\pdfoutput=1
\documentclass[11pt]{article}

\usepackage[margin=1in]{geometry}
\usepackage{amsmath,amssymb,amsthm,mathtools}
\usepackage[T1]{fontenc}
\usepackage{lmodern}
\usepackage{microtype}
\usepackage{authblk}
\usepackage[table]{xcolor}
\usepackage[most]{tcolorbox}
\usepackage[section]{placeins}

\usepackage{booktabs,array,tabularx,xltabular}
\usepackage[font=small,labelfont=bf]{caption}
\usepackage{enumitem}
\setlist{itemsep=3pt plus 1pt,topsep=5pt plus 1pt,parsep=0pt}
\usepackage{tikz}
\usetikzlibrary{decorations.pathreplacing,arrows.meta,positioning,fit,backgrounds,calc,shapes.geometric}
\usepackage[hyphens]{url}

\usepackage{hyperref}
\usepackage[capitalise,noabbrev,nameinlink]{cleveref}

\definecolor{hlink}{RGB}{28,55,120}
\definecolor{hcite}{RGB}{23,95,70}
\definecolor{hurl}{RGB}{15,85,110}
\hypersetup{
  colorlinks=true,
  linkcolor=hlink,
  citecolor=hcite,
  urlcolor=hurl,
  linktoc=page,
  bookmarksnumbered=true,
  bookmarksdepth=3,
  pdftitle={Classical Obfuscation of Quantum Channels},
  pdfauthor={Atul Mantri},
}

\crefname{fact}{Fact}{Facts}
\crefname{claim}{Claim}{Claims}
\crefname{appendix}{Appendix}{Appendices}
\crefname{subappendix}{Appendix}{Appendices}

\newtcolorbox{protocolbox}[2][]{
  enhanced,
  breakable=false,
  colback=white,
  colframe=black,
  colbacktitle=white,
  coltitle=black,
  fonttitle=\bfseries\small,
  title={#2},
  boxrule=0.5pt,
  titlerule=0.4pt,
  arc=0pt,
  left=9pt,right=9pt,top=7pt,bottom=7pt,
  toptitle=4.5pt,bottomtitle=4.5pt,
  before skip=10pt plus 2pt,after skip=10pt plus 2pt,
  #1
}

\newtheoremstyle{balancedplain}{9pt plus 2pt minus 1pt}{8pt plus 2pt minus 1pt}{\itshape}{}{\bfseries}{.}{0.55em}{}
\newtheoremstyle{balanceddef}{9pt plus 2pt minus 1pt}{8pt plus 2pt minus 1pt}{\normalfont}{}{\bfseries}{.}{0.55em}{}
\theoremstyle{balancedplain}
\newtheorem{theorem}{Theorem}[section]
\newtheorem{lemma}[theorem]{Lemma}
\newtheorem{proposition}[theorem]{Proposition}
\newtheorem{corollary}[theorem]{Corollary}
\newtheorem{fact}[theorem]{Fact}
\newtheorem{claim}[theorem]{Claim}
\newtheorem*{theoremA}{Theorem A (informal)}
\newtheorem*{theoremB}{Theorem B (informal)}
\theoremstyle{balanceddef}
\newtheorem{definition}[theorem]{Definition}
\newtheorem{example}[theorem]{Example}
\newtheorem{remark}[theorem]{Remark}

\newtcolorbox[use counter*=theorem, crefname={Construction}{Constructions}]{constructionbox}[2][]{
  enhanced,
  breakable=false,
  float=tbp,
  colback=white,
  colframe=black,
  colbacktitle=white,
  coltitle=black,
  fonttitle=\bfseries,
  title={Construction~\thetcbcounter: #2},
  boxrule=0.5pt,
  titlerule=0.4pt,
  arc=0pt,
  left=9pt,right=9pt,top=7pt,bottom=7pt,
  toptitle=4.5pt,bottomtitle=4.5pt,
  before skip=10pt plus 2pt,after skip=10pt plus 2pt,
  #1
}

\newcommand{\proofidea}[1][Proof idea]{\par\addvspace{6pt plus 2pt minus 1pt}\noindent\textit{#1.}\enspace\ignorespaces}
\newcommand{\proofstage}[1]{\par\addvspace{6pt plus 2pt minus 1pt}\noindent\textit{#1.}\enspace\ignorespaces}

\newcommand{\ket}[1]{\lvert #1\rangle}
\newcommand{\bra}[1]{\langle #1\rvert}
\newcommand{\braket}[2]{\langle #1\vert #2\rangle}
\newcommand{\norm}[1]{\lVert #1\rVert}
\newcommand{\dnorm}[1]{\lVert #1\rVert_{\diamond}}
\newcommand{\opnorm}[1]{\lVert #1\rVert_{\mathrm{op}}}
\DeclareMathOperator{\Tr}{Tr}
\DeclareMathOperator{\negl}{negl}
\DeclareMathOperator{\poly}{poly}
\DeclareMathOperator{\diag}{diag}
\newcommand{\Swap}{\mathsf{Swap}}
\newcommand{\id}{\mathrm{id}}
\newcommand{\E}{\mathbb{E}}
\newcommand{\F}{\mathbb{F}}

\title{Classical Obfuscation of Quantum Channels}
\author{Atul Mantri\thanks{atulmantri@vt.edu}}
\affil{Department of Computer Science, Virginia Tech, Blacksburg, VA 24061, USA}
\date{}

\AtBeginDocument{\setlength{\abovedisplayskip}{8.5pt plus 2pt minus 1.5pt}\setlength{\belowdisplayskip}{8.5pt plus 2pt minus 1.5pt}\setlength{\abovedisplayshortskip}{5.5pt plus 1.5pt minus 1pt}\setlength{\belowdisplayshortskip}{6.5pt plus 1.5pt minus 1pt}}

\newcommand{\tocdivider}{\addvspace{0.5em}}
\newcommand{\beginappendixtoc}{\newpage\noindent{\large\bfseries Appendices}\par\nobreak\addvspace{0.35em}}

\begin{document}
\maketitle
\thispagestyle{plain}

\begin{abstract}
We construct a reusable, non-interactive classical obfuscator for all polynomial-size quantum circuits in the classical oracle model, assuming post-quantum one-way functions. An obfuscated program consists of a public string and hidden classical functions queried in superposition. Evaluation applies the circuit's channel with exponentially small error, even on entangled inputs, and needs no quantum memory between uses.

Prior obfuscators for general quantum circuits output a quantum state holding authenticated magic states. Our evaluator instead prepares a circuit-independent state by querying the classical functions and teleports every gate, including non-Clifford gates, through Bell pairs, with the measurements performed by further queries.

We prove simulation-based security relative to an ideal functionality that answers forward, inverse, and complex-conjugate queries to a random Stinespring dilation of the channel. This implies indistinguishability obfuscation (iO) for circuits with negligibly close channels. Such queries are inherent to classical programs, whose evaluation can be repeated, inverted, and complex-conjugated. Indeed, we prove unconditionally that the programs of any correct classical obfuscator, with or without classical oracles, can be used to implement this functionality efficiently. Under our assumption, our obfuscator thus satisfies an oracle-model analogue of best-possible obfuscation among classical programs.

In the classical oracle model, a reusable quantum state of superlogarithmic size is necessary and sufficient to achieve security without conjugate queries, assuming post-quantum one-way functions. In the plain model, even with conjugate queries, no correct classical obfuscator achieves simulation-based security for an explicit family of one-qubit phase gates. For this family, correct plain-model iO implies post-quantum one-way functions.
\end{abstract}

\newpage
\pagestyle{plain}
{\small\linespread{0.97}\selectfont\setlength{\parskip}{0pt}\tableofcontents}

\newpage
\pagestyle{plain}
\thispagestyle{plain}
\section{Introduction}\label{sec:intro}

An obfuscator maps a program to another program with the same functionality while hiding its implementation. For quantum computation, the obfuscator takes a classical description of a quantum circuit. The circuit's functionality is the quantum channel it implements on arbitrary inputs, including inputs entangled with external systems.

In the classical oracle model, the evaluator can query hidden classical functions in superposition. A classical circuit can be obfuscated trivially in this model by providing the circuit itself as the oracle. A quantum circuit cannot, because it acts on superpositions and outputs quantum states that a classical function cannot directly compute. Prior work divides into two lines. The first constructs \emph{quantum obfuscated programs}, in which the obfuscated program contains a quantum state. In the classical oracle model, such programs are known for pseudo-deterministic circuits~\cite{BKNY23,BBV24}, unitary and approximately unitary circuits~\cite{HT25}, and all quantum channels under post-quantum one-way functions~\cite{HT26}. In these constructions, the obfuscator is quantum, and the evaluator must maintain quantum memory between evaluations.

The second line constructs \emph{classical obfuscated programs}, which were known only for restricted classes (\cref{tab:results}). Prior constructions handle Clifford circuits~\cite{BK21}, null quantum circuits that reject every input with overwhelming probability~\cite{BM22}, unitary circuits under uninstantiated assumptions~\cite{GGHL26}, and classical-input classical-output pseudo-deterministic circuits in the classical oracle model under learning with errors (LWE)~\cite{BGMS25}. Using interaction instead of a non-interactive classical program, Kalai, Khurana, and Raizes~\cite{KKR26} show under LWE how a classical obfuscator can interact with a quantum evaluator over classical communication so that the evaluator obtains a quantum obfuscated program. Their protocol preserves an underlying obfuscator's indistinguishability obfuscation (iO) guarantee, or achieves $\epsilon$-simulation in the classical oracle model.

A classical obfuscated program can be generated by a classical computer, and its evaluator needs no quantum memory between evaluations. Its classical string can be stored, published, and sent classically, although evaluating a copy in the classical oracle model still requires query access to the hidden classical functions. A classical program can be copied, so it does not offer the copy protection of quantum obfuscated programs~\cite{CG24,BBV24}. Nevertheless, these classical advantages motivate the question left open by prior work~\cite{BKNY23,BBV24,BGMS25,KKR26}:
\begin{center}
\emph{Can a non-interactive classical obfuscator output\\ a classical obfuscated program for every quantum channel?}
\end{center}

In this work, we answer this question positively in the classical oracle model under post-quantum one-way functions secure against non-uniform quantum polynomial-time algorithms with classical advice. We construct a non-interactive classical obfuscator for all quantum channels (Theorem~A). Our construction achieves simulation-based security relative to an ideal functionality with conjugate queries, which implies indistinguishability obfuscation. We also show, without computational assumptions, that an obfuscated program from any correct classical obfuscator can be used to implement our ideal functionality with negligible average error. Moreover, under post-quantum one-way functions, no correct classical obfuscator for all channels achieves simulation-based security without conjugate queries (Theorem~B).

Prior obfuscators beyond restricted circuit classes output quantum obfuscated programs. Bartusek, Brakerski, and Vaikuntanathan~\cite{BBV24} and Huang and Tang~\cite{HT25} distribute an authenticated quantum state holding the circuit and authenticated magic states, with Huang and Tang~\cite{HT25} adding signed input and output teleportation. Huang and Tang~\cite{HT26} use this construction as a building block to obfuscate arbitrary channels. Bartusek, Gupte, Mutreja, and Shmueli~\cite{BGMS25} identify these encoded magic states as the obstacle to constructing a classical program. A classical program exposes only classical oracles, whose query unitaries are real-valued permutations of basis states that rule out secret-phase states while permitting arbitrary state copying and inverted or complex-conjugated evaluation~\cite{Zha25,HT25}.

Drawing on measurement-based quantum computation and gate teleportation (\cref{sec:overview}), we move the circuit out of the quantum state and into the classical functions that the oracles evaluate on measurement outcomes. Every measurement basis is public and circuit-independent. The evaluator prepares a circuit-independent state of coset-encoded $\ket{+}$ qubits, with no magic states and no Pauli-$Z$ one-time pad, and teleports every gate through Bell pairs. For the controlled-controlled-$Z$ ($\mathrm{CCZ}$) gate on qubits $1,2,3$ paired with the first qubits $1',2',3'$ of three Bell pairs, rotating the Bell observable $X_1 X_{1'}$ by $\mathrm{CCZ}$ gives $X_1 X_{1'}\mathrm{CZ}_{2,3}$, which is diagonal in the $(X,X,Z,Z)$ product basis with binary outcome $x_1 \oplus x_{1'} \oplus z_2 z_3$ from the decoded bits. The non-Clifford step thus reduces to a classical AND gate inside the oracle, while all teleportation corrections remain Pauli operators.

Three further mechanisms complete the construction and security proof (\cref{sec:overview}). First, the construction omits the Pauli-$Z$ one-time pad, assigns independent coset keys to each qubit, and rejects the zero string in basis~$X$. In the security proof, we restore authentication by conditioning on auxiliary random superspaces: coset shifts cancel off-diagonal $\ket{+}\!\bra{-}$ terms while averaging over the conditional key distribution makes encodings of $\ket{+}$ and $\ket{-}$ statistically close. Second, to handle multi-copy attacks, we combine $2^\lambda$ independent \emph{instances} with pseudorandomly derived keys and instance nonces. Following~\cite{SZ25,HV25,BGMS25}, we extend our stateful quantum single-instance simulator across all instances via a compressed database indexed by collision-free $3\lambda$-bit identifiers. Third, to hide the circuit's purification, we apply the input Pauli correction only when all ancillas are in~$\ket{0}$. By the unitary equivalence of projective measurements with equal induced POVM elements (\cref{lem:compare}), the adversary's view in the simulation then depends only on the channel.

\subsection{Our results}

A \emph{classical obfuscator} is a non-interactive classical probabilistic polynomial-time algorithm that maps $1^\lambda$ and a quantum circuit $D$, implementing a quantum channel $\Phi_D$, to a classical obfuscated program~$K$. It comes with a quantum evaluation algorithm that implements a channel $\Psi_{D,K}$ on fresh ancillas. We consider three models. In the \emph{classical oracle model}, $K$ pairs a public classical string with coherent access to hidden classical functions. In the \emph{quantum-accessible pseudorandom oracle (QPrO) model}~\cite{JLLW23,BJRT25}, the oracle is sampled from public parameters alone, independently of the circuit. In the \emph{plain model}, $K$ is only a string. Correctness requires expected diamond-norm error $\E_K\dnorm{\Psi_{D,K}-\Phi_D}\le\negl(\lambda)$, which implies reusability. Half of the diamond norm between two channels equals the maximum single-query distinguishing advantage, even on inputs entangled with external systems. The \emph{circuit parameters} of $D$ are public polynomial upper bounds on its size and number of qubits, together with the numbers and positions of its input and output qubits. Whenever we compare two circuits, they have the same circuit parameters, and we consider non-uniform quantum polynomial-time adversaries with classical advice (\cref{sec:models}).

We define \emph{simulation-based security} following Huang and Tang~\cite{HT26}, who call this notion ideal obfuscation. We require a single efficient simulator that outputs a public string and answers oracle queries so that no efficient adversary can distinguish it from the obfuscated program. The simulator receives only the circuit parameters and query access to an \emph{ideal functionality} determined by $\lambda$, those parameters, and the channel~$\Phi$. Since the evaluation algorithm is public and queries classical oracles with real-valued query unitaries, an adversary can evaluate the program in superposition, invert it, and run its entrywise complex conjugate. The ideal functionality must therefore support all three operations.

Our ideal functionality $\mathcal{I}_{\Phi,e}$ exposes reversible and complex-conjugated access to a channel $\Phi$ from input register $X$ to output register $B$ without revealing how $\Phi$ is implemented. By deferring measurements and keeping all discarded qubits in an $e$-qubit environment register $E$, any circuit for $\Phi$ defines an isometry $V : X \to B \otimes E$, called a Stinespring dilation of~$\Phi$ (\cref{sec:chan-to-unitary}). Two circuits for the same channel yield dilations that differ by a unitary on~$E$. The functionality therefore samples one Haar-random unitary $L_\star$ on $E$, reused across all queries, and composes it with~$V$. By Haar invariance, the distribution of $(I_B\otimes L_\star)V$ depends only on $\Phi$ and~$e$.

To support forward and inverse queries without exposing how a circuit behaves on nonzero ancillas, we identify $B \otimes E$ with $X \otimes A$ for an ancilla register $A$ of matching size and adjoin a flag qubit~$\mathrm{fl}$. We then define the unitary $G$ by
\begin{align*}
  G\,\ket{0}_{\mathrm{fl}}\ket{\psi}_X\ket{0}_A &= \ket{1}_{\mathrm{fl}}\,(I_B\otimes L_\star)V\ket{\psi},\\
  G\,\ket{1}_{\mathrm{fl}}\,(I_B\otimes L_\star)V\ket{\psi} &= \ket{0}_{\mathrm{fl}}\ket{\psi}_X\ket{0}_A
\end{align*}
for every $\ket{\psi}\in X$, where $G$ acts as the identity on all states orthogonal to these. A query with the flag in $\ket{0}$ thus applies the channel, and a query with the flag in $\ket{1}$ undoes it. Using the same unitary $L_\star$, the functionality $\mathcal{I}_{\Phi,e}$ gives controlled access to $G$ and to its entrywise complex conjugate, even in superposition across both branches. We call queries to the complex conjugate \emph{conjugate queries}. We choose $e$ as a polynomial function of $\lambda$ and the circuit parameters so that $E$ holds all discarded qubits and $2^e / (|X||B|)$ grows superpolynomially in~$\lambda$, where $|X|$ and $|B|$ denote the dimensions of $X$ and~$B$. Under this choice, $\mathcal{I}_{\Phi,e}$ can be implemented efficiently, up to negligible error, from any circuit for~$\Phi$ with these circuit parameters~\cite{GY25,FLMNW26} (\cref{sec:ideal-functionality}).

\begin{theoremA}
Assume post-quantum one-way functions secure against non-uniform quantum polynomial-time algorithms with classical advice. In the classical oracle model, there is a classical obfuscator for all polynomial-size quantum circuits with the following properties:
\begin{enumerate}[label=(\arabic*)]
\item \emph{Correctness.} For every circuit, its obfuscated program implements the circuit's channel with exponentially small diamond-norm error on each use.
\item \emph{Simulation-based security.} The obfuscator satisfies simulation-based security relative to $\mathcal{I}_{\Phi,e}$.
\item \emph{Indistinguishability obfuscation.} In particular, it is an indistinguishability obfuscator: obfuscated programs of circuits with matching circuit parameters and negligibly close channels are computationally indistinguishable.
\end{enumerate}
\end{theoremA}

We state Theorem~A formally in \cref{thm:main} (proved via \cref{lem:evalcorrect,thm:sim-ideal,cor:sim-to-io}), with the required primitives derived from post-quantum one-way functions in \cref{lem:owf}.

We next show that conjugate queries are inherent to classical obfuscated programs. The ideal functionality of Huang and Tang~\cite{HT26} answers forward and inverse queries to a random unitary extension of the channel.

\begin{theoremB}
\leavevmode
\begin{enumerate}[label=(\arabic*)]
\item \emph{Necessity of conjugate queries.} Under the assumption of Theorem~A, no correct classical obfuscator for all channels satisfies simulation-based security relative to $\mathcal{I}_{\Phi,e}$ without its conjugate queries, nor relative to the ideal functionality of Huang and Tang~\cite{HT26}.
\item \emph{Unconditional converse.} For every correct classical obfuscator in the plain, classical oracle, or QPrO model, there is an efficient quantum algorithm that, given the circuit parameters of a circuit~$D$ and an obfuscated program $K$ of~$D$, answers polynomially many queries to $\mathcal{I}_{\Phi_D,e}$ sampled independently of~$K$. Its statistical error is negligible on average over~$K$, without computational assumptions.
\item \emph{Characterization and best-possible obfuscation.} If some correct classical obfuscator, in any of the three models, satisfies simulation-based security relative to an ideal functionality $\mathcal{G}$, then $\mathcal{I}_{\Phi,e}$ can be implemented from $\mathcal{G}$ without computational assumptions. Conversely, under the assumption of Theorem~A, if $\mathcal{I}_{\Phi,e}$ can be implemented from $\mathcal{G}$, then our obfuscator in the classical oracle model satisfies simulation-based security relative to $\mathcal{G}$ (\cref{thm:characterization}). In particular, our obfuscator achieves an oracle-model analogue of best-possible obfuscation~\cite{GR07} among classical programs (\cref{cor:best-possible}).
\end{enumerate}
\end{theoremB}

We state Theorem~B formally in \cref{prop:separation,cor:no-conj-imposs,prop:converse,thm:characterization,cor:best-possible}. In Part~(2), the error bound holds even against computationally unbounded distinguishers that hold~$K$. This converse is nontrivial because the evaluator's workspace can be arbitrarily larger than~$E$ while its channel only approximates~$\Phi_D$. We handle both issues unconditionally via path recording and a Choi-matrix polynomial continuity bound. In Part~(3), best-possible obfuscation means that given any correct classical obfuscated program for~$D$, together with the circuit parameters of $D$ and of any $D'$ implementing a negligibly close channel, an efficient algorithm can simulate our obfuscated program for~$D'$.

\paragraph{Classical obfuscation in the QPrO model.} We compile the obfuscated program of Theorem~A into a single reusable classical string relative to one QPrO whose distribution depends only on $\lambda$ and the circuit parameters (\cref{cor:qpro}). We apply the ideal obfuscator for classical circuits in the QPrO model of Jain, Lin, Luo, and Wichs~\cite{JLLW23}, whose post-quantum security is proved by Bartusek et al.~\cite{BJRT25}, to the classical oracle circuits of Theorem~A, and we show that all guarantees of Theorem~A carry over. Here we additionally assume subexponentially secure post-quantum functional encryption and pseudorandom functions (PRFs), as well as security of the QPrO ideal obfuscator~\cite{JLLW23,BJRT25} against two-stage adversaries sharing an auxiliary input.

\paragraph{Obfuscation with a small quantum state.} In the classical oracle model under post-quantum one-way functions, we determine the quantum state size required to eliminate conjugate queries. We consider obfuscators whose obfuscated program includes a reusable $s$-qubit quantum state returned after each evaluation. We prove that simulation-based security relative to $\mathcal{I}_{\Phi,e}$ without conjugate queries, or relative to the ideal functionality of Huang and Tang~\cite{HT26}, requires $s=\omega(\log\lambda)$ qubits, already for an explicit family of circuits preparing pseudorandom phase states with common circuit parameters (\cref{qs:thm:lower}). Conversely, for every efficiently computable, polynomially bounded $s=\omega(\log\lambda)$, we show that one circuit-size-independent $s$-qubit stabilizer state suffices to achieve the ideal security of Huang and Tang~\cite{HT26} for all channels from post-quantum one-way functions (\cref{qs:thm:upper}). We thus reduce the quantum state size from $\poly(\lambda,|D|)$ qubits in the construction of~\cite{HT26} to $\omega(\log\lambda)$ qubits.

\paragraph{Private-key classical verification of quantum sampling.} Applying Theorem~A, we obtain non-interactive classical verification of quantum sampling with a reusable obfuscated program (\cref{cor:sampling-verif}). We obfuscate a sampler that outputs a fresh random nonce, a sample encrypted under a one-time pad, and an authentication tag. A stateful classical verifier holding a secret key verifies candidate samples without running the sampler. It rejects repeated nonces and privately recovers accepted samples. Even when the adversary interleaves adaptive quantum queries with submitting candidate samples, we can simulate the interaction from independent samples of the target distribution.

\paragraph{The plain model.} In the plain model the obfuscated program is only a string, so a simulator must finish all its queries before the program is evaluated. We show that no correct plain-model classical obfuscator for an explicit family of one-qubit phase gates with angles $\pi 2^{-j}$ together with the identity ($\theta=0$) satisfies simulation-based security relative to $\mathcal{I}_{\Phi,e}$, even against a distinguisher that evaluates the program only once. Moreover, correct plain-model iO for this family, which requires security even at negligible nonzero diamond distances, implies the one-way functions used in Theorem~A (\cref{prop:plain-phase}). We further prove equivalence to correct plain-model iO for biased-coin circuits that output either $0$ or the AND of $j$ fair coins, and for all circuits of logarithmic total width (\cref{prop:plain-width}). Plain-model iO for all channels remains open (\cref{sec:discussion}).

\paragraph{Organization.} \Cref{sec:overview} gives a technical overview of our results. \Cref{sec:models} defines our notation, models, ideal functionality, and cryptographic primitives. \Cref{sec:oracle} presents the obfuscation construction, states Theorem~A formally, and proves correctness, and \Cref{sec:simulation} proves simulation-based security and iO. \Cref{sec:bestpossible} establishes the necessity of conjugate queries, the unconditional converse, best-possible obfuscation, and the small-quantum-state threshold. \Cref{sec:further} develops QPrO compilation and private-key verification of quantum sampling, \Cref{sec:plain} presents our plain-model results, and \Cref{sec:discussion} discusses open problems. Full proofs appear in \crefrange{app:owf}{app:plain}.

\subsection{Related work}\label{sec:related}

We compare prior obfuscators with ours in \cref{tab:results}. Here iO covers negligibly close channels, and null-iO hides null circuits. Virtual black-box denotes simulation from oracle access to the circuit's functionality, ideal denotes simulation relative to each work's ideal functionality, and $\epsilon$-simulation allows simulation error~$\epsilon$~\cite{KKR26}. In the construction of Bartusek and Malavolta~\cite{BM22}, evaluation uses multiple copies of the input and achieves correctness on inputs with nearly deterministic outcomes. Their plain-model construction assumes a trapdoor dual-mode CVQC scheme, which they derive from LWE in the QROM.

\begin{table}[tbp]
\begingroup
\footnotesize
\setlength{\tabcolsep}{4pt}
\setlength{\aboverulesep}{0pt}
\setlength{\belowrulesep}{0pt}
\setlength{\extrarowheight}{1.5pt}
\renewcommand{\arraystretch}{1.18}
\begin{tabularx}{\textwidth}{l>{\raggedright\arraybackslash}p{2.05cm}>{\raggedright\arraybackslash}p{2.90cm}>{\raggedright\arraybackslash}p{2.15cm}>{\raggedright\arraybackslash}p{2.45cm}>{\raggedright\arraybackslash}X}
\toprule
\textbf{Work} & \textbf{Program} & \textbf{Circuits} & \textbf{Model} & \textbf{Security} & \textbf{Assumptions}\rule[-3.5pt]{0pt}{0pt}\\
\midrule
\cite{BKNY23} & quantum & pseudo-deterministic & classical oracle & virtual black-box & LWE\\
\addlinespace[2pt]
\cite{BBV24} & quantum & pseudo-deterministic & classical oracle & ideal & none, or OWF for efficient oracles\\
\addlinespace[2pt]
\cite{HT25} & quantum & approximately unitary circuits & classical oracle & ideal & none, or OWF for efficient oracles\\
\addlinespace[2pt]
\cite{HT26} & quantum & all channels & classical oracle & ideal & OWF\\
\addlinespace[2pt]
\cite{HT26} & quantum & all channels & QPrO & ideal & subexponential OWF and FE\\
\addlinespace[2pt]
\cite{KKR26} & quantum, interactive (classical comm.) & quantum circuits & plain or classical oracle & underlying iO, or $\epsilon$-simulation & LWE, underlying obfuscator\\
\addlinespace[2pt]
\rowcolor{black!7}\textbf{This work} & quantum, $\omega(\log\lambda)$ qubits\rule[-3.5pt]{0pt}{0pt} & all channels & classical oracle & ideal without conjugate queries\rule[-3.5pt]{0pt}{0pt} & OWF\\
\midrule
\cite{BK21} & classical & Clifford circuits & plain & perfect iO & none\\
\addlinespace[2pt]
\cite{BM22} & classical & null quantum circuits & plain or QROM & null-iO & classical iO, LWE, and trapdoor dual-mode CVQC (from LWE in QROM)\\
\addlinespace[2pt]
\cite{BGMS25} & classical & pseudo-deterministic & classical oracle & ideal & LWE\\
\addlinespace[2pt]
\cite{GGHL26} & classical & ancilla-free or tidy unitaries & plain & iO & uninstantiated: quantum SCP, quantum RIO, and stability\\
\addlinespace[2pt]
\rowcolor{black!7}\textbf{This work} & classical & all channels & classical oracle & ideal, with conjugate queries\rule[-2.5pt]{0pt}{0pt} & OWF\\
\arrayrulecolor{white}\hline\arrayrulecolor{black}
\rowcolor{black!7}\textbf{This work} & classical & all channels & QPrO & ideal, with conjugate queries\rule[-3.5pt]{0pt}{0pt} & OWF, subexponential FE and PRF, and auxiliary-input security of \cite{JLLW23,BJRT25}\rule[-3.5pt]{0pt}{0pt}\\
\bottomrule
\end{tabularx}
\endgroup
\caption{Obfuscators for quantum circuits (rows of this work are highlighted). The \textbf{Program} column indicates whether the obfuscated program is quantum or classical, and tidy unitaries clean their ancillas~\cite{GGHL26}. QPrO denotes a quantum-accessible pseudorandom oracle, QROM the quantum random oracle model, CVQC classical verification of quantum computation, SCP split-circuit pseudorandomness, and RIO random-input obfuscation~\cite{GGHL26}. Here OWF, FE, and PRF denote post-quantum one-way functions, functional encryption, and pseudorandom functions.}
\label{tab:results}
\end{table}

Beyond reusable obfuscation, Gupte et al.~\cite{GLQRRZ26} build quantum one-time programs for all channels with single-effective-query security, and Stambler~\cite{Sta25} studies classical protocols for one-time programs and stateful obfuscation. Broadbent and Kazmi~\cite{BK21} give single-use quantum obfuscated programs for logarithmic $T$-count circuits from classical iO, and Nevin~\cite{Nev25} extends this to $T$-depth one with an $\mathrm{NP}$-hardness barrier at $T$-depth $O(\log n)$.

Gheorghiu, Gupte, Havl{\'\i}{\v{c}}ek, and Liu~\cite{GGHL26} adapt the local-mixing framework of Canetti, Chamon, Mucciolo, and Ruckenstein~\cite{CCMR25} to construct an obfuscator for ancilla-free and tidy unitaries under uninstantiated assumptions. Zhandry refutes classical SCP~\cite{Zha26SCP}. Unlike classical probabilistic iO~\cite{CLTV15}, which gives computational correctness on distinct inputs, our obfuscator is correct under repeated evaluations on arbitrary inputs.

Alagic, Jeffery, and Jordan~\cite{AJJ14} obfuscate braid-group unitaries classically, and Coladangelo and Gunn~\cite{CG24} link quantum state iO to copy protection. Plain-model virtual black-box obfuscation of quantum circuits with classical programs is impossible~\cite{AF16,ABDS21}. Assuming a $\mathrm{QMA}$ versus $\mathrm{QCIP}[2]$ gap problem, Barhoush, Morimae, and Movassagh~\cite{BMM26} separate plain-model classical null-iO from falsifiable assumptions under reductions that make classical, non-adaptive queries at the same security parameter. Barhoush~\cite{Bar26} constructs such a problem relative to a unitary oracle and obtains a conditional relativized barrier for plain-model iO (\cref{sec:discussion}).

We build on the coset authentication code~\cite{BBV24}, the compiler of Huang and Tang~\cite{HT25} (signed measurements), and secret-bijection state preparation~\cite{SZ25}. Our converse extends the path-recording oracle of Ma and Huang~\cite{MH25} (see also~\cite{SMLBH25} for conjugate path recording), and our separation builds on the reality testing of Tang, Wright, and Zhandry~\cite{TWZ25}.

\subsection{AI disclosure and acknowledgments}

Between April and November 2026, the author tried to approach classical obfuscation of quantum circuits using ideas from measurement-based quantum computation and gate teleportation, later focusing on the non-interactive setting left open by Kalai, Khurana, and Raizes~\cite{KKR26}. Working with GPT-6.2 Astra made this approach work, leading to a way to avoid authenticated magic states by teleporting gates through ordinary Bell pairs and implementing the non-Clifford step via coherent queries to classical measurement oracles. GPT-6.2 Astra contributed substantially to the main mathematical ideas in this paper (including this gate-teleportation construction and the converse characterizing what any correct classical obfuscated program reveals) and to turning them into explicit constructions and proofs. GPT-6.3 Astra and Claude Fable 5.2 were used to identify errors, extend the results, and suggest better ways to formulate proofs and restructure the paper. Gemini was used in drafting and editing the manuscript, and the author takes full responsibility for its contents.

This project was supported by credits from Anthropic's AI for Science program and access through Google's Antigravity for Science program (both used for editing and revising the manuscript), as well as the author's faculty startup grant from Virginia Tech.

\section{Technical overview}\label{sec:overview}

In this section, we give an overview of our construction and proofs. We present the obstacles to classical obfuscation and a one-gate warm-up in \cref{sec:overview-classical}, and we describe the full construction in \cref{sec:overview-construction}. We establish purification invariance in \cref{sec:overview-channel} and outline the three-stage security proof in \cref{sec:overview-security}. Finally, we discuss conjugate queries, best-possible obfuscation, and obfuscation with a small quantum state in \cref{sec:overview-simulation,sec:overview-further}. Until \cref{sec:overview-security}, we replace the pseudorandom primitives by uniformly random functions and a uniform bijection, and we assume exact gate synthesis.

\subsection{From quantum to classical programs}\label{sec:overview-classical}

Our starting point is the quantum obfuscated programs of Bartusek, Brakerski, and Vaikuntanathan~\cite{BBV24} and Huang and Tang~\cite{HT25}, which Huang and Tang~\cite{HT26} extend to all quantum channels. These constructions combine three building blocks. First, a \emph{coset authentication code}~\cite{BBV24} encodes each logical qubit as a uniform superposition over a coset of a secret subspace with a quantum one-time pad. Second, \emph{subspace states}~\cite{BDS16} act as quantum one-time signatures on classical input-teleportation outcomes~$h$~\cite{HT25}. Third, the quantum state stores encoded circuit bits together with authenticated magic states for non-Clifford gates.

Moving to a classical obfuscated program creates three structural obstacles, all arising from one property: a classical program exposes only classical oracles, whose query unitaries are real-valued permutations of computational-basis states.
\begin{enumerate}[label=(\arabic*),itemsep=3pt,topsep=4pt]
\item \emph{No secret phases.} To let the evaluator prepare the key-dependent state itself, we provide a secret bijection $\varphi$ onto the secret cosets and subspaces together with its partial inverse~\cite{SZ25,HV25,BGMS25}. Querying $\varphi$ on a uniform superposition and uncomputing the input prepares a uniform superposition over hidden cosets and subspaces with no secret phases. Any classical oracle that applies secret phases for magic states or Pauli-$Z$ one-time pads reveals those phases when queried on computational-basis states, which breaks authentication. Our initial state therefore contains neither magic states nor a Pauli-$Z$ one-time pad.
\item \emph{Unbounded copying of the program.} An evaluator that can prepare the state once can prepare arbitrarily many copies of it. Two copies of a subspace state allow signing both values of a bit, so one set of keys tolerates only one copy. We therefore combine $2^\lambda$ independent \emph{instances}, each with its own keys, state, oracles, and instance nonce.
\item \emph{Complex conjugation of evaluation.} Since every classical oracle's query unitary is real-valued, an adversary can run the entrywise complex conjugate of the evaluation algorithm on the same oracles~\cite{Zha25,HT25}. Simulation must therefore allow conjugate queries, which Theorem~B proves are necessary.
\end{enumerate}

\paragraph{Warm-up: teleporting a $\mathrm{CCZ}$ gate with a classical oracle.}
We first show the main step on a single gate. An evaluator holds a three-qubit state $\ket{\psi}$ on a register $\mathsf{M}=(\mathsf{M}[1],\mathsf{M}[2],\mathsf{M}[3])$ and three Bell pairs $\ket{\Phi^+}^{\otimes 3}$ on registers $\mathsf{L}\mathsf{R}$, with $\ket{\Phi^+}=(\ket{00}+\ket{11})/\sqrt{2}$, and it should obtain $\mathrm{CCZ}\ket{\psi}$ up to a Pauli correction, without a magic state. For this warm-up, we assume that the evaluator can neither read nor alter the qubits of $\mathsf{M}$ and $\mathsf{L}$ and can measure them only by querying a classical oracle; in the construction, the coset authentication code provides this (\cref{sec:overview-construction}).

The natural approach, used with magic states in~\cite{BBV24,HT25}, is gate teleportation~\cite{GC99}: apply $\mathrm{CCZ}$ to the Bell pairs in advance and teleport $\ket{\psi}$ through them. However, the evaluator would then need these Bell pairs in authenticated form with $\mathrm{CCZ}$ already applied. This state has phases that depend on the encoded values, and by obstacle~(1) our program gives the evaluator no oracle that applies such phases. Moreover, on Bell outcome $(\xi,\zeta)\in\{0,1\}^3\times\{0,1\}^3$, teleportation leaves the correction $\mathrm{CCZ}\,(X^\xi Z^\zeta)\,\mathrm{CCZ}$, which is not a Pauli operator. We instead keep the plain Bell pairs and rotate the measurement. Measuring $\mathsf{M}\mathsf{L}$ in the basis
\[
  (\mathrm{CCZ}\otimes I)\ket{\Omega_{\xi,\zeta}},
  \qquad
  \ket{\Omega_{\xi,\zeta}}=(I\otimes X^\xi Z^\zeta)\ket{\Phi^+}^{\otimes 3},
\]
leaves $X^\xi Z^\zeta\,\mathrm{CCZ}\ket{\psi}$ on $\mathsf{R}$ (\cref{lem:comp-gate}), so the correction is a Pauli operator and no magic state is used.

It remains to see how a classical oracle can perform this entangled measurement. The Bell basis on $\mathsf{M}\mathsf{L}$ is the joint eigenbasis of the six commuting observables $Z_{\mathsf{M}[i]}Z_{\mathsf{L}[i]}$ and $X_{\mathsf{M}[i]}X_{\mathsf{L}[i]}$ for $i\in\{1,2,3\}$. Rotating by $\mathrm{CCZ}$ leaves the observables $Z_{\mathsf{M}[i]}Z_{\mathsf{L}[i]}$ unchanged and changes $X_{\mathsf{M}[1]}X_{\mathsf{L}[1]}$ into
\[
  (\mathrm{CCZ}\otimes I)\,(X_{\mathsf{M}[1]}X_{\mathsf{L}[1]})\,(\mathrm{CCZ}\otimes I)
  = X_{\mathsf{M}[1]}X_{\mathsf{L}[1]}\,\mathrm{CZ}_{\mathsf{M}[2]\mathsf{M}[3]}.
\]
This observable is diagonal in the product basis in which $\mathsf{M}[1]$ and $\mathsf{L}[1]$ are decoded in the $X$ basis and $\mathsf{M}[2]$ and $\mathsf{M}[3]$ in the $Z$ basis. The evaluator must know these bases: in the construction, it applies Hadamard gates to an encoded qubit before a query that decodes it in the $X$ basis. Writing $x_q$ and $z_q$ for the bits decoded on qubit~$q$, the eigenvalue of the observable is $(-1)^{f}$, where
\[
  f = x_{\mathsf{M}[1]}\oplus x_{\mathsf{L}[1]}\oplus z_{\mathsf{M}[2]}z_{\mathsf{M}[3]}.
\]
To measure the observable, the oracle decodes the four qubits in these bases, computes $f$ into an answer register, and uncomputes the decoded values, so that only this one observable is measured. This matters because $\mathsf{M}[1]$ is decoded in the $X$ basis here and in the $Z$ basis in the queries for $i=2,3$. The observables for $i=2,3$ are obtained by permuting the indices, and the observables $Z_{\mathsf{M}[i]}Z_{\mathsf{L}[i]}$ give the bits $z_{\mathsf{M}[i]}\oplus z_{\mathsf{L}[i]}$. The six observables commute, so six queries made one after another perform the rotated Bell measurement, and their answers are the bits of $(\xi,\zeta)$. The only non-Clifford step is the AND in~$f$, which the oracle computes classically.

A known Pauli error changes only the bits, not the bases. If the input arrives as $P_h\ket{\psi}$, for instance after being teleported into $\mathsf{M}$, the oracle decodes the same qubits in the same bases and adds the corresponding bits of $h$ to the decoded values before evaluating~$f$. Since the evaluator applies the basis changes itself, no basis may depend on the circuit, and the circuit enters our construction in the same way as $h$ (\cref{sec:overview-construction}). Every gate of a fixed public universal circuit is teleported as above, and the circuit to be obfuscated is written on qubits that the universal circuit reads. Since $\ket{c} = X^c H\ket{+}$ satisfies $(X^c H)^\dagger Z (X^c H) = (-1)^c X$ and $(X^c H)^\dagger X (X^c H) = Z$, folding $X^c H$ into the oracles replaces each $\ket{c}$ qubit by $\ket{+}$: a $Z$-basis decoding becomes an $X$-basis decoding shifted by~$c$, and an $X$-basis decoding becomes a $Z$-basis decoding with no shift (\cref{lem:circuit-indep,lem:comp-conj}). The evaluator's state therefore holds only $\ket{+}$ qubits, and the bits of the circuit enter the oracles only as shifts of decoded values.

\subsection{The construction}\label{sec:overview-construction}

We now describe the construction for an arbitrary circuit~$D$. Let $\Phi_D : X \to B$ denote the channel that $D$ implements. By deferred measurement, we purify the measurements, classical controls, and qubit initializations of $D$ into a unitary $U_D$ on $\mathcal{H} = B\otimes E = X\otimes A$. Here $A$ holds fresh $\ket{0}$ ancillas and $E$ holds $e$ discarded environment qubits. Gate teleportation over $\{H,\mathrm{CNOT},\mathrm{CCZ}\}$ without magic states uses real-valued gates and therefore approximates only real orthogonal unitaries. We adjoin an auxiliary qubit $o$ with $Y$-basis eigenstates $\ket{o_\pm} = (\ket{0} \mp i\ket{1})/\sqrt{2}$~\cite{BV97} and represent $U_D$ by the real-valued unitary
\[
  \mathcal{R}(U_D) = \ket{o_+}\!\bra{o_+}\otimes U_D + \ket{o_-}\!\bra{o_-}\otimes \overline{U_D}.
\]
Honest evaluation prepares $o$ in $\ket{o_+}$ to run $\Phi_D$. Preparing $\ket{o_-}$ instead runs the complex-conjugate channel $\overline{\Phi_D}$ and links the $\ket{o_-}$ branch directly to conjugate queries (\cref{eq:encoded}). We deterministically compile $\mathcal{R}(U_D)$ over $\{H,\mathrm{CNOT},\mathrm{CCZ}\}$ into a padded circuit $C$, described by a classical circuit-description string~$c$.

To support $2^\lambda$ independent instances, we assign each instance $y \in \{0,1\}^\lambda$ an instance nonce $n_y$ and keys for $m$ logical qubits under the coset authentication code~\cite{BBV24,HT25} without a Pauli-$Z$ one-time pad. Each instance also includes subspace states~\cite{AC12,BDS16} for signing input-teleportation outcomes~$h$. The bijection oracle $\varphi$ and its partial inverse $\varphi^{-1}$ map a public domain onto valid triples $(y,n_y,v)$, where $v$ ranges over the instance's secret cosets and subspaces. Querying $\varphi$ and $\varphi^{-1}$ on a uniform superposition and measuring $(y,n_y)$ prepares a random instance's initial state of $m$ authenticated $\ket{+}$ qubits and signing subspace states. A membership oracle tests whether a queried triple $(y,n',v)$ is valid, and every remaining oracle rejects any query with $n' \neq n_y$.

Rather than storing $c$ in the quantum state, we define a local Clifford basis change $F$ that maps $\ket{+}^{\otimes m}$ to the target logical starting state. On each paired $(u,v)$, the two-qubit block $F_{uv} = \mathrm{CNOT}_{u\to v}(I\otimes H_v)$ turns $\ket{+}\ket{+}$ into a Bell pair $\ket{\Phi^+}$ for input, output, or gate teleportation. On each remaining qubit $w$, the single-qubit factor $X^{c_w}H$ turns $\ket{+}$ into $\ket{c_w}$ on qubits holding $c$ and into $\ket{0}$ on ancillas. We fold $F$ into the classical oracles by measuring $F$-conjugated projectors directly on $\ket{+}^{\otimes m}$. For each input or output Bell pair, the teleportation oracles decode the $F$-conjugated logical $Z$ and $X$ observables of its first qubit. Using these teleportation oracles, the evaluator teleports quantum states into the second qubits, which form $o\otimes X$ and the private output register~$R_{\mathrm{out}}$. No adaptive measurement acts on the first qubit of an input or output Bell pair or on both qubits of any Bell pair. Thus every $F$-conjugated measurement basis is independent of $c$, and $c$ enters only as modulo-two shifts of decoded bits (\cref{lem:circuit-indep,lem:comp-conj}).

A fixed universal circuit over $\{H,\mathrm{CNOT},\mathrm{CCZ}\}$ reads $c$ to execute~$C$. As we motivate in \cref{sec:overview-channel}, this circuit begins with an ancilla-controlled input Pauli correction $L_h^\dagger$ that undoes $P_h$ only when $A=\ket{0}$. It ends with the Bell-basis transformation on $B\otimes R_{\mathrm{out}}$. We teleport every gate of this universal circuit through fresh Bell pairs by rotated Bell measurements as in \cref{sec:overview-classical}, without magic states. The adaptive measurement oracles $O_1,\dots,O_{t+1}$ verify the signature on $h$ and earlier outcome labels and decode the scheduled qubits. Oracles $O_1,\dots,O_t$ return random labels for their binary outcomes, whereas $O_{t+1}$ returns only the classical Bell outcome $z$ on $B\otimes R_{\mathrm{out}}$. By \cref{lem:circuit-indep}, the bijection, membership, and teleportation oracles do not depend on~$D$. Grouped by~$z$, the logical projectors of $O_1,\dots,O_{t+1}$ act on the \emph{private registers} $\mathcal{K} = o\otimes X\otimes A\otimes R_{\mathrm{out}}$ as the projective measurement
\[
  \{L_h Q_z L_h^\dagger\}_z,
  \qquad
  Q_z = (C^\dagger\otimes I_{R_{\mathrm{out}}})(I_o\otimes\Pi^{BR_{\mathrm{out}}}_z\otimes I_E)(C\otimes I_{R_{\mathrm{out}}}),
\]
where $\Pi^{BR_{\mathrm{out}}}_z$ is the Bell projector on $B\otimes R_{\mathrm{out}}$ (\cref{lem:exact-bell}).

To evaluate the program, we prepare a random instance and teleport $\ket{o_+}$ and the input on $X$ through the first qubits of the input Bell pairs. We also teleport halves of fresh Bell pairs through the first qubits of the output Bell pairs into~$R_{\mathrm{out}}$. We then sign~$h$, query $O_1,\dots,O_{t+1}$, and apply the resulting Pauli correction on the output register. Each evaluation implements $\Phi_D$ within diamond-norm error $O(t\sqrt{m}\,2^{-\lambda/2})$ (\cref{lem:evalcorrect}).

\subsection{Invariance under the choice of purification}\label{sec:overview-channel}

At the end of the security hybrids in \cref{sec:overview-security}, functional authentication replaces the adversary's physical qubits by encodings of $\ket{0}$ and transfers the $m$ logical qubits, including $\mathcal{K} = o\otimes X\otimes A\otimes R_{\mathrm{out}}$, to a challenger. At that stage, only the final measurement $\{L_h Q_z L_h^\dagger\}_z$ still depends on~$D$, and we must simulate it from the channel $\Phi = \Phi_D$ alone. Two circuits $D_0$ and $D_1$ for the same channel $\Phi$ can leave different states in their discarded environment $E$ and act differently outside $A=\ket{0}$. For example, $\mathrm{CNOT}_{X\to A}$ and $\mathrm{CNOT}_{X\to A}Z_A$ both dilate the completely dephasing channel when $A$ starts in $\ket{0}$, yet their projectors $Q_z$ are orthogonal (\cref{ex:dephasing}). While reaching this hybrid uses our pseudorandom primitives, the purification invariance proved here holds without computational assumptions.

To see why a naive input Pauli correction fails, we omit the auxiliary qubit $o$ first and consider a purified circuit $U$ on $X\otimes A = B\otimes E$ for~$\Phi$. Writing $\ket{0}_A$ for the isometry that appends $A$ in~$\ket{0}$, we obtain a Stinespring dilation $V = U\ket{0}_A$ of~$\Phi$. For $Q_z = (U^\dagger \otimes I_{R_{\mathrm{out}}})(\Pi^{BR_{\mathrm{out}}}_z \otimes I_E)(U \otimes I_{R_{\mathrm{out}}})$, the natural attempt is to undo the input Pauli error on all of $\mathcal{K}$ via $P_h\otimes I_A$ and rely on the \emph{induced POVM elements}
\[
  \bra{0}_A Q_z \ket{0}_A = (\Phi^\dagger \otimes \id_{R_{\mathrm{out}}})(\Pi^{BR_{\mathrm{out}}}_z),
\]
which depend only on~$\Phi$. However, equal induced POVM elements constrain only states with $A = \ket{0}$. Even a single query can move $\mathcal{K}$ outside the subspace where $A = \ket{0}$, as happens for the completely depolarizing channel (\cref{ex:depolarizing}). Once $A$ leaves $\ket{0}$, two circuits for the same channel can respond differently to $P_h\otimes I_A$. Two queries under different messages $h$ then distinguish them with probability~$1$ (\cref{rem:compare-restriction}).

We resolve this by using the \emph{ancilla-controlled Pauli correction}
\[
  L_h = P_h\otimes\ket{0}\!\bra{0}_A + I\otimes(I - \ket{0}\!\bra{0}_A) = I + (P_h - I)\otimes\ket{0}\!\bra{0}_A,
\]
which applies $P_h$ only when $A = \ket{0}$. Write $Q_{i,z}$ and $A_i$ for the conjugated Bell projectors and ancilla register of $D_i$ for $i \in \{0,1\}$. Every state reachable from clean ancillas under $\{Q_{i,z}\}_z$ and $L_h$ lies in the post-measurement subspace spanned by $\{Q_{i,z}(\ket{\psi}\otimes\ket{0}_{A_i})\}$. By orthogonality of $\{Q_{i,z}\}_z$, we determine all pairwise inner products among these spanning vectors from the induced POVM elements:
\[
  \bigl\langle Q_{i,z}(\ket{\psi}\otimes\ket{0}_{A_i}),\, Q_{i,z'}(\ket{\psi'}\otimes\ket{0}_{A_i})\bigr\rangle
  = \delta_{zz'}\,\bra{\psi}\bigl(\bra{0}_{A_i} Q_{i,z} \ket{0}_{A_i}\bigr)\ket{\psi'}.
\]
Since these inner products coincide for $D_0$ and $D_1$, \cref{lem:compare} gives one circuit-independent and message-independent unitary $\Gamma$ between the two post-measurement subspaces. This unitary conjugates every $Q_{0,z}$ to $Q_{1,z}$ and every operator $I + N\otimes\ket{0}\!\bra{0}_{A_0}$, including $L_h$ and $L_h^\dagger$, to $I + N\otimes\ket{0}\!\bra{0}_{A_1}$. Since $\Gamma$ acts only on private registers that the adversary never holds, the adversary's view is identical for both circuits across all adaptive queries (\cref{cor:compare-views}).

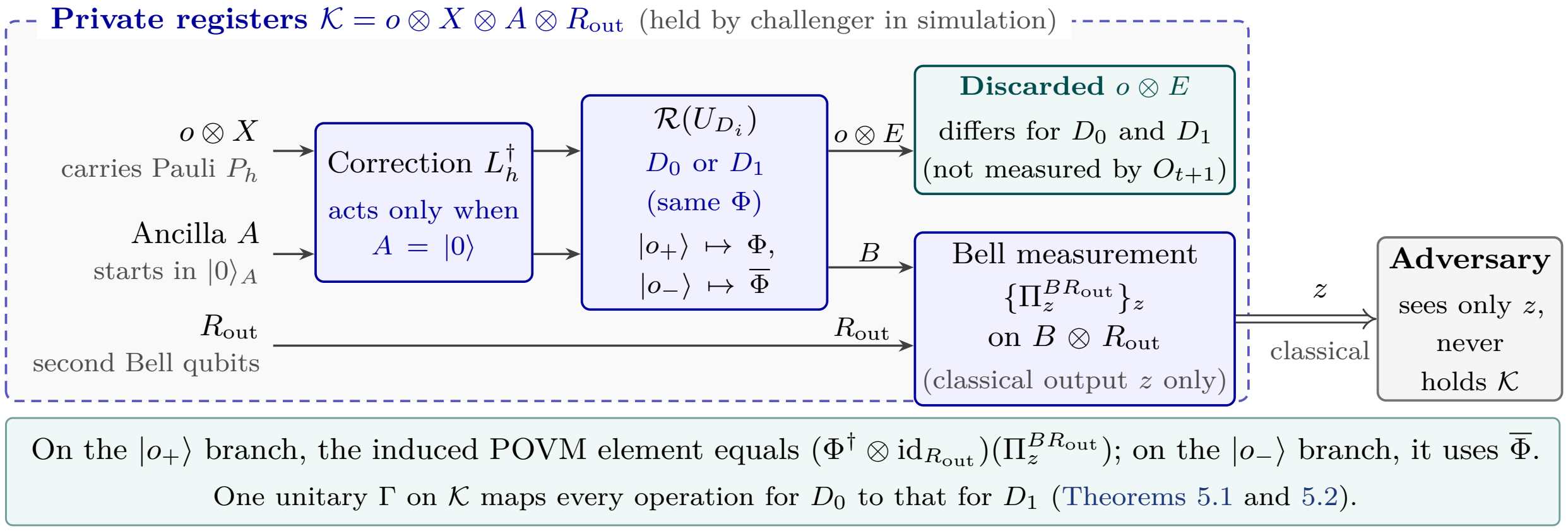
\begin{figure}[!tb]
\centering
\begin{tikzpicture}[x=1cm,y=1cm,font=\footnotesize,
  qarr/.style={-{Stealth[length=4.5pt,width=3.6pt]},line width=0.65pt,draw=black!75},
  carr/.style={double,double distance=1.6pt,-{Implies},line width=0.55pt,draw=black!75},
  gate/.style={draw=blue!60!black,fill=blue!6,line width=0.7pt,rounded corners=2.5pt,align=center,inner xsep=3pt,inner ysep=3pt},
  envbox/.style={draw=teal!60!black,fill=teal!6,line width=0.7pt,rounded corners=2.5pt,align=center,inner xsep=3pt,inner ysep=3pt},
  evalbox/.style={draw=black!55,fill=black!4,line width=0.7pt,rounded corners=2.5pt,align=center,inner xsep=3pt,inner ysep=3pt},
  reglab/.style={anchor=east,align=right,inner sep=2pt},
  wlab/.style={font=\scriptsize,inner sep=1.5pt,anchor=south}
]
\draw[fill=black!2.5,draw=blue!60!black!65,densely dashed,line width=0.7pt,rounded corners=3pt]
  (-0.18,0.12) rectangle (12.84,4.10);
\node[anchor=west,fill=white,inner xsep=4pt,inner ysep=1.2pt,font=\footnotesize\bfseries,text=blue!60!black]
  at (0.14,4.10) {Private registers $\mathcal{K}=o\otimes X\otimes A\otimes R_{\mathrm{out}}$ \textnormal{\scriptsize\color{black!70}(held by challenger in simulation)}};

\node[reglab] (inOX) at (2.56,2.74) {$o\otimes X$\\[-1pt]{\scriptsize\color{black!70}carries Pauli $P_h$}};
\node[reglab] (inA)  at (2.56,1.66) {Ancilla $A$\\[-1pt]{\scriptsize\color{black!70}starts in $\ket{0}_A$}};
\node[reglab] (inR)  at (2.56,0.70) {$R_{\mathrm{out}}$\\[-1pt]{\scriptsize\color{black!70}second Bell qubits}};

\node[gate,minimum width=2.22cm,minimum height=1.66cm,text width=2.06cm] (Lh) at (4.20,2.20)
  {Correction $L_h^\dagger$\\[2pt]{\scriptsize\color{blue!60!black}acts only when}\\[-1pt]{\scriptsize\color{blue!60!black}$A=\ket{0}$}};

\node[gate,minimum width=2.52cm,minimum height=1.66cm,text width=2.36cm] (Cbox) at (7.14,2.20)
  {$\mathcal{R}(U_{D_i})$\\[1pt]{\scriptsize\color{blue!60!black}$D_0$ or $D_1$ (same $\Phi$)}\\[1pt]{\scriptsize$\ket{o_+}\mapsto\Phi$, $\ket{o_-}\mapsto\overline{\Phi}$}};

\node[envbox,minimum width=3.30cm,minimum height=1.18cm,text width=3.14cm] (Env) at (11.02,2.96)
  {{\scriptsize\bfseries\color{teal!60!black}Discarded $o\otimes E$}\\[1.5pt]{\scriptsize differs for $D_0$ and $D_1$}\\[-0.5pt]{\scriptsize (not measured by $O_{t+1}$)}};

\node[gate,minimum width=3.30cm,minimum height=1.24cm,text width=3.14cm] (Bell) at (11.02,0.98)
  {Bell measurement\\[1pt]$\{\Pi^{BR_{\mathrm{out}}}_z\}_z$ on $B\otimes R_{\mathrm{out}}$\\[1pt]{\scriptsize\color{black!70}(classical output $z$ only)}};

\node[evalbox,minimum width=1.88cm,minimum height=1.24cm,text width=1.72cm] (Eval) at (15.16,0.98)
  {\textbf{Adversary}\\[1.5pt]{\scriptsize sees only $z$,}\\[-0.5pt]{\scriptsize never holds $\mathcal{K}$}};

\draw[qarr] (2.62,2.74) -- (Lh.west |- 0,2.74);
\draw[qarr] (2.62,1.66) -- (Lh.west |- 0,1.66);
\draw[qarr] (Lh.east |- 0,2.74) -- (Cbox.west |- 0,2.74);
\draw[qarr] (Lh.east |- 0,1.66) -- (Cbox.west |- 0,1.66);
\draw[qarr] (Cbox.east |- 0,2.74) -- node[wlab,pos=0.48]{$o\otimes E$} (Env.west |- 0,2.74);
\draw[qarr] (Cbox.east |- 0,1.52) -- node[wlab,pos=0.48]{$B$} (Bell.west |- 0,1.52);
\draw[qarr] (2.62,0.70) -- node[wlab,pos=0.92]{$R_{\mathrm{out}}$} (Bell.west |- 0,0.70);

\draw[carr] (Bell.east) -- node[font=\footnotesize,pos=0.60,above=2.5pt]{$z$}
                            node[font=\scriptsize,text=black!70,pos=0.60,below=2.5pt]{classical} (Eval.west);

\node[draw=teal!60!black!55,fill=teal!6,line width=0.55pt,rounded corners=2pt,inner xsep=5pt,inner ysep=4pt,minimum width=16.28cm,text width=15.88cm,font=\footnotesize,align=center]
  at (7.96,-0.62)
  {On the $\ket{o_+}$ branch, the induced POVM element equals $(\Phi^\dagger\otimes\id_{R_{\mathrm{out}}})(\Pi^{BR_{\mathrm{out}}}_z)$; on the $\ket{o_-}$ branch, it uses $\overline{\Phi}$.\\[2pt]
   {\scriptsize One unitary $\Gamma$ on $\mathcal{K}$ maps every operation for $D_0$ to that for $D_1$ (\cref{lem:compare,cor:compare-views}).}};
\end{tikzpicture}
\caption{The final logical measurement in the simulated experiment with the exact real-valued representation. Functional authentication transfers the $m$ logical qubits, including the private registers $\mathcal{K}$, to the challenger. Controlling the Pauli correction on $A=\ket{0}$ lets one unitary $\Gamma$ identify the post-measurement subspaces of any two circuits implementing the same channel, even when their discarded registers differ.}
\label{fig:overview-purification}
\end{figure}

By \cref{eq:encoded}, restoring the auxiliary qubit $o$ and setting $C_i = \mathcal{R}(U_{D_i})$ gives the induced POVM element $(\Phi^\dagger\otimes\id_{R_{\mathrm{out}}})(\Pi^{BR_{\mathrm{out}}}_z)$ on the $\ket{o_+}$ branch and $(\overline{\Phi}^\dagger\otimes\id_{R_{\mathrm{out}}})(\Pi^{BR_{\mathrm{out}}}_z)$ on the $\ket{o_-}$ branch. Thus \cref{lem:compare} applies directly, while the $\ket{o_-}$ branch introduces conjugate queries (\cref{fig:overview-purification}).

\subsection{Simulation-based security and iO}\label{sec:overview-security}

\begin{figure}[tb]
\centering
\resizebox{\linewidth}{!}{\begin{tikzpicture}[x=1cm,y=1cm,font=\footnotesize,
  card/.style={rounded corners=3pt,line width=0.7pt},
  arr/.style={-{Stealth[length=5pt,width=4pt]},line width=0.8pt,draw=blue!60!black},
  exarr/.style={-{Stealth[length=6pt,width=4.8pt]},line width=1.4pt,draw=teal!60!black},
  ioarr/.style={-{Stealth[length=4.5pt,width=3.8pt]},line width=0.95pt,draw=teal!60!black},
  brc/.style={decorate,decoration={brace,amplitude=4.5pt,mirror},line width=0.7pt,draw=blue!60!black!80}
]
\node[card,draw=black!55,fill=black!4,minimum width=3.45cm,minimum height=2.20cm] (c1) at (1.725,3.12) {};
\node[card,draw=blue!60!black,fill=blue!6,minimum width=4.10cm,minimum height=2.20cm] (c3) at (9.10,3.12) {};
\node[card,draw=teal!60!black,fill=teal!8,line width=1.05pt,minimum width=3.80cm,minimum height=2.20cm] (c4) at (15.85,3.12) {};

\draw[black!25,line width=0.45pt]        ($(c1.north west)+(0.16,-0.58)$) -- ($(c1.north east)+(-0.16,-0.58)$);
\draw[blue!60!black!28,line width=0.45pt] ($(c3.north west)+(0.16,-0.58)$) -- ($(c3.north east)+(-0.16,-0.58)$);
\draw[teal!60!black!35,line width=0.5pt]  ($(c4.north west)+(0.16,-0.58)$) -- ($(c4.north east)+(-0.16,-0.58)$);

\node[font=\scriptsize\bfseries,anchor=base] at (1.725,3.80)  {Real program $K$};
\node[font=\scriptsize\bfseries,anchor=base] at (9.10,3.80)   {Hybrid $\mathsf{Sim}^{\mathrm{hyb}}_D$};
\node[font=\scriptsize\bfseries,anchor=base,text=teal!60!black] at (15.85,3.80) {Simulator $\mathsf{Sim}^{\mathcal{I}_{\Phi_D,e}}$};

\node[font=\scriptsize,align=center] at (1.725,2.80)
  {$2^\lambda$ keyed instances\\[2pt]$D$ used in $O_1,\dots,O_{t+1}$};
\node[font=\scriptsize,align=center] at (9.10,2.80)
  {knows $D$ in $O_{t+1}$ only\\[2pt]compressed permutation and\\[0.5pt]compressed database};
\node[font=\scriptsize,align=center] at (15.85,2.80)
  {independent of $D$\\[2pt]$O_{t+1}$ calls $\mathcal{I}_{\Phi_D,e}$ twice\\[2pt]{\color{teal!60!black}Haar $L_\star$ enters here}};

\draw[arr] (c1.east) -- node[font=\scriptsize,align=center,above=3pt]{{\bfseries Stage 2} (\hyperref[sec:multi-instance]{Sec.~\ref*{sec:multi-instance}})\\[0.5pt]{\color{black!70}small-range reduction}} (c3.west);
\draw[exarr] (c3.east) -- node[font=\scriptsize\bfseries,text=teal!60!black,above=3pt]{Stage 3}
                          node[font=\scriptsize,align=center,below=3pt]{{\bfseries\color{teal!60!black}zero error} up to\\[-0.5pt]gate synthesis\\[-0.5pt](\hyperref[sec:compare]{Sec.~\ref*{sec:compare}},\,\hyperref[sec:sim-ideal]{Sec.~\ref*{sec:sim-ideal}})} (c4.west);

\node[card,draw=blue!60!black,fill=blue!6,minimum width=7.50cm,minimum height=1.08cm,align=center] (s1) at (5.25,0.88)
  {{\scriptsize\bfseries\color{blue!60!black}Stage 1: Single-instance simulation (\hyperref[sec:single-instance]{Sec.~\ref*{sec:single-instance}})}\\[2pt]
   {\scriptsize encodings of $\ket{0}$, outcome-$0$ labels in $O_1,\dots,O_t$, and $D$ isolated in $O_{t+1}$}};
\draw[arr] (4.85,1.42) -- node[font=\scriptsize,text=blue!60!black,right=4pt,align=left]{extended to\\[-1pt]$2^\lambda$ instances} (4.85,3.12);

\draw[brc] (0.00,0.06) -- (11.15,0.06)
  node[midway,below=5pt,align=center,text width=10.8cm]
  {{\footnotesize\bfseries\color{blue!60!black}All computational and statistical hybrids end at $\mathsf{Sim}^{\mathrm{hyb}}_D$}};

\node[card,draw=teal!60!black,fill=teal!8,line width=0.8pt,minimum width=3.80cm,minimum height=0.94cm,align=center] (iobox)
  at (15.85,0.88)
  {{\footnotesize\bfseries\color{teal!60!black}iO}\;{\scriptsize(\hyperref[sec:proof-io]{Sec.~\ref*{sec:proof-io}})}\\[1pt]{\scriptsize Stinespring continuity}};
\draw[ioarr] (c4.south) -- (iobox.north);
\end{tikzpicture}}
\caption{Three-stage security proof. Stage~1 in \cref{sec:single-instance} removes $D$ from $O_1,\dots,O_t$ on one instance via functional authentication and subspace-state signatures. Stage~2 in \cref{sec:multi-instance} extends this stateful quantum simulation across all $2^\lambda$ instances to $\mathsf{Sim}^{\mathrm{hyb}}_D$. Stage~3 in \cref{sec:compare,sec:sim-ideal} switches via $\Gamma$ to $\mathsf{Sim}^{\mathcal{I}_{\Phi_D,e}}$ with zero error up to gate synthesis, and \cref{sec:proof-io} deduces iO by Stinespring continuity.}
\label{fig:overview-stages}
\end{figure}
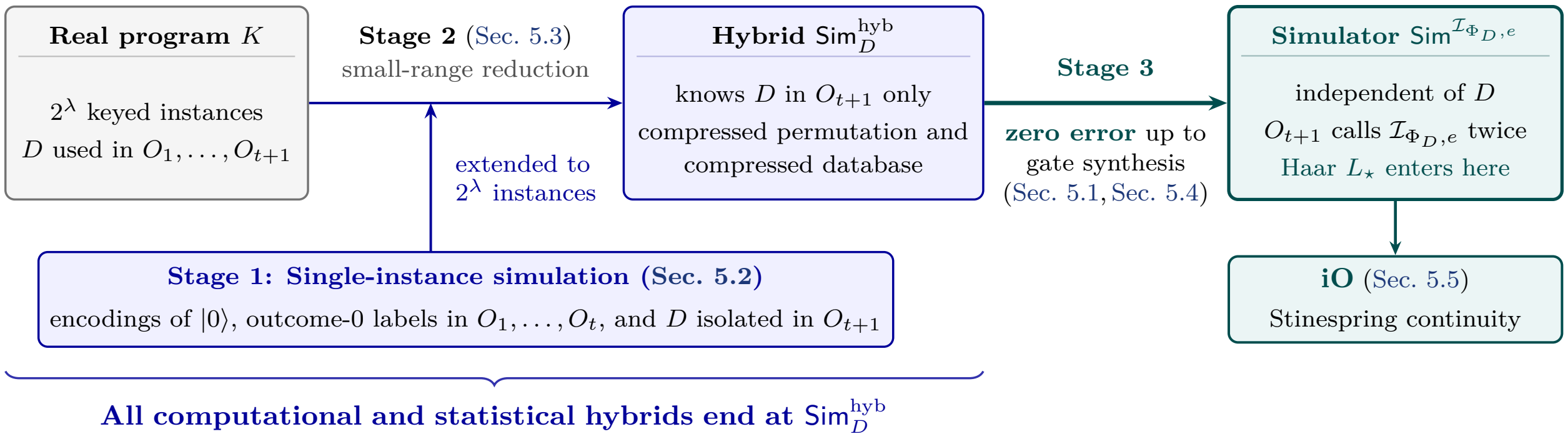

Our goal is a simulator $\mathsf{Sim}$ that queries $\mathcal{I}_{\Phi_D,e}$ and does not know~$D$. Starting from the real obfuscated program, we first replace the pseudorandom functions and the strong pseudorandom permutation by uniformly random functions and a uniform permutation. Our computational and statistical reductions then proceed through one \emph{hybrid simulator} $\mathsf{Sim}^{\mathrm{hyb}}_D$ that still knows~$D$ and uses a PRF for instance generation. Next, we replace the compiled circuit $C$ in $\mathsf{Sim}^{\mathrm{hyb}}_D$ by the exact real representation $\mathcal{R}(U_D)$ up to gate-synthesis error $O(q\,2^{-\lambda})$. Finally, we switch from $\mathsf{Sim}^{\mathrm{hyb}}_D$ to $\mathsf{Sim}$ in a zero-error step where $\mathcal{I}_{\Phi_D,e}$ enters for the first time (\cref{fig:overview-stages}).

\paragraph{Stage 1: Single-instance simulation.} On one copy of one instance, we first prove functional authentication~\cite{HT25} in \cref{lem:funcauth}. We replace the adversary's authenticated state by encodings of $\ket{0}$ while a challenger holds the $m$ logical qubits and applies the oracles' logical operations. The authentication proofs of~\cite{BBV24,HT25} use a Pauli-$Z$ one-time pad to swap $\ket{+}$ and $\ket{-}$ (canceling $\ket{0}\!\bra{1}$ coherence) and shift $S^\perp$ in basis~$X$. Without this pad, $0\in S^\perp$ distinguishes encodings of $\ket{+}$ from encodings of~$\ket{-}$, and given $(S,P,x_0+P)$ those two encodings remain orthogonal. In the construction, we omit the Pauli-$Z$ pad, assign independent keys $k=(S,P,x_0)$ with $S\subset P$ to distinct qubits~\cite{BJRT25}, and reject $0\in S^\perp$ in basis~$X$. In the security proof, we sample auxiliary random subspaces $S_-\subset S\subset P\subset P_+$ and condition on the superspace key $k_+=(S_-,P_+,x_0+P_+)$~\cite{BBV24}. Conditioned on $k_+$, shifting $x_0\mapsto x_0+\Delta$ ($\Delta\in P\setminus S$) applies logical $X$ to cancel $\ket{+}\!\bra{-}$, while averaging over $(S,P)$ and $x_0\in x_0+P_+$ makes encodings of $\ket{+}$ and $\ket{-}$ statistically close (\cref{app:auth}).

Next, we remove all circuit dependence from the intermediate measurement oracles $O_1,\dots,O_t$. For $j\le t$, each oracle $O_j$ returns independent random labels for outcomes $0$ and~$1$ rather than the raw outcome bit. Swapping the outcome-$0$ and outcome-$1$ labels for a fixed message $h$ according to the logical transcript therefore leaves the adversary's view unchanged. For two distinct messages $h\neq h'$, the logical transcript projectors need not commute, so no single swap works across both. By unforgeability of subspace-state signatures~\cite{BDS16}, however, an adversary holding one copy of the signing states produces valid signatures on two distinct messages only with negligible amplitude. We purify the label pairs in an oracle register~\cite{Zha19,HT25} and apply this swap on each single-message subspace. We can then replace $O_1,\dots,O_t$ by circuit-independent oracles that always return the outcome-$0$ label, with no error dependence on~$t$ (\cref{lem:measoracles}). Thus $D$ enters only the final measurement oracle $O_{t+1}$, which measures $\{L_h Q_z L_h^\dagger\}_z$ on~$\mathcal{K}$.

\paragraph{Stage 2: Multi-instance simulation.} Applying Stage~1 to one instance at a time would lose a factor of $2^\lambda$ in the security bound. Following~\cite{SZ25,HV25,BGMS25}, we hash the $2^\lambda$ instances into $M=\poly(\lambda)$ samples via a small-range distribution~\cite{Zha12}. Here a $k$-wise independent hash function $g:\{0,1\}^\lambda\to[M]$ assigns shared keys to all instances in each preimage $g^{-1}(u)$, and we switch one sample $u\in[M]$ at a time. When we expand state preparation into a bounded number of state copies, multi-copy terms in $g^{-1}(u)$ have small weight by pairwise independence, and one-copy terms reduce to Stage~1. Checking the instance nonce $n_y$ rejects queries to zero-copy samples $g^{-1}(u)$ and bounds their cross terms with copied samples.

Unlike the stateless classical simulators in~\cite{SZ25,HV25,BGMS25}, our single-instance simulator is stateful and quantum. It retains $\mathcal{K}$ and the first qubits of the input and output Bell pairs for every queried instance. However, an efficient simulator can neither allocate $2^\lambda$ quantum registers nor sample $2^\lambda$ keys upfront. To avoid sampling all keys in advance, we simulate $\varphi$ and $\varphi^{-1}$ via a reflection-based compressed permutation oracle~\cite{Car25,CM26}. In the security reduction, we approximate its reflections from $T=\poly(\lambda)$ copies of a superposition over all instances via density-matrix exponentiation~\cite{LMR14,KLLOY17}. To store only active quantum registers, we represent each instance's Bell pairs and $\mathcal{K}$ in the Bell basis, where every unqueried instance is $\ket{0}$. This lets us store only queried registers in a sorted compressed database. We assign each instance a collision-free $3\lambda$-bit identifier so the reduction can unpack this compressed database into uncompressed instance registers for the hybrid over~$[M]$. Restoring the instance-generation PRF then yields $\mathsf{Sim}^{\mathrm{hyb}}_D$ (\cref{lem:simtransfer}).

\paragraph{Stage 3: The simulator and indistinguishability obfuscation.} Without knowing $D$, our simulator $\mathsf{Sim}$ matches $\mathsf{Sim}^{\mathrm{hyb}}_D$ on every oracle except~$O_{t+1}$. We adjoin the flag qubit $\mathrm{fl}$ of $\mathcal{I}_{\Phi_D,e}$ to each instance's private registers. To answer an accepted $O_{t+1}$ query, $\mathsf{Sim}$ applies $L_h^\dagger$ and applies the dilated channel forward with one query to $\mathcal{I}_{\Phi_D,e}$. It then measures $\Pi^{BR_{\mathrm{out}}}_z$ on $B\otimes R_{\mathrm{out}}$, uncomputes the dilated channel with a second query to $\mathcal{I}_{\Phi_D,e}$, and applies~$L_h$. These two queries take the place of $C$ and $C^\dagger$ in~$O_{t+1}$ (\cref{thm:sim-ideal}).

Once $C$ is replaced by $\mathcal{R}(U_D)$, the unitary $L_\star$ inside $\mathcal{I}_{\Phi_D,e}$ acts only on $E$ and commutes with $\Pi^{BR_{\mathrm{out}}}_z$ on $B\otimes R_{\mathrm{out}}$. The induced POVM elements of $\mathsf{Sim}^{\mathrm{hyb}}_D$ and $\mathsf{Sim}$ therefore agree for every fixed~$L_\star$. By \cref{lem:compare}, the adversary has the same view under both simulators for every fixed~$L_\star$ (\cref{lem:sim-model}). Finally, by Stinespring continuity~\cite{KSW08} and \cref{lem:ideal-coupling}, we bound the distinguishing advantage of $q'$ queries to the ideal functionalities of two channels at diamond distance $\delta$ by $3q'\sqrt{\delta}$. Since $\mathsf{Sim}$ makes at most $2q$ ideal queries when answering $q$ adversary queries, any efficient distinguisher between two obfuscated programs has advantage at most $6q\sqrt{\delta}+\negl(\lambda)$. Thus our obfuscator is an indistinguishability obfuscator (\cref{sec:proof-io}).

\subsection{Conjugate queries, characterization, and best-possible obfuscation}\label{sec:overview-simulation}

\paragraph{Necessity of conjugate queries.} Since classical oracles have real-valued query unitaries, an adversary holding a classical obfuscated program can run the evaluation algorithm alongside its complex conjugate on the same oracles. It can then apply a swap test to the two outputs. For a quantum-query-secure PRF $f_k:\{0,1\}^\lambda\to\{0,1\}$ and a bit $b\in\{0,1\}$, we consider circuits preparing the binary-phase states~\cite{BS19,TWZ25,HBK25}
\[
  \ket{\psi_{b,k}} = 2^{-\lambda/2}\sum_{x\in\{0,1\}^\lambda}(-1)^{f_k(x)}i^{bx_1}\ket{x},
  \qquad
  \frac{1 + |\braket{\psi_{b,k}}{\overline{\psi_{b,k}}}|^2}{2} =
  \begin{cases}
    1 & \text{if } b = 0,\\
    1/2 & \text{if } b = 1,
  \end{cases}
\]
which are real-valued for $b=0$ and orthogonal to their complex conjugates for $b=1$. Given a correct classical obfuscated program, the swap test accepts with probability $1$ for $b=0$ and $1/2$ for $b=1$, up to correctness error. Without conjugate queries, we bound the $q$-query advantage for a uniformly random function by $O(q^{3/2}2^{-\lambda/2})$ via Fourier-basis phase cancellation~\cite{Zha19}. By PRF security, the advantage remains negligible for~$f_k$, so no simulator without conjugate queries can exist (\cref{prop:separation,cor:no-conj-imposs}).

\paragraph{Implementing the ideal functionality.} Conversely, we prove without computational assumptions that an obfuscated program $K$ of any correct classical obfuscator can be used to implement $\mathcal{I}_{\Phi_D,e}$ with negligible average error over~$K$. Purifying the evaluation algorithm into a unitary $Q_K$ lets us invert and conjugate $Q_K$ using only standard queries to the real-valued classical oracles. However, $Q_K$'s discarded workspace $W$ can be arbitrarily larger than~$E$. Adapting~\cite{MH25,SMLBH25} and the compressed-oracle method~\cite{Zha19}, we build a path-recording algorithm $\mathsf{PR}$ that maintains an internal sorted database mapping distinct $e$-bit strings in $E$ to queried workspace states. On $\mathrm{fl}=\ket{0}$, $\mathsf{PR}$ coherently inserts $W$ into the database under a uniform superposition over unused strings in~$E$, and on $\mathrm{fl}=\ket{1}$ it uncomputes the recorded entry.

Since $\mathsf{PR}$ records states in the arbitrarily large workspace $W$ (and, for smaller target environments of dimension below $|X||B|$, $\Psi_{D,K}$ at diamond distance $\delta_K = \dnorm{\Psi_{D,K}-\Phi_D}$ can have Kraus rank exceeding the environment dimension), Stinespring continuity on the target environment does not apply directly. Instead, we expand $\mathsf{PR}$ over computational-basis paths to express any $q$-query distinguisher's acceptance probability as a polynomial of degree at most $2q$ in the channel's Choi-matrix entries, regardless of $\dim W$ and Kraus rank. Applying Markov's inequality for bounded-degree polynomials~\cite{NS94} along segments in the set of channels bounds the change from replacing $\Psi_{D,K}$ by $\Phi_D$ inside $\mathsf{PR}$ by $\min\{1,4q^2\delta_K\}\le 2q\sqrt{\delta_K}$. We then map each size-$k$ database to entries from $k$ distinct rows of a Haar-random unitary $L_\star$ to match $\mathcal{I}_{\Phi_D,e}$ (\cref{prop:converse}).

\paragraph{Characterization and best-possible obfuscation.} Combining \cref{prop:converse} with \cref{thm:sim-ideal} characterizes which ideal functionalities $\mathcal{G}$ for a circuit class $\mathcal{C}$ are achievable (\cref{thm:characterization}). First, without computational assumptions, if some correct classical obfuscator for $\mathcal{C}$ in the plain, classical oracle, or QPrO model satisfies simulation-based security relative to $\mathcal{G}$, then composing its simulator with $\mathsf{PR}$ implements $\mathcal{I}_{\Phi,e}$ from~$\mathcal{G}$. Conversely, assuming post-quantum one-way functions, if $\mathcal{I}_{\Phi,e}$ can be implemented from $\mathcal{G}$, then composing our simulator $\mathsf{Sim}$ with that implementation makes our classical-oracle obfuscator secure relative to~$\mathcal{G}$. Likewise, we compose $\mathsf{Sim}$ directly with $\mathsf{PR}$ on an obfuscated program $K'$ from any correct classical obfuscator for $D$ in any of the three models. This simulates our classical-oracle obfuscated program of any circuit $D_0$ implementing a negligibly close channel, which gives our oracle-model analogue of best-possible obfuscation~\cite{GR07} (\cref{cor:best-possible}).

\subsection{Obfuscation with a small quantum state}\label{sec:overview-further}

Suppose an obfuscated program in the classical oracle model includes a reusable $s$-qubit state $\tau_K$ returned after each evaluation. Running the complex-conjugated evaluator requires $\overline{\tau_K}$, yet $s=O(\log\lambda)$ qubits do not stop the swap-test attack. We run evaluation once on $\tau_K$, apply a uniformly random $s$-qubit Pauli operator $\Sigma\in\{I,X,Y,Z\}^{\otimes s}$ to the returned state, and run the complex-conjugated evaluation. We then apply a swap test to the two outputs and flip its outcome whenever the number $y(\Sigma)$ of Pauli-$Y$ factors in $\Sigma$ is odd. Since $\tau_K$ is Hermitian, the signed average over $\Sigma$ satisfies the Pauli transpose identity
\[
  4^{-s}\sum_{\Sigma\in\{I,X,Y,Z\}^{\otimes s}}(-1)^{y(\Sigma)}\Sigma\tau_K\Sigma = 2^{-s}\tau_K^\top = 2^{-s}\overline{\tau_K},
\]
so this test distinguishes $\ket{\psi_{0,k}}$ from $\ket{\psi_{1,k}}$ with advantage $2^{-s-1}$ up to correctness error. Under quantum-query-secure PRFs, removing conjugate queries therefore requires $s=\omega(\log\lambda)$ qubits (\cref{qs:thm:lower}).

Conversely, assuming post-quantum one-way functions, one $s$-qubit stabilizer state suffices for every efficiently computable, polynomially bounded $s=\omega(\log\lambda)$. We sample a random $s$-qubit quadratic-phase stabilizer state $\ket{\phi_\kappa}$ with projector $P_\kappa = \ket{\phi_\kappa}\!\bra{\phi_\kappa}$. Using \cref{thm:main}, we obfuscate a circuit that measures $\{P_\kappa,I-P_\kappa\}$ into a discarded qubit, runs $D$ on outcome $P_\kappa$, and applies a fixed $D$-independent channel otherwise. Inside our simulator, only the $\ket{o_-}$ branch $\ket{o_-}\!\bra{o_-}\otimes\overline{P_\kappa}$ accesses conjugate queries. Since $\ket{\phi_\kappa}$ matches the second moment of a uniformly random phase state, purifying the seed $\kappa$ bounds the squared norm of this conjugate branch on the initial subspace (and its compression to that subspace) by $O(2^{-s})$, with $O(2^{-s/2})$ amplitude leaving that subspace on each query. Across $q$ queries, this bounds the cumulative error from omitting the conjugate branch by $O(q^2 2^{-s})=\negl(\lambda)$, so we can drop conjugate queries altogether (\cref{qs:thm:upper}).

\section{Preliminaries and definitions}\label{sec:models}

\subsection{Notation and quantum channels}\label{sec:quantum-prelims}

Throughout this paper, $\lambda$ denotes the security parameter and $[N]$ denotes $\{0,1,\dots,N-1\}$. We write $\negl(\lambda)$ for a negligible function, namely one bounded by $1/p(\lambda)$ for every polynomial $p$ and all sufficiently large~$\lambda$. We identify each quantum register $X$ with its Hilbert space and write $|X| = \dim X$, so an $n$-qubit register satisfies $|X| = 2^n$. We denote the space of linear operators on $X$ by $\mathcal{L}(X)$. In the computational basis, $\overline{M}$ and $M^\top$ denote the entrywise complex conjugate and transpose of~$M$.

We refer to~\cite{Wat18} for standard quantum-information background and fix our norm and channel conventions here. The operator norm is $\opnorm{M} = \max_{\norm{\ket{v}}=1}\norm{M\ket{v}}$, the trace norm is $\norm{M}_1 = \Tr\sqrt{M^\dagger M}$, and the trace distance between states $\rho$ and $\sigma$ is $\frac{1}{2}\norm{\rho - \sigma}_1$. A \emph{quantum channel} $\Phi : \mathcal{L}(X) \to \mathcal{L}(B)$, which we also write as $\Phi : X \to B$, is a completely positive, trace-preserving linear map. For any Hermiticity-preserving linear map $\Delta : \mathcal{L}(X) \to \mathcal{L}(B)$, such as a channel difference $\Delta = \Phi_0 - \Phi_1$ or a completely positive map, we define the \emph{diamond norm} without the factor of~$1/2$ by
\[
  \dnorm{\Delta} = \max_{\rho} \norm{(\Delta \otimes \id_R)(\rho)}_1.
\]
Here the maximum ranges over density matrices $\rho$ on $X\otimes R$ with $|R| = |X|$. With this normalization, $\frac{1}{2}\dnorm{\Phi_0 - \Phi_1}$ is the maximum single-query distinguishing advantage on entangled inputs, and $\dnorm{\Delta}$ bounds $\norm{(\Delta\otimes\id_R)(Y)}_1$ for every operator $Y$ with $\norm{Y}_1 \le 1$~\cite{Wat18}.

A \emph{Stinespring dilation}, or purification, of $\Phi : X \to B$ with environment $E$ is an isometry $V : X \to B\otimes E$ with $V^\dagger V = I_X$ that satisfies $\Phi(\rho) = \Tr_E[V\rho V^\dagger]$ for all~$\rho$. For a fixed environment $E$, this dilation is unique up to a unitary on~$E$. The \emph{adjoint} map $\Phi^\dagger : \mathcal{L}(B) \to \mathcal{L}(X)$ is defined by $\Tr[\Phi^\dagger(Y)\rho] = \Tr[Y\Phi(\rho)]$ for all $Y$ and~$\rho$, and the \emph{conjugate channel} is $\overline{\Phi}(\rho) = \overline{\Phi(\overline{\rho})}$. The \emph{Choi matrix} of $\Phi$ is the operator on $B\otimes X$ defined by
\[
  C_\Phi = \sum_{x,x'} \Phi(\ket{x}\!\bra{x'}) \otimes \ket{x}\!\bra{x'}.
\]
Its rank $r_\Phi = \operatorname{rank}(C_\Phi) \le |X||B|$ is the \emph{Kraus rank} of~$\Phi$, which equals the minimum environment dimension needed to purify~$\Phi$. We write $\ket{0}_A$ for the isometry that appends a register $A$ in state $\ket{0}$, $\bra{0}_A$ for its adjoint, and $\ket{0}\!\bra{0}_A$ for the projector onto $A$ being in~$\ket{0}$. We omit identity factors on other registers. When a circuit appends fresh $\ket{0}$ ancillas in register~$A$ and performs a projective measurement $\{Q_z\}_z$, the operators $\bra{0}_A Q_z \ket{0}_A$ form its \emph{induced POVM elements}.

Finally, using an auxiliary qubit $o$ with orthonormal states $\ket{o_\pm} = (\ket{0}\mp i\ket{1})/\sqrt{2}$, we represent any complex matrix $G$ by the real-valued operator~\cite{BV97,Aha03}
\[
  \mathcal{R}(G) = \ket{o_+}\!\bra{o_+}\otimes G + \ket{o_-}\!\bra{o_-}\otimes\overline{G}.
\]
The operator $\mathcal{R}(G)$ applies $G$ on $\ket{o_+}$ and $\overline{G}$ on $\ket{o_-}$, and $\mathcal{R}$ preserves matrix products, adjoints, unitarity, and operator-norm distances.

\subsection{Obfuscation models and security definitions}\label{sec:obf-defs}

\begin{definition}[Circuits and circuit parameters]\label{def:circuits}
A \emph{circuit} $D$ is a classically described polynomial-size quantum circuit from input register $X$ to output register $B$ that implements a channel $\Phi_D : \mathcal{L}(X) \to \mathcal{L}(B)$.
\begin{itemize}
\item \emph{Operations and gate set.} The circuit $D$ uses elementary unitary gates, computational-basis measurements, classically controlled operations, ancilla initializations in $\ket{0}$, and qubit discarding by partial trace. Any other allowed operations are expanded into these basic operations. Each elementary gate acts on at most a fixed constant number of qubits. A single deterministic classical algorithm computes the matrix entries of any elementary gate, including phases, to error $2^{-b}$ in time polynomial in the gate's description length and~$b$. We specify larger gates as subcircuits of elementary gates.
\item \emph{Size and circuit parameters.} The size of $D$ counts its elementary gate descriptions together with the Boolean circuits that compute its classical controls. The \emph{circuit parameters} of $D$ consist of public polynomial upper bounds on its size and total qubit count, along with the qubit counts and positions of $X$ and~$B$, encoded in unary in the padded description of~$D$. Any two circuits being compared always share the same circuit parameters.
\end{itemize}
\end{definition}

The circuit parameters determine an upper bound on the ancilla count after purification (\cref{sec:ideal-functionality,sec:chan-to-unitary}). In \cref{sec:oracle}, we pad any two circuits under comparison so that all public parameters and oracle input and output lengths match. By a polynomial-size circuit, we mean a family indexed by $\lambda$ that need not be uniform.

\begin{definition}[Classical obfuscator]\label{def:obfuscator}
A \emph{classical obfuscator} $(\mathsf{Obf},\mathsf{Eval})$ for a circuit class $\mathcal{C}$ consists of a non-interactive classical probabilistic polynomial-time \emph{obfuscation algorithm} $\mathsf{Obf}$ and a quantum polynomial-time \emph{evaluation algorithm} $\mathsf{Eval}$. Given $1^\lambda$ and $D\in\mathcal{C}$, the algorithm $\mathsf{Obf}$ runs in time $\poly(\lambda,|D|)$, where $|D|$ includes the unary circuit parameters, and outputs a classical \emph{obfuscated program}~$K$. Depending on the model in \cref{def:models}, $K$ consists of a classical bit string called the \emph{public string}, together with any classical oracles specified by the model.

Given $1^\lambda$, the public string of $K$, and a quantum input on $X$, the algorithm $\mathsf{Eval}$ runs without~$D$, makes quantum queries to any oracles of $K$ (\cref{def:models}), and outputs a state on~$B$. We call a party running $\mathsf{Eval}$ an \emph{evaluator}, and we write $\Psi_{D,K} : \mathcal{L}(X) \to \mathcal{L}(B)$ for the channel of a single evaluation on $K$ with fresh ancillas.
\end{definition}

\begin{definition}[Classical oracle, QPrO, and plain models]\label{def:models}
A \emph{classical oracle} is a fixed classical function $f$ that is implemented by a hidden classical circuit and queried coherently via $\ket{x,z}\mapsto\ket{x,z\oplus f(x)}$. A single oracle may provide several functions, called \emph{component oracles}, selected by an extra input.
\begin{itemize}
\item \emph{Classical oracle model.} The obfuscated program $K$ pairs a public string with hidden polynomial-size classical circuits provided as classical oracles. The evaluator receives the public string and quantum query access to these oracles.
\item \emph{Quantum-accessible pseudorandom oracle (QPrO) model}~\cite{JLLW23,BJRT25}. Fix public input and output lengths and a pseudorandom function family~$f$. A QPrO samples a uniformly random permutation $\pi$ of the key space, independently of $D$ and the obfuscator's randomness. Parties query the QPrO in superposition via coherent XOR access to two functions, denoted $\mathrm{Gen}$ and $\mathrm{Eval}$ by Bartusek et al.~\cite{BJRT25}:
\[
  \mathsf{QGen}(k) = \pi(k), \qquad \mathsf{QEval}(\hat{k}, x) = f_{\pi^{-1}(\hat{k})}(x).
\]
The obfuscator may query the QPrO, and the evaluator receives the public string of $K$ together with quantum query access to the QPrO. We include the QPrO in $K$ so that $K$ determines $\Psi_{D,K}$, and the expectation in \cref{def:correctness} averages over both the QPrO and the obfuscator's randomness.
\item \emph{Plain model.} The obfuscated program $K$ consists of the public string alone, and there are no oracles.
\end{itemize}
\end{definition}

\begin{definition}[Correctness]\label{def:correctness}
A classical obfuscator for $\mathcal{C}$ is \emph{correct} if, for every polynomial-size sequence $D_\lambda\in\mathcal{C}$,
\[
  \E_K\,\dnorm{\Psi_{D_\lambda,K}-\Phi_{D_\lambda}}\le\negl(\lambda),
\]
where we take the expectation over the obfuscated program $K$ output on~$D_\lambda$.
\end{definition}

A correct obfuscator is automatically \emph{reusable}. Conditioned on $K$, each evaluation uses fresh ancillas and queries the same oracles, so $u$ adaptive evaluations incur expected error at most $u$ times the single-use error. Placing the expectation outside the diamond norm is essential for reusability. Suppose $\Phi_D$ outputs a fresh uniformly random bit on each call, whereas the obfuscator samples one uniformly random bit, stores it in~$K$, and has $\mathsf{Eval}$ output that stored bit. Averaged over~$K$, a single evaluation implements $\Phi_D$, yet repeated evaluations on the same~$K$ always return the same bit. \Cref{def:correctness} rules out such programs.

\paragraph{Adversaries.} Throughout this paper, $\mathcal{X}$ denotes the class of \emph{non-uniform quantum polynomial-time adversaries} with \emph{classical advice} and optional classical \emph{auxiliary input}. An adversary in $\mathcal{X}$ is a uniform quantum polynomial-time algorithm that receives $1^\lambda$, a polynomial-length classical advice string depending only on~$\lambda$, and a polynomial-length classical auxiliary input, with no quantum advice.

Whenever we compare two experiments, the adversary receives the same classical auxiliary input in both. This auxiliary input may describe the circuits being obfuscated and is drawn from a distribution independent of all secret keys, any QPrO, and the randomness of the obfuscator, simulator, and ideal functionality. We quantify all security definitions below over~$\mathcal{X}$, so our assumed primitives must also hold against~$\mathcal{X}$.

\paragraph{Security notions.} Indistinguishability obfuscation hides which of two circuits with negligibly close channels was obfuscated.

\begin{definition}[Indistinguishability obfuscation]\label{def:io}
Let $\mathcal{C}$ be a circuit class. A \emph{distinguisher} is an adversary in $\mathcal{X}$ that receives the public string of an obfuscated program, makes adaptive quantum queries allowed by \cref{def:models}, and outputs a bit.

Let $D_{0,\lambda}, D_{1,\lambda}\in\mathcal{C}$ be two polynomial-size circuit sequences sharing the same circuit parameters for each~$\lambda$. On a common auxiliary input as above, the \emph{advantage} of a distinguisher is the absolute difference between its acceptance probabilities on obfuscated programs of $D_{0,\lambda}$ and $D_{1,\lambda}$. A classical obfuscator for $\mathcal{C}$ is an \emph{indistinguishability obfuscator} (iO) if every distinguisher in $\mathcal{X}$ has negligible advantage whenever $\dnorm{\Phi_{D_{0,\lambda}}-\Phi_{D_{1,\lambda}}}\le\negl(\lambda)$.
\end{definition}

We state simulation-based security following Huang and Tang~\cite{HT26}.

\begin{definition}[Simulation-based security]\label{def:sim-security}
Let $\mathcal{C}$ be a class of circuits.
\begin{enumerate}[label=(\arabic*)]
\item \emph{Ideal functionality.} An \emph{ideal functionality} for $\mathcal{C}$ assigns to each $D\in\mathcal{C}$ an interactive, possibly stateful quantum algorithm determined solely by $\lambda$, the circuit parameters of $D$, and the channel~$\Phi_D$. There must exist a single quantum polynomial-time algorithm that, given $1^\lambda$ and any $D\in\mathcal{C}$, simulates polynomially many queries to this functionality within negligible statistical error.
\item \emph{Simulation-based security.} A classical obfuscator for $\mathcal{C}$ satisfies \emph{simulation-based security} relative to this functionality if there exists a single quantum polynomial-time \emph{simulator} $\mathsf{Sim}$ with the following property. Given $1^\lambda$, the circuit parameters of $D$, and oracle access to the ideal functionality for $D$, the simulator $\mathsf{Sim}$ outputs a public string. In the classical oracle model it also answers queries to the classical oracles, and in the QPrO model it also answers queries to the QPrO. For every polynomial-size sequence $D_\lambda\in\mathcal{C}$, every adversary in $\mathcal{X}$ querying as in \cref{def:io}, on a common auxiliary input that may contain $D_\lambda$ as above, has negligible advantage in distinguishing an obfuscated program of $D_\lambda$ from $\mathsf{Sim}$.
\end{enumerate}
\end{definition}

The simulator $\mathsf{Sim}$ is fixed before the circuit sequence and the adversary. Huang and Tang~\cite{HT26} also allow the obfuscated program to include a quantum state and require simulation for circuits whose channels are negligibly close to that of the ideal functionality. We define our ideal functionality next.

\subsection{The ideal functionality}\label{sec:ideal-functionality}

We now define the ideal functionality $\mathcal{I}_{\Phi,e}$ for a channel $\Phi : \mathcal{L}(X) \to \mathcal{L}(B)$. Before answering queries, $\mathcal{I}_{\Phi,e}$ fixes a Stinespring dilation $V : X \to B\otimes E$ into an $e$-qubit environment $E$ and samples one Haar-random unitary $L_\star$ on $E$ for all queries. Each query applies a controlled, self-inverse unitary built from $(I_B\otimes L_\star)V$. On the $\ket{o_+}$ branch, this unitary applies $(I_B\otimes L_\star)V$ to an input on $X$ paired with $\ket{0}$ ancillas and flips a flag qubit, while a query with the flag qubit in $\ket{1}$ reverses the map. On the $\ket{o_-}$ branch, $\mathcal{I}_{\Phi,e}$ applies the entrywise complex conjugate with the same unitary~$L_\star$ to answer the complex-conjugate queries inherent to classical programs (\cref{sec:overview,sec:bestpossible}).

\paragraph{Purified circuit and environment size.} Let $D$ be a circuit from an $n_X$-qubit input register $X$ to an $n_B$-qubit output register $B$. By deferred measurement, we purify all measurements, classical controls, and qubit initializations using fresh $\ket{0}$ ancillas and defer qubit discarding to the end. This yields a unitary \emph{purified circuit} with output register $B$ and discarded environment~$E$.

We enlarge $E$ to a polynomially bounded \emph{environment size} of $e\ge\lambda$ qubits that is computable in polynomial time from $\lambda$ and the circuit parameters alone. We choose $e$ large enough to hold all discarded and temporary qubits of the purified circuit and to satisfy
\[
  2^e \ge 2^{\lceil(\log_2(\lambda+2))^2\rceil}\, |X|\,|B|.
\]
In particular, $2^e \ge 2|X||B|$ and $|X||B|/2^e = \negl(\lambda)$. We decompose the dilated space as $\mathcal{H} = B\otimes E = X\otimes A$, where the \emph{ancilla register} $A$ has $n_A = n_B + e - n_X$ qubits. Let $U_D$ denote the unitary of the purified circuit on $\mathcal{H}$, extended by the identity on any padding qubits added to~$E$. Then the isometry $V_D = U_D\ket{0}_A : X \to B\otimes E$ is a Stinespring dilation of~$\Phi_D$.

\paragraph{Self-inverse unitary for a Stinespring dilation.} Let $V : X \to \mathcal{H}$ be an isometry into $\mathcal{H} = B\otimes E = X\otimes A$. We adjoin one \emph{flag qubit} $\mathrm{fl}$ and define the unitary $G(V)$ on $\mathrm{fl}\otimes\mathcal{H}$ by
\begin{equation}
  G(V)\,\ket{0}_{\mathrm{fl}}\ket{\psi}_X\ket{0}_A = \ket{1}_{\mathrm{fl}} V\ket{\psi},
  \qquad
  G(V)\,\ket{1}_{\mathrm{fl}} V\ket{\psi} = \ket{0}_{\mathrm{fl}}\ket{\psi}_X\ket{0}_A
  \label{eq:flag}
\end{equation}
for every $\ket{\psi}\in X$, with $G(V)$ equal to the identity on the orthogonal complement. A query to $G(V)$ with $\mathrm{fl}$ and $A$ in $\ket{0}$ applies $V$ and flips $\mathrm{fl}$ to $\ket{1}$, a second query undoes $V$, and $G(V)$ acts as the identity on all orthogonal states, so $G(V)^2 = I$.

If $U$ is any unitary on $\mathcal{H}$ with $V = U\ket{0}_A$, we can implement $G(V)$ in three steps: apply $U^\dagger$ controlled on $\mathrm{fl}=\ket{1}$, flip $\mathrm{fl}$ controlled on $A=\ket{0}$ via $X_{\mathrm{fl}}\otimes\ket{0}\!\bra{0}_A + I\otimes(I-\ket{0}\!\bra{0}_A)$, and apply $U$ controlled on $\mathrm{fl}=\ket{1}$. In the $\mathrm{fl}\in\{0,1\}$ basis,
\[
  G(V) = \begin{pmatrix}
    I - \ket{0}\!\bra{0}_A & \ket{0}\!\bra{0}_A\,U^\dagger \\
    U\ket{0}\!\bra{0}_A & U(I - \ket{0}\!\bra{0}_A)U^\dagger
  \end{pmatrix}.
\]
Since $U\ket{0}\!\bra{0}_A = V\bra{0}_A$ and $U(I - \ket{0}\!\bra{0}_A)U^\dagger = I - VV^\dagger$, the operator $G(V)$ depends on $U$ only through~$V$. This operator has the form of the single-effective-query oracle in Definition~4.2 of~\cite{GLQRRZ26}, except that here the querying algorithm holds $E$ and $\mathrm{fl}$ and a Haar-random unitary acts on~$E$ below. By Lemma~6.7 of~\cite{GGHL26}, a blockwise expansion of $G(V) - G(V')$ gives
\begin{equation}
  \opnorm{G(V)-G(V')}\le 3\opnorm{V-V'},
  \label{eq:flagcont}
\end{equation}
which bounds the operator-norm change in $G(V)$ by three times the distance between the dilations.

\begin{definition}[Ideal functionality]\label{def:ideal-functionality}
Let $\Phi : \mathcal{L}(X) \to \mathcal{L}(B)$ be a channel, and let $e\ge 0$ be any integer for which $\Phi$ admits a Stinespring dilation $V : X \to B\otimes E$ into an $e$-qubit environment $E$ of dimension $|E|=2^e$. We identify $\mathcal{H} = B\otimes E$ with $X\otimes A$, where the ancilla register $A$ has $n_A = n_B + e - n_X \ge 0$ qubits with all-zero state $\ket{0}_A$, and we identify $X$ with $B$ when $e=0$ and $n_B=n_X$.

The \emph{ideal functionality} $\mathcal{I}_{\Phi,e}$ samples a single Haar-random unitary $L_\star$ on $E$ once for all queries. On registers $(o,\mathrm{fl},\mathcal{H})$ together with a control qubit, each query applies the controlled version of the self-inverse unitary
\[
  \mathcal{R}\bigl(G((I_B\otimes L_\star)V)\bigr)
\]
once. Unless stated otherwise, $e$ is the prescribed environment size defined above.
\end{definition}

On the branch $\ket{o_-}$, the functionality $\mathcal{I}_{\Phi,e}$ answers \emph{conjugate queries} by applying the entrywise complex conjugate of the $\ket{o_+}$-branch unitary with the same~$L_\star$. By \cref{lem:ideal-coupling}(iii) below, the distribution of $\mathcal{I}_{\Phi,e}$ does not depend on the choice of Stinespring dilation~$V$.

\begin{lemma}[Continuity of the ideal functionality and independence of the dilation]\label{lem:ideal-coupling}
Let $X$ and $B$ be input and output registers, and let $\Phi_0,\Phi_1 : \mathcal{L}(X) \to \mathcal{L}(B)$ be channels at diamond distance $\delta = \dnorm{\Phi_0-\Phi_1}$ with Stinespring dilations $V_0,V_1 : X \to B\otimes E$ into an $e$-qubit environment $E$. Parts~(i), (ii), and~(iv) hold whenever $|E|\ge 2|X||B|$, and part~(iii) holds for every environment size $e\ge 0$ admitting a dilation into $B\otimes E$.
\begin{enumerate}[label=(\roman*)]
\item There exists a unitary $W_E$ on $E$ such that $\opnorm{V_1-(I_B\otimes W_E)V_0}\le\sqrt{\delta}$.
\item For this unitary $W_E$ and every unitary $L_E$ on $E$,
\[
  \bigl\lVert\mathcal{R}\bigl(G((I_B\otimes L_E)V_0)\bigr)-\mathcal{R}\bigl(G((I_B\otimes L_EW_E^\dagger)V_1)\bigr)\bigr\rVert_{\mathrm{op}}\le 3\sqrt{\delta}.
\]
\item Let $\Phi : \mathcal{L}(X) \to \mathcal{L}(B)$ be any channel and $e\ge 0$ any environment size admitting dilations into $B\otimes E$. For any two Stinespring dilations $V,V' : X \to B\otimes E$ of $\Phi$, the query unitaries of $\mathcal{I}_{\Phi,e}$ defined from $V$ and from $V'$ have the same distribution. Thus $\mathcal{I}_{\Phi,e}$ does not depend on the choice of dilation.
\item Any $q$-query quantum algorithm that outputs a bit, even without computational bounds, distinguishes $\mathcal{I}_{\Phi_0,e}$ from $\mathcal{I}_{\Phi_1,e}$ with advantage at most $3q\sqrt{\delta}$.
\end{enumerate}
\end{lemma}

\begin{proof}
When $|E|\ge 2|X||B|$, the dimension of $E$ is at least the sum of the Kraus ranks of $\Phi_0$ and~$\Phi_1$. By Stinespring continuity~\cite{KSW08,DKSW07,vE23}, there exists a unitary $W_E$ on $E$ satisfying $\opnorm{V_1-(I_B\otimes W_E)V_0}\le\sqrt{\delta}$, which proves~(i). We left-multiply by the unitary $I_B\otimes L_E W_E^\dagger$ to obtain $\opnorm{(I_B\otimes L_EW_E^\dagger)V_1-(I_B\otimes L_E)V_0}\le\sqrt{\delta}$. We then combine \cref{eq:flagcont} with operator-norm preservation under $\mathcal{R}$ (\cref{sec:quantum-prelims}) to obtain~(ii).

For~(iii), by the unitary freedom of Stinespring dilations in Corollary~2.24 of~\cite{Wat18}, any two dilations $V,V' : X \to B\otimes E$ of $\Phi$ satisfy $V'=(I_B\otimes W_E)V$ for some unitary $W_E$ on~$E$. By right-invariance of the Haar measure on $U(2^e)$, when $L_\star$ is Haar-random on $E$, the unitary $L_\star W_E^\dagger$ has the same Haar distribution as~$L_\star$. We couple $L_\star$ in the functionality for $V$ with $L_\star W_E^\dagger$ in the functionality for $V'$. Then $(I_B\otimes L_\star W_E^\dagger)V' = (I_B\otimes L_\star)V$, so the two query unitaries coincide for every draw of~$L_\star$. For~(iv), we apply the same Haar coupling $L_\star \mapsto L_\star W_E^\dagger$ with the unitary $W_E$ from~(i). For each draw of $L_\star$, part~(ii) bounds the operator-norm distance between the two controlled single-query unitaries by $3\sqrt{\delta}$. When we purify the algorithm and defer its measurements, $q$ queries shift the final state vector in Euclidean norm by at most $3q\sqrt{\delta}$. Hence the trace distance and the distinguishing advantage are at most $3q\sqrt{\delta}$.
\end{proof}

\paragraph{Efficient implementation from a circuit.} Let $e'\ge 0$ be any efficiently computable, polynomially bounded environment size admitting a polynomial-size purified circuit $U_D$ on $\mathcal{H} = B\otimes E' = X\otimes A$, such as the prescribed size~$e$. Given $(1^\lambda, D)$, we satisfy \cref{def:sim-security}(1) by simulating polynomially many queries to $\mathcal{I}_{\Phi_D,e'}$ within negligible error in three steps. First, controlled on the query's control qubit, we implement \cref{eq:flag} by conjugating the $A=\ket{0}$-controlled $X_{\mathrm{fl}}$ flip by $\mathrm{fl}=\ket{1}$-controlled $(I_B\otimes L_\star)U_D$ on $\ket{o_+}$ and by $\mathrm{fl}=\ket{1}$-controlled $(I_B\otimes\overline{L_\star})\overline{U_D}$ on $\ket{o_-}$. Second, when $e' > 0$, we implement controlled queries to $L_\star$, $L_\star^\dagger$, $\overline{L_\star}$, and $L_\star^\top$ via exact stateful simulation of Haar-random unitaries~\cite{GY25,FLMNW26} and synthesize elementary gates to error $2^{-\lambda}$ (\cref{sec:conventions}). Third, when $e' = 0$ and $n_B = n_X$, the unitary $L_\star \in U(1)$ is a uniform global phase, which we approximate to operator-norm error $O(2^{-\lambda})$ on each query by sampling one uniformly random $2^\lambda$-th root of unity. We give the gate-synthesis accounting and the case $e' = 0$ for unitary channels whose circuits discard ancillas in \cref{app:converse}.

\subsection{Cryptographic primitives and conventions}\label{sec:conventions}

We now define the two pseudorandom primitives used in \cref{thm:main} and the one-way-function assumption from which both follow:
\begin{itemize}
\item A \emph{quantum-query-secure pseudorandom function} (PRF) is a keyed family of efficiently computable functions that is indistinguishable from a uniformly random function under quantum queries by~$\mathcal{X}$.
\item A \emph{strong pseudorandom permutation} (strong PRP) \emph{secure against quantum forward and inverse queries} is a keyed family of permutations efficiently computable in both directions that is indistinguishable from a uniformly random permutation under quantum forward and inverse queries by~$\mathcal{X}$.
\item A \emph{post-quantum one-way function} is a classical polynomial-time function $f$ such that, for uniformly random $x\in\{0,1\}^\lambda$, no adversary in $\mathcal{X}$ without auxiliary input inverts $f(x)$ with non-negligible probability.
\end{itemize}

\begin{fact}[Pseudorandom primitives from one-way functions~{\cite{HILL99,GGM86,Zha12,Zha16}}]\label{lem:owf}
Suppose there exists a post-quantum one-way function secure against non-uniform quantum polynomial-time algorithms with classical advice. Then the following exist, all secure against $\mathcal{X}$:
\begin{enumerate}[label=(\roman*)]
\item Quantum-query-secure pseudorandom functions for all polynomially bounded input and output lengths.
\item For every polynomially bounded length, a strong pseudorandom permutation on bit strings of that length, secure against quantum forward and inverse queries.
\end{enumerate}
\end{fact}

In \cref{app:owf}, we verify that the standard reductions of~\cite{HILL99,GGM86,Zha12,Zha16} carry over to adversaries with classical advice and auxiliary input in~$\mathcal{X}$. Every result below that assumes only these pseudorandom primitives, including \cref{thm:main,qs:thm:upper}, therefore holds under this one-way-function assumption alone.

\paragraph{Conventions.} We adopt four conventions throughout \crefrange{sec:oracle}{sec:plain} and the appendices unless stated otherwise:
\begin{enumerate}[label=(\arabic*)]
\item \emph{Rounding and padding.} Internally, we round $\lambda$ up to an even integer when needed, whereas external parameters such as the quantum-state size $s(\lambda)$ (\cref{qs:sec:shortstate}) and the circuit-width parameter $w_{\mathrm{HT}}$ of Huang and Tang~\cite{HT26} (\cref{sec:separation,qs:sec:shortstate}) use the original~$\lambda$. Before key generation, we pad any circuits under comparison to common, efficiently computable circuit parameters.
\item \emph{Auxiliary inputs.} Whenever we compare two experiments, the adversary receives the same classical auxiliary input in both, which may contain the circuits being obfuscated and satisfies the independence condition of \cref{sec:obf-defs}. We state any stronger independence requirement explicitly.
\item \emph{Gate synthesis.} We present simulators, adversaries, and reductions using exact elementary gates and form any controlled gates before synthesis. Synthesizing each elementary gate to operator-norm error $2^{-\lambda}$ adds negligible $\poly(\lambda)\,2^{-\lambda}$ total error. We treat this error implicitly in the main body and account for it explicitly where needed in the appendices.
\item \emph{Invalid queries.} We write $\bot$ for a dedicated rejection symbol. On invalid, out-of-range, or unallocated inputs, any Boolean membership oracle returns~$0$ and every other oracle returns~$\bot$, without changing any internal state of the oracle or simulator.
\end{enumerate}

\section{Construction}\label{sec:oracle}

In this section, we construct our classical obfuscator in the classical oracle model. In \cref{sec:chan-to-unitary}, we compile the real representation of the purified circuit and define the ancilla-controlled Pauli correction and logical Bell measurement. In \cref{sec:program}, we specify the obfuscation and evaluation algorithms and characterize the logical action of the measurement oracles. In \cref{sec:correctness}, we state our main theorem (\cref{thm:main}) and prove efficiency and evaluation correctness.

\subsection{Purified circuits and private registers}\label{sec:chan-to-unitary}

On the logical level, one evaluation teleports $\ket{o_+}$ and the input into $o\otimes X$, applies an ancilla-controlled Pauli correction $L_h^\dagger$ followed by a compiled real circuit $C$, and measures $B\otimes R_{\mathrm{out}}$ in the Bell basis to teleport the output to the evaluator (\cref{lem:exact-bell}).

\paragraph{Compiled real circuit.} Let $D$ be a circuit with $n_X$-qubit input register $X$ and $n_B$-qubit output register $B$. We recall from \cref{sec:ideal-functionality} the prescribed environment size $e\ge\lambda$, computed in polynomial time from $\lambda$ and the circuit parameters alone so that $2^e \ge 2|X||B|$ and $|X||B|/2^e = \negl(\lambda)$. We also recall the dilated space $\mathcal{H} = B \otimes E = X \otimes A$, where the ancilla register $A$ has $n_A = n_B + e - n_X$ qubits. Writing $U_D$ for the purified circuit unitary on $\mathcal{H}$, the isometry $V_D = U_D\ket{0}_A : X \to B \otimes E$ is a Stinespring dilation of $\Phi_D$. On $o\otimes\mathcal{H}$ with $\ket{o_\pm} = (\ket{0}\mp i\ket{1})/\sqrt{2}$, we recall the real representation $\mathcal{R}(U_D) = \ket{o_+}\!\bra{o_+}\otimes U_D + \ket{o_-}\!\bra{o_-}\otimes\overline{U_D}$~\cite{BV97,Aha03}.

The gates $H$, $\mathrm{CNOT}$, and $\mathrm{CCZ}$ used in our magic-state-free gate teleportation (\cref{sec:program}) are real-valued, so circuits over them approximate real orthogonal unitaries. We therefore compile $\mathcal{R}(U_D)$ rather than $U_D$ itself. Using gate synthesis over $\{H,\mathrm{CNOT},\mathrm{CCZ}\}$~\cite{Shi03,Kup23} (\cref{app:compiler}), we deterministically compile $\mathcal{R}(U_D)$ in polynomial time into a circuit $C$ on the $n = 1 + n_X + n_A$ qubits of $o\otimes\mathcal{H}$. We pad $C$ to a gate count $s_C$ computable in polynomial time from $\lambda$ and the circuit parameters alone. Its real-valued unitary, also denoted $C$, satisfies
\[
  \opnorm{C - \mathcal{R}(U_D)} \le \epsilon_{\mathrm{syn}} = 2^{-\lambda}.
\]
Here $\epsilon_{\mathrm{syn}}$ bounds the gate-synthesis error in operator norm.

\paragraph{Private registers and ancilla-controlled Pauli correction.} We define the \emph{private registers} (held in encoded form by the evaluator and transferred to the challenger by \cref{lem:funcauth}) as $\mathcal{K} = o \otimes X \otimes A \otimes R_{\mathrm{out}} = o \otimes B \otimes E \otimes R_{\mathrm{out}}$. Here $o\otimes X$ and the $n_B$-qubit \emph{private output register} $R_{\mathrm{out}}$ hold the second qubits of the input and output Bell pairs (\cref{sec:program}), while $A$ starts in~$\ket{0}$. We set $\mathcal{K}_0 = o \otimes X \otimes R_{\mathrm{out}}$. Omitting identities on other registers, we write $\ket{0}_A : \mathcal{K}_0 \to \mathcal{K}$ for the isometry appending $A$ in~$\ket{0}$, with adjoint $\bra{0}_A$ and range projector $\ket{0}\!\bra{0}_A$.

Teleporting the $n_{\mathrm{in}} = 1 + n_X$ qubits of $o\otimes X$ produces a $2n_{\mathrm{in}}$-bit outcome $h = (h^Z_p, h^X_p)_p \in \{0,1\}^{2n_{\mathrm{in}}}$ and a Pauli error $P_h = \bigotimes_p X^{h^Z_p} Z^{h^X_p}$ on $o\otimes X$ (indexed by qubits $p$ of $o\otimes X$). We regard $P_h$ as acting on $\mathcal{K}_0$ and $\mathcal{K}$ as well. In \cref{sec:program}, we sign $h$ as a message and pass it to every measurement query.

We cannot undo $P_h$ with the unconditioned operator $P_h^\dagger \otimes I_A$, since even a single query can move $\mathcal{K}$ out of the $A = \ket{0}$ subspace (\cref{ex:depolarizing}). Outside that subspace, two circuits for the same channel can respond differently to $P_h \otimes I_A$, so two queries under distinct $h$ distinguish them with probability~$1$ (\cref{rem:compare-restriction}). We instead define the \emph{ancilla-controlled Pauli correction} $L_h$ on $\mathcal{K}$ by
\begin{equation}
\begin{aligned}
  L_h &= P_h \otimes \ket{0}\!\bra{0}_A + I \otimes (I - \ket{0}\!\bra{0}_A), \\
  L_h \ket{0}_A &= \ket{0}_A P_h.
\end{aligned}
\label{eq:correction}
\end{equation}
The unitary $L_h$ applies $P_h$ when $A$ is in $\ket{0}$ and acts as the identity on its orthogonal complement. Both $L_h$ and $L_h^\dagger$ have the form $I + N \otimes \ket{0}\!\bra{0}_A$ (with $N = P_h - I$ and $N = P_h^\dagger - I$), which \cref{lem:compare} handles across purifications via one $h$-independent unitary.

\paragraph{Bell measurement.} Operators labeled by a subsystem act tensored with the identity on the remaining registers of~$\mathcal{K}$. For a Bell outcome $z = (\xi,\zeta)$ with $\xi,\zeta \in \{0,1\}^{n_B}$, we write $\Pi^{BR_{\mathrm{out}}}_z$ for the projector onto the Bell basis state
\[
  \bigotimes_{a=1}^{n_B}\bigl(I \otimes X^{\xi_a} Z^{\zeta_a}\bigr)\ket{\Phi^+},
  \qquad
  \ket{\Phi^+} = \frac{\ket{00} + \ket{11}}{\sqrt{2}},
\]
on the paired qubits of $B$ and $R_{\mathrm{out}}$. For any unitary $C$ on $o\otimes\mathcal{H}$, we define
\begin{equation}
  Q_z = (C^\dagger\otimes I_{R_{\mathrm{out}}})(I_o\otimes\Pi^{BR_{\mathrm{out}}}_z\otimes I_E)(C\otimes I_{R_{\mathrm{out}}}).
  \label{eq:Qy}
\end{equation}
Both $\{Q_z\}_z$ and $\{L_hQ_zL_h^\dagger\}_z$ form complete families of orthogonal projectors on $\mathcal{K}$ for every~$h$.

\paragraph{Channel of the real representation and POVM elements.} For any unitary $C$ on $o\otimes\mathcal{H}$, we define the channel $\widetilde\Phi_C : o\otimes X \to B$ by $\widetilde\Phi_C(\rho) = \Tr_{oE}[C(\rho \otimes \ket{0}\!\bra{0}_A)C^\dagger]$, and we write $\widetilde\Phi_D$ when $C = \mathcal{R}(U_D)$. Set $\rho_\pm = (\bra{o_\pm} \otimes I)\rho(\ket{o_\pm} \otimes I)$. Tracing out $o$ drops off-diagonal blocks between $\ket{o_+}$ and $\ket{o_-}$, and $\overline{U_D}\ket{0}_A = \overline{V_D}$ holds since $\ket{0}_A$ is real. With the conjugate channel $\overline{\Phi_D}$ of \cref{sec:quantum-prelims}, we obtain
\begin{equation}
  \widetilde\Phi_D(\rho) = \Phi_D(\rho_+) + \overline{\Phi_D}(\rho_-).
  \label{eq:encoded}
\end{equation}
Initializing $o$ in $\ket{o_+}$ therefore recovers $\Phi_D$: for every input state $\rho_X$ on $X$, we have $\widetilde\Phi_D(\ket{o_+}\!\bra{o_+} \otimes \rho_X) = \Phi_D(\rho_X)$. From $\opnorm{C - \mathcal{R}(U_D)} \le \epsilon_{\mathrm{syn}}$, we bound the diamond-norm distance between the compiled and exact channels by
\begin{equation}
  \dnorm{\widetilde\Phi_C - \widetilde\Phi_D} \le 2\epsilon_{\mathrm{syn}}.
  \label{eq:encoded-close}
\end{equation}
We next relate $Q_z$ to the adjoint channel $\widetilde\Phi_C^\dagger$. Setting $\Pi_z = \Pi^{BR_{\mathrm{out}}}_z$ and $V_C = (C \otimes I_{R_{\mathrm{out}}})\ket{0}_A$, we apply cyclicity of the trace to express each induced POVM element as
\begin{equation}
  \bra{0}_A Q_z \ket{0}_A = V_C^\dagger \Pi_z V_C = (\widetilde\Phi_C^\dagger \otimes \id_{R_{\mathrm{out}}})(\Pi_z).
  \label{eq:compare-compression}
\end{equation}
By \cref{eq:encoded}, exact real representations of two circuits for the same channel have identical induced POVM elements, even when their projectors $Q_z$ are orthogonal (\cref{ex:dephasing}).

\subsection{Obfuscation and evaluation algorithms}\label{sec:program}

\paragraph{Coset-state authentication code.} We adapt the coset-state authentication code of Bartusek, Brakerski, and Vaikuntanathan~\cite{BBV24} and Huang and Tang~\cite{HT25}. A uniformly random \emph{key} $k = (S,P,x_0)$ consists of uniform nested subspaces $S \subset P \subset \F_2^{2\lambda+1}$ of dimensions $\lambda$ and $\lambda+1$ together with an independent uniform offset $x_0 \in \F_2^{2\lambda+1}$. In \cref{fig:program}, we derive keys pseudorandomly with these prescribed dimensions for every seed. For any $\Delta \in P \setminus S$, we set
\[
  \mathrm{Enc}_k\ket{b} = \ket{x_0 + b\Delta + S}.
\]
Here $\ket{x_0 + b\Delta + S}$ denotes the uniform superposition over the coset $x_0 + b\Delta + S$. We call a logical qubit encoded with $\mathrm{Enc}_k$ an \emph{authenticated qubit}. In particular, $\mathrm{Enc}_k\ket{+}$ is the uniform superposition over $x_0 + P$.

We evaluate the \emph{classical decoding map} internally inside the teleportation and measurement oracles rather than exposing it as a standalone oracle. On input $(\theta, w) \in \{Z,X\} \times \F_2^{2\lambda+1}$, it outputs
\[
  \begin{cases}
    b & \text{if } \theta = Z \text{ and } w \in x_0 + b\Delta + S, \\
    w \cdot \Delta & \text{if } \theta = X \text{ and } w \in S^\perp \setminus \{0\}, \\
    \bot & \text{otherwise.}
  \end{cases}
\]
We call a string \emph{valid} if it lies in $x_0 + P$ for basis $Z$, or in $S^\perp \setminus \{0\}$ for basis $X$. Neither $\mathrm{Enc}_k$ nor the classical decoding map depends on the choice of $\Delta$. Decoding agrees with logical $Z$ and $X$ measurements except at $0$ in basis $X$, which occurs with probability at most~$2^{-\lambda}$.

Our code departs from~\cite{BBV24,HT25} in three ways. First, we omit the Pauli-$Z$ one-time pad so that the encoded state $\mathrm{Enc}_k\ket{+}$ has no secret phases (\cref{sec:overview-classical}). Second, we assign independent coset keys to distinct qubits~\cite{BJRT25} so that multi-qubit authentication reduces by a hybrid argument to a single qubit (\cref{lem:funcauth}). Third, we reject $0 \in S^\perp$ in basis~$X$, since without a Pauli-$Z$ pad the zero vector would always decode to $0$ and violate functional authentication (\cref{lem:funcauth}).

\paragraph{Teleportation and signatures.} Each instance uses $n_{\mathrm{in}} = 1 + n_X$ \emph{input Bell pairs} and $n_B$ \emph{output Bell pairs}~\cite{BBCJPW93}. Each input or output Bell pair consists of a \emph{first qubit}, measured by the teleportation oracles of \cref{fig:program}, and a \emph{second qubit}. The second qubits of the input and output Bell pairs form the \emph{private input register} $o\otimes X$ and the private output register $R_{\mathrm{out}}$, respectively.

Following Huang and Tang~\cite{HT25}, to sign $h \in \{0,1\}^{2n_{\mathrm{in}}}$ we include $2n_{\mathrm{in}}$ subspace states~\cite{BDS16} $\ket{A^{\mathrm{sig}}_u}$, each being the uniform superposition over a random $\lambda$-dimensional subspace $A^{\mathrm{sig}}_u \subset \F_2^{2\lambda}$. Measuring $\ket{A^{\mathrm{sig}}_u}$ in the computational basis produces a uniform vector in $A^{\mathrm{sig}}_u$ (signing~$0$), whereas measuring in the Hadamard basis produces a uniform vector in $(A^{\mathrm{sig}}_u)^\perp$ (signing~$1$). Each measurement yields a nonzero vector except with probability $2^{-\lambda}$. From a single copy of $\ket{A^{\mathrm{sig}}_u}$, no query-bounded algorithm making polynomially many membership queries can output nonzero vectors in both subspaces except with negligible probability~\cite{BDS16}.

A \emph{signature} $\sigma$ of $h$ gives, for every $u \in \{1,\dots,2n_{\mathrm{in}}\}$, a nonzero vector in $A^{\mathrm{sig}}_u$ when $h_u = 0$ and in $(A^{\mathrm{sig}}_u)^\perp$ when $h_u = 1$. We write $\mathrm{Ver}(h,\sigma) = 1$ when this condition holds. We neither sign teleportation outcomes for the output Bell pairs nor send them to any oracle.

\paragraph{Universal circuit and gate teleportation.} The measurement oracles of \cref{fig:program} verify and decode the strings in a query. On the logical qubits, they implement the adaptive measurements of a fixed circuit over $\{H,\mathrm{CNOT},\mathrm{CCZ}\}$,
\[
  U_{\mathrm{prog}} = U_{\mathrm{Bell}}\, U_{\mathrm{univ}}\, U_{\mathrm{corr}}.
\]
Its three stages act as follows:
\begin{itemize}
\item \emph{Correction $U_{\mathrm{corr}}$.} Classically adjusting later outcomes undoes $P_h$ on all of $\mathcal{K}$, whereas we want to undo it only when $A$ is in $\ket{0}$. We therefore apply $P_h$ once more in $U_{\mathrm{corr}}$ when $A$ is not in $\ket{0}$, so the two cancel there. We initialize $2n_{\mathrm{in}}$ logical qubits holding $h$ to $\ket{0}$ and take $P_h$ on $o\otimes X$ together with $X^h$ on those qubits as the \emph{initial Pauli correction}. This choice keeps the initial state independent of~$h$. Using fresh ancillas, $U_{\mathrm{corr}}$ computes the OR of $A$, applies $P_h$ to $o\otimes X$ controlled on that OR and the $h$-qubits, and uncomputes the OR. Writing $U^{(h)}_{\mathrm{corr}} = I \otimes \ket{0}\!\bra{0}_A + P_h \otimes (I - \ket{0}\!\bra{0}_A)$ on $\mathcal{K}$, we obtain $U^{(h)}_{\mathrm{corr}} P_h^\dagger = L_h^\dagger$ while restoring the work ancillas to~$\ket{0}$.
\item \emph{Universal circuit $U_{\mathrm{univ}}$.} We describe $C$ by a \emph{circuit-description string} $c$, whose bits sit on dedicated logical qubits. At each of the $s_C$ gate positions, $U_{\mathrm{univ}}$ moves the gate's target qubits to the first three qubit positions using $O(n)$ controlled swaps. It then applies the selected gate via three controlled-gate subcircuits and reverses the swaps (\cref{app:compiler}). The bits of $c$ control these operations without changing, and the work ancillas end in a state determined only by~$c$.
\item \emph{Bell-basis transformation $U_{\mathrm{Bell}}$.} For each $a \in \{1,\dots,n_B\}$, we apply $\mathrm{CNOT}_{B\to R_{\mathrm{out}}}$ followed by $H_B$ to the $a$-th qubits of $B$ and $R_{\mathrm{out}}$. This maps $(I\otimes X^{\xi_a}Z^{\zeta_a})\ket{\Phi^+}$ to $\ket{\zeta_a,\xi_a}$, so a final computational-basis measurement recovers $z=(\xi,\zeta)$.
\end{itemize}

We implement $U_{\mathrm{prog}}$ by a fixed sequence of adaptive measurements~\cite{BBV24,HT25} without magic states. We do not prepare gate-dependent resource states in advance. Instead, we teleport every gate through fresh Bell pairs~\cite{GC99} by measuring the gate qubits and the first qubits of those Bell pairs in the rotated Bell basis (\cref{app:compiler-teleport}). This absorbs even the non-Clifford gate $\mathrm{CCZ}$ into two-outcome product-basis measurements and keeps the residual teleportation error purely Pauli.

Specifically, consider $\mathrm{CCZ}$ on qubits $\mathsf{M}[1],\mathsf{M}[2],\mathsf{M}[3]$ paired with the first qubits $\mathsf{L}[1],\mathsf{L}[2],\mathsf{L}[3]$ of three fresh Bell pairs. The three $Z$-parity observables $Z_{\mathsf{M}[i]}Z_{\mathsf{L}[i]}$ commute with $\mathrm{CCZ}$. For each $i \in \{1,2,3\}$ with $\{i',i''\} = \{1,2,3\} \setminus \{i\}$, conjugating the $X$-parity observable $X_{\mathsf{M}[i]}X_{\mathsf{L}[i]}$ gives
\[
  (\mathrm{CCZ}\otimes I)\bigl(X_{\mathsf{M}[i]}X_{\mathsf{L}[i]}\bigr)(\mathrm{CCZ}\otimes I)
  = X_{\mathsf{M}[i]}X_{\mathsf{L}[i]}\mathrm{CZ}_{\mathsf{M}[i']\mathsf{M}[i'']}.
\]
Since $i \notin \{i',i''\}$, this observable is diagonal in the product basis decoding $\mathsf{M}[i]$ and $\mathsf{L}[i]$ in $X$ and $\mathsf{M}[i']$ and $\mathsf{M}[i'']$ in~$Z$, with quadratic Boolean outcome $x_{\mathsf{M}[i]} \oplus x_{\mathsf{L}[i]} \oplus z_{\mathsf{M}[i']} z_{\mathsf{M}[i'']}$. Together with the three $Z$-parity checks, these six commuting observables complete the rotated Bell measurement for $\mathrm{CCZ}$. More generally, each adaptive measurement before the last decodes a fixed subset of qubits in basis $X$ or $Z$. It returns one Boolean function of the decoded bits determined by $h$ and earlier outcomes. The final measurement is in the computational basis, and the projectors onto the full outcome strings form a complete family of orthogonal projectors (\cref{prop:comp-teleport}(i)).

We write $t+1$ for the total number of adaptive measurements (including the final computational-basis measurement). We write $m$ for the total number of authenticated qubits: both qubits of the input and output Bell pairs, the ancilla register $A$, and the auxiliary register defined next.

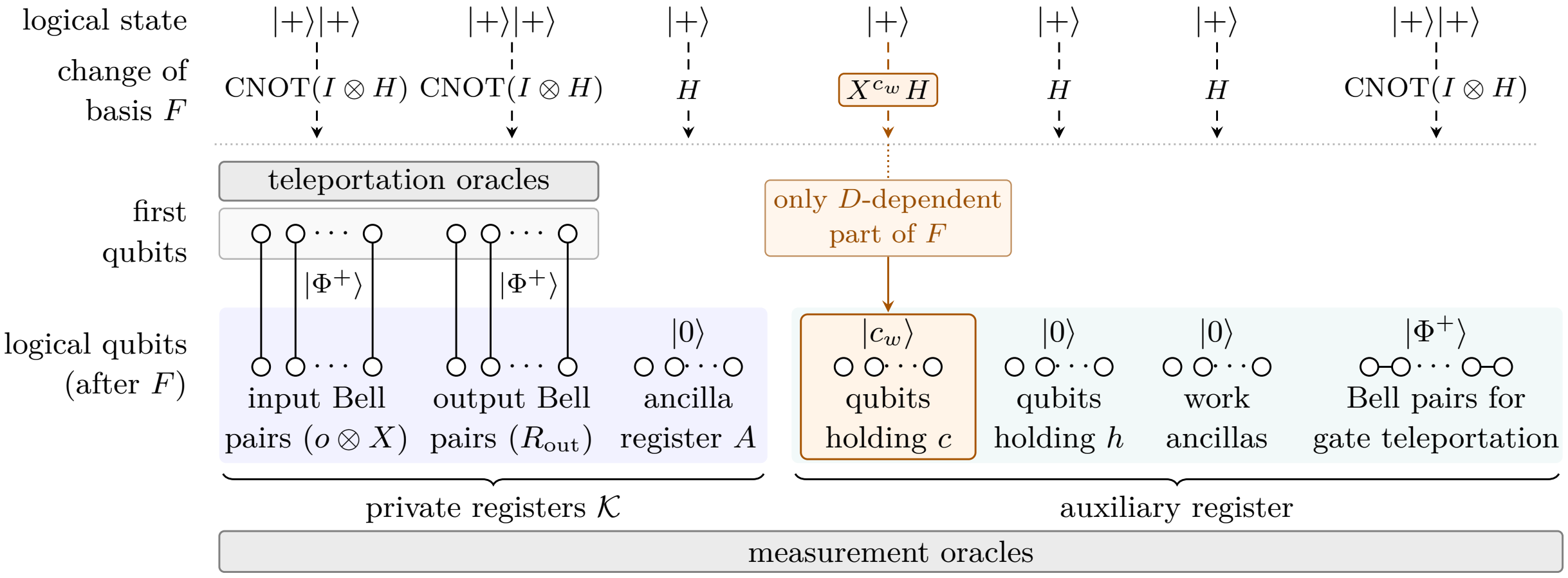
\begin{figure}[tbp]
\centering
\begin{tikzpicture}[x=0.955cm,y=1cm,font=\footnotesize,
  qb/.style={draw,circle,line width=0.55pt,fill=white,inner sep=0pt,minimum size=5.2pt},
  orc/.style={draw=black!50,line width=0.55pt,fill=black!8,rounded corners=1.5pt,align=center},
  pr/.style={line width=0.55pt},
  fa/.style={->,>=stealth,line width=0.55pt,densely dashed},
  brc/.style={decorate,decoration={brace,amplitude=3.2pt,mirror},line width=0.55pt},
  lab/.style={inner sep=1.5pt},
  fac/.style={inner sep=2pt,fill=white,font=\scriptsize},
  dts/.style={inner sep=0.5pt},
]
\def\yL{0}\def\yF{-0.70}\def\ySep{-1.26}\def\yP{-2.18}\def\yV{-3.55}
\node[anchor=east,lab] at (1.72,\yL) {logical state};
\node[anchor=east,lab,align=right] at (1.72,\yF) {change of\\basis $F$};
\node[anchor=east,lab,align=right] at (1.72,\yP) {first\\qubits};
\node[anchor=east,lab,align=right] at (1.72,\yV) {logical qubits\\(after $F$)};
\begin{scope}[on background layer]
  \filldraw[fill=black!2.5,draw=black!30,line width=0.45pt,rounded corners=1.5pt]
    (2.00,-2.44) rectangle (6.08,-1.92);
  \fill[blue!5,rounded corners=2pt] (2.00,-4.54) rectangle (7.90,-2.94);
  \fill[teal!5,rounded corners=2pt] (8.16,-4.54) rectangle (16.46,-2.94);
  \filldraw[fill=orange!9,draw=orange!65!black,line width=0.55pt,rounded corners=2pt]
    (8.26,-4.50) rectangle (10.14,-3.01);
\end{scope}
\foreach \x/\st/\fc in {
  3.05/{$\ket{+}\ket{+}$}/{$\mathrm{CNOT}(I\otimes H)$},
  5.15/{$\ket{+}\ket{+}$}/{$\mathrm{CNOT}(I\otimes H)$},
  7.05/{$\ket{+}$}/{$H$},
  11.04/{$\ket{+}$}/{$H$},
  12.74/{$\ket{+}$}/{$H$},
  15.10/{$\ket{+}\ket{+}$}/{$\mathrm{CNOT}(I\otimes H)$}}
  {\node[lab] at (\x,\yL) {\st};
   \draw[fa] (\x,\yL-0.21) -- (\x,\ySep+0.06);
   \node[fac] at (\x,\yF) {\fc};}
\node[lab] at (9.20,\yL) {$\ket{+}$};
\draw[fa,orange!65!black] (9.20,\yL-0.21) -- (9.20,\ySep+0.06);
\node[fac,fill=orange!10,draw=orange!65!black,line width=0.5pt,rounded corners=1.5pt]
  at (9.20,\yF) {$X^{c_w}H$};
\draw[black!28,densely dotted,line width=0.55pt] (1.95,\ySep) -- (16.20,\ySep);
\draw[orc] (2.00,-1.44) rectangle (6.08,-1.84);
\node at (4.04,-1.64) {teleportation oracles};
\node[font=\scriptsize,text=orange!60!black,fill=orange!7,draw=orange!60!black!65,
  rounded corners=1.5pt,inner sep=2.5pt,align=center] (dtag) at (9.20,-2.02)
  {only $D$-dependent\\part of $F$};
\draw[densely dotted,orange!65!black,line width=0.55pt] (9.20,\ySep) -- (dtag.north);
\draw[->,>=stealth,orange!65!black,line width=0.55pt] (dtag.south) -- (9.20,-2.99);
\foreach \x/\lb in {
  3.05/{input Bell\\pairs ($o\otimes X$)},
  5.15/{output Bell\\pairs ($R_{\mathrm{out}}$)}}
  {\foreach \dx in {-0.60,-0.23,0.60}
     {\draw[pr] (\x+\dx,\yP) -- (\x+\dx,\yV);
      \node[qb] at (\x+\dx,\yP) {};
      \node[qb] at (\x+\dx,\yV) {};}
   \node[dts] at (\x+0.185,\yP) {$\cdots$};
   \node[dts] at (\x+0.185,\yV) {$\cdots$};
   \node[font=\scriptsize,inner sep=1pt] at (\x+0.185,-2.70) {$\ket{\Phi^+}$};
   \node[anchor=north,lab,align=center] at (\x,\yV-0.14) {\lb};}
\foreach \x/\st/\lb in {
  7.05/{$\ket{0}$}/{ancilla\\register $A$},
  9.20/{$\ket{c_w}$}/{qubits\\holding $c$},
  11.04/{$\ket{0}$}/{qubits\\holding $h$},
  12.74/{$\ket{0}$}/{work\\ancillas}}
  {\foreach \dx in {-0.48,-0.15,0.48} \node[qb] at (\x+\dx,\yV) {};
   \node[dts] at (\x+0.165,\yV) {$\cdots$};
   \node[anchor=south,lab] at (\x,\yV+0.12) {\st};
   \node[anchor=north,lab,align=center] at (\x,\yV-0.14) {\lb};}
\foreach \x in {14.38,15.48}
  {\draw[pr] (\x,\yV) -- (\x+0.34,\yV);
   \node[qb] at (\x,\yV) {};
   \node[qb] at (\x+0.34,\yV) {};}
\node[dts] at (15.10,\yV) {$\cdots$};
\node[anchor=south,lab] at (15.10,\yV+0.12) {$\ket{\Phi^+}$};
\node[anchor=north,lab,align=center] at (15.10,\yV-0.14) {Bell pairs for\\gate teleportation};
\draw[brc] (2.04,-4.65) -- (7.86,-4.65) node[midway,below=2.5pt] {private registers $\mathcal{K}$};
\draw[brc] (8.20,-4.65) -- (16.42,-4.65) node[midway,below=2.5pt] {auxiliary register};
\draw[orc] (2.00,-5.24) rectangle (16.46,-5.66);
\node at (9.23,-5.45) {measurement oracles};
\end{tikzpicture}
\caption{Logical qubits of an instance in $\ket{+}^{\otimes m}$ (top) and after the basis change $F$ (bottom). In the construction, $F$ is incorporated into the oracles rather than applied to the state. The private registers $\mathcal{K}=o\otimes X\otimes A\otimes R_{\mathrm{out}}$ and the auxiliary register form the lower row beneath the first qubits of the input and output Bell pairs. Shaded bands denote the teleportation and measurement oracles aligned with the qubits they access after~$F$, and the highlighted column marks the only part of $F$ that depends on~$D$, namely $X^{c_w}H\ket{+}=\ket{c_w}$ (\cref{lem:circuit-indep}). Qubit counts are schematic ($O(s_C n)$ qubits hold~$c$).}
\label{fig:registers}
\end{figure}

\paragraph{Auxiliary register and basis change.} The qubits holding $c$ and $h$, the work ancillas of $U_{\mathrm{univ}}$ and $U_{\mathrm{corr}}$, and the gate-teleportation Bell pairs form the \emph{auxiliary register}. This excludes the ancilla register $A\subset\mathcal{K}$, whose final state depends on the input.

All $m$ authenticated qubits start in $\ket{+}$. A local Clifford transformation $F$ maps $\ket{+}^{\otimes m}$ to the initial logical state of $U_{\mathrm{prog}}$ (\cref{fig:registers}). On each Bell pair $(u,v)$ (with first qubit $u$ for input and output Bell pairs), $F$ applies $\mathrm{CNOT}_{u\to v}(I\otimes H_v)$ to map $\ket{+}\ket{+}$ to $\ket{\Phi^+}$. On each remaining qubit $w$ (setting $c_w = 0$ outside the qubits holding~$c$), $F$ applies $F_w = X^{c_w} H$ so that $F_w\ket{+} = \ket{c_w}$.

We need the evaluator's state $\ket{A_y}$ and the bijection oracles $\varphi,\varphi^{-1}$ to be independent of $c$ (\cref{lem:circuit-indep}). We therefore absorb $F$ into the classical oracles rather than applying $F$ to the state: the oracles measure $F$-conjugated projectors on logical qubits initialized to $\ket{+}^{\otimes m}$. On single qubits, $(X^{c_w}H)\ket{+} = \ket{c_w}$ satisfies $(X^{c_w}H)^\dagger Z (X^{c_w}H) = (-1)^{c_w} X$ and $(X^{c_w}H)^\dagger X (X^{c_w}H) = Z$. Meanwhile, no adaptive measurement touches the first qubit of an input or output Bell pair or both qubits of any Bell pair (\cref{lem:comp-conj}(i)). Conjugating by $F$ therefore keeps all physical decoding bases independent of~$c$.

Specifically, consider measurement $j \in \{1,\dots,t+1\}$ on logical subset $\mathcal{S}_j$ with outcome function $f_j(\cdot \mid h, r_{<j})$, which is Boolean for $j \le t$ and the identity on $\{0,1\}^{\mathcal{S}_{t+1}}$ for $j = t+1$ (\cref{app:compiler-univ}). After conjugation by $F$, oracle $O_j$ decodes a $c$-independent subset $\mathcal{S}'_j$ in $c$-independent product bases $\theta'_j \in \{X,Z\}^{\mathcal{S}'_j}$ to obtain $d \in \{0,1\}^{\mathcal{S}'_j}$. It then applies a public $\F_2$-linear parity map $M_j : \{0,1\}^{\mathcal{S}'_j} \to \{0,1\}^{\mathcal{S}_j}$ (adding the two decoded bits of a Bell pair whenever the conjugated observable acts on both qubits) and evaluates
\[
  r_j = f_j\bigl(M_j(d) \oplus c^{(j)} \mid h, r_{<j}\bigr).
\]
Here $c^{(j)} \in \{0,1\}^{\mathcal{S}_j}$ equals $c_w$ on each qubit $w \in \mathcal{S}_j$ holding a bit of $c$ and measured in logical basis~$Z$, and $0$ elsewhere (\cref{eq:comp-conj}). Thus $c$ enters the oracles only through the modulo-two shift $c^{(j)}$. We call $(\mathcal{S}'_j,\theta'_j)_{j=1}^{t+1}$ the \emph{measurement sequence and bases} of the $t+1$ adaptive measurements. From $h$ and the full transcript $r = (r_1,\dots,r_{t+1})$, we write $g(h,r) = (\xi,\zeta) \in \{0,1\}^{2n_B}$ for the final output bits on $R_{\mathrm{out}}$ and $B$, in this order, after the Pauli correction determined by $h$ and~$r$ (\cref{app:compiler-teleport}).

\paragraph{Instances, labels, and obfuscation.} Since a classical obfuscated program contains no quantum state, we provide a secret bijection $\varphi$ and its partial inverse $\varphi^{-1}$ so the evaluator can prepare key-dependent superpositions from computational-basis states~\cite{SZ25,HV25,BGMS25}. Anyone with access to $\varphi$ and $\varphi^{-1}$ can repeat state preparation, whereas one set of subspace-state signature keys tolerates only one copy before an adversary can sign two distinct messages. We therefore combine $Y = 2^\lambda$ independent instances indexed by $y \in [Y]$, all sharing $C$ and~$c$, so that two honest runs draw distinct instances except with probability~$2^{-\lambda}$. We assign each instance a $\nu$-bit \emph{instance nonce} $n_y$ output by $\varphi$, and every other oracle rejects queries with $n' \neq n_y$. This check prevents valid queries to uncopied small-range samples in the multi-instance security proof (\cref{sec:multi-instance}). Finally, each intermediate measurement oracle $O_j$ ($j\le t$) returns one of two random $\ell$-bit \emph{labels} instead of its raw outcome bit $r_j$, and later oracles verify those labels to recover $r_{<j}$. Random labels hide the intermediate transcript from the evaluator and allow our simulator to return outcome-$0$ labels for all $j\le t$ (\cref{lem:measoracles}).

For each $y \in [Y]$, we evaluate an \emph{instance-generation PRF} at $y$ to obtain the $\nu$-bit instance nonce $n_y$ and a secret seed. We partition this seed into disjoint blocks for the offsets $x_{0,i}$ and fixed-trial rejection sampling of the subspaces (\cref{app:keys-circuit}), together with a key for the \emph{label PRF} $F_{\mathrm{lab}}$. Here $F_{\mathrm{lab}}$ outputs $\ell$-bit strings, and we set $\nu = \ell = \lambda$ in \cref{fig:program}. For every seed, the sampler produces $m$ authentication keys $k_i = (S_i, P_i, x_{0,i})$ and $2n_{\mathrm{in}}$ subspaces $A^{\mathrm{sig}}_u$ of the prescribed dimensions. On a uniform seed, the offsets $x_{0,i}$ are independent and uniform, and the sampled keys and subspaces lie within statistical distance $2^{-3\lambda}$ of uniform. Each instance $y$ defines a secret set $A_y$ of size $N_A = 2^{m(\lambda+1)+2n_{\mathrm{in}}\lambda}$, the valid-tuple set $\mathcal{T}$, and the \emph{instance state} $\ket{A_y}$:
\begin{gather*}
  A_y = \prod_{i=1}^m (x_{0,i}+P_i) \times \prod_{u=1}^{2n_{\mathrm{in}}} A_u^{\mathrm{sig}}, \qquad
  \mathcal{T} = \{(y,n_y,v) : y\in[Y],\, v\in A_y\}, \\[4pt]
  \ket{A_y} = N_A^{-1/2}\!\sum_{v\in A_y}\ket{v} = \bigotimes_{i=1}^m\mathrm{Enc}_{k_i}\ket{+} \otimes \bigotimes_{u=1}^{2n_{\mathrm{in}}}\ket{A_u^{\mathrm{sig}}},
\end{gather*}
together with a polynomial-time basis-coordinate bijection $\beta_y : [N_A] \to A_y$ and its inverse. We call $\bigotimes_{i=1}^m \mathrm{Enc}_{k_i}\ket{+}$ the \emph{authenticated state}.

Given $1^\lambda$ and $D$, our obfuscator $\mathsf{Obf}$ computes $C$ and $c$ and samples keys for the instance-generation PRF and an independent strong PRP $\pi$ on $[Y]\times[N_A]$ identified with $[YN_A]$. It then outputs the public string and polynomial-size classical oracles of \cref{fig:program}, where each oracle computes only the instance named in its query. Every oracle other than $\varphi$ and $\mathsf{Mem}_{\mathcal{T}}$ prefixes valid outputs with $0$ and invalid outputs with $1$ (representing $\bot$ as $10\cdots 0$), and we write $\mathrm{XOR}_w$ for the operation that adds the encoding of $w$ to the answer register. Every oracle other than $\varphi$ takes $(y,n')$ and rejects (returning $0$ for $\mathsf{Mem}_{\mathcal{T}}$ and $\bot$ otherwise) whenever $n'\neq n_y$ (\cref{fig:program,app:recovery}).

\begin{constructionbox}[label={fig:program},top=7pt,bottom=7pt,toptitle=5pt,bottomtitle=5pt]{Obfuscated program $K$ for a compiled circuit $C$}
{\small
\noindent\textbf{Public string.} Even $\lambda$, the circuit parameters of $D$, $Y = 2^\lambda$, $\nu = \ell = \lambda$, and the measurement sequence and bases $(\mathcal{S}'_j,\theta'_j)_{j=1}^{t+1}$ on $m$ authenticated qubits.

\vspace{3pt}
\noindent\textbf{Instances ($y \in [Y]$).} Derived from the instance-generation PRF: $(n_y, \{k_i\}_{i=1}^m, \{A^{\mathrm{sig}}_u\}_{u=1}^{2n_{\mathrm{in}}}, F_{\mathrm{lab}})$, which defines $A_y$, $\beta_y : [N_A] \to A_y$, and $\mathcal{T} = \{(y,n_y,v) : y\in[Y],\, v\in A_y\}$. All instances share~$C$.

\par\vspace{4pt}{\renewcommand{\arraystretch}{1.18}\setlength{\tabcolsep}{4.5pt}\noindent\begin{tabularx}{\linewidth}{@{} >{\raggedright\arraybackslash}p{2.75cm} >{\raggedright\arraybackslash}p{3.05cm} >{\raggedright\arraybackslash}X @{}}
\toprule
\textbf{Oracle} & \textbf{Query input} & \textbf{Output (for $n'=n_y$)} \\
\midrule
\textbf{Bijection}\newline $\varphi,\varphi^{-1}$ & $a\in[YN_A]$ /\newline $(y,n',v)$ & For $(y,p)=\pi(a)$, set $\varphi(a)=(y,n_y,\beta_y(p))$. On $(y,n',v)$, $\varphi^{-1}$ returns the unique $a$ with $\varphi(a)=(y,n',v)$ if $(y,n',v)\in\mathcal{T}$, and $\bot$ otherwise. \\
\addlinespace[3pt]
\textbf{Membership}\newline $\mathsf{Mem}_{\mathcal{T}}$ & $(y,n',v)$ & $1$ if $(y,n',v)\in\mathcal{T}$ and $0$ otherwise. \\
\addlinespace[3pt]
\textbf{Teleportation}\newline {\footnotesize ($2(n_{\mathrm{in}}+n_B)$ oracles)} & $(y,n',w_u)$ or\newline $(y,n',w_u,w_{u'})$\newline {\footnotesize ($w_u,w_{u'}\in\F_2^{2\lambda+1}$)} & For each input or output Bell pair $(u,u')$ with first qubit $u$, returns the logical $Z_u$ or $X_u$ outcome from $F^\dagger Z_u F = Z_u$ ($w_u$) or $F^\dagger X_u F = X_u Z_{u'}$ ($w_u,w_{u'}$), or $\bot$ if any queried string is invalid. \\
\addlinespace[3pt]
\textbf{Measurement}\newline $O_1,\dots,O_{t+1}$ & $(y,n',h,\sigma,$\newline earlier labels,\newline strings on $\mathcal{S}'_j$) & Runs steps~(i) to~(iv) below, where $h\in\{0,1\}^{2n_{\mathrm{in}}}$, $\sigma\in(\F_2^{2\lambda})^{2n_{\mathrm{in}}}$, and each earlier label has $\ell+1$ bits. \\
\bottomrule
\end{tabularx}}

\par\vspace{4pt}\noindent\textbf{Measurement oracle $O_j$ ($j=1,\dots,t+1$).}
\begin{enumerate}[label=(\roman*),leftmargin=1.8em,itemsep=2.5pt,topsep=3pt,parsep=1pt]
\item \emph{Labels and checks.} For $n'=n_y$ and $i\le t$, set $w_{i,0} = F_{\mathrm{lab}}(i,0,h,\sigma)$ and $w_{i,1} = F_{\mathrm{lab}}(i,1,h,\sigma)$ in $\{0,1\}^\ell$, and flip the first bit of $w_{i,1}$ if $w_{i,1}=w_{i,0}$. Verify that $\mathrm{Ver}(h,\sigma)=1$, each earlier label ($i<j$) equals $0\Vert w_{i,0}$ or $0\Vert w_{i,1}$, and all queried strings on $\mathcal{S}'_j$ are valid in $\theta'_j$. Return $\bot$ if any check fails.
\item \emph{Decode.} Recover $r_{<j}$ from the earlier labels and decode the strings on $\mathcal{S}'_j$ to $d\in\{0,1\}^{\mathcal{S}'_j}$.
\item \emph{Evaluate.} Compute $r_j = f_j\!\bigl(M_j(d) \oplus c^{(j)} \mid h, r_{<j}\bigr)$ (\cref{eq:comp-conj,app:compiler-teleport,app:compiler-univ}, where $f_j$ is Boolean for $j\le t$ and the identity on $\{0,1\}^{\mathcal{S}_{t+1}}$ for $j=t+1$).
\item \emph{Output.} For $j\le t$, return $0\Vert w_{j,r_j}$. For $j = t+1$, compute $z = g(h,r) = (\xi,\zeta) \in \{0,1\}^{2n_B}$ from $h$ and $r = (r_1,\dots,r_{t+1})$ (\cref{app:compiler-teleport}) and return only $0\Vert z$.
\end{enumerate}
}
\end{constructionbox}

In the security proof (\cref{sec:multi-instance}), we replace the PRFs and $\pi$ by uniform functions and a uniform permutation, so $\varphi$ becomes a uniformly random bijection from $[YN_A]$ onto $\mathcal{T}$ given the seeds and instance nonces.

\begin{lemma}[Circuit independence of the other oracles and of the measurement bases]\label{lem:circuit-indep}
Fix $\lambda$, the circuit parameters of $D$, the authentication keys, subspaces $A^{\mathrm{sig}}_u$, keys for $F_{\mathrm{lab}}$, instance nonces, and permutation~$\pi$ in \cref{fig:program}. Across all $n$-qubit circuits $C$ with $s_C$ gates (described by~$c$), the following coincide:
\begin{enumerate}[label=(\roman*)]
\item every set $A_y$ and the bijection oracles $\varphi,\varphi^{-1}$,
\item the membership and teleportation oracles,
\item the measurement sequence and bases $(\mathcal{S}'_j,\theta'_j)_{j=1}^{t+1}$ and all input and output lengths,
\item the verification and decoding bases of each measurement oracle, and
\item the responses to invalid inputs.
\end{enumerate}
The measurement oracles depend on $C$ only through $c$, which enters each outcome function $f_j$ ($j = 1,\dots,t+1$) only as modulo-two shifts of decoded outcomes.
\end{lemma}

\proofidea The circuit parameters and $\lambda$ determine $U_{\mathrm{prog}}$ and the measurement sequence and bases, which gives~(iii). We sample the keys, subspaces, instance nonces, and $\pi$ independently of $C$, which gives~(i). No adaptive measurement acts on the first qubit of an input or output Bell pair or on both qubits of any Bell pair. Conjugation by $F$ therefore leaves all bases independent of $c$, and $c$ enters only through the shifts $c^{(j)}$. This establishes~(ii), (iv), and~(v) (\cref{app:compiler}).

For functionally equivalent circuits, the measurement oracles themselves can still differ on queries arising in honest evaluation (\cref{ex:reachable}), yet the security proof shows that an efficient adversary cannot detect these differences (\cref{lem:measoracles} for $O_1,\dots,O_t$ and \cref{lem:sim-model} for $O_{t+1}$).

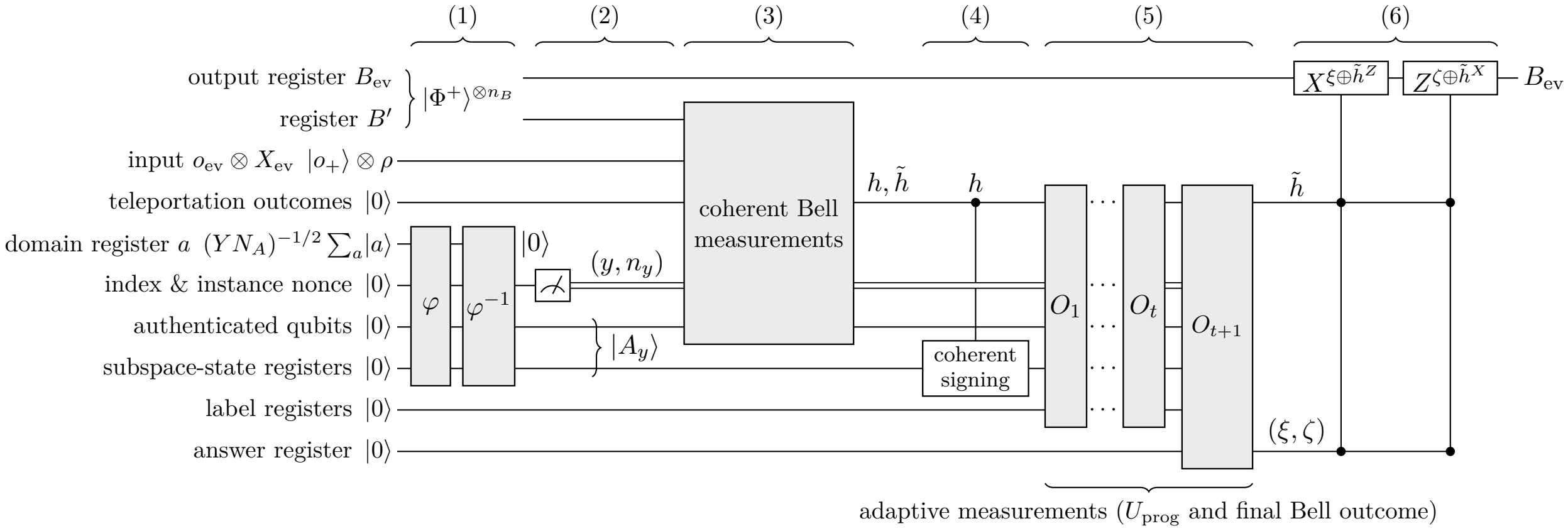
\begin{figure}[tbp]
\centering
\resizebox{\textwidth}{!}{\begin{tikzpicture}[x=1cm,y=1cm,font=\small,
  q/.style={line width=0.55pt},
  c/.style={double,double distance=1.8pt,line width=0.48pt},
  orc/.style={draw,line width=0.6pt,fill=black!8},
  loc/.style={draw,line width=0.6pt,fill=white},
  brc/.style={decorate,decoration={brace,amplitude=3.5pt},line width=0.55pt},
  nm/.style={anchor=east,inner sep=1.5pt},
]
\def\yB{0}\def\yBp{-0.60}\def\yX{-1.20}\def\yh{-1.80}\def\ya{-2.40}\def\yn{-3.00}\def\yA{-3.60}\def\yS{-4.20}\def\yL{-4.80}\def\yO{-5.40}
\def\hb{0.25}
\def\xs{3.85}
\def\xpa{4.05}\def\xpb{4.62}
\def\xqa{4.80}\def\xqb{5.55}
\def\xma{5.85}\def\xmb{6.35}
\def\xba{8.00}\def\xbb{10.45}
\def\xsa{11.45}\def\xsb{12.98}
\def\xoa{13.22}\def\xob{13.82}
\def\xta{14.35}\def\xtb{14.95}
\def\xua{15.20}\def\xub{16.22}
\def\xca{16.82}\def\xcb{18.18}
\def\xcca{18.40}\def\xccb{19.76}
\def\xe{20.06}
\node[nm] at (\xs,\yB)  {output register $B_{\mathrm{ev}}$};
\node[nm] at (\xs,\yBp) {register $B'$};
\node[nm] at (\xs,\yX)  {input $o_{\mathrm{ev}}\otimes X_{\mathrm{ev}}$\enspace$\ket{o_+}\otimes\rho$};
\node[nm] at (\xs,\yh)  {teleportation outcomes\enspace$\ket{0}$};
\node[nm] at (\xs,\ya)  {domain register $a$\enspace$(Y N_A)^{-1/2}\sum_a\ket{a}$};
\node[nm] at (\xs,\yn)  {index \& instance nonce\enspace$\ket{0}$};
\node[nm] at (\xs,\yA)  {authenticated qubits\enspace$\ket{0}$};
\node[nm] at (\xs,\yS)  {subspace-state registers\enspace$\ket{0}$};
\node[nm] at (\xs,\yL)  {label registers\enspace$\ket{0}$};
\node[nm] at (\xs,\yO)  {answer register\enspace$\ket{0}$};
\draw[brc] ({\xs+0.12},\yB+0.12) -- ({\xs+0.12},\yBp-0.12) node[midway,right=3pt] {$\ket{\Phi^+}^{\otimes n_B}$};
\draw[q] ({\xs+1.82},\yB) -- (\xca,\yB) (\xcb,\yB) -- (\xcca,\yB) (\xccb,\yB) -- (\xe,\yB);
\draw[q] ({\xs+1.82},\yBp) -- (\xba,\yBp);
\draw[q] (\xs,\yX)  -- (\xba,\yX);
\draw[q] (\xs,\yh)  -- (\xob,\yh)  (\xta,\yh) -- (19.08,\yh);
\draw[q] (\xs,\ya)  -- (\xqb,\ya);
\draw[q] (\xs,\yn)  -- (\xma,\yn);
\draw[q] (\xs,\yA)  -- (\xob,\yA)  (\xta,\yA) -- (\xua,\yA);
\draw[q] (\xs,\yS)  -- (\xob,\yS)  (\xta,\yS) -- (\xua,\yS);
\draw[q] (\xs,\yL)  -- (\xob,\yL)  (\xta,\yL) -- (\xua,\yL);
\draw[q] (\xs,\yO)  -- (19.08,\yO);
\draw[q] ({(\xsa+\xsb)/2},\yh) -- ({(\xsa+\xsb)/2},\yS+0.40);
\draw[q] (17.50,\yB-0.24) -- (17.50,\yO);
\draw[q] (19.08,\yB-0.24) -- (19.08,\yO);
\draw[c] (\xmb,\yn) -- (\xba,\yn) (\xbb,\yn) -- (\xoa,\yn) (\xtb,\yn) -- (\xua,\yn);
\foreach \yy in {\yh,\yn,\yA,\yS,\yL} \node at ({(\xob+\xta)/2},\yy) {$\cdots$};
\draw[orc] (\xpa,\ya+\hb) rectangle (\xpb,\yS-\hb);
\node[font=\normalsize] at ({(\xpa+\xpb)/2},{(\yn+\yA)/2}) {$\varphi$};
\draw[orc] (\xqa,\ya+\hb) rectangle (\xqb,\yS-\hb);
\node[font=\normalsize] at ({(\xqa+\xqb)/2},{(\yn+\yA)/2}) {$\varphi^{-1}$};
\node[anchor=west,inner sep=2pt,font=\normalsize] at (\xqb,\ya) {$\ket{0}$};
\draw[loc] (\xma,\yn-0.23) rectangle (\xmb,\yn+0.23);
\draw[line width=0.55pt] ({(\xma+\xmb)/2-0.17},\yn-0.10) arc[start angle=150,end angle=30,radius=0.195];
\draw[line width=0.55pt] ({(\xma+\xmb)/2},\yn-0.12) -- ({(\xma+\xmb)/2+0.13},\yn+0.14);
\node[anchor=south,inner sep=3pt,font=\normalsize] at ({(\xmb+\xba)/2},\yn) {$(y,n_y)$};
\draw[brc] ({\xmb+0.32},\yA+0.12) -- ({\xmb+0.32},\yS-0.12) node[midway,right=3.5pt,font=\normalsize] {$\ket{A_y}$};
\draw[orc] (\xba,\yBp+\hb) rectangle (\xbb,\yA-\hb);
\node[align=center] at ({(\xba+\xbb)/2},{-2.10}) {coherent Bell\\measurements};
\node[anchor=south,inner sep=2.5pt,font=\normalsize] at ({(\xbb+\xsa)/2},\yh) {$h,\tilde{h}$};
\fill ({(\xsa+\xsb)/2},\yh) circle (1.9pt);
\node[anchor=south,inner sep=3pt,font=\normalsize] at ({(\xsa+\xsb)/2},\yh+0.04) {$h$};
\draw[loc] (\xsa,\yS+0.40) rectangle (\xsb,\yS-0.40);
\node[align=center,font=\footnotesize] at ({(\xsa+\xsb)/2},\yS) {coherent\\[-1.5pt]signing};
\draw[orc] (\xoa,\yh+\hb) rectangle (\xob,\yL-\hb);
\node[font=\normalsize] at ({(\xoa+\xob)/2},{(\yn+\yA)/2}) {$O_1$};
\draw[orc] (\xta,\yh+\hb) rectangle (\xtb,\yL-\hb);
\node[font=\normalsize] at ({(\xta+\xtb)/2},{(\yn+\yA)/2}) {$O_t$};
\draw[orc] (\xua,\yh+\hb) rectangle (\xub,\yO-\hb);
\node[font=\small] at ({(\xua+\xub)/2},\yA) {$O_{t+1}$};
\node[anchor=south,inner sep=2.5pt,font=\normalsize] at ({(\xub+17.50)/2},\yh) {$\tilde{h}$};
\node[anchor=south,inner sep=2.5pt,font=\normalsize] at ({(\xub+17.50)/2},\yO) {$(\xi,\zeta)$};
\fill (17.50,\yh) circle (1.9pt);
\fill (17.50,\yO) circle (1.9pt);
\draw[loc] (\xca,\yB-0.24) rectangle (\xcb,\yB+0.24);
\node[font=\normalsize] at ({(\xca+\xcb)/2},\yB) {$X^{\xi\oplus\tilde{h}^Z}$};
\fill (19.08,\yh) circle (1.9pt);
\fill (19.08,\yO) circle (1.9pt);
\draw[loc] (\xcca,\yB-0.24) rectangle (\xccb,\yB+0.24);
\node[font=\normalsize] at ({(\xcca+\xccb)/2},\yB) {$Z^{\zeta\oplus\tilde{h}^X}$};
\node[anchor=west,inner sep=2pt,font=\normalsize] at (\xe,\yB) {$B_{\mathrm{ev}}$};
\def\yb{0.46}
\draw[brc] (\xpa,\yb) -- (\xqb,\yb) node[midway,above=3pt] {(1)};
\draw[brc] (\xma,\yb) -- ({\xba-0.15},\yb) node[midway,above=3pt] {(2)};
\draw[brc] (\xba,\yb) -- (\xbb,\yb) node[midway,above=3pt] {(3)};
\draw[brc] (\xsa,\yb) -- (\xsb,\yb) node[midway,above=3pt] {(4)};
\draw[brc] (\xoa,\yb) -- (\xub,\yb) node[midway,above=3pt] {(5)};
\draw[brc] (\xca,\yb) -- (\xccb,\yb) node[midway,above=3pt] {(6)};
\draw[brc] (\xub,\yO-0.46) -- (\xoa,\yO-0.46) node[midway,below=3pt,font=\small] {adaptive measurements ($U_{\mathrm{prog}}$ and final Bell outcome)};
\end{tikzpicture}}
\caption{One evaluation of the obfuscated program through Steps~(1) to~(6) of the evaluation algorithm in \cref{sec:program}. Gray boxes denote classical oracle queries (in Step~(3), interleaved with local XOR and basis-change gates), white boxes denote local operations, and double lines carry the classical pair $(y,n_y)$ measured in Step~(2). Register $B_{\mathrm{ev}}$ is returned as output register~$B$ after Step~(6), and all other registers are discarded.}
\label{fig:evaluation}
\end{figure}

\paragraph{Evaluation.} We write $X_{\mathrm{ev}}$ for the evaluator's input register (holding the input state on~$X$), $o_{\mathrm{ev}}$ for a fresh qubit initialized to $\ket{o_+}$, and $B_{\mathrm{ev}}, B'$ for two $n_B$-qubit registers initialized to $\ket{\Phi^+}^{\otimes n_B}$. The evaluator receives the channel output on $B_{\mathrm{ev}}$ through two teleportations without ever decoding an authenticated output register directly. First, in Step~(3), teleporting $B'$ through the instance's output Bell pairs transfers entanglement with $B_{\mathrm{ev}}$ onto the private output register $R_{\mathrm{out}}$ up to a recorded Pauli outcome~$\tilde{h}$. Second, after the circuit produces the channel output on $B$, the final oracle $O_{t+1}$ returns the Bell-measurement outcome $z = (\xi,\zeta)$ on $B\otimes R_{\mathrm{out}}$, which teleports that output onto $B_{\mathrm{ev}}$ up to the combined Pauli correction applied in Step~(6). Whenever a query decodes an authenticated qubit in basis~$X$, the evaluator applies $H^{\otimes(2\lambda+1)}$ to that register before and after the query (\cref{fig:evaluation}):
\begin{enumerate}[label=(\arabic*)]
\item Prepare $(YN_A)^{-1/2} \sum_{a\in[YN_A]} \ket{a}$, query $\varphi$, and uncompute $a$ with $\varphi^{-1}$ (using an ancilla qubit in $\ket{0}$ for the leading status bit) to obtain the uniform superposition over~$\mathcal{T}$.
\item Measure the index and instance-nonce registers to obtain $(y,n_y)$ and the instance state~$\ket{A_y}$.
\item Coherently teleport~\cite{BBCJPW93} $o_{\mathrm{ev}}\otimes X_{\mathrm{ev}}$ through the input Bell pairs into $o\otimes X$, and $B'$ through the output Bell pairs into $R_{\mathrm{out}}$. For each teleported qubit and each parity observable $Z\otimes Z$ and $X\otimes X$, query the teleportation oracle for the logical $Z_u$ or $X_u$ outcome of first qubit~$u$. XOR its answer bit ($0$ on~$\bot$) and the evaluator's own qubit value in that basis into a fresh teleportation-outcome register, and uncompute the oracle answer with a second query. These measurements record $h \in \{0,1\}^{2n_{\mathrm{in}}}$ and $\tilde{h} = (\tilde{h}^Z_a, \tilde{h}^X_a)_{a=1}^{n_B}$.
\item Sign $h$ coherently~\cite{BDS16}. For each $u \in \{1,\dots,2n_{\mathrm{in}}\}$, apply $H^{\otimes 2\lambda}$ to $\ket{A^{\mathrm{sig}}_u}$ controlled on $h_u$ to prepare the uniform superposition over $A^{\mathrm{sig}}_u$ or $(A^{\mathrm{sig}}_u)^\perp$, and leave $\tilde{h}$ unsigned.
\item For $j = 1,\dots,t$, sequentially query $O_j$ on $(y,n_y)$, $h$, the signed subspace-state registers, the $(\ell+1)$-bit earlier labels, and the authenticated qubits on $\mathcal{S}'_j$. Store each answer in a fresh label register. Query $O_{t+1}$ in the same way to write $0\Vert z$, with $z=(\xi,\zeta)$, or $\bot$ into a fresh answer register.
\item Controlled on $\tilde{h}$ and the last $2n_B$ bits $(\xi,\zeta)$ of $O_{t+1}$'s answer register, apply $X^{\xi_a\oplus\tilde{h}^Z_a}$ followed by $Z^{\zeta_a\oplus\tilde{h}^X_a}$ to the $a$-th qubit of $B_{\mathrm{ev}}$ for each $a\in\{1,\dots,n_B\}$. Return $B_{\mathrm{ev}}$ (as output register~$B$) and discard all remaining registers.
\end{enumerate}
The evaluator does not uncompute any register after Step~(3). Each run measures a uniformly random $y \in [Y]$, so two runs of the same obfuscated program draw different instances except with probability~$2^{-\lambda}$.

\paragraph{Transcript and Bell-outcome projectors.} Let $\mathcal{V}$ be the space of $\mathcal{K}$ and the auxiliary register. We write $\ket{\mathrm{aux}_0}$ for the fixed ($h$-independent) initial state of the auxiliary register, also regarded as the isometry $\mathcal{K} \to \mathcal{V}$ appending the auxiliary register in~$\ket{\mathrm{aux}_0}$. For each $h \in \{0,1\}^{2n_{\mathrm{in}}}$ and transcript $r = (r_1,\dots,r_{t+1})$, we define the \emph{transcript projector} $\Pi_{h,r}$ on $\mathcal{V}$ onto transcript $r$ of the $t+1$ adaptive measurements of $U_{\mathrm{prog}}$ under the initial Pauli correction for~$h$ (\cref{app:compiler-teleport}). This projector does not depend on~$\sigma$. Before the basis change~$F$, these projectors take the form $F^\dagger(\Pi_{h,r}\otimes I_{\mathrm{pub}})F$, where $I_{\mathrm{pub}}$ acts on the first qubits of the input and output Bell pairs. Using the final Bell-outcome map $g(h,r) \in \{0,1\}^{2n_B}$ defined above, we define for each $z \in \{0,1\}^{2n_B}$ the Bell-outcome projector
\[
  \Pi^{(z)}_h = \sum_{r:\, g(h,r) = z} \Pi_{h,r}.
\]
When all checks pass, each $O_j$ applies the $F$-conjugated $j$-th measurement projectors and $O_{t+1}$ returns only $z = g(h,r)$. We bound failed-check errors in \cref{app:recovery}.

\begin{lemma}[Logical action of the measurement oracles]\label{lem:exact-bell}
For every teleportation outcome $h\in\{0,1\}^{2n_{\mathrm{in}}}$, the transcript projectors $\Pi_{h,r}$ form a complete family of orthogonal projectors on $\mathcal{V}$. Moreover,
\begin{equation}
  \Pi^{(z)}_h\ket{\mathrm{aux}_0}=\ket{\mathrm{aux}_0}\,L_hQ_zL_h^\dagger,\qquad z\in\{0,1\}^{2n_B},
  \label{eq:exactproj}
\end{equation}
as an identity of operators on all of $\mathcal{K}$, where $Q_z$ is given by \cref{eq:Qy} for the compiled circuit $C$. In particular, $\bra{\mathrm{aux}_0}\Pi^{(z)}_h\ket{\mathrm{aux}_0} = L_h Q_z L_h^\dagger$ is a projector on $\mathcal{K}$, so $\Pi^{(z)}_h$ preserves $\mathcal{K}\otimes\ket{\mathrm{aux}_0}$ and acts there as $L_hQ_zL_h^\dagger$.
\end{lemma}

\proofidea Since the rotated Bell bases and the final computational basis are orthonormal, $\{\Pi_{h,r}\}_r$ is complete and orthogonal. By induction over teleported gates~\cite{BBCJPW93,GC99,HT25}, we show that $U_{\mathrm{prog}}$ applies $U_{\mathrm{Bell}} (C \otimes I_{R_{\mathrm{out}}}) U^{(h)}_{\mathrm{corr}}$ on all of $\mathcal{K}$ (including states with $A$ outside $\ket{0}$, as needed in \cref{sec:simulation,ex:depolarizing}) while keeping the final state of the auxiliary register independent of~$\mathcal{K}$. We then conjugate the final computational-basis projector by $U_{\mathrm{Bell}}$, $C\otimes I_{R_{\mathrm{out}}}$, and $L_h^\dagger = U^{(h)}_{\mathrm{corr}} P_h^\dagger$ to obtain \cref{eq:exactproj}. Finally, we conjugate by $F$ to transfer this identity to $\ket{+}^{\otimes m}$ (\cref{app:compiler}).

\subsection{Main theorem, efficiency, and correctness}\label{sec:correctness}

\begin{theorem}[Classical obfuscation of all quantum channels; Theorem~A]\label{thm:main}
Assume post-quantum one-way functions secure against non-uniform quantum polynomial-time algorithms with classical advice (or, directly, the PRF and strong-PRP primitives of \cref{lem:owf} against $\mathcal{X}$). \Cref{fig:program} and the evaluation algorithm above form a classical obfuscator in the classical oracle model for all polynomial-size quantum circuits (\cref{def:circuits}):
\begin{enumerate}[label=(\roman*)]
\item \emph{Efficiency and correctness.} $\mathsf{Obf}(1^\lambda,D)$ runs in classical time $\poly(\lambda,|D|)$ and outputs polynomial-size oracle circuits; $\mathsf{Eval}$ runs in quantum polynomial time with no quantum memory between evaluations; and for every $D$ and every obfuscated program $K$ in the support of $\mathsf{Obf}(1^\lambda,D)$,
\[
  \dnorm{\Psi_{D,K}-\Phi_D} \le O\bigl(t\sqrt{m}\,2^{-\lambda/2}\bigr) = \negl(\lambda),
\]
where $m,t=\poly(\lambda,|D|)$.
\item \emph{Simulation-based security.} The obfuscator satisfies simulation-based security relative to $\mathcal{I}_{\Phi,e}$ (\cref{def:sim-security,def:ideal-functionality}), with a simulator $\mathsf{Sim}$ that makes at most $2q$ ideal queries when answering $q$ adversary queries.
\item \emph{Indistinguishability obfuscation.} In particular, it is an indistinguishability obfuscator (\cref{def:io}): for circuits $D_0,D_1$ with common circuit parameters and $\delta = \dnorm{\Phi_{D_0}-\Phi_{D_1}}$, every $q$-query distinguisher in $\mathcal{X}$ has advantage at most $6q\sqrt{\delta}+\negl(\lambda)$.
\end{enumerate}
\end{theorem}

We prove part~(i) via \cref{lem:evalcorrect} below, and establish parts~(ii) and~(iii) in \cref{sec:simulation} (\cref{thm:sim-ideal,cor:sim-to-io}).

\begin{lemma}[Evaluation correctness]\label{lem:evalcorrect}
Let $D$ be a circuit and $K$ be any obfuscated program in the support of $\mathsf{Obf}(1^\lambda,D)$ (\cref{fig:program}), with $m$ authenticated qubits and $t+1$ adaptive measurements in each instance. Then the channel $\Psi_{D,K}$ implemented by one run of $\mathsf{Eval}$ (\cref{sec:program}) satisfies
\[
  \dnorm{\Psi_{D,K} - \Phi_D} \le O\bigl(t\sqrt{m}\,2^{-\lambda/2}\bigr).
\]
\end{lemma}

\proofidea We compare $\mathsf{Eval}$ with a modified evaluation in which the oracles accept the zero vector in basis~$X$ and in signatures. Under that modification no query is rejected, and by \cref{lem:exact-bell,eq:correction} one evaluation implements $\widetilde\Phi_C$ with $\ket{o_+}$ on register~$o$. Each zero vector has amplitude at most $2^{-\lambda/2}$ on encoded states. We sum the resulting single-query perturbations over all $O(t)$ queries and add the gate-synthesis error $2\epsilon_{\mathrm{syn}}$ from \cref{eq:encoded,eq:encoded-close} to obtain the bound (\cref{app:recovery}).

\begin{proof}[Proof of \cref{thm:main}\textup{(i)}]
For efficiency, we compile $\mathcal{R}(U_D)$ into $C$ (\cref{sec:chan-to-unitary}) and construct the oracle circuits of \cref{fig:program} in classical time $\poly(\lambda,|D|)$. In $U_{\mathrm{prog}}$, we route the target qubits of each of the $s_C$ gates of $C$ to the first three qubit positions using $O(n)$ controlled operations. Meanwhile, $U_{\mathrm{corr}}$ and $U_{\mathrm{Bell}}$ use $O(n)$ gates (\cref{app:compiler}). Since we teleport each gate through at most three Bell pairs with two adaptive measurements for each Bell pair, we have $m, t = O(s_C n) = \poly(\lambda,|D|)$. The oracle circuits therefore have polynomial size independent of any bound on the number of queries. Moreover, $\mathsf{Eval}$ runs in quantum polynomial time using only fresh ancillas on each evaluation.

For correctness, we combine \cref{lem:evalcorrect} with $m, t = \poly(\lambda,|D|)$ to obtain $\dnorm{\Psi_{D,K} - \Phi_D} \le O(t\sqrt{m}\,2^{-\lambda/2}) = \negl(\lambda)$ for every obfuscated program $K$ in the support of $\mathsf{Obf}(1^\lambda,D)$. Taking the expectation over $K$ establishes correctness and reusability (\cref{def:correctness}).
\end{proof}

\section{Security}\label{sec:simulation}

In this section, we prove that the obfuscator of \cref{fig:program} satisfies simulation-based security (\cref{thm:sim-ideal}) relative to the ideal functionality $\mathcal{I}_{\Phi_D,e}$ of \cref{sec:ideal-functionality}. From this, we deduce that it is an iO scheme (\cref{sec:proof-io}). Following the three-stage structure of \cref{fig:overview-stages}, every computational and statistical reduction terminates at a hybrid simulator $\mathsf{Sim}^{\mathrm{hyb}}_D$ that still receives~$D$. Thus we never simulate the Haar-random unitary inside $\mathcal{I}_{\Phi_D,e}$ within a reduction, and the final switch from $\mathsf{Sim}^{\mathrm{hyb}}_D$ to the circuit-independent simulator $\mathsf{Sim}$ incurs zero error for every fixed choice of that unitary. We establish invariance under the choice of purification in \cref{sec:compare}, prove single- and multi-instance security in \cref{sec:single-instance,sec:multi-instance}, and complete the simulation and iO proofs in \cref{sec:sim-ideal,sec:proof-io}.

\subsection{Invariance under the choice of purification}\label{sec:compare}

Once single- and multi-instance security isolate the compiled circuit in the final measurement oracle $O_{t+1}$, an adversary accesses an instance's private registers $\mathcal{K}=\mathcal{K}_0\otimes A$ only through the projectors $Q_z$ and the corrections $L_h$ and $L_h^\dagger$. Here the ancilla register $A$ starts in $\ket{0}_A$. In \cref{sec:sim-ideal}, we replace the circuit's exact real representation $\mathcal{R}(U_D)$ by queries to $\mathcal{I}_{\Phi_D,e}$. More generally, suppose two circuits $D_0$ and $D_1$ implement the same channel $\Phi_{D_0}=\Phi_{D_1}$. By \cref{eq:encoded,eq:compare-compression}, we have $\widetilde{\Phi}_{D_0}=\widetilde{\Phi}_{D_1}$, so their conjugated Bell projectors $Q_{0,z}$ and $Q_{1,z}$ share the same induced POVM elements on inputs with ancillas in $\ket{0}$:
\[
  \bra{0}_A Q_{0,z}\ket{0}_A
  = (\widetilde{\Phi}_{D_0}^\dagger\otimes\id_{R_{\mathrm{out}}})(\Pi_z)
  = \bra{0}_A Q_{1,z}\ket{0}_A.
\]

Equality of these induced POVM elements does not equate $Q_{0,z}$ and $Q_{1,z}$ on $\mathcal{K}$, nor does it keep $A$ in $\ket{0}_A$ across queries. Two purifications of the same channel can produce orthogonal projectors (\cref{ex:dephasing}), and a single query can move a state with ancillas in $\ket{0}$ outside the $A=\ket{0}$ subspace (\cref{ex:depolarizing}). In \cref{lem:compare}, we show that equal induced POVM elements determine a single $h$-independent unitary $\Gamma$ between the two post-measurement subspaces. This unitary maps every projector $Q_{0,z}$ to $Q_{1,z}$ by conjugation and likewise conjugates every ancilla-controlled operator $I+N\otimes\ket{0}\!\bra{0}_A$. By \cref{cor:compare-views}, we conclude that the adversary's reduced state is identical under both purifications across adaptive queries.

Parts~(i) and~(ii) of \cref{lem:compare} establish the unitary equivalence of projective measurements inducing the same POVM (compare Naimark's theorem in Section~2.3 of~\cite{Wat18}). In part~(iii), we show that $\Gamma$ also conjugates every operator of the form $I+N\otimes\ket{0}\!\bra{0}_{A_i}$ between the two post-measurement subspaces. In particular, $\Gamma$ conjugates $L_h$ and $L_h^\dagger$ for every message $h$ simultaneously.

\begin{lemma}[Unitary equivalence of measurements with equal induced POVM elements]\label{lem:compare}
Let $\mathcal{M}$, $A_0$, and $A_1$ be finite-dimensional Hilbert spaces. Set $\mathcal{N}_i=\mathcal{M}\otimes A_i$ ($i\in\{0,1\}$), with distinguished unit states $\ket{0}_{A_i}\in A_i$ (omitting $I_{\mathcal{M}}$ when applying $\ket{0}_{A_i}$ or $\bra{0}_{A_i}$ on $\mathcal{N}_i$). For $i\in\{0,1\}$, let $\{Q_{i,z}\}_z$ be a complete family of orthogonal projectors on $\mathcal{N}_i$ over a common finite outcome set satisfying
\begin{equation}
  \bra{0}_{A_0}Q_{0,z}\ket{0}_{A_0}=\bra{0}_{A_1}Q_{1,z}\ket{0}_{A_1}\qquad\text{for every }z.
  \label{eq:compare-hyp}
\end{equation}
Let $\mathcal{G}_i=\operatorname{span}\{Q_{i,z}(\ket{v}\otimes\ket{0}_{A_i}) : z,\,\ket{v}\in\mathcal{M}\}\subseteq\mathcal{N}_i$ be the \emph{post-measurement subspace}. Then there is a unitary $\Gamma:\mathcal{G}_0\to\mathcal{G}_1$ such that, for $i\in\{0,1\}$:
\begin{enumerate}[label=(\roman*)]
\item $\mathcal{M}\otimes\ket{0}_{A_i}\subseteq\mathcal{G}_i$ and $\Gamma(\ket{v}\otimes\ket{0}_{A_0})=\ket{v}\otimes\ket{0}_{A_1}$ for all $\ket{v}\in\mathcal{M}$.
\item Each $Q_{i,z}$ preserves $\mathcal{G}_i$, and $\Gamma Q_{0,z}\ket{w}=Q_{1,z}\Gamma\ket{w}$ for all $\ket{w}\in\mathcal{G}_0$.
\item For every operator $N$ on $\mathcal{M}$, the operator $I+N\otimes\ket{0}\!\bra{0}_{A_i}$ preserves $\mathcal{G}_i$ and satisfies $\Gamma(I+N\otimes\ket{0}\!\bra{0}_{A_0})\ket{w}=(I+N\otimes\ket{0}\!\bra{0}_{A_1})\Gamma\ket{w}$ for all $\ket{w}\in\mathcal{G}_0$.
\end{enumerate}
\end{lemma}

\begin{proof}
Every vector in $\mathcal{G}_i$ has the form $\sum_z Q_{i,z}(\ket{v_z}\otimes\ket{0}_{A_i})$ with $\ket{v_z}\in\mathcal{M}$. By orthogonality of $\{Q_{i,z}\}_z$ and \cref{eq:compare-hyp}, we find that the squared norm
\[
  \Bigl\lVert\sum_z Q_{i,z}(\ket{v_z}\otimes\ket{0}_{A_i})\Bigr\rVert^2
  = \sum_z \bra{v_z}\bigl(\bra{0}_{A_i}Q_{i,z}\ket{0}_{A_i}\bigr)\ket{v_z}
\]
is independent of~$i$. We therefore obtain a well-defined, isometric, and surjective linear map $\Gamma:\mathcal{G}_0\to\mathcal{G}_1$ (hence a unitary) by setting
\[
  \Gamma\Bigl(\sum_z Q_{0,z}(\ket{v_z}\otimes\ket{0}_{A_0})\Bigr)
  = \sum_z Q_{1,z}(\ket{v_z}\otimes\ket{0}_{A_1}).
\]
Since $\sum_z Q_{i,z}=I$, we have $\ket{v}\otimes\ket{0}_{A_i}=\sum_z Q_{i,z}(\ket{v}\otimes\ket{0}_{A_i})\in\mathcal{G}_i$ for all $\ket{v}\in\mathcal{M}$. Summing the definition of $\Gamma$ over $z$ gives $\Gamma(\ket{v}\otimes\ket{0}_{A_0})=\ket{v}\otimes\ket{0}_{A_1}$, which proves~(i). By orthogonality, we also have $Q_{i,z}Q_{i,z'}(\ket{v}\otimes\ket{0}_{A_i})=\delta_{zz'}Q_{i,z}(\ket{v}\otimes\ket{0}_{A_i})\in\mathcal{G}_i$. Thus $Q_{i,z}$ preserves $\mathcal{G}_i$ and $\Gamma Q_{0,z}=Q_{1,z}\Gamma$ on $\mathcal{G}_0$, which proves~(ii).

For~(iii), part~(i) and unitarity of $\Gamma$ imply that for all $\ket{v}\in\mathcal{M}$ and $\ket{w}\in\mathcal{G}_0$,
\[
  (\bra{v}\otimes\bra{0}_{A_1})\Gamma\ket{w}
  = \bigl(\Gamma(\ket{v}\otimes\ket{0}_{A_0})\bigr)^\dagger\Gamma\ket{w}
  = (\bra{v}\otimes\bra{0}_{A_0})\ket{w},
\]
so $\bra{0}_{A_1}\Gamma=\bra{0}_{A_0}$ on $\mathcal{G}_0$. For any $\ket{w}\in\mathcal{G}_i$, part~(i) gives $(I+N\otimes\ket{0}\!\bra{0}_{A_i})\ket{w}=\ket{w}+(N\bra{0}_{A_i}\ket{w})\otimes\ket{0}_{A_i}\in\mathcal{G}_i$. Finally, for all $\ket{w}\in\mathcal{G}_0$, we obtain
\[
  \Gamma(I+N\otimes\ket{0}\!\bra{0}_{A_0})\ket{w}
  = \Gamma\ket{w}+(N\bra{0}_{A_0}\ket{w})\otimes\ket{0}_{A_1}
  = (I+N\otimes\ket{0}\!\bra{0}_{A_1})\Gamma\ket{w}.\qedhere
\]
\end{proof}

\begin{corollary}[Adversary views under equal induced POVM elements]\label{cor:compare-views}
Assume the hypotheses of \cref{lem:compare}, with unitary $\Gamma:\mathcal{G}_0\to\mathcal{G}_1$. Let $\mathsf{Z}$ be an external register and fix $\ket{\xi}\in\mathsf{Z}\otimes\mathcal{M}$. For $i\in\{0,1\}$, define $\ket{\psi_{i,0}}=\ket{\xi}\otimes\ket{0}_{A_i}$ and $\ket{\psi_{i,s}}=\Lambda_{i,s}\ket{\psi_{i,s-1}}$ for $s=1,\dots,d$. Here each step operator $\Lambda_{i,s}$ is a finite sum of terms $T_{\mathsf{Z}}\otimes W_{i,1}\cdots W_{i,p}$ ($p\ge 0$), where $T_{\mathsf{Z}}$ acts on $\mathsf{Z}$ and each $W_{i,j}$ equals $Q_{i,z}$ or $I+N\otimes\ket{0}\!\bra{0}_{A_i}$ (with the same $T_{\mathsf{Z}}$, $z$, and $N$ for $i=0,1$). Then for every $s\in\{0,\dots,d\}$, we have
\[
  \ket{\psi_{0,s}}\in\mathsf{Z}\otimes\mathcal{G}_0
  \qquad\text{and}\qquad
  \ket{\psi_{1,s}}=(I_{\mathsf{Z}}\otimes\Gamma)\ket{\psi_{0,s}}.
\]
In particular, $\ket{\psi_{0,d}}$ and $\ket{\psi_{1,d}}$ have the same reduced state on~$\mathsf{Z}$.
\end{corollary}

\begin{proof}
For each term $T_{\mathsf{Z}}\otimes W_i$ with $W_i=W_{i,1}\cdots W_{i,p}$, we apply \cref{lem:compare}(ii)--(iii) from right to left. This shows that $W_0$ preserves $\mathcal{G}_0$ and $\Gamma W_0\ket{w}=W_1\Gamma\ket{w}$ on $\mathcal{G}_0$. Summing over the terms of $\Lambda_{i,s}$ gives
\[
  (I_{\mathsf{Z}}\otimes\Gamma)\Lambda_{0,s}\ket{\psi} = \Lambda_{1,s}(I_{\mathsf{Z}}\otimes\Gamma)\ket{\psi}
  \qquad\text{for all }\ket{\psi}\in\mathsf{Z}\otimes\mathcal{G}_0.
\]
We now induct on~$s$. The base case $s=0$ follows from \cref{lem:compare}(i), and the identity above completes the inductive step. Since $I_{\mathsf{Z}}\otimes\Gamma$ is isometric on $\mathsf{Z}\otimes\mathcal{G}_0$ and commutes with every $T_{\mathsf{Z}}\otimes I$, we have $\bra{\psi_{1,d}}(T_{\mathsf{Z}}\otimes I)\ket{\psi_{1,d}}=\bra{\psi_{0,d}}(T_{\mathsf{Z}}\otimes I)\ket{\psi_{0,d}}$. Thus the reduced states on $\mathsf{Z}$ coincide.
\end{proof}

Since $\Gamma$ is independent of the message~$h$, \cref{cor:compare-views} holds across adaptive queries that copy a Bell outcome, uncompute, and query again under a new message. In \cref{sec:sim-ideal}, we extend $\Gamma$ across all instances by taking its tensor product over the instance registers. The following examples and remark illustrate why we restrict to the post-measurement subspaces and use ancilla-controlled Pauli corrections.

\begin{example}[Completely dephasing channel]\label{ex:dephasing}
Two purified circuits for the same channel can have mutually orthogonal conjugated Bell projectors. On single qubits $X,A,B,E,R_{\mathrm{out}}$ with $\mathcal{H}=X\otimes A=B\otimes E$, we consider
\[
  U_0 = \mathrm{CNOT}_{X\to A},
  \qquad
  U_1 = \mathrm{CNOT}_{X\to A} Z_A = Z_B Z_E U_0,
  \qquad
  C_i = \mathcal{R}(U_i) = I_o \otimes U_i.
\]
Since $Z\ket{0}=\ket{0}$, both circuits dilate the completely dephasing channel via $\ket{b}\mapsto\ket{b,b}$. Conjugating a Bell projector $\Pi_z$ by $Z_B$ flips the phase bit $\zeta$ of $z=(\xi,\zeta)$ to $\tilde z=(\xi,\zeta\oplus 1)\neq z$, while $Z_E$ commutes with $\Pi_z$. Since $Z_A\ket{0}_A=\ket{0}_A$, we obtain
\[
  Q_{1,z} = Q_{0,\tilde z} \perp Q_{0,z},
  \qquad\text{yet}\qquad
  \bra{0}_A Q_{1,z} \ket{0}_A = \bra{0}_A Z_A Q_{0,z} Z_A \ket{0}_A = \bra{0}_A Q_{0,z} \ket{0}_A.
\]
\end{example}

\begin{example}[Completely depolarizing channel]\label{ex:depolarizing}
Even a single projector $Q_z$ can map a state with ancillas in $\ket{0}$ outside the $A=\ket{0}$ subspace. Let $D$ be a single-qubit circuit implementing $\Phi_D(\rho)=\Tr(\rho)\,I_B/2$, and set $C=\mathcal{R}(U_D)$. By \cref{eq:encoded}, $\widetilde\Phi_D$ is also completely depolarizing, with adjoint $\widetilde\Phi_D^\dagger(Y)=\frac{1}{2}\Tr(Y)\,I_{oX}$. Substituting $\Tr_B\Pi_z=I_{R_{\mathrm{out}}}/2$ into \cref{eq:compare-compression}, we find
\[
  \bra{0}_A Q_z \ket{0}_A
  = (\widetilde\Phi_D^\dagger\otimes\id_{R_{\mathrm{out}}})(\Pi_z)
  = \frac{I_{oX}}{2}\otimes\Tr_B\Pi_z
  = \frac{I}{4}.
\]
Since $Q_z^2=Q_z$, every unit vector $\ket{\phi}\in\mathcal{K}_0$ satisfies
\[
  \bigl\lVert(I-\ket{0}\!\bra{0}_A)Q_z(\ket{\phi}\otimes\ket{0}_A)\bigr\rVert^2
  = \bra{\phi}\Bigl(\bra{0}_A Q_z \ket{0}_A - (\bra{0}_A Q_z \ket{0}_A)^2\Bigr)\ket{\phi}
  = \frac{3}{16}.
\]
Thus $Q_z$ maps every unit vector with $A$ in $\ket{0}$ to a vector whose component orthogonal to $A=\ket{0}$ has norm $\sqrt{3}/4$.
\end{example}

\begin{remark}[Necessity of the ancilla-controlled Pauli correction]\label{rem:compare-restriction}
\Cref{cor:compare-views} fails if we replace $L_h$ by the unconditioned Pauli correction $P_h\otimes I_A$. On single qubits as in \cref{ex:dephasing}, we take
\[
  U_0 = \Swap_{XA},
  \qquad
  U_1 = \Swap_{XA}\mathrm{CNOT}_{A\to X},
  \qquad
  C_i = I_o \otimes U_i.
\]
Both circuits extend the reset channel $\rho\mapsto\Tr(\rho)\ket{0}\!\bra{0}$ via $\ket{\psi}\ket{0}_A\mapsto\ket{0}_B\ket{\psi}_E$. By \cref{eq:compare-compression}, they induce the same POVM elements.

Suppose an adversary starts from any unit vector $\ket{\psi}$ with ancillas in $\ket{0}_A$. The adversary makes two unconditioned queries into separate answer registers, first with $P_h=I$ and then with $P_h=Z_X$. This produces the state
\[
  \sum_{z,z'}\ket{z}\ket{z'}\otimes Z_X Q_{i,z'} Z_X Q_{i,z}\ket{\psi}.
\]
Since $U_0 Z_X = Z_E U_0$ and $U_1 Z_X = Z_B Z_E U_1$, the conjugation identity of \cref{ex:dephasing} gives
\[
  Z_X Q_{0,z} Z_X = Q_{0,z},
  \qquad\text{whereas}\qquad
  Z_X Q_{1,z} Z_X = Q_{1,\tilde z} \quad (\tilde z\neq z).
\]
By orthogonality of $\{Q_{i,z}\}_z$, the product $Z_X Q_{i,z'} Z_X Q_{i,z}$ vanishes unless $z'=z$ under $U_0$ and unless $z'=\tilde z\neq z$ under $U_1$. Measuring both answer registers therefore distinguishes $U_0$ from $U_1$ with probability~$1$, whereas $L_h$ makes the two views identical by \cref{cor:compare-views}.
\end{remark}

\subsection{Single-instance security}\label{sec:single-instance}

We now prove single-instance security (\cref{lem:single-instance}) for a fixed circuit $D$ with compiled circuit $C$ (\cref{sec:chan-to-unitary}). Let $k=((k_1,\dots,k_m),(A^{\mathrm{sig}}_1,\dots,A^{\mathrm{sig}}_{2n_{\mathrm{in}}}))$ denote a tuple of $m$ authentication keys and $2n_{\mathrm{in}}$ signature subspaces of dimension~$\lambda$. Here $A_k$ denotes the set $A_y$ of \cref{sec:program} formed from $k$, and $\mathsf{Mem}_{A_k}$ denotes its membership oracle. We define the real and simulated instance states
\[
  \ket{A_k}=\bigotimes_{i=1}^m\mathrm{Enc}_{k_i}\ket{+}\otimes\bigotimes_{u=1}^{2n_{\mathrm{in}}}\ket{A^{\mathrm{sig}}_u},
  \qquad
  \ket{A'_k}=\bigotimes_{i=1}^m\mathrm{Enc}_{k_i}\ket{0}\otimes\bigotimes_{u=1}^{2n_{\mathrm{in}}}\ket{A^{\mathrm{sig}}_u}.
\]

Throughout \cref{sec:single-instance,sec:multi-instance}, $q$ counts controlled queries to component oracles. Each instance has $N_{\mathrm{or}}=2(n_{\mathrm{in}}+n_B)+t+2$ component oracles (without an index or instance nonce), plus $\varphi$ and $\varphi^{-1}$ in the full program. By \cref{eq:interface-factor} (\cref{app:simtransfer}), any superposition query over these oracles expands into a product of controlled calls that invokes $O_{t+1}$ at most once. We pass from the real single-instance experiment to the simulated single-instance experiment through five hybrids:
\[
\begin{aligned}
  \text{(0) Real}
  &\xrightarrow[\epsilon_{\mathrm{lab}}+2^{-3\lambda}]{\text{uniform}}
  \text{(1) Uniform}
  \xrightarrow[m\,\epsilon_{\mathrm{auth}}(4q)]{\text{\cref{lem:funcauth}}}
  \text{(2) Logical measurement} \\
  &\xrightarrow[\epsilon_{\mathrm{sig}}(q)]{\text{\cref{lem:measoracles}}}
  \text{(3) Simulated}
  \xrightarrow[\epsilon_{\mathrm{lab}}+2^{-3\lambda}]{\text{restore PRF}}
  \text{(4) Simulated single-instance.}
\end{aligned}
\]
We define Experiments~\ref{exp:one-real} and~\ref{exp:one-sim} together with the intermediate hybrids as follows:
\begin{enumerate}[label=(\arabic*),start=0,leftmargin=2.0em]
\item\label{exp:one-real} \emph{Real single-instance experiment.} We sample a uniform seed and derive $k$ by fixed-trial rejection sampling together with the key for $F_{\mathrm{lab}}$ (\cref{sec:program,fig:program}). The distinguisher receives $\ket{A_k}$ and queries $\mathsf{Mem}_{A_k}$ together with the instance's teleportation and measurement oracles $O_1,\dots,O_{t+1}$ for~$C$ (without an index or instance nonce).
\item \emph{Uniform randomness.} We modify Experiment~\ref{exp:one-real} by replacing $F_{\mathrm{lab}}$ with independent uniform $\ell$-bit draws (flipping the first bit of the second label when the two draws coincide, as in \cref{fig:program}). We also draw $k_1,\dots,k_m$ and $A^{\mathrm{sig}}_1,\dots,A^{\mathrm{sig}}_{2n_{\mathrm{in}}}$ uniformly (\cref{sec:program}). By a $(4tq)$-query PRF reduction and \cref{app:compiler}, the distinguishing advantage from Experiment~\ref{exp:one-real} is at most $\epsilon_{\mathrm{lab}}+2^{-3\lambda}$.
\item \emph{Logical-measurement experiment.} We modify Hybrid~(1) by giving the distinguisher $\ket{A'_k}$, while a challenger holds $m$ logical qubits across the first qubits of the input and output Bell pairs, $\mathcal{K}$, and the auxiliary register. After the Clifford basis change $F$ (\cref{sec:program,app:measoracles-setting}), these qubits start in $\ket{\Phi^+}^{\otimes(n_{\mathrm{in}}+n_B)}\otimes\ket{0}_A\otimes\ket{\mathrm{aux}_0}$ and are traced out at the end. Here $\mathsf{Mem}_{A_k}$ leaves the challenger's registers unchanged, the teleportation oracles act only on the first qubits of the input and output Bell pairs, and $O_1,\dots,O_{t+1}$ run the checks and logical adaptive measurements of $C$ on~$\mathcal{V}$. By \cref{lem:funcauth,lem:decoding-f}, the trace distance from Hybrid~(1) is at most $m\,\epsilon_{\mathrm{auth}}(4q)$.
\item \emph{Simulated experiment.} We modify Hybrid~(2) in $O_1,\dots,O_{t+1}$ alone. Each intermediate oracle $O_j$ ($j\le t$) verifies $\mathrm{Ver}(h,\sigma)=1$, checks that the queried strings are valid in basis $\theta'_j$, and checks all queried earlier labels against the prefixed outcome-$0$ labels at $(h,\sigma)$. It returns $\bot$ on failure and the prefixed outcome-$0$ label of measurement~$j$ otherwise, while leaving the challenger's registers unchanged. The final oracle $O_{t+1}$ runs the same checks and returns $\bot$ on failure. When all checks pass, $O_{t+1}$ leaves the auxiliary register unchanged and applies $\sum_{z\in\{0,1\}^{2n_B}}X^z\otimes L_hQ_zL_h^\dagger$ (with $X^z=\bigotimes_a X^{z_a}$) to its $2n_B$ Bell-outcome qubits and~$\mathcal{K}$. By \cref{lem:measoracles}, the trace distance from Hybrid~(2) is at most $\epsilon_{\mathrm{sig}}(q)$.
\item\label{exp:one-sim} \emph{Simulated single-instance experiment.} We modify Hybrid~(3) by tracing out the auxiliary register (which stays in $\ket{\mathrm{aux}_0}$), restoring fixed-trial rejection sampling for $k$ from a uniform seed, and restoring $F_{\mathrm{lab}}$ for the prefixed outcome-$0$ labels. Thus the distinguisher receives $\ket{A'_k}$, while the challenger holds the first qubits of the input and output Bell pairs and $\mathcal{K}$ initialized to $\ket{\Phi^+}^{\otimes(n_{\mathrm{in}}+n_B)}\otimes\ket{0}_A$. By \cref{app:compiler} and a $(4tq)$-query PRF reduction implementing $O_{t+1}$ via \cref{eq:last-oracle}, the distinguishing advantage from Hybrid~(3) is at most $\epsilon_{\mathrm{lab}}+2^{-3\lambda}$.
\end{enumerate}

\paragraph{Functional authentication without a Pauli-$Z$ one-time pad.} Following Definition~4.1 of Huang and Tang~\cite{HT25}, we fix independent keys $k_1,\dots,k_m$ and a function family $\mathcal{F}$ independent of the keys. A query to the \emph{decoding oracle for $\mathcal{F}$} specifies (possibly in superposition) $f\in\mathcal{F}$, a qubit subset, and a basis $\theta_i\in\{Z,X\}$ and string for each qubit $i$ in that subset. The oracle decodes the strings coherently (\cref{sec:program}). If every string is valid, it XORs $f$ of the decoded bits into the answer register, and otherwise it XORs $\bot$, before uncomputing its workspace.

Let $\rho_{\mathsf{Q}_1\dots\mathsf{Q}_mR}$ be any state on $m$ logical qubits $\mathsf{Q}_1,\dots,\mathsf{Q}_m$ and a reference register $R$, independent of the keys. We compare two experiments:
\begin{itemize}[leftmargin=1.6em]
\item \emph{Real experiment.} The adversary receives $\bigl(\bigotimes_{i=1}^m\mathrm{Enc}_{k_i}\otimes I_R\bigr)\rho_{\mathsf{Q}_1\dots\mathsf{Q}_mR}\bigl(\bigotimes_{i=1}^m\mathrm{Enc}_{k_i}^\dagger\otimes I_R\bigr)$ and queries the decoding oracle for $\mathcal{F}$.
\item \emph{Ideal experiment.} The adversary receives $\bigotimes_{i=1}^m\mathrm{Enc}_{k_i}\ket{0}\!\bra{0}\mathrm{Enc}_{k_i}^\dagger$ together with $R$, while a challenger holds the logical qubits $\mathsf{Q}_1,\dots,\mathsf{Q}_m$ of $\rho_{\mathsf{Q}_1\dots\mathsf{Q}_mR}$. On each query, the challenger checks whether the strings are valid and evaluates $f$ coherently on $\mathsf{Q}_1,\dots,\mathsf{Q}_m$ in the requested bases, tracing out $\mathsf{Q}_1,\dots,\mathsf{Q}_m$ at the end.
\end{itemize}

\begin{lemma}[Functional authentication for independent keys]\label{lem:funcauth}
Let $k_1,\dots,k_m$ be independent keys drawn from the uniform key distribution (\cref{sec:program}), let $\mathcal{F}$ be fixed independent of the keys, and let $\rho_{\mathsf{Q}_1\dots\mathsf{Q}_mR}$ be independent of $(k_1,\dots,k_m)$. For any (possibly unbounded) adversary making $q$ queries to the decoding oracle for $\mathcal{F}$, the trace distance between the final states of the adversary and $R$ averaged over the keys in the real and ideal experiments is at most
\[
  m\,\epsilon_{\mathrm{auth}}(2q),
  \qquad\text{where } \epsilon_{\mathrm{auth}}(q)=36(q+1)^2\,2^{-\lambda/4}.
\]
\end{lemma}

\proofidea A hybrid over the $m$ independent keys reduces the bound to a single qubit (\cref{app:auth-proof}). Without a Pauli-$Z$ one-time pad, $0\in S^\perp$ would distinguish $\ket{+}$ from $\ket{-}$ in basis~$X$, and $\ket{+}\!\bra{-}$ coherence is not canceled by a secret phase. In \cref{app:auth}, we resolve the first obstacle by rejecting $0\in S^\perp$ in basis~$X$. We resolve the second by conditioning on auxiliary random nested subspaces $S_-\subset S\subset P\subset P_+$ ($\dim S_-=\lambda/2$, $\dim P_+=3\lambda/2+1$, adapting~\cite{BBV24}), under which shifting $x_0\mapsto x_0+\Delta$ preserves the superspace verification oracle while applying logical~$X$ to cancel $\ket{+}\!\bra{-}$. Combining the resulting privacy and soundness bounds via post-selected teleportation (replacing the Pauli-update tracking of~\cite{HT25}) gives $\epsilon_{\mathrm{auth}}(q)$.

\paragraph{Isolating the circuit in $O_{t+1}$.} For $q_{\mathrm{mem}}\ge 0$, let $p_{\mathrm{forge}}(q_{\mathrm{mem}})$ denote the maximum probability that a computationally unbounded algorithm outputs valid signatures on two distinct messages $h\neq h'$, given one copy of $\bigotimes_{u=1}^{2n_{\mathrm{in}}}\ket{A^{\mathrm{sig}}_u}$ and at most $q_{\mathrm{mem}}$ total queries to the $4n_{\mathrm{in}}$ membership oracles for $A^{\mathrm{sig}}_u$ and $(A^{\mathrm{sig}}_u)^\perp$. Each component-oracle query makes at most two calls to each of those $4n_{\mathrm{in}}$ membership oracles, or at most $8n_{\mathrm{in}}$ calls in total.

\begin{lemma}[Simulation of the measurement oracles]\label{lem:measoracles}
Fix a compiled circuit $C$, and sample uniform keys $k_1,\dots,k_m$, subspaces $A^{\mathrm{sig}}_1,\dots,A^{\mathrm{sig}}_{2n_{\mathrm{in}}}$, and $\ell$-bit labels as in Hybrid~(1). For any (possibly unbounded) adversary making $q$ queries to the component oracles, the trace distance between the averaged final states of the adversary and any key-independent reference register $R$ in the logical-measurement experiment (Hybrid~(2)) and the simulated experiment (Hybrid~(3)) is at most
\[
  \epsilon_{\mathrm{sig}}(q) = 2q\sqrt{p_{\mathrm{forge}}(8n_{\mathrm{in}}q) + 2^{1-\ell}}.
\]
\end{lemma}

By Theorem~16 of Ben-David and Sattath~\cite{BDS16}, $p_{\mathrm{forge}}(8n_{\mathrm{in}}q)$ is negligible for polynomial $q$ (losing a factor of $2n_{\mathrm{in}}$ to guess a coordinate where $h$ and $h'$ differ). Thus $\epsilon_{\mathrm{sig}}(q)$ is negligible for $\ell=\lambda$.

\proofidea Adapting Section~7.2 of~\cite{HT25}, we purify each label pair in an oracle register~\cite{Zha19}. We relate Hybrids~(2) and~(3) by a self-inverse unitary that swaps outcome-$0$ and outcome-$1$ labels on single-message subspaces according to the logical transcript. By \cref{lem:exact-bell}, this correspondence fails on a query only in two events: when valid signatures on two distinct messages are recorded (bounded by $p_{\mathrm{forge}}(8n_{\mathrm{in}}q)$), or when the adversary guesses the unseen opposite label at the first mismatched position (probability at most $2^{1-\ell}$, independent of~$t$). We sum these single-query deviations over $q$ queries via the hybrid argument of~\cite{BBBV97} to obtain $\epsilon_{\mathrm{sig}}(q)$ (\cref{app:transcript}).

By \cref{lem:circuit-indep}, only $O_{t+1}$'s coherent measurement depends on $C$ in Hybrid~(3). Moreover, by \cref{eq:Qy} we factor that measurement as
\begin{equation}
  \sum_{z}X^z\otimes L_hQ_zL_h^\dagger
  = \bigl(I\otimes L_h C^\dagger\bigr)\Bigl(\sum_{z}X^z\otimes \Pi_z\Bigr)\bigl(I\otimes C L_h^\dagger\bigr),
  \label{eq:last-oracle}
\end{equation}
where $C$ and $C^\dagger$ act on $o\otimes\mathcal{H}$ and $\Pi_z$ acts on $B\otimes R_{\mathrm{out}}$. Thus simulated $O_{t+1}$ runs in quantum polynomial time given $C$ and $h$, which we use in \cref{lem:single-instance} and \cref{sec:multi-instance}.

\begin{lemma}[Single-instance indistinguishability]\label{lem:single-instance}
Let $D$ be a circuit. Every distinguisher in $\mathcal{X}$ making $q=\poly(\lambda)$ queries to the component oracles distinguishes Experiment~\ref{exp:one-real} from Experiment~\ref{exp:one-sim} for $D$ with advantage at most
\[
  \epsilon_{\mathrm{single}}=m\,\epsilon_{\mathrm{auth}}(4q)+\epsilon_{\mathrm{sig}}(q)+2\cdot2^{-3\lambda}+2\,\epsilon_{\mathrm{lab}},
\]
where $\epsilon_{\mathrm{lab}}$ is the larger advantage against the label PRF $F_{\mathrm{lab}}$ of the two $(4tq)$-query reductions in $\mathcal{X}$ constructed in the proof below. Under the PRF assumption of \cref{thm:main}, $\epsilon_{\mathrm{single}}$ is negligible.
\end{lemma}

\begin{proof}
We fix a $q$-query distinguisher in $\mathcal{X}$ and move along Hybrids~\ref{exp:one-real} through~\ref{exp:one-sim}:
\begin{itemize}[leftmargin=1.8em]
\item \emph{Experiment~\ref{exp:one-real} $\to$ Hybrid~(1).} Checking up to $t$ earlier label pairs evaluates and uncomputes $F_{\mathrm{lab}}$ at most $4t$ times on each query, or at most $4tq$ times in total. We therefore construct a $(4tq)$-query PRF reduction in $\mathcal{X}$ (receiving $D$ in its auxiliary input) to replace $F_{\mathrm{lab}}$ by a uniform random function at cost at most $\epsilon_{\mathrm{lab}}$. Switching $k_1,\dots,k_m$ and $A^{\mathrm{sig}}_u$ from fixed-trial rejection sampling to uniform adds statistical distance at most $2^{-3\lambda}$ (\cref{app:compiler}).
\item \emph{Hybrid~(1) $\to$ Hybrid~(2).} By \cref{lem:decoding-f} (\cref{app:auth}), each component oracle factors into two decoding-oracle queries. We apply \cref{lem:funcauth} with $\ket{+}^{\otimes m}$ on $\mathsf{Q}_1,\dots,\mathsf{Q}_m$ (placing $\bigotimes_{u=1}^{2n_{\mathrm{in}}}\ket{A^{\mathrm{sig}}_u}$, workspace, and auxiliary input in $R$) and apply the Clifford basis change $F$ to the challenger's logical qubits (\cref{app:measoracles-setting}). This replaces the authenticated state by encodings of $\ket{0}$ at cost $m\,\epsilon_{\mathrm{auth}}(4q)$.
\item \emph{Hybrid~(2) $\to$ Hybrid~(3).} By \cref{lem:measoracles}, we replace $O_1,\dots,O_{t+1}$ by the simulated measurement oracles at trace-distance cost at most $\epsilon_{\mathrm{sig}}(q)$.
\item \emph{Hybrid~(3) $\to$ Experiment~\ref{exp:one-sim}.} Tracing out the auxiliary register (which stays in $\ket{\mathrm{aux}_0}$) preserves the distinguisher's view, and restoring fixed-trial rejection sampling for $k$ costs at most $2^{-3\lambda}$ (\cref{app:compiler}). Finally, we build a second reduction in $\mathcal{X}$ that restores $F_{\mathrm{lab}}$ using only outcome-$0$ labels (at most $2tq\le 4tq$ PRF calls) and implements $O_{t+1}$ in quantum polynomial time via \cref{eq:last-oracle}, adding at most $\epsilon_{\mathrm{lab}}$.
\end{itemize}
Summing these step bounds gives~$\epsilon_{\mathrm{single}}$.
\end{proof}

\subsection{From single-instance to multi-instance security}\label{sec:multi-instance}

We now lift \cref{lem:single-instance} from one instance to all $Y=2^\lambda$ instances of the obfuscated program. A direct hybrid over individual instances would lose a factor of $2^\lambda$. Following the small-range lifting framework of~\cite{SZ25,HV25,BGMS25}, we instead replace the instance-generation function by a small-range distribution~\cite{Zha12,Zha12b} over $M=\poly(\lambda)$ samples via a hash $g:[Y]\to[M]$, and we attach an instance nonce $n_y$ to each index~$y$. When we approximate state reflections from $T$ copies of an instance superposition, the instance nonces prevent valid queries on preimages $g^{-1}(u)$ containing none of the $T$ copies.

Unlike stateless multi-instance reductions, our single-instance simulator (Experiment~\ref{exp:one-sim}) holds an entangled quantum state for each instance across queries, yet a polynomial-time simulator cannot allocate $2^\lambda$ quantum registers. Our \emph{hybrid simulator} $\mathsf{Sim}^{\mathrm{hyb}}_D$, which still receives $D$ and~$C$, resolves this with three mechanisms. First, we store active instances in a compressed database in the Bell basis, where unqueried instances are all-zero and require no storage. Second, we simulate $\varphi$ and $\varphi^{-1}$ via a compressed permutation oracle~\cite{Car25,CM26} driven by state reflections, keeping the permutation workspace separate from the compressed database. Third, we index the compressed database by $3\lambda$-bit identifiers $r_y$, which remain collision-free across the $M$ samples and let the proof unpack the compressed database into uncompressed instance registers.

Using a quantum-query-secure PRF, $\mathsf{Sim}^{\mathrm{hyb}}_D$ maps each $y\in[Y]$ to $\mathsf{gen}(y)=(\mathrm{seed}_y,n_y,r_y)$. Here $n_y$ is the instance nonce, $r_y\in\{0,1\}^{\ell_{\mathrm{id}}}$ has length $\ell_{\mathrm{id}}=3\lambda$, and $k_y$ is derived from $\mathrm{seed}_y$ (with $A_{k_y}=A_y$ from \cref{sec:program}). With $\ket{A_k},\ket{A'_k}$ from \cref{sec:single-instance} and a blank symbol $\#$, we set
\[
  \ket{\omega_{\mathcal{T}}}=\frac{1}{\sqrt{2}}\ket{\#}-\frac{1}{\sqrt{2Y}}\sum_{y\in[Y]}\ket{y}\ket{n_y}\ket{A_{k_y}},
  \qquad
  \ket{\omega'}=\frac{1}{\sqrt{2}}\ket{\#}-\frac{1}{\sqrt{2Y}}\sum_{y\in[Y]}\ket{y}\ket{n_y}\ket{A'_{k_y}}.
\]
The reflection $I-2\ket{\omega_{\mathcal{T}}}\!\bra{\omega_{\mathcal{T}}}$ exchanges $\ket{\#}$ with the uniform superposition over $\mathcal{T}$, whereas $\ket{\omega'}$ replaces each authenticated state by encodings of $\ket{0}$. To access entry $r$ in the compressed database reversibly, we use a self-inverse lookup unitary $\mathsf{Load}_r$ ($\mathsf{Load}_r^2=I$). It swaps the stored state for identifier $r$ with a fresh work register, inserting or deleting the database entry whenever that state is nonzero.

\begin{protocolbox}[float=tbp]{Hybrid simulator $\mathsf{Sim}^{\mathrm{hyb}}_D$}
\begin{itemize}[leftmargin=1.4em]
\item \textbf{Simulator state.} Output the public string and keep two registers: a compressed-permutation workspace for $\varphi,\varphi^{-1}$, and a compressed database of sorted pairs $(r,x)$ ($r\in\{0,1\}^{\ell_{\mathrm{id}}}$, $x\neq 0$) storing only active instance registers. Each instance register holds the first qubits of the input and output Bell pairs together with $\mathcal{K}$ in the Bell basis, so the initial state $\ket{\Phi^+}^{\otimes(n_{\mathrm{in}}+n_B)}\otimes\ket{0}_A$ is all-zero and unqueried instances need no storage.
\item \textbf{Bijection $\varphi,\varphi^{-1}$.} Run the reversible compressed permutation oracle of \cref{app:simtransfer} (adapting~\cite{Car25,CM26}), using controlled reflections about $\ket{\omega'}$ computed from $\mathsf{gen}$ in place of reflections about $\ket{\omega_{\mathcal{T}}}$. This leaves the compressed database unchanged.
\item \textbf{Membership $\mathsf{Mem}_{\mathcal{T}}$.} On $(y,n',v)$, compute $\mathsf{gen}(y)$, test $n'=n_y$ and $v\in A_{k_y}$, and uncompute $\mathsf{gen}(y)$, while leaving the compressed database unchanged.
\item \textbf{Teleportation and measurement oracles.} On $(y,n')$, compute $\mathsf{gen}(y)$, reject (returning $\bot$) if $n'\neq n_y$, execute the matching case below if $n'=n_y$, and uncompute $\mathsf{gen}(y)$:
  \begin{itemize}[leftmargin=1.3em]
  \item \emph{Intermediate measurement oracles $O_1,\dots,O_t$.} Run the simulated checks (\cref{sec:single-instance}) and return the prefixed outcome-$0$ label (or $\bot$ on failure) on the query registers alone.
  \item \emph{Teleportation oracles.} Apply $\mathsf{Load}_{r_y}$, undo the Bell-basis change, check the queried strings, apply the logical measurements on the first qubits of the input and output Bell pairs (\cref{sec:single-instance}), reapply the Bell-basis change, and reapply $\mathsf{Load}_{r_y}$.
  \item \emph{Final measurement oracle $O_{t+1}$.} Run the simulated checks (\cref{sec:single-instance}). When they pass, use $\mathsf{Load}_{r_y}$ and the Bell-basis change to apply $\sum_z X^z\otimes L_hQ_zL_h^\dagger$ on the Bell-outcome qubits and $r_y$'s copy of $\mathcal{K}$ via one call each to $C$ and $C^\dagger$ (\cref{eq:last-oracle}). Otherwise, return~$\bot$.
  \end{itemize}
\end{itemize}
\end{protocolbox}

We give the full reversible specification of $\mathsf{Sim}^{\mathrm{hyb}}_D$ in \cref{app:simtransfer}.

\paragraph{Multi-instance experiments.} Fix a circuit $D$. Alongside the single-instance Experiments~\ref{exp:one-real} and~\ref{exp:one-sim} of \cref{sec:single-instance}, we define two multi-instance experiments. In both, distinguishers query the component oracles, with superposition queries expanded via \cref{eq:interface-factor}:
\begin{enumerate}[label=(\alph*),leftmargin=1.8em]
\item\label{exp:multi-real} \emph{Real multi-instance experiment.} We take the obfuscated program of \cref{fig:program} for $D$, replace the instance-generation PRF and $\pi$ by a uniform random function and uniform permutation, and adjoin independent uniform identifiers $r_y\in\{0,1\}^{\ell_{\mathrm{id}}}$ (unused by the real oracles) to form $\mathsf{gen}(y)=(\mathrm{seed}_y,n_y,r_y)$, keeping $F_{\mathrm{lab}}$ keyed by $\mathrm{seed}_y$.
\item\label{exp:multi-sim} \emph{Simulated multi-instance experiment.} The distinguisher receives the public string for $D$, and $\mathsf{Sim}^{\mathrm{hyb}}_D$ answers queries under an independent uniform function $\mathsf{gen}(y)=(\mathrm{seed}_y,n_y,r_y)$.
\end{enumerate}

\begin{lemma}[From single-instance to multi-instance security]\label{lem:simtransfer}
Let $D$ be a circuit, and consider auxiliary inputs independent of the seeds, instance nonces, identifiers $r_y$, and permutation. Suppose every polynomial-query distinguisher in $\mathcal{X}$ has negligible distinguishing advantage between Experiments~\ref{exp:one-real} and~\ref{exp:one-sim} for every such auxiliary input. Then every such distinguisher also has negligible distinguishing advantage between Experiments~\ref{exp:multi-real} and~\ref{exp:multi-sim}.
\end{lemma}

\proofidea As outlined in \cref{sec:overview} and proved in \cref{app:simtransfer}, we replace $\varphi$ and $\varphi^{-1}$ by the compressed permutation oracle~\cite{Car25,CM26}. We approximate reflections about $\ket{\omega_{\mathcal{T}}}$ and $\ket{\omega'}$ from $T=O(q^2/\epsilon)$ copies via density-matrix exponentiation~\cite{LMR14,KLLOY17}, and we replace $\mathsf{gen}$ by a small-range distribution~\cite{Zha12,Zha12b} over $M=\poly(q,1/\epsilon)$ samples with uncompressed instance registers (\cref{lem:sim-list}). We then switch the $M$ samples one at a time. At each step, we bound the zero-copy and cross terms by the probability of guessing an instance nonce, the multi-copy terms by pairwise independence, and the one-copy term by indistinguishability of Experiments~\ref{exp:one-real} and~\ref{exp:one-sim}.

\subsection{The simulator and proof of simulation-based security}\label{sec:sim-ideal}

We now complete Stage~3 by removing all remaining dependence on $D$ and~$C$. Starting from $\mathsf{Sim}^{\mathrm{hyb}}_D$, we construct the final simulator $\mathsf{Sim}$ by replacing $\mathcal{R}(U_D)$ inside $O_{t+1}$ with two calls to $\mathcal{I}_{\Phi_D,e}$ on an augmented flag-qubit register. By \cref{lem:compare}, this final switch incurs zero error for every fixed unitary $L_\star$ (\cref{lem:sim-model}) and establishes \cref{thm:sim-ideal}.

\paragraph{The simulator $\mathsf{Sim}$.} Let $U_{\mathcal{I}}=\mathcal{R}\bigl(G((I_B\otimes L_\star)V)\bigr)$ denote the self-inverse query unitary applied by the ideal functionality $\mathcal{I}_{\Phi_D,e}$ (\cref{def:ideal-functionality}). Given $1^\lambda$, the circuit parameters of $D$, and oracle access to $\mathcal{I}_{\Phi_D,e}$ (without $D$, $C$, or~$V$), $\mathsf{Sim}$ modifies $\mathsf{Sim}^{\mathrm{hyb}}_D$ (\cref{sec:multi-instance}) in two ways.

First, $\mathsf{Sim}$ adjoins the flag qubit $\mathrm{fl}$ to each instance's private registers $\mathcal{K}$ to form $\widetilde{\mathcal{K}}=o\otimes\mathrm{fl}\otimes\mathcal{H}\otimes R_{\mathrm{out}}$, writing $\ket{0}_{\mathrm{fl},A}=\ket{0}_{\mathrm{fl}}\ket{0}_A$. Let $z=0$ denote the all-zero Bell outcome, with omitted registers carrying the identity. On $\widetilde{\mathcal{K}}$, we define the projectors and ancilla-controlled Pauli correction
\begin{align*}
  \Pi^{\mathrm{fl}}_z &= \ket{1}\!\bra{1}_{\mathrm{fl}}\otimes\Pi^{BR_{\mathrm{out}}}_z + \delta_{z,0}\,\ket{0}\!\bra{0}_{\mathrm{fl}}\otimes I,
  \qquad
  \widetilde{Q}_z = U_{\mathcal{I}}\,\Pi^{\mathrm{fl}}_z\,U_{\mathcal{I}},
  \\
  \widetilde{L}_h &= P_h\otimes\ket{0}\!\bra{0}_{\mathrm{fl},A} + I\otimes(I-\ket{0}\!\bra{0}_{\mathrm{fl},A}).
\end{align*}
The $\delta_{z,0}\,\ket{0}\!\bra{0}_{\mathrm{fl}}\otimes I$ term completes the family of orthogonal projectors and never contributes on states with $\mathrm{fl},A=\ket{0,0}$, where $U_{\mathcal{I}}$ flips $\mathrm{fl}$ to $\ket{1}$. Since $U_{\mathcal{I}}^2=I$, the operators $\{\widetilde{Q}_z\}_z$ form a complete family of orthogonal projectors on $\widetilde{\mathcal{K}}$. Moreover, the Bell-basis change maps $\ket{\Phi^+}^{\otimes(n_{\mathrm{in}}+n_B)}\otimes\ket{0}_{\mathrm{fl},A}$ to the all-zero state.

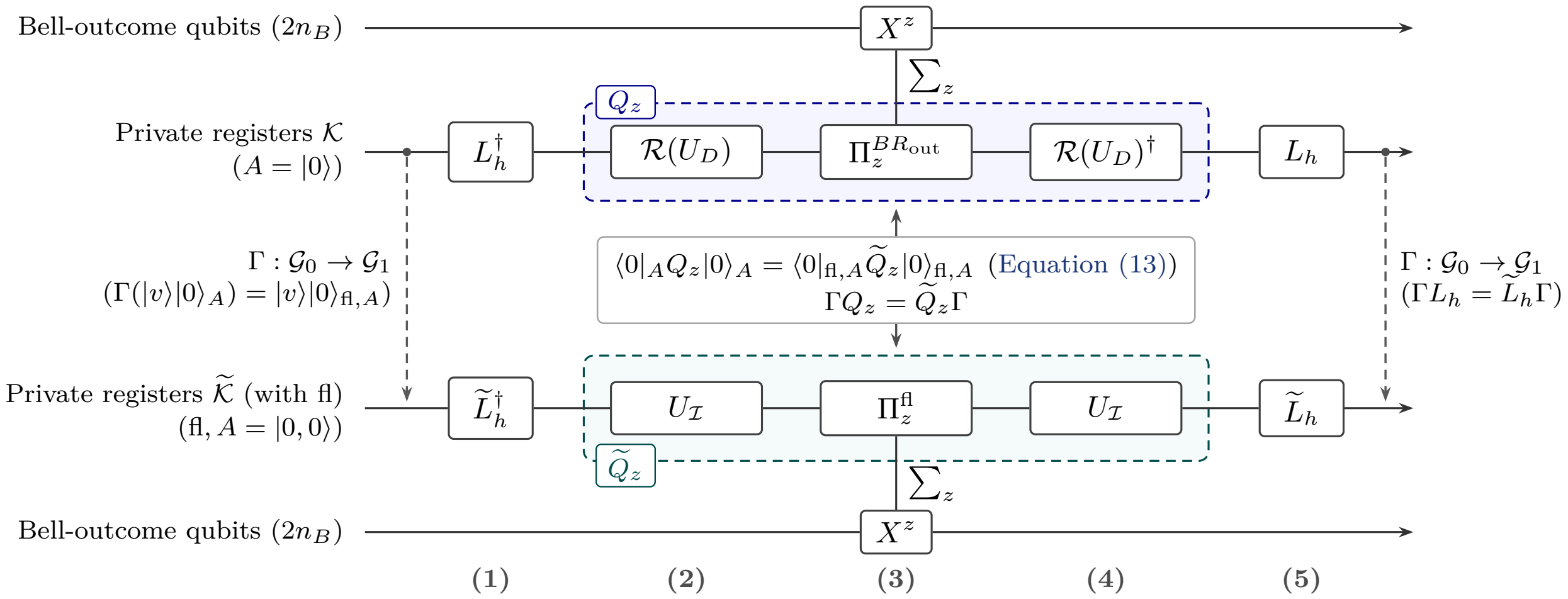
\begin{figure}[tbp]
\centering
\resizebox{\linewidth}{!}{\begin{tikzpicture}[x=1cm,y=1cm,font=\footnotesize,
  gate/.style={draw=black!75,line width=0.6pt,fill=white,rounded corners=1.5pt,inner xsep=4pt,inner ysep=3.5pt,minimum height=0.56cm,align=center},
  ogate/.style={gate,minimum width=0.90cm},
  mgate/.style={gate,minimum width=1.62cm},
  xgate/.style={draw=black!75,line width=0.6pt,fill=white,rounded corners=1.5pt,inner xsep=4.5pt,inner ysep=2.5pt,minimum height=0.46cm,align=center},
  qline/.style={line width=0.6pt,black!80},
  warrow/.style={-{Stealth[length=4.5pt,width=3.2pt]},line width=0.6pt,black!80},
  iarrow/.style={-{Stealth[length=4.5pt,width=3.2pt]},densely dashed,line width=0.65pt,black!65},
  darrow/.style={{Stealth[length=4.5pt,width=3.2pt]}-{Stealth[length=4.5pt,width=3.2pt]},line width=0.65pt,black!70},
  wlbl/.style={anchor=east,font=\scriptsize,align=right,inner sep=2pt},
  pill/.style={rounded corners=1.5pt,fill=white,line width=0.45pt,inner xsep=3.5pt,inner ysep=1.5pt,font=\scriptsize\bfseries},
  stag/.style={font=\scriptsize\bfseries,text=black!70,inner sep=1pt}
]
\def\yOutTop{2.98}
\def\yPrivTop{1.65}
\def\yMid{0.275}
\def\yPrivBot{-1.10}
\def\yOutBot{-2.43}
\def\yTag{-2.95}
\def\xLbl{3.15}
\def\xStart{3.30}
\def\xLeft{3.75}
\def\xA{4.65}
\def\xB{6.75}
\def\xC{9.00}
\def\xD{11.25}
\def\xE{13.35}
\def\xRight{14.25}
\def\xEnd{14.55}

\node[wlbl] at (\xLbl,\yOutTop) {Bell-outcome qubits ($2n_B$)};
\node[wlbl] at (\xLbl,\yPrivTop) {Private registers $\mathcal{K}$\\($A=\ket{0}$)};
\node[wlbl] at (\xLbl,\yPrivBot) {Private registers $\widetilde{\mathcal{K}}$ (with $\mathrm{fl}$)\\($\mathrm{fl},A=\ket{0,0}$)};
\node[wlbl] at (\xLbl,\yOutBot) {Bell-outcome qubits ($2n_B$)};

\node[xgate] (rx) at (\xC,\yOutTop) {$X^z$};
\node[ogate] (r1) at (\xA,\yPrivTop) {$L_h^\dagger$};
\node[mgate] (r2) at (\xB,\yPrivTop) {$\mathcal{R}(U_D)$};
\node[mgate] (r3) at (\xC,\yPrivTop) {$\Pi^{BR_{\mathrm{out}}}_z$};
\node[mgate] (r4) at (\xD,\yPrivTop) {$\mathcal{R}(U_D)^\dagger$};
\node[ogate] (r5) at (\xE,\yPrivTop) {$L_h$};

\node[ogate] (m1) at (\xA,\yPrivBot) {$\widetilde{L}_h^\dagger$};
\node[mgate] (m2) at (\xB,\yPrivBot) {$U_{\mathcal{I}}$};
\node[mgate] (m3) at (\xC,\yPrivBot) {$\Pi^{\mathrm{fl}}_z$};
\node[mgate] (m4) at (\xD,\yPrivBot) {$U_{\mathcal{I}}$};
\node[ogate] (m5) at (\xE,\yPrivBot) {$\widetilde{L}_h$};
\node[xgate] (mx) at (\xC,\yOutBot) {$X^z$};

\begin{scope}[on background layer]
  \node[fit=(r2)(r3)(r4),draw=blue!55!black,densely dashed,line width=0.6pt,fill=blue!4,rounded corners=3pt,inner xsep=8pt,inner ysep=6pt] (qz) {};
  \node[fit=(m2)(m3)(m4),draw=teal!60!black,densely dashed,line width=0.6pt,fill=teal!4,rounded corners=3pt,inner xsep=8pt,inner ysep=7.5pt] (qpz) {};
\end{scope}
\node[pill,draw=blue!55!black,text=blue!55!black] at ($(qz.north west)+(0.46,0)$) {$Q_z$};
\node[pill,draw=teal!60!black,text=teal!60!black] at ($(qpz.south west)+(0.46,-0.04)$) {$\widetilde{Q}_z$};

\draw[qline] (\xStart,\yOutTop) -- (rx.west);
\draw[warrow] (rx.east) -- (\xEnd,\yOutTop);
\draw[qline] (\xStart,\yPrivTop) -- (r1.west);
\draw[qline] (r1.east) -- (r2.west);
\draw[qline] (r2.east) -- (r3.west);
\draw[qline] (r3.east) -- (r4.west);
\draw[qline] (r4.east) -- (r5.west);
\draw[warrow] (r5.east) -- (\xEnd,\yPrivTop);
\draw[qline] (r3.north) -- (rx.south);
\node[anchor=west,font=\scriptsize,fill=white,inner sep=1pt] at ({\xC+0.08},2.46) {$\sum_z$};

\draw[qline] (\xStart,\yPrivBot) -- (m1.west);
\draw[qline] (m1.east) -- (m2.west);
\draw[qline] (m2.east) -- (m3.west);
\draw[qline] (m3.east) -- (m4.west);
\draw[qline] (m4.east) -- (m5.west);
\draw[warrow] (m5.east) -- (\xEnd,\yPrivBot);
\draw[qline] (\xStart,\yOutBot) -- (mx.west);
\draw[warrow] (mx.east) -- (\xEnd,\yOutBot);
\draw[qline] (m3.south) -- (mx.north);
\node[anchor=west,font=\scriptsize,fill=white,inner sep=1pt] at ({\xC+0.08},-1.91) {$\sum_z$};

\draw[darrow,shorten >=2pt,shorten <=2pt] (r3 |- qz.south) -- (m3 |- qpz.north);
\node[draw=black!35,line width=0.5pt,fill=white,rounded corners=2pt,inner xsep=5pt,inner ysep=2.5pt,align=center,font=\scriptsize] at (\xC,\yMid) {$\bra{0}_A Q_z \ket{0}_A = \bra{0}_{\mathrm{fl},A}\widetilde{Q}_z\ket{0}_{\mathrm{fl},A}$\;\,(\cref{eq:sim-compress})\\[-0.5pt]
  $\Gamma Q_z = \widetilde{Q}_z \Gamma$};

\fill[black!70] (\xLeft,\yPrivTop) circle (1.3pt);
\draw[iarrow,shorten >=2pt,shorten <=1.5pt] (\xLeft,\yPrivTop) -- (\xLeft,\yPrivBot);
\node[anchor=east,font=\scriptsize,align=right,inner sep=2pt] at ({\xLeft-0.08},\yMid) {$\Gamma:\mathcal{G}_0\to\mathcal{G}_1$\\[-0.5pt]
  ($\Gamma(\ket{v}\ket{0}_A)=\ket{v}\ket{0}_{\mathrm{fl},A}$)};
\fill[black!70] (\xRight,\yPrivTop) circle (1.3pt);
\draw[iarrow,shorten >=2pt,shorten <=1.5pt] (\xRight,\yPrivTop) -- (\xRight,\yPrivBot);
\node[anchor=west,font=\scriptsize,align=left,inner sep=2pt] at ({\xRight+0.08},\yMid) {$\Gamma:\mathcal{G}_0\to\mathcal{G}_1$\\[-0.5pt]
  ($\Gamma L_h = \widetilde{L}_h\Gamma$)};

\node[stag] at (\xA,\yTag) {(1)};
\node[stag] at (\xB,\yTag) {(2)};
\node[stag] at (\xC,\yTag) {(3)};
\node[stag] at (\xD,\yTag) {(4)};
\node[stag] at (\xE,\yTag) {(5)};
\end{tikzpicture}}
\caption{Action of an accepted $O_{t+1}$ query in $\mathsf{Sim}^{\mathrm{hyb}}_D$ (top, on $\mathcal{K}$ via $\mathcal{R}(U_D)$) and $\mathsf{Sim}$ (bottom, on $\widetilde{\mathcal{K}}$ via two calls to $U_{\mathcal{I}}$, steps~(1)--(5)). Equal induced POVM elements (\cref{eq:sim-compress}) yield a unitary $\Gamma:\mathcal{G}_0\to\mathcal{G}_1$ satisfying $\Gamma(\ket{v}\ket{0}_A)=\ket{v}\ket{0}_{\mathrm{fl},A}$, $\Gamma L_h=\widetilde{L}_h\Gamma$, and $\Gamma Q_z=\widetilde{Q}_z\Gamma$ (\cref{lem:compare,lem:sim-model}).}
\label{fig:simulator}
\end{figure}

Second, on an $O_{t+1}$ query with control $\ket{1}$ and $n'=n_y$, $\mathsf{Sim}$ accesses $r_y$'s instance register via $\mathsf{Load}_{r_y}$, undoes the Bell-basis change, and computes the simulated checks (\cref{sec:single-instance}) into a fresh ancilla qubit. It then runs five steps (\cref{fig:simulator}):
\begin{enumerate}[label=(\arabic*),leftmargin=1.8em,itemsep=1pt]
\item apply $\widetilde{L}_h^\dagger$ controlled on $h$,
\item query $\mathcal{I}_{\Phi_D,e}$ (applying $U_{\mathcal{I}}$) on $o,\mathrm{fl},\mathcal{H}$,
\item apply $\sum_z X^z\otimes\Pi^{\mathrm{fl}}_z$ if the checks pass and add $\bot$ otherwise,
\item query $\mathcal{I}_{\Phi_D,e}$ (applying $U_{\mathcal{I}}$) again, and
\item apply $\widetilde{L}_h$ controlled on $h$.
\end{enumerate}
After step~(5), $\mathsf{Sim}$ uncomputes the check ancilla and reapplies the Bell-basis change and $\mathsf{Load}_{r_y}$. When all checks pass, this sequence implements the operator
\begin{equation}
  \sum_{z\in\{0,1\}^{2n_B}}X^z\otimes \widetilde{L}_h\widetilde{Q}_z\widetilde{L}_h^\dagger.
  \label{eq:sim-last}
\end{equation}

To keep its ideal-query pattern independent of the control qubit and check outcomes, $\mathsf{Sim}$ makes two queries to $\mathcal{I}_{\Phi_D,e}$ on every $O_{t+1}$ call (and none on other component oracles). On control-$\ket{0}$ or rejected instance-nonce branches, it routes those two queries to a fresh all-zero work register. Specifically, when $n'=n_y$ and any simulated check fails in step~(3), steps~(4) and~(5) cancel steps~(1) and~(2) because $U_{\mathcal{I}}^2=I$. When the control qubit is $\ket{0}$ or $n'\neq n_y$, $\mathsf{Sim}$ skips $\mathsf{Load}_{r_y}$ and runs the same canceling steps on the fresh all-zero work register, adding $\bot$ in step~(3) only when the control qubit is $\ket{1}$ and $n'\neq n_y$. By \cref{lem:circuit-indep}, $\mathsf{Sim}$ is independent of~$D$ and runs in quantum polynomial time.

\paragraph{Compressed-database representation.} We collect all registers outside the compressed database, including the permutation workspace, into a register~$\mathsf{Z}$. With exact elementary gates, each component-oracle query in $\mathsf{Sim}$ or $\mathsf{Sim}^{\mathrm{hyb}}_D$ preserves its control, index, and instance-nonce input $\gamma=(b,y,n')$. It therefore acts as
\begin{equation}
  \sum_\gamma\ket{\gamma}\!\bra{\gamma}\otimes\Lambda_\gamma.
  \label{eq:sim-answer}
\end{equation}
For teleportation and $O_{t+1}$ queries with $b=1$ and $n'=n_y$, we have $\Lambda_\gamma=\mathsf{Load}_{r_y}\,O_\gamma\,\mathsf{Load}_{r_y}$, where $O_\gamma$ includes the Bell-basis changes before and after the query. In all other cases, $\Lambda_\gamma$ acts only on $\mathsf{Z}$ and agrees in both simulators. By \cref{lem:sim-list} (\cref{app:sim-list}), we may replace the compressed database by an uncompressed-register representation holding $2^{\ell_{\mathrm{id}}}$ instance registers initialized to $\ket{0}$, on which $O_\gamma$ acts directly at register~$r_y$, without changing the reduced state on $\mathsf{Z}$ after any step.

We now prove that $\mathsf{Sim}$ and $\mathsf{Sim}^{\mathrm{hyb}}_D$ (with $\mathcal{R}(U_D)$ in place of~$C$) induce the exact same view for every algorithm.

\begin{lemma}[Equivalence of the hybrid simulator and $\mathsf{Sim}$]\label{lem:sim-model}
Let $D$ be a circuit, let $V$ be any Stinespring dilation of $\Phi_D$ with environment $E$ (absorbing $L_\star$ into~$V$), and fix any function $\mathsf{gen}$ assigning a seed, an instance nonce, and an $\ell_{\mathrm{id}}$-bit identifier to every index. Run both $\mathsf{Sim}$ (with $U_{\mathcal{I}}=\mathcal{R}(G(V))$) and $\mathsf{Sim}^{\mathrm{hyb}}_D$ (with $\mathcal{R}(U_D)$ in place of~$C$) using exact elementary gates and $\mathsf{gen}$ in place of the PRF. Then for every (possibly unbounded) algorithm given the public string and any initial state, the reduced state of the algorithm's registers is identical after every local operation and query under $\mathsf{Sim}$ and under $\mathsf{Sim}^{\mathrm{hyb}}_D$.

More generally, consider any channel $\Phi:X\to B$ on the same registers $X$ and $B$, and let $V_1,V_2$ be any two Stinespring dilations of $\Phi$ with environment~$E$. Then the reduced state of the algorithm's registers is identical under $\mathsf{Sim}$ with $U_{\mathcal{I}}=\mathcal{R}(G(V_1))$ and under $\mathsf{Sim}$ with $U_{\mathcal{I}}=\mathcal{R}(G(V_2))$.
\end{lemma}

\begin{proof}
We first verify equal induced POVM elements on inputs with ancillas in $\ket{0}$. We then obtain the unitary $\Gamma$ from \cref{lem:compare} relating the private registers and extend it across uncompressed instance registers via \cref{lem:sim-list}. Write $\Pi_z=\Pi^{BR_{\mathrm{out}}}_z$ and $Q_z=\mathcal{R}(U_D)^\dagger\Pi_z\mathcal{R}(U_D)$ on $\mathcal{K}$ (omitting identities on other registers), and mark the corresponding objects of $\mathsf{Sim}$ on $\widetilde{\mathcal{K}}$ with a tilde.

\proofstage{Step 1: Equal induced POVM elements} We set $V_+=V_D$, $V_-=\overline{V_D}$, $\widetilde{V}_+=V$, and $\widetilde{V}_-=\overline{V}$. Since $\ket{0}_{\mathrm{fl}}$, $\ket{1}_{\mathrm{fl}}$, and $\ket{0}_A$ have real entries, \cref{eq:flag} gives
\begin{align*}
  (\mathcal{R}(U_D)\otimes I_{R_{\mathrm{out}}})\ket{0}_A
  &= \sum_{\pm}\ket{o_\pm}\!\bra{o_\pm}\otimes V_\pm\otimes I_{R_{\mathrm{out}}}, \\
  (U_{\mathcal{I}}\otimes I_{R_{\mathrm{out}}})\ket{0}_{\mathrm{fl},A}
  &= \sum_{\pm}\ket{o_\pm}\!\bra{o_\pm}\otimes\ket{1}_{\mathrm{fl}}\otimes\widetilde{V}_\pm\otimes I_{R_{\mathrm{out}}}.
\end{align*}
Since $\ket{o_+}\perp\ket{o_-}$ and the output of $(U_{\mathcal{I}}\otimes I_{R_{\mathrm{out}}})\ket{0}_{\mathrm{fl},A}$ has $\mathrm{fl}=\ket{1}$, only the $\ket{1}\!\bra{1}_{\mathrm{fl}}\otimes\Pi_z$ term in $\Pi^{\mathrm{fl}}_z$ contributes even when $z=0$. We therefore have
\[
  \bra{0}_A Q_z \ket{0}_A = \sum_{\pm}\ket{o_\pm}\!\bra{o_\pm}\otimes(V_\pm^\dagger\otimes I_{R_{\mathrm{out}}})\Pi_z(V_\pm\otimes I_{R_{\mathrm{out}}}),
\]
and $\bra{0}_{\mathrm{fl},A}\widetilde{Q}_z\ket{0}_{\mathrm{fl},A}$ has the same expression with $\widetilde{V}_\pm$ in place of $V_\pm$. By Stinespring uniqueness (Corollary~2.24 of~\cite{Wat18}), we have $V=(I_B\otimes W_E)V_D$ for a unitary $W_E$ on $E$. Since $I_B\otimes W_E$ and $I_B\otimes\overline{W_E}$ commute with $\Pi_z$ and cancel with their adjoints, we obtain
\begin{equation}
  \bra{0}_A Q_z \ket{0}_A=\bra{0}_{\mathrm{fl},A}\widetilde{Q}_z\ket{0}_{\mathrm{fl},A}\qquad\text{for every }z\in\{0,1\}^{2n_B}.
  \label{eq:sim-compress}
\end{equation}

\proofstage{Step 2: Unitary equivalence $\Gamma$} We apply \cref{lem:compare}(i)--(iii) with $\mathcal{M}=\mathcal{K}_0$, $A_0=A$, $A_1=\mathrm{fl}\otimes A$ (with distinguished states $\ket{0}_A$ and $\ket{0}_{\mathrm{fl},A}$), and projectors $\{Q_z\}_z,\{\widetilde{Q}_z\}_z$. This gives a unitary $\Gamma:\mathcal{G}_0\to\mathcal{G}_1$ between the post-measurement subspaces with $\mathcal{K}_0\otimes\ket{0}_A\subseteq\mathcal{G}_0$ satisfying
\begin{gather*}
  \Gamma(\ket{v}\otimes\ket{0}_A) = \ket{v}\otimes\ket{0}_{\mathrm{fl},A},
  \qquad
  \Gamma Q_z = \widetilde{Q}_z\Gamma,
  \\
  \Gamma\bigl(I+N\otimes\ket{0}\!\bra{0}_A\bigr) = \bigl(I+N\otimes\ket{0}\!\bra{0}_{\mathrm{fl},A}\bigr)\Gamma
\end{gather*}
for all $\ket{v}\in\mathcal{K}_0$, every operator $N$ on $\mathcal{K}_0$, and all states in $\mathcal{G}_0$. Writing $L_h=I+(P_h-I)\otimes\ket{0}\!\bra{0}_A$ (and likewise for $L_h^\dagger$ and $\widetilde{L}_h$), we conclude that
\begin{equation}
  L_hQ_zL_h^\dagger\ \text{preserves $\mathcal{G}_0$, and}\qquad \Gamma\,L_hQ_zL_h^\dagger=\widetilde{L}_h\widetilde{Q}_z\widetilde{L}_h^\dagger\,\Gamma\quad\text{on }\mathcal{G}_0,
  \label{eq:sim-conjugate}
\end{equation}
for every message $h$ and Bell outcome $z$.

\proofstage{Step 3: Uncompressed instance registers and invariant} We purify the algorithm and collect all external registers together with the permutation workspace into~$\mathsf{Z}$. By \cref{eq:sim-answer,lem:sim-list}, we pass from the compressed database in both simulators to uncompressed-register representations holding $2^{\ell_{\mathrm{id}}}$ instance registers without altering the reduced state on~$\mathsf{Z}$. We then undo the Bell-basis change on each instance register. This leaves $\mathsf{Z}$ unchanged, cancels the Bell-basis changes before and after each query, and initializes each register to $\ket{\Phi^+}^{\otimes(n_{\mathrm{in}}+n_B)}\otimes\ket{0}_A$ in $\mathsf{Sim}^{\mathrm{hyb}}_D$ and $\ket{\Phi^+}^{\otimes(n_{\mathrm{in}}+n_B)}\otimes\ket{0}_{\mathrm{fl},A}$ in $\mathsf{Sim}$.

Let $\mathsf{Z}^+$ combine $\mathsf{Z}$ with the first qubits of the input and output Bell pairs across all $2^{\ell_{\mathrm{id}}}$ registers. In this basis, every query decomposes into identical operators on $\mathsf{Z}^+$ alone (covering all non-$O_{t+1}$, control-$\ket{0}$, and rejected branches) plus accepted $O_{t+1}$ branches. Those accepted branches apply $\sum_z X^z\otimes L_hQ_zL_h^\dagger$ on register $r_y$'s copy of $\mathcal{K}$ in $\mathsf{Sim}^{\mathrm{hyb}}_D$, and \cref{eq:sim-last} on register $r_y$'s copy of $\widetilde{\mathcal{K}}$ in $\mathsf{Sim}$. Define the product unitary
\[
  \widehat{\Gamma} = \bigotimes_{r\in\{0,1\}^{\ell_{\mathrm{id}}}} \Gamma.
\]
By \cref{eq:sim-conjugate} and the induction of \cref{cor:compare-views} applied with $I_{\mathsf{Z}^+}\otimes\widehat{\Gamma}$, the two joint states are related by $I_{\mathsf{Z}^+}\otimes\widehat{\Gamma}$ after every step. Hence their reduced states on $\mathsf{Z}$ coincide.

Finally, for any two dilations $V_1,V_2$ of $\Phi$ with environment~$E$, Stinespring uniqueness (Corollary~2.24 of~\cite{Wat18}) gives $V_2=(I_B\otimes W_E)V_1$. Step~1 therefore equates their induced POVM elements, and Steps~2--3 apply verbatim.
\end{proof}

\begin{theorem}[Simulation-based security in the classical oracle model; proof of \cref{thm:main}(ii)]\label{thm:sim-ideal}
Under the assumptions of \cref{thm:main} and the conventions of \cref{sec:conventions}, the classical obfuscator of \cref{fig:program} satisfies simulation-based security (\cref{def:sim-security}) relative to $\mathcal{I}_{\Phi,e}$ (\cref{def:ideal-functionality}) for all circuits of \cref{def:circuits}, with the simulator $\mathsf{Sim}$ defined above. Moreover, against any adversary making $q$ queries (possibly controlled or in superposition over all component oracles), $\mathsf{Sim}$ makes at most $2q$ queries to $\mathcal{I}_{\Phi_D,e}$.
\end{theorem}

\begin{proof}[Proof of \cref{thm:sim-ideal}]
We bridge the real obfuscated program and $\mathsf{Sim}$ through the hybrid simulator $\mathsf{Sim}^{\mathrm{hyb}}_D$, deferring $\mathcal{I}_{\Phi_D,e}$ until the final zero-error step (\cref{lem:sim-model}).

Condition~(1) of \cref{def:sim-security} (efficient implementation of $\mathcal{I}_{\Phi_D,e}$ from~$D$) holds by \cref{sec:ideal-functionality,app:converse}. For condition~(2), $\mathsf{Sim}$ runs in quantum polynomial time, does not depend on $D$ or the adversary, and queries $\mathcal{I}_{\Phi_D,e}$ twice on each $O_{t+1}$ call and never otherwise. Fix a circuit $D$ and an adversary $\mathcal{A}\in\mathcal{X}$ making at most $q=\poly(\lambda)$ queries (possibly controlled or in superposition over all $N_{\mathrm{or}}+2$ component oracles). By \cref{eq:interface-factor}, we expand these into $q_{\mathrm{or}}\le(N_{\mathrm{or}}+2)q=\poly(\lambda)$ controlled component-oracle calls, at most $q$ of which invoke $O_{t+1}$. Thus $\mathsf{Sim}$ makes at most $2q$ queries to $\mathcal{I}_{\Phi_D,e}$.

Let $\mathsf{G}_0$ be the real obfuscated program of $D$ (real experiment of \cref{def:sim-security}), and write $\Pr[\mathsf{G}_i]$ for the probability that $\mathcal{A}$ outputs~$1$ in $\mathsf{G}_i$. Every reduction in steps~(1)--(3) below receives $D$ in its advice or auxiliary input independently of its challenge key and therefore lies in~$\mathcal{X}$. Working with exact elementary gates in $\mathsf{Sim}^{\mathrm{hyb}}_D$, $\mathsf{Sim}$, and the quantum polynomial-time reduction of step~(3) adds at most $\poly(\lambda)\,2^{-\lambda}$ total gate-synthesis error:
\begin{enumerate}[label=(\arabic*),leftmargin=1.8em]
\item \emph{$\mathsf{G}_0 \to \mathsf{G}_1$ (real multi-instance experiment~\ref{exp:multi-real}).} We first replace the instance-generation PRF by a uniform random function (at most $q_{\mathrm{seed}}\le 2q_{\mathrm{or}}$ calls, cost $\epsilon_{\mathrm{seed}}$) and adjoin independent uniform identifiers $r_y\in\{0,1\}^{\ell_{\mathrm{id}}}$ (unused by the real oracles) to form $\mathsf{gen}(y)=(\mathrm{seed}_y,n_y,r_y)$. To switch $\pi$ to a uniform permutation inside a quantum polynomial-time reduction in $\mathcal{X}$, the reduction cannot store $2^\lambda$ independent values of $\mathsf{gen}(y)$ (including uniform $r_y$). By Theorem~3.1 of~\cite{Zha12b}, we temporarily replace $\mathsf{gen}$ by an efficiently computable $\max\{2,2q_{\mathrm{seed}}\}$-wise independent function without changing the adversary's view. We then invoke strong PRP security of $\pi$ (at most $2q_{\mathrm{or}}$ calls, cost $\epsilon_{\mathrm{PRP}}$) and restore uniform $\mathsf{gen}$. This gives $|\Pr[\mathsf{G}_0]-\Pr[\mathsf{G}_1]|\le\epsilon_{\mathrm{seed}}+\epsilon_{\mathrm{PRP}}$.
\item \emph{$\mathsf{G}_1 \to \mathsf{G}_2$ (simulated multi-instance experiment~\ref{exp:multi-sim}: $\mathsf{Sim}^{\mathrm{hyb}}_D$ with uniform $\mathsf{gen}$).} Since $q_{\mathrm{or}}=\poly(\lambda)$, we apply \cref{lem:single-instance,lem:simtransfer} to conclude that $\epsilon_{\mathrm{inst}}=|\Pr[\mathsf{G}_1]-\Pr[\mathsf{G}_2]|$ is negligible.
\item \emph{$\mathsf{G}_2 \to \mathsf{G}_3$ ($\mathsf{G}_2$ with $\mathsf{gen}$ computed by the simulator's PRF).} By \cref{lem:bijection} (\cref{app:sim-bijection}), each query to $\mathsf{Sim}^{\mathrm{hyb}}_D$ evaluates $\mathsf{gen}$ a constant number of times. A PRF reduction in $\mathcal{X}$ therefore gives $|\Pr[\mathsf{G}_2]-\Pr[\mathsf{G}_3]|\le\epsilon_{\mathrm{gen}}$.
\item \emph{$\mathsf{G}_3 \to \mathsf{G}_4$ ($\mathcal{R}(U_D)$ in place of~$C$).} Each $O_{t+1}$ query invokes $C$ and $C^\dagger$ once each (\cref{eq:last-oracle}), and we have $\opnorm{C-\mathcal{R}(U_D)}\le\epsilon_{\mathrm{syn}}=2^{-\lambda}$ (\cref{sec:chan-to-unitary}). Since $\mathsf{Load}_{r_y}$ is unitary in \cref{eq:sim-answer}, at most $q$ calls to $O_{t+1}$ yield $|\Pr[\mathsf{G}_3]-\Pr[\mathsf{G}_4]|\le 2q\,\epsilon_{\mathrm{syn}}$.
\item \emph{$\mathsf{G}_4 \to \mathsf{G}_5$ (ideal simulator $\mathsf{Sim}$ querying $\mathcal{I}_{\Phi_D,e}$).} For every fixed unitary $L_\star$, the isometry $(I_B\otimes L_\star)V$ dilates $\Phi_D$ with environment~$E$. By \cref{lem:sim-model}, the final states of $\mathsf{G}_4$ and $\mathsf{G}_5$ coincide for every fixed PRF key and $L_\star$. Averaging over Haar-random $L_\star$ gives $\Pr[\mathsf{G}_4]=\Pr[\mathsf{G}_5]$.
\end{enumerate}

Summing the five bounds yields
\begin{equation}
  \bigl|\Pr[\mathsf{G}_0]-\Pr[\mathsf{G}_5]\bigr|
  \le \epsilon_{\mathrm{seed}}+\epsilon_{\mathrm{PRP}}+\epsilon_{\mathrm{inst}}+\epsilon_{\mathrm{gen}}+2q\,\epsilon_{\mathrm{syn}}+\poly(\lambda)\,2^{-\lambda},
  \label{eq:sim-total}
\end{equation}
which is negligible since $q,q_{\mathrm{or}}=\poly(\lambda)$ and $\epsilon_{\mathrm{syn}}=2^{-\lambda}$. This proves \cref{thm:sim-ideal} and \cref{thm:main}(ii).
\end{proof}

\subsection{Indistinguishability obfuscation}\label{sec:proof-io}

\begin{corollary}[Simulation-based security implies iO; proof of \cref{thm:main}(iii)]\label{cor:sim-to-io}
Suppose a classical obfuscator satisfies simulation-based security (\cref{def:sim-security}) relative to $\mathcal{I}_{\Phi,e}$ with $2^e\ge 2|X||B|$. For any distinguisher $\mathcal{A}\in\mathcal{X}$ for which the simulator makes at most $q'=\poly(\lambda)$ queries to $\mathcal{I}_{\Phi,e}$, the advantage of $\mathcal{A}$ between two circuits with the same circuit parameters at diamond distance $\delta$ is at most $3q'\sqrt{\delta}+\negl(\lambda)$. In particular, the obfuscator is an iO scheme (\cref{def:io}). For the obfuscator of \cref{fig:program}, this yields advantage bound $6q\sqrt{\delta}+\negl(\lambda)$ and proves \cref{thm:main}(iii).
\end{corollary}

\begin{proof}
We fix circuits $D_0,D_1$ with matching circuit parameters and $\delta=\dnorm{\Phi_{D_0}-\Phi_{D_1}}$, together with any distinguisher $\mathcal{A}\in\mathcal{X}$ whose auxiliary input (possibly containing $(D_0,D_1)$) is independent of the obfuscator, simulator, and ideal functionality. For each $b\in\{0,1\}$, simulation-based security replaces the obfuscated program of $D_b$ by the simulator querying $\mathcal{I}_{\Phi_{D_b},e}$ at cost $\negl(\lambda)$. Composing $\mathcal{A}$ with the simulator distinguishes $\mathcal{I}_{\Phi_{D_0},e}$ from $\mathcal{I}_{\Phi_{D_1},e}$ with advantage at most $3q'\sqrt{\delta}$ by \cref{lem:ideal-coupling}(iv). By the triangle inequality, the total advantage is at most $3q'\sqrt{\delta}+\negl(\lambda)$, which is negligible whenever $\delta$ is negligible and establishes \cref{def:io}.

To deduce \cref{thm:main}(iii), we apply \cref{thm:sim-ideal}: the obfuscator of \cref{fig:program} satisfies simulation-based security with $2^e\ge 2|X||B|$ (\cref{sec:chan-to-unitary}) and at most $q'=2q$ queries to $\mathcal{I}_{\Phi_{D_b},e}$ against any $q$-query distinguisher in~$\mathcal{X}$. Substituting $q'=2q$ gives distinguishing advantage at most $6q\sqrt{\delta}+\negl(\lambda)$.
\end{proof}

\begin{remark}[Approximate channels and faithfulness]\label{rem:approximate-io}
\Cref{lem:ideal-coupling}(iv) does not require the target channel to come from a circuit. Given $\mathcal{I}_{\Phi,e}$ for any channel $\Phi$ at diamond distance $\delta$ from $\Phi_D$, the simulator $\mathsf{Sim}$ reproduces the view of any $q$-query adversary in $\mathcal{X}$ within additional error $6q\sqrt{\delta}$. Similarly, implementing $q$ queries to $\mathcal{I}_{\Phi,e}$ from $D$ as in \cref{sec:ideal-functionality} adds error at most $3q\sqrt{\delta}$ beyond gate synthesis and Haar-random unitary simulation. This satisfies the faithfulness condition of Definition~4.5 of Huang and Tang~\cite{HT26}, under which the efficient implementation from $D$ remains indistinguishable from the ideal functionality for every channel $\Phi$ at negligible diamond distance from~$\Phi_D$.
\end{remark}

\section{Best-possible classical obfuscation}\label{sec:bestpossible}

\Cref{thm:main,thm:sim-ideal} show that our classical obfuscator is secure relative to the ideal functionality $\mathcal{I}_{\Phi,e}$ of \cref{def:ideal-functionality}. That functionality answers forward, inverse, and complex-conjugate queries to a Stinespring dilation with Haar-random environment unitary $L_\star$ on~$E$. Here we prove that $\mathcal{I}_{\Phi,e}$ captures the exact power of classical obfuscation. In \cref{sec:separation}, we show that no correct classical obfuscator achieves simulation-based security without conjugate queries. In \cref{sec:converse}, we prove unconditionally that an obfuscated program of any correct classical obfuscator implements $\mathcal{I}_{\Phi,e}$. In \cref{sec:characterization}, we combine both directions to characterize all achievable ideal functionalities and deduce best-possible classical obfuscation. In \cref{qs:sec:shortstate}, we show that $\omega(\log\lambda)$ qubits of reusable quantum state are necessary and sufficient to dispense with conjugate queries. Throughout \crefrange{sec:separation}{sec:characterization}, $\Psi_{D,K}$ denotes the single-evaluation channel of a classical obfuscated program $K$ of~$D$.

\subsection{Necessity of conjugate queries}\label{sec:separation}

Every classical oracle query (and QPrO call) acts as a real-valued permutation matrix in the computational basis. Given a classical obfuscated program of a state-preparation circuit for $\ket{\psi}$, we can run both the evaluation algorithm and its entrywise complex conjugate with the same oracles. We then apply the swap test to the joint output $\ket{\psi}\otimes\ket{\overline{\psi}}$, which accepts with probability
\[
  \frac{1}{2}\bigl(1 + |\braket{\psi}{\overline{\psi}}|^2\bigr).
\]
This acceptance probability equals $1$ when $\ket{\psi}$ has real amplitudes and $1/2$ when $\ket{\psi}$ is orthogonal to $\ket{\overline{\psi}}$. Under quantum-query-secure pseudorandom functions, we use this gap to rule out simulation from state copies or from forward and inverse queries alone.

Let $f_k:\{0,1\}^\lambda\to\{0,1\}$ be a quantum-query-secure PRF with uniform key $k$. We fix circuits $D_{b,k}$ ($b\in\{0,1\}$) with common, efficiently computable circuit parameters that prepare
\begin{equation}
  \ket{\psi_{b,k}}=2^{-\lambda/2}\sum_{x\in\{0,1\}^{\lambda}}(-1)^{f_k(x)}\,i^{\,bx_1}\ket{x},\qquad b\in\{0,1\},
  \label{eq:phasestates}
\end{equation}
where $x_1$ is the first bit of $x$, so $\braket{\psi_{b,k}}{\overline{\psi_{b,k}}}=1-b$. We write $\ket{\psi_{b,f}}$ when a uniformly random function $f:\{0,1\}^\lambda\to\{0,1\}$ replaces $f_k$. These states combine reality testing, the task of distinguishing real-valued states from complex ones~\cite{TWZ25,HBK25}, with the pseudorandom binary-phase states of~\cite{BS19}.

For a channel $\Phi:\mathcal{L}(X)\to\mathcal{L}(B)$ on $n_X$ and $n_B$ qubits, we consider two ideal functionalities without conjugate queries:
\begin{itemize}[leftmargin=1.4em]
\item $\mathsf{Ideal}_{\lambda,p,\Phi}$ from Definitions~4.1 and~4.7 and Figure~1 of~\cite{HT26}, with $p=(n_X,n_B,w_{\mathrm{HT}},s_{\mathrm{HT}})$ and $w_{\mathrm{HT}}\ge n_X+2n_B$. Here $w_{\mathrm{HT}}$ is a polynomially bounded circuit-width parameter and $s_{\mathrm{HT}}$ is the circuit's gate count in their convention. This functionality samples a random $(\lambda+w_{\mathrm{HT}})$-qubit unitary extension $W$ of $\Phi$ satisfying
\[
  \Tr_{\lambda+w_{\mathrm{HT}}-n_B}\!\bigl[W\bigl(\ket{1}\!\bra{1}^{\otimes(\lambda+w_{\mathrm{HT}}-n_X)}\otimes\rho\bigr)W^\dagger\bigr]
  = \Phi(\rho),
\]
and answers forward and inverse queries to $W$ with classically chosen query direction.
\item $\mathcal{I}^{+}_{\Phi,e}$, which restricts $\mathcal{I}_{\Phi,e}$ (\cref{def:ideal-functionality}) to the $\ket{o_+}$ branch. It grants controlled access to $G((I\otimes L_\star)V)$ without access to its complex conjugate.
\end{itemize}
For a $\lambda$-qubit pure state $\ket{\psi}$, let $\Phi_\psi$ denote the state-preparation channel outputting $\ket{\psi}\!\bra{\psi}$, with $n_X=0$, $n_B=\lambda$, and $w_{\mathrm{HT}}\ge 2\lambda$. We write $\mathcal{O}_\psi$ for either $\mathsf{Ideal}_{\lambda,p,\Phi_\psi}$ or $\mathcal{I}^{+}_{\Phi_\psi,e}$.

\begin{lemma}[Swap-test separation and phase-state indistinguishability]\label{prop:separation}
Consider the phase states $\ket{\psi_{b,k}}$ and $\ket{\psi_{b,f}}$ of \cref{eq:phasestates}.
\begin{enumerate}[label=(\roman*)]
\item Consider any classical obfuscator (\cref{def:obfuscator,def:models}) for a circuit class containing circuits $D_{b,k}$ that prepare $\ket{\psi_{b,k}}$. There is an adversary in $\mathcal{X}$ (independent of $b$ and~$k$) that, given an obfuscated program $K$ of $D_{b,k}$, runs evaluation once and its complex conjugate once on fresh ancillas and applies the swap test. Averaged over~$K$, it accepts with probability $\frac12 + (1-b)\frac12$, up to additive error at most $\E_K\dnorm{\Psi_{D_{b,k},K}-\Phi_{D_{b,k}}}$.
\item Unconditionally, for a uniformly random function $f$ and all $T, q \ge 1$, the $T$-copy mixtures $\E_f[\ket{\psi_{b,f}}\!\bra{\psi_{b,f}}^{\otimes T}]$ for $b\in\{0,1\}$ have trace distance $O(T^2 2^{-\lambda})$. Moreover, every unbounded $q$-query algorithm distinguishes $\mathcal{O}_{\psi_{0,f}}$ from $\mathcal{O}_{\psi_{1,f}}$ with advantage at most $O(q^{3/2} 2^{-\lambda/2})$. If $f_k$ is a quantum-query-secure PRF against $\mathcal{X}$ and $T=\poly(\lambda)$, every algorithm in $\mathcal{X}$ with $k$-independent advice and auxiliary input has advantage $\negl(\lambda)$ in distinguishing $\E_k[\ket{\psi_{0,k}}\!\bra{\psi_{0,k}}^{\otimes T}]$ from $\E_k[\ket{\psi_{1,k}}\!\bra{\psi_{1,k}}^{\otimes T}]$, or $\mathcal{O}_{\psi_{0,k}}$ from $\mathcal{O}_{\psi_{1,k}}$.
\end{enumerate}
\end{lemma}

By \cref{prop:separation}(ii), we need $\Omega(2^{\lambda/3})$ queries to distinguish $\mathcal{O}_{\psi_{0,f}}$ from $\mathcal{O}_{\psi_{1,f}}$ with constant advantage. By contrast, the general reduction from $q$ queries to $O(q^2)$ state copies in Theorems~1.3 and~1.5 of~\cite{TWZ25} yields $\Omega(2^{\lambda/4})$.

\begin{proof}[Proof of \cref{prop:separation}(i)]
Every classical oracle query (and QPrO call) is a real-valued permutation matrix. Conjugating every gate of the evaluation algorithm therefore leaves all oracle queries and computational-basis measurements unchanged (Convention~(3)). Fix an obfuscated program $K$ of $D_{b,k}$ preparing $\ket{\psi}=\ket{\psi_{b,k}}$, and set $\delta_K=\dnorm{\Psi_{D_{b,k},K}-\Phi_{D_{b,k}}}$. Evaluation outputs a state $\rho_K$ with $\norm{\rho_K-\ket{\psi}\!\bra{\psi}}_1\le\delta_K$, and its conjugate outputs $\overline{\rho_K}$. Running both on fresh ancillas produces $\rho_K\otimes\overline{\rho_K}$ within trace norm $2\delta_K$ of $\ket{\psi}\!\bra{\psi}\otimes\ket{\overline{\psi}}\!\bra{\overline{\psi}}$, so the swap test accepts within $\delta_K$ of $\frac12(1+|\braket{\psi}{\overline{\psi}}|^2)$. By \cref{eq:phasestates}, we have
\[
  \braket{\psi_{b,k}}{\overline{\psi_{b,k}}} = 2^{-\lambda}\sum_{x\in\{0,1\}^\lambda}(-1)^{bx_1} = 1-b,
\]
and averaging over $K$ proves~(i).
\end{proof}

\proofidea[Proof idea of \cref{prop:separation}(ii)] We first analyze a uniformly random function~$f$. When we average $T$ copies over $f$, the phases cancel on all tuples of distinct strings. Tuples with repeated strings have weight at most $\binom{T}{2}2^{-\lambda}$. For the query bound, we factor each query through a reflection and purify $f$ in the Fourier basis~\cite{Zha19}. We conjugate the $b=1$ execution by a diagonal phase unitary on the database so that insertions match $b=0$ and only deletions differ. A hybrid argument~\cite{BBBV97} then gives the bound $O(q^{3/2}2^{-\lambda/2})$. Finally, we replace $f$ by $f_k$ using stateful simulation of Haar-random unitaries~\cite{GY25,FLMNW26}. This step adds two PRF advantages and negligible gate-synthesis error (\cref{app:sep}).

\begin{theorem}[Necessity of conjugate queries; Theorem~B(1)]\label{cor:no-conj-imposs}
Assume that quantum-query-secure pseudorandom functions against $\mathcal{X}$ exist. Let $\mathcal{C}$ be a circuit class containing, for every $b\in\{0,1\}$ and key $k$, a circuit $D_{b,k}$ preparing $\ket{\psi_{b,k}}$ with common circuit parameters. Consider any correct classical obfuscator for $\mathcal{C}$ (\cref{def:obfuscator,def:models,def:correctness}), and let $\mathsf{Sim}'$ be any quantum polynomial-time simulator given $1^\lambda$, the common circuit parameters, and either $\poly(\lambda)$ copies of $\ket{\psi_{b,k}}$ or oracle access to $\mathcal{O}_{\psi_{b,k}}$. Let $a_b$ and $a'_b$ denote the probabilities, averaged over uniform~$k$, that the swap-test adversary of \cref{prop:separation}(i) accepts on an obfuscated program of $D_{b,k}$ and on $\mathsf{Sim}'$, respectively. Then
\[
  |a_0 - a'_0| + |a_1 - a'_1| \ge \frac12 - \negl(\lambda).
\]
In particular, no correct classical obfuscator for $\mathcal{C}$ satisfies simulation-based security (\cref{def:sim-security}) relative to $\mathsf{Ideal}_{\lambda,p,\Phi}$ or $\mathcal{I}^{+}_{\Phi,e}$.
\end{theorem}

Thus any ideal functionality for classical obfuscation of general circuits must provide more than state copies and unconjugated dilation queries.

\begin{proof}
We define $\mathcal{B}$ to run $\mathsf{Sim}'$ and answer the queries of the swap-test adversary of \cref{prop:separation}(i), given either $\poly(\lambda)$ copies of $\ket{\psi_{b,k}}$ or oracle access to $\mathcal{O}_{\psi_{b,k}}$. Then $a'_b$ is the acceptance probability of $\mathcal{B}$ averaged over~$k$. Since all circuits $D_{b,k}$ share the same circuit parameters, $\mathcal{B}$ is independent of $b$ and~$k$ and lies in $\mathcal{X}$ with $k$-independent advice (\cref{def:sim-security}). By \cref{prop:separation}(ii), we obtain $|a'_0-a'_1|\le\negl(\lambda)$ in both cases.

We next apply \cref{def:correctness} to a sequence of circuits $D_{b,k}$ maximizing $\E_K\dnorm{\Psi_{D_{b,k},K}-\Phi_{D_{b,k}}}$ over~$k$. This expected error is negligible uniformly in~$k$, so \cref{prop:separation}(i) gives $a_0\ge 1-\negl(\lambda)$ and $a_1\le\frac12+\negl(\lambda)$. Therefore
\[
  |a_0-a'_0|+|a_1-a'_1|
  \ge (a_0-a_1)-|a'_0-a'_1|
  \ge \frac12-\negl(\lambda).
\]
If the obfuscator were secure relative to $\mathsf{Ideal}_{\lambda,p,\Phi}$ or $\mathcal{I}^{+}_{\Phi,e}$, its simulator $\mathsf{Sim}'$ would achieve negligible worst-case error over~$k$ against the swap-test adversary. Averaging over~$k$ would give $|a_0 - a'_0| + |a_1 - a'_1| = \negl(\lambda)$, which contradicts the bound above.
\end{proof}

\subsection{Implementing the ideal functionality from any obfuscator}\label{sec:converse}

Conversely to \cref{thm:sim-ideal}, we prove unconditionally that an obfuscated program $K$ of any correct classical obfuscator implements $\mathcal{I}_{\Phi_D,e'}$. When we purify evaluation into a unitary $Q_K : X\otimes A \to B\otimes W$, we can run its inverse and entrywise complex conjugate with the same real-valued classical oracles. Two obstacles prevent us from using $Q_K$ directly as a dilation on an $e'$-qubit environment $E'$. First, the purified workspace $W$ can be arbitrarily larger than $E'$, and $\Psi_{D,K}$ can have Kraus rank exceeding $2^{e'}$. Second, $\Psi_{D,K}$ only approximates $\Phi_D$ in expectation over~$K$, so an approximate channel of huge Kraus rank cannot enter a Haar-random dilation analysis on~$E'$ directly.

We resolve both obstacles by combining path recording~\cite{MH25,SMLBH25} with a polynomial continuity bound in the Choi matrix. We record queried workspace states in a sorted database indexed by fresh $e'$-bit labels. Before comparing workspace dimensions, we express any $q$-query distinguisher's acceptance probability as a degree-$2q$ polynomial in the Choi matrix to replace $\Psi_{D,K}$ by $\Phi_D$. We first prove this polynomial continuity bound for $\mathcal{I}_{\Phi,e}$.

\begin{lemma}[Linear continuity bound for $\mathcal{I}_{\Phi,e}$ in diamond norm]\label{lem:ideal-linear}
Let $\Phi,\Psi:\mathcal{L}(X)\to\mathcal{L}(B)$ be channels and let $e$ satisfy $2^e\ge|X||B|$. Define $\mathcal{I}_{\Phi,e}$ and $\mathcal{I}_{\Psi,e}$ on the same register identification $\mathcal{H}=B\otimes E=X\otimes A$ with ancilla register $A$ initialized in $\ket{0}_A$. Consider any (possibly unbounded) algorithm making at most $q$ queries to the ideal functionality (\cref{def:ideal-functionality}) and outputting a bit, allowing arbitrary mixed initial states, intermediate measurements, and fixed oracles independent of $L_\star$. Its acceptance probabilities $p(\Phi)$ and $p(\Psi)$ satisfy
\begin{equation}
  \bigl|p(\Phi)-p(\Psi)\bigr|\le4q^2\,\dnorm{\Phi-\Psi}.
  \label{eq:ideal-linear}
\end{equation}
\end{lemma}

\proofidea Let $\delta=\dnorm{\Phi-\Psi}$. We first average over $L_\star$ via the Weingarten formula (Corollary~2.4 of~\cite{CS06}). This expectation contracts the environment indices and expresses $p(\mathcal{E})\in[0,1]$, for every channel $\mathcal{E}:\mathcal{L}(X)\to\mathcal{L}(B)$, as a polynomial of degree at most $2q$ in the Choi matrix $C_{\mathcal{E}}$. Next, we decompose $\Phi-\Psi=\frac{\delta}{2}(\Lambda_0-\Lambda_1)$ for two channels $\Lambda_0,\Lambda_1$ (\cref{lem:ideal-linear-diff}, derived from the dual semidefinite program in Section~3.2 of~\cite{Wat13}). Setting $a=\delta/(2+\delta)$ gives $(1-a)\Phi+a\Lambda_1=(1-a)\Psi+a\Lambda_0$, which connects $\Phi$ to $\Psi$ by two line segments inside the set of channels. Along each segment, $p$ is a bounded single-variable polynomial of degree at most $2q$. Markov's inequality for bounded-degree polynomials~\cite{NS94,BE95} bounds its derivative by $4q^2$, and integrating across both segments yields \cref{eq:ideal-linear} (\cref{app:converse}).

Combining \cref{lem:ideal-coupling,lem:ideal-linear} bounds the $q$-query distinguishing advantage between $\mathcal{I}_{\Phi_0,e}$ and $\mathcal{I}_{\Phi_1,e}$ by $\min\{3q\sqrt{\delta},4q^2\delta\}$ for $\delta=\dnorm{\Phi_0-\Phi_1}$ and $2^e\ge2|X||B|$. The linear bound $4q^2\delta$ is smaller when $\delta<9/(16q^2)$, whereas $3q\sqrt{\delta}$ exceeds~$1$ for larger $\delta$. For randomized programs, correctness holds only in expectation over~$K$. Since any acceptance probability changes by at most~$1$, a fixed-program shift of $\min\{1,4q^2\delta_K\}$ is at most $2q\sqrt{\delta_K}$ for all $\delta_K\ge 0$. Cauchy--Schwarz then gives
\[
  \E_K\min\{1,4q^2\delta_K\} \le 2q\,\E_K\sqrt{\delta_K} \le 2q\sqrt{\E_K\delta_K}.
\]
This square-root bound converts expected correctness $\E_K\delta_K=\negl(\lambda)$ into negligible average simulation error in \cref{prop:converse}(i).

We now state our converse for any correct classical obfuscator (\cref{def:models,def:correctness}) for a circuit class~$\mathcal{C}$. For an obfuscated program $K$ of $D\in\mathcal{C}$, we set $\delta_K=\dnorm{\Psi_{D,K}-\Phi_D}$ and define
\[
  \mu_{\Phi_D} = \max\bigl\{1,\opnorm{\Phi_D(I_X)}\bigr\} \le |X|,
  \qquad
  \opnorm{\Phi_D(I_X)} = |X|\,\lambda_{\max}\!\bigl(\Phi_D(I_X/|X|)\bigr) \in \bigl[|X|/|B|,\,|X|\bigr].
\]
This parameter measures how strongly $\Phi_D$ concentrates its output and governs how often two queries to $\mathcal{I}_{\Phi_D,e'}$ collide on a row of~$L_\star$. It equals~$1$ for unitary channels and completely depolarizing channels with $|X|=|B|$, and reaches~$|X|$ for state-preparation channels.

\begin{theorem}[Implementing $\mathcal{I}_{\Phi,e'}$ from any correct classical obfuscator; Theorem~B(2)]\label{prop:converse}
Let $\mathcal{C}$ be a circuit class and consider any correct classical obfuscator for $\mathcal{C}$ (\cref{def:models,def:correctness}). For every efficiently computable, polynomially bounded environment size~$e'$, there are quantum polynomial-time algorithms $\mathsf{PR}$ and $\mathsf{PR}_{\mathrm{unit}}$ that depend only on $\lambda$, $e'$, the circuit parameters, and the evaluation algorithm.

Let $D\in\mathcal{C}$, and consider any (possibly unbounded) distinguisher that receives an obfuscated program $K$ of~$D$ with oracle access, makes $q=\poly(\lambda)$ further queries, and outputs a bit. Compare its acceptance probability when those $q$ queries are answered by the algorithm given $K$ against when they are answered by an independent instance of $\mathcal{I}_{\Phi_D,e'}$:
\begin{enumerate}[label=(\roman*)]
\item If $2^{e'} \ge |X||B|$, then the path-recording algorithm $\mathsf{PR}$ has distinguishing advantage at most
\[
  \min\bigl\{O(q\,\E_K\sqrt{\delta_K}),\,O(q^2\,\E_K\delta_K)\bigr\}
  + O\bigl(q^2\sqrt{\mu_{\Phi_D}/2^{e'}}\bigr)
  + \negl(\lambda).
\]
In particular, this bound applies at the prescribed environment size $e'=e$ and is negligible whenever $e' - n_X = \omega(\log\lambda)$.
\item If $\Phi_D(\rho) = U\rho U^\dagger$ is a unitary channel ($n_X = n_B$), then for every $e' \ge 0$, the decontrolled-inversion algorithm $\mathsf{PR}_{\mathrm{unit}}$ has distinguishing advantage at most $5q\,\E_K\delta_K + \negl(\lambda)$, which is negligible without requiring $e' - n_X = \omega(\log\lambda)$.
\end{enumerate}
\end{theorem}

Every correct classical obfuscator thus grants efficient access to $\mathcal{I}_{\Phi_D,e'}$ whenever $e'-n_X=\omega(\log\lambda)$, and at every $e'\ge 0$ when $\Phi_D$ is unitary.

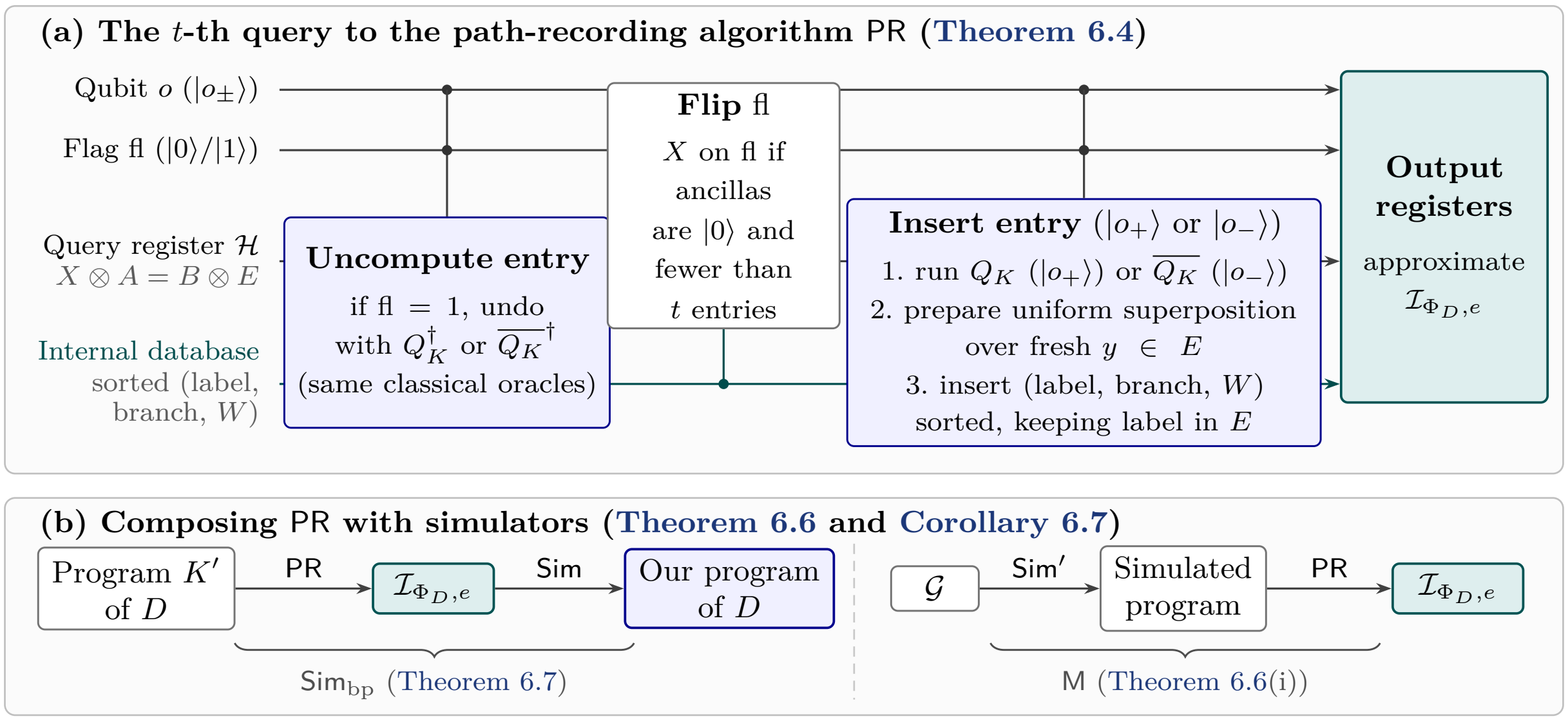
\begin{figure}[tbp]
\centering
\begin{tikzpicture}[x=1cm,y=1cm,font=\footnotesize,
  panel/.style={draw=black!25,line width=0.5pt,fill=black!1.5,rounded corners=3pt},
  box/.style={draw=black!55,line width=0.55pt,fill=white,rounded corners=2pt,inner xsep=4pt,inner ysep=3pt,align=center},
  bluebox/.style={box,draw=blue!55!black,fill=blue!6},
  tealbox/.style={box,draw=teal!60!black,fill=teal!7},
  tealstrong/.style={box,draw=teal!65!black,line width=0.7pt,fill=teal!13},
  conn/.style={line width=0.6pt,draw=black!75},
  warr/.style={-{Stealth[length=4.5pt,width=3.2pt]},line width=0.6pt,draw=black!75},
  albl/.style={font=\scriptsize,align=center,inner sep=1.5pt},
  brc/.style={decorate,decoration={brace,amplitude=4pt,mirror},line width=0.55pt,black!70}
]
\draw[panel] (0,0) rectangle (16.0,4.80);
\node[anchor=west,font=\footnotesize\bfseries] at (0.22,4.52) {(a) The $t$-th query to the path-recording algorithm $\mathsf{PR}$ (\hyperref[prop:converse]{Theorem~\ref*{prop:converse}})};

\def\yO{3.94}
\def\yFl{3.32}
\def\yH{2.18}
\def\yT{0.92}

\node[anchor=east,font=\scriptsize,align=right] at (2.75,\yO)  {Qubit $o$ ($\ket{o_\pm}$)};
\node[anchor=east,font=\scriptsize,align=right] at (2.75,\yFl) {Flag $\mathrm{fl}$ ($\ket{0}/\ket{1}$)};
\node[anchor=east,font=\scriptsize,align=right] at (2.75,\yH)  {Query register $\mathcal{H}$\\[-1pt]{\color{black!65}$X\otimes A=B\otimes E$}};
\node[anchor=east,font=\scriptsize,align=right,text=teal!60!black] at (2.75,\yT) {Internal database\\[-1pt]{\color{black!65}sorted (label,}\\[-1.5pt]{\color{black!65}branch, $W$)}};

\node[tealstrong,minimum width=2.12cm,minimum height=3.40cm,text width=1.96cm,inner xsep=2.2pt] (out) at (14.78,2.43)
  {\textbf{Output}\\[-0.5pt]\textbf{registers}\\[4pt]
   {\scriptsize approximate}\\[-0.5pt]{\scriptsize $\mathcal I_{\Phi_D,e}$}};

\draw[warr] (2.82,\yO)  -- (out.west |- 0,\yO);
\draw[warr] (2.82,\yFl) -- (out.west |- 0,\yFl);
\draw[warr] (2.82,\yH)  -- (out.west |- 0,\yH);
\draw[warr,draw=teal!60!black] (2.82,\yT) -- (out.west |- 0,\yT);

\node[bluebox,minimum width=3.20cm,minimum height=2.16cm,text width=3.06cm] (Q1) at (4.54,1.55)
  {\textbf{Uncompute entry}\\[2pt]
   {\scriptsize if $\mathrm{fl}=1$, undo}\\[-0.5pt]
   {\scriptsize with $Q_K^\dagger$ or $\overline{Q_K}^\dagger$}\\[-0.5pt]
   {\scriptsize (same classical oracles)}};

\node[box,minimum width=2.24cm,minimum height=1.56cm,text width=2.10cm] (Nt) at (7.38,2.75)
  {\textbf{Flip $\mathrm{fl}$}\\[1.5pt]
   {\scriptsize $X$ on $\mathrm{fl}$ if}\\[-0.5pt]
   {\scriptsize ancillas are $\ket{0}$ and}\\[-0.5pt]
   {\scriptsize fewer than $t$ entries}};

\node[bluebox,minimum width=4.76cm,minimum height=2.16cm,text width=4.58cm] (Q2) at (11.08,1.55)
  {\textbf{Insert entry} ($\ket{o_+}$ or $\ket{o_-}$)\\[2pt]
   {\scriptsize 1.\ run $Q_K$ ($\ket{o_+}$) or $\overline{Q_K}$ ($\ket{o_-}$)}\\[-0.5pt]
   {\scriptsize 2.\ prepare uniform superposition}\\[-1pt]
   {\scriptsize over fresh $y\in E$}\\[-0.5pt]
   {\scriptsize 3.\ insert (label, branch, $W$)}\\[-1pt]
   {\scriptsize sorted, keeping label in $E$}};

\fill[black!80] (4.54,\yO) circle (1.5pt);
\draw[conn] (4.54,\yO) -- (Q1.north);
\fill[black!80] (4.54,\yFl) circle (1.5pt);

\fill[teal!60!black] (7.38,\yT) circle (1.5pt);
\draw[conn,draw=teal!60!black] (7.38,\yT) -- (Nt.south);

\fill[black!80] (11.08,\yO) circle (1.5pt);
\draw[conn] (11.08,\yO) -- (Q2.north);
\fill[black!80] (11.08,\yFl) circle (1.5pt);

\draw[panel] (0,-2.48) rectangle (16.0,-0.25);
\node[anchor=west,font=\footnotesize\bfseries] at (0.22,-0.52) {(b) Composing $\mathsf{PR}$ with simulators (\hyperref[thm:characterization]{Theorem~\ref*{thm:characterization}} and \hyperref[cor:best-possible]{Corollary~\ref*{cor:best-possible}})};

\node[box,minimum width=1.82cm] (b1) at (1.35,-1.18) {Program $K'$\\[-1pt]of~$D$};
\node[tealstrong,minimum width=1.24cm] (b2) at (4.40,-1.18) {$\mathcal{I}_{\Phi_D,e}$};
\node[bluebox,line width=0.7pt,minimum width=1.74cm] (b3) at (7.44,-1.18) {Our program\\[-1pt]of~$D$};

\draw[warr] (b1.east) -- node[above=1.5pt,albl]{$\mathsf{PR}$} (b2.west);
\draw[warr] (b2.east) -- node[above=1.5pt,albl]{$\mathsf{Sim}$} (b3.west);
\draw[brc] (2.36,-1.74) -- (6.46,-1.74) node[midway,below=6pt,albl]{$\mathsf{Sim}_{\mathrm{bp}}$ (\cref{cor:best-possible})};

\draw[densely dashed,black!22,line width=0.5pt] (8.72,-0.72) -- (8.72,-2.32);

\node[box,minimum width=0.90cm] (c1) at (9.55,-1.18) {$\mathcal{G}$};
\node[box,minimum width=1.34cm] (c2) at (12.10,-1.18) {Simulated\\[-1pt]program};
\node[tealstrong,minimum width=1.34cm] (c3) at (14.92,-1.18) {$\mathcal{I}_{\Phi_D,e}$};

\draw[warr] (c1.east) -- node[above=1.5pt,albl]{$\mathsf{Sim}'$} (c2.west);
\draw[warr] (c2.east) -- node[above=1.5pt,albl]{$\mathsf{PR}$} (c3.west);
\draw[brc] (10.12,-1.74) -- (14.12,-1.74) node[midway,below=6pt,albl]{$\mathsf{M}$ (\cref{thm:characterization}(i))};
\end{tikzpicture}
\caption{(a)~The $t$-th query to $\mathsf{PR}$ at $e'=e$ with control $\ket{1}$ (\cref{app:converse}). Flag $\mathrm{fl}$ controls uncomputing and inserting sorted database entries under fresh labels $y\in E$. The central $X$ gate flips $\mathrm{fl}$ only when ancillas are $\ket{0}$ and fewer than $t$ entries are recorded, which keeps the database within $\mathcal{L}_{\le t}$ and approximates $\mathcal{R}(G((I\otimes L_\star)V))$ within the bound of \cref{prop:converse}(i). (b)~Left ($D_0=D$): $\mathsf{Sim}\circ\mathsf{PR}$ forms $\mathsf{Sim}_{\mathrm{bp}}$ (\cref{cor:best-possible}). Right: $\mathsf{PR}\circ\mathsf{Sim}'$ forms $\mathsf{M}$ (\cref{thm:characterization}(i)).}
\label{fig:converse-bestpossible}
\end{figure}

\proofidea[Proof idea of \cref{prop:converse}] We purify evaluation into a unitary $Q_K$ dilating $\Psi_{D,K}$ into $B\otimes W$. Its inverse, complex conjugate, and controlled versions query only the real-valued classical oracles of~$K$ (\cref{def:models}). Adapting the path-recording oracle of Ma and Huang~\cite{MH25} and the conjugate path-recording oracle of Schuster et al.~\cite{SMLBH25} (a unitary analogue of compressed oracles~\cite{Zha19}), $\mathsf{PR}$ stores workspace states in a sorted database indexed by distinct $e'$-bit labels in~$E'$ and branch tags $s\in\{+,-\}$. It runs in polynomial time without an advance query bound and places $X,B,E'$ by a fixed qubit permutation shared across both branches. Before the $t$-th query, $\mathsf{PR}$ holds at most $t-1$ recorded entries in $t$ database positions and conjugates a central flag-flip gate on $\mathrm{fl}$ by controlled insertion (\cref{fig:converse-bestpossible}(a)). Checking that ancillas are $\ket{0}$ and fewer than $t$ entries are recorded prevents insertion on $\mathrm{fl}=\ket{0}$ from overflowing the $t$ positions. On $\mathrm{fl}=\ket{1}$, uncomputing a matched entry vacates a position before the check, so the subspace $\mathcal{L}_{\le t}$ of databases of size at most $t$ remains invariant.

For~(i), we first replace $\Psi_{D,K}$ by $\Phi_D$ inside $\mathsf{PR}$. Before gate synthesis, expanding the $q$-query execution over computational-basis paths outside $W$ pairs workspace vectors into Choi-matrix inner products. The acceptance probability is therefore a polynomial of degree at most $2q$ in $C_{\Psi_{D,K}}$ regardless of $\dim W$. By Markov's inequality for bounded-degree polynomials~\cite{NS94,BE95}, switching to $\Phi_D$ changes acceptance by at most $\min\{1,4q^2\delta_K\}\le 2q\sqrt{\delta_K}$.

We next compare $\mathsf{PR}$ on a minimal Stinespring dilation $F_+ = \sum_{j=1}^r F_{+,j}\otimes\ket{\eta_{+,j}}$ of $\Phi_D$ ($r\le d=2^{e'}$, with $\ket{\eta_{-,j}}=\overline{\ket{\eta_{+,j}}}$) against $\mathcal{I}_{\Phi_D,e'}$. Write $L_{\star,+}=L_\star$ and $L_{\star,-}=\overline{L_\star}$. We map each size-$k$ database state on a tagged label set $\tau$ to a function of $L_\star\in U(d)$ by
\[
  \mathcal{M}\!\left(\bigotimes_{y\in\tau}\ket{\eta_{s_y, j_y}}\right)
  = \sqrt{d(d-1)\cdots(d-k+1)} \prod_{y\in\tau} (L_{\star,s_y})_{y j_y},
\]
extended by $1$ on the empty database and by the identity on all other registers. Under the Haar inner product over $L_\star$, this linear map has operator norm at most~$1$. Comparing the ideal and path-recording query unitaries under $\mathcal{M}$ across $q$ queries bounds the row-collision error by $O(q^2\sqrt{\mu_{\Phi_D}/2^{e'}})$ (\cref{app:converse}).

For~(ii), when $\Phi_D(\rho)=U\rho U^\dagger$ is unitary, $Q_K$ leaves a workspace state that is nearly independent of the input. We evaluate $Q_K$ once on $\ket{0^{n_X}}$ to prepare this workspace state. Applying $Q_K^\dagger$ and $\overline{Q_K}^\dagger$ then inverts $U$ and $\overline{U}$ within diamond distance $4\delta_K$. This step uses the purified circuit $Q_K$ rather than black-box channel access alone. For general channels, Theorem~7.1 and Corollary~7.8 of Goldin~\cite{Gol26} separate the two models. We combine these uncontrolled forward and inverse channels with the decontrolling reduction in Theorem~1.1 of Tang and Wright~\cite{TW25} and stateful simulation of Haar-random unitaries~\cite{GY25,FLMNW26} to obtain $\mathsf{PR}_{\mathrm{unit}}$ (\cref{app:converse}).

In \cref{app:conv-haar,rem:conv-env-lower}, we extend \cref{prop:converse}(i) to every publicly computable, polynomially bounded $e'$ with $2^{e'}\ge r_{\Phi_D}$ (the Kraus rank of $\Phi_D$), where $\mathsf{PR}$ succeeds if and only if $\opnorm{\Phi_D(I_X)}/2^{e'}=\negl(\lambda)$. We next show that smaller environments grant stronger access and that the threshold $e'-n_X=\omega(\log\lambda)$ in \cref{prop:converse}(i) is tight in the worst case over channels.

\begin{proposition}[Environment-size threshold]\label{prop:env-body}
Let $e'$ and $e$ be publicly computable, polynomially bounded environment sizes with $2^{e'}\ge |X||B|$.
\begin{enumerate}[label=(\roman*)]
\item Whenever $e\ge e'$, $\mathcal{I}_{\Phi,e'}$ implements $\mathcal{I}_{\Phi,e}$ in quantum polynomial time with negligible error against any polynomial-query distinguisher.
\item Suppose $e'\ge\lambda$, $n_B\ge 1$, and $|X|/2^{e'}$ is non-negligible. For public circuit bounds large enough for the binary measurements of \cref{prop:environment-separation}, that family admits a perfectly correct classical obfuscator (an unconditional classical iO) in the classical oracle model with the following property. No polynomial-query algorithm given an obfuscated program (or given the public parameters and oracle access to $\mathcal{I}_{\Phi_D,e}$ for $e>e'$) can simulate two queries to $\mathcal{I}_{\Phi_D,e'}$ against all efficient distinguishers.
\end{enumerate}
\end{proposition}

\proofidea For~(i), we pad the $e'$-qubit dilation with $e-e'$ ancillas in $\ket{0}$ and conjugate the $\mathrm{fl}=\ket{1}$ subspace by an independent Haar-random unitary on $E$ via stateful simulation of Haar-random unitaries~\cite{GY25,FLMNW26}. For~(ii), one $\ket{o_+}$ query and one $\ket{o_-}$ query to $\mathcal{I}_{\Phi_D,e'}$ share $L_\star$ and overlap with $\ket{\Omega_d}=d^{-1/2}\sum_{a\in[d]}\ket{a,a}$ ($d=2^{e'}$) with weight proportional to $|X|/2^{e'}$. Hidden-location programs in the classical oracle model and sign-randomized dilations in a larger environment $E$ cannot reproduce this two-query correlation in polynomially many queries (\cref{thm:env,prop:environment-separation,prop:environment-transfer} in \cref{app:conv-env}).

\subsection{Characterization and best-possible obfuscation}\label{sec:characterization}

Let $\mathcal{G},\mathcal{G}'$ be ideal functionalities for a circuit class $\mathcal{C}$ (\cref{def:sim-security}). We say that $\mathcal{G}'$ \emph{can be implemented from} $\mathcal{G}$ if a single quantum polynomial-time algorithm, given $1^\lambda$, the circuit parameters of $D\in\mathcal{C}$, and access to $\mathcal{G}$ for $D$, answers polynomially many queries indistinguishably from $\mathcal{G}'$ for $D$ against every adversary in $\mathcal{X}$ (\cref{sec:models}).

\begin{theorem}[Characterization of achievable ideal functionalities; Theorem~B(3)]\label{thm:characterization}
Let $\mathcal{C}$ be a class of circuits and $\mathcal{G}$ an ideal functionality for $\mathcal{C}$.
\begin{enumerate}[label=(\roman*)]
\item Unconditionally, if some correct classical obfuscator for $\mathcal{C}$ in any of the three models (\cref{def:models}) satisfies simulation-based security relative to $\mathcal{G}$, then $\mathcal{I}_{\Phi,e}$ can be implemented from $\mathcal{G}$.
\item Under the assumptions of \cref{thm:main}, if $\mathcal{I}_{\Phi,e}$ can be implemented from $\mathcal{G}$, then our obfuscator in the classical oracle model (\cref{fig:program,thm:main}), restricted to $\mathcal{C}$, satisfies simulation-based security relative to $\mathcal{G}$.
\end{enumerate}
\end{theorem}

Together with \cref{thm:sim-ideal}, \cref{thm:characterization} shows that $\mathcal{I}_{\Phi,e}$ can be implemented from every ideal functionality achievable by a correct classical obfuscator, and that our obfuscator achieves $\mathcal{I}_{\Phi,e}$. Zhandry~\cite{Zha25} obtains an analogous characterization for uncontrolled access to unitary oracles.

\begin{proof}
In both parts, when we compose an adversary in $\mathcal{X}$ with a quantum polynomial-time query simulator, we obtain an adversary in $\mathcal{X}$ with the circuit parameters appended to its classical advice.

\proofstage{Proof of~(i)} Let $\mathsf{Sim}'$ be the simulator of the given correct classical obfuscator relative to $\mathcal{G}$, and let $\mathsf{PR}$ be the path-recording algorithm of \cref{prop:converse}(i) at environment size~$e$. Given $1^\lambda$, the circuit parameters of $D\in\mathcal{C}$, and access to $\mathcal{G}$, our algorithm $\mathsf{M}$ runs $\mathsf{Sim}'$ to obtain a public string. It then answers queries via $\mathsf{PR}$ on that string while forwarding the oracle queries of $\mathsf{PR}$ to $\mathsf{Sim}'$ (\cref{fig:converse-bestpossible}(b)). For any $\mathcal{A}\in\mathcal{X}$ making $q=\poly(\lambda)$ queries and an obfuscated program $K'$ of $D$, we pass through two hybrids:
\[
  \mathsf{M}^{\mathcal{G}}
  \;\approx\;
  \mathsf{PR}(K')
  \;\approx\;
  \mathcal{I}_{\Phi_D,e}.
\]
Since $\mathsf{PR}$ makes only oracle queries as in \cref{def:models}, composing $\mathcal{A}$ with $\mathsf{PR}$ gives an adversary in $\mathcal{X}$, so the first step has negligible error by \cref{def:sim-security}. By \cref{prop:converse}(i), correctness, and $|X|/2^e \le 2^{-\lambda}$, the second step has error at most $O(q\,\E_{K'}\sqrt{\delta_{K'}})+O(q^2\sqrt{|X|/2^e})+\negl(\lambda)=\negl(\lambda)$.

\proofstage{Proof of~(ii)} Let $\mathsf{M}$ implement $\mathcal{I}_{\Phi,e}$ from $\mathcal{G}$, and let $\mathsf{Sim}$ be the simulator of \cref{thm:sim-ideal}. We define $\mathsf{Sim}''$ to run $\mathsf{Sim}$ and answer its ideal queries using $\mathsf{M}$, which gives a quantum polynomial-time simulator relative to $\mathcal{G}$. For any $\mathcal{A}\in\mathcal{X}$, \cref{thm:sim-ideal} replaces the obfuscated program of $D$ by $\mathsf{Sim}$ querying $\mathcal{I}_{\Phi_D,e}$ with negligible error. Composing $\mathcal{A}$ with $\mathsf{Sim}$ gives an adversary in $\mathcal{X}$, so replacing $\mathcal{I}_{\Phi_D,e}$ by $\mathsf{M}$ querying $\mathcal{G}$ also changes acceptance negligibly.
\end{proof}

In Definition~5 of~\cite{GR07}, Goldwasser and Rothblum call an obfuscator best possible if everything efficiently learnable from its output can also be learned from any other program of similar size with the same functionality. We prove an analogue in the classical oracle model by composing $\mathsf{Sim}$ with $\mathsf{PR}$ (\cref{fig:converse-bestpossible}(b)).

\begin{corollary}[Best-possible classical obfuscation; Theorem~B(3)]\label{cor:best-possible}
Under the assumptions of \cref{thm:main}, for every correct classical obfuscator $\mathsf{Obf}'$ for a circuit class $\mathcal{C}'$ in any of the three models of \cref{def:models}, there is a quantum polynomial-time algorithm $\mathsf{Sim}_{\mathrm{bp}}$ that depends only on the evaluation algorithm of $\mathsf{Obf}'$.

Let $D \in \mathcal{C}'$, and let $D_0$ be any circuit with the same input and output qubit counts as $D$ and $\dnorm{\Phi_{D_0}-\Phi_D} = \negl(\lambda)$. Given $1^\lambda$, the circuit parameters of $D$ and $D_0$, and an obfuscated program $K'$ of $D$ produced by $\mathsf{Obf}'$ (with oracle access, if any), $\mathsf{Sim}_{\mathrm{bp}}$ outputs a public string and answers queries indistinguishably from an obfuscated program of $D_0$ produced by our obfuscator (\cref{fig:program,thm:main}) against every adversary in $\mathcal{X}$ making polynomially many queries.
\end{corollary}

\begin{proof}
Let $e_0$ be the prescribed environment size of \cref{sec:chan-to-unitary} for $D_0$. Since $D$ and $D_0$ share input and output qubit counts, we have $2^{e_0} \ge |X||B|$ and $|X|/2^{e_0} \le 2^{-\lambda}$. Let $\mathsf{PR}$ be the path-recording algorithm of \cref{prop:converse}(i) for $\mathsf{Obf}'$ with $e_0$ environment qubits and register positions matching $D_0$. We define $\mathsf{Sim}_{\mathrm{bp}}$ to run $\mathsf{Sim}$ of \cref{thm:sim-ideal} for $D_0$ while answering its ideal queries via $\mathsf{PR}$ on~$K'$ (\cref{fig:converse-bestpossible}(b)).

Fix any adversary $\mathcal{A}\in\mathcal{X}$ making $q=\poly(\lambda)$ queries, so $\mathsf{Sim}$ makes $q'\le 2q$ ideal queries (\cref{thm:sim-ideal}). Writing $\mathsf{Obf}(D_0)$ for our obfuscated program of $D_0$ and setting $\delta=\dnorm{\Phi_{D_0}-\Phi_D}$, we pass from $\mathsf{Obf}(D_0)$ to $\mathsf{Sim}_{\mathrm{bp}}(K')=\mathsf{Sim}^{\mathsf{PR}(K')}$ in three steps:
\[
  \mathsf{Obf}(D_0)
  \;\approx\;
  \mathsf{Sim}^{\mathcal{I}_{\Phi_{D_0},e_0}}
  \;\approx\;
  \mathsf{Sim}^{\mathcal{I}_{\Phi_D,e_0}}
  \;\approx\;
  \mathsf{Sim}^{\mathsf{PR}(K')}.
\]
First, \cref{thm:sim-ideal} replaces $\mathsf{Obf}(D_0)$ by $\mathsf{Sim}$ querying $\mathcal{I}_{\Phi_{D_0},e_0}$ with negligible error. Second, \cref{lem:ideal-coupling}(iv) switches the oracle from $\mathcal{I}_{\Phi_{D_0},e_0}$ to $\mathcal{I}_{\Phi_D,e_0}$ across $q'$ queries with error at most $3q'\sqrt{\delta}=\negl(\lambda)$. Third, \cref{prop:converse}(i) replaces $\mathcal{I}_{\Phi_D,e_0}$ by $\mathsf{PR}$ on~$K'$ with error at most $O(q'\,\E_{K'}\sqrt{\delta_{K'}})+O((q')^2\sqrt{|X|/2^{e_0}})+\negl(\lambda)$, which is negligible by correctness of $\mathsf{Obf}'$ and $|X|/2^{e_0}\le 2^{-\lambda}$. Summing the three bounds completes the proof.
\end{proof}

Unlike Definition~5 of Goldwasser and Rothblum~\cite{GR07}, \cref{cor:best-possible} allows oracle access, different resource bounds, negligibly close channels, and averaging over $K'$.

\subsection{Removing conjugate queries with a small quantum state}\label{qs:sec:shortstate}

The quantum obfuscated program of Huang and Tang~\cite{HT26} uses a polynomial-size quantum state to achieve ideal obfuscation without conjugate queries. Classical programs cannot avoid conjugate queries (\cref{cor:no-conj-imposs}). We now determine how many qubits are needed when a reusable quantum state is returned after each evaluation. Under quantum-query-secure pseudorandom functions in the classical oracle model, $s=O(\log\lambda)$ qubits do not suffice (\cref{qs:thm:lower}). Conversely, under post-quantum one-way functions alone, one $s$-qubit stabilizer state suffices for every efficiently computable, polynomially bounded $s=\omega(\log\lambda)$ (\cref{qs:thm:upper}).

\begin{definition}[Obfuscator with a quantum state]\label{qs:def:obfuscator}
Let $\mathcal{C}$ be a circuit class and let $s=s(\lambda)$ be polynomially bounded. An \emph{obfuscator with a quantum state of $s$ qubits} for $\mathcal{C}$ in the classical oracle model is a pair of quantum polynomial-time algorithms $(\mathsf{Obf},\mathsf{Eval})$ modifying \cref{def:obfuscator,def:models} as follows. On $(1^\lambda,D)$, $\mathsf{Obf}$ outputs a classical component $K$ (\cref{def:models}) and an $s(\lambda)$-qubit register $S$ in conditional state $\tau_K$. On $1^\lambda$, the public string of $K$, input register $X$, and state register $S$, $\mathsf{Eval}$ queries the oracles of $K$, outputs register $B$, and returns~$S$. One evaluation with fresh ancillas implements a channel $\Psi_{D,K} : \mathcal{L}(X\otimes S)\to\mathcal{L}(B\otimes S)$.
\begin{enumerate}[label=(\arabic*)]
\item The obfuscator is \emph{correct} if for every polynomial-size sequence $D_\lambda\in\mathcal{C}$, as channels from $X$ to $B\otimes S$,
\[
  \E_K\,\dnorm{\Psi_{D_\lambda,K}(\,\cdot\otimes\tau_K)-\Phi_{D_\lambda}(\cdot)\otimes\tau_K}\le\negl(\lambda).
\]
\item It satisfies \emph{simulation-based security} relative to an ideal functionality if \cref{def:sim-security} holds when the adversary receives $S$, the public string of $K$, and oracle access to $K$, while the simulator outputs a public string and an $s(\lambda)$-qubit register before answering queries.
\end{enumerate}
\end{definition}

Below, $\mathcal{I}^{+}_{\Phi,e}$ and $\mathsf{Ideal}_{\lambda,p,\Phi}$ denote the two functionalities without conjugate queries from \cref{sec:separation}, with $p=(n_X,n_B,w_{\mathrm{HT}},s_{\mathrm{HT}})$ and $w_{\mathrm{HT}}\ge n_X+2n_B$.

\begin{theorem}[Lower bound on the number of qubits without conjugate queries]\label{qs:thm:lower}
Assume quantum-query-secure pseudorandom functions against $\mathcal{X}$ exist, and let $\mathcal{O}$ be either $\mathcal{I}^{+}_{\Phi,e}$ or $\mathsf{Ideal}_{\lambda,p,\Phi}$ (\cref{sec:separation}). Consider any correct obfuscator with a quantum state of $s$ qubits (\cref{qs:def:obfuscator}) for a circuit class with common circuit parameters containing the phase-state circuits of \cref{eq:phasestates} for all $b$ and $k$.
\begin{enumerate}[label=(\roman*)]
\item There is an adversary in $\mathcal{X}$ that, given an obfuscation of the circuit $D$ preparing $\ket{\psi_{b,k}}$, runs evaluation once and its complex conjugate once on~$S$. It accepts with probability $\tfrac12+(1-b)\,2^{-s-1}$, up to additive error at most
\[
  \E_K\,\dnorm{\Psi_{D,K}(\,\cdot\otimes\tau_K)-\Phi_D(\cdot)\otimes\tau_K}.
\]
\item If the obfuscator satisfies simulation-based security relative to $\mathcal{O}$, then $2^{-s(\lambda)}$ is negligible, so $s(\lambda)=\omega(\log\lambda)$.
\end{enumerate}
\end{theorem}

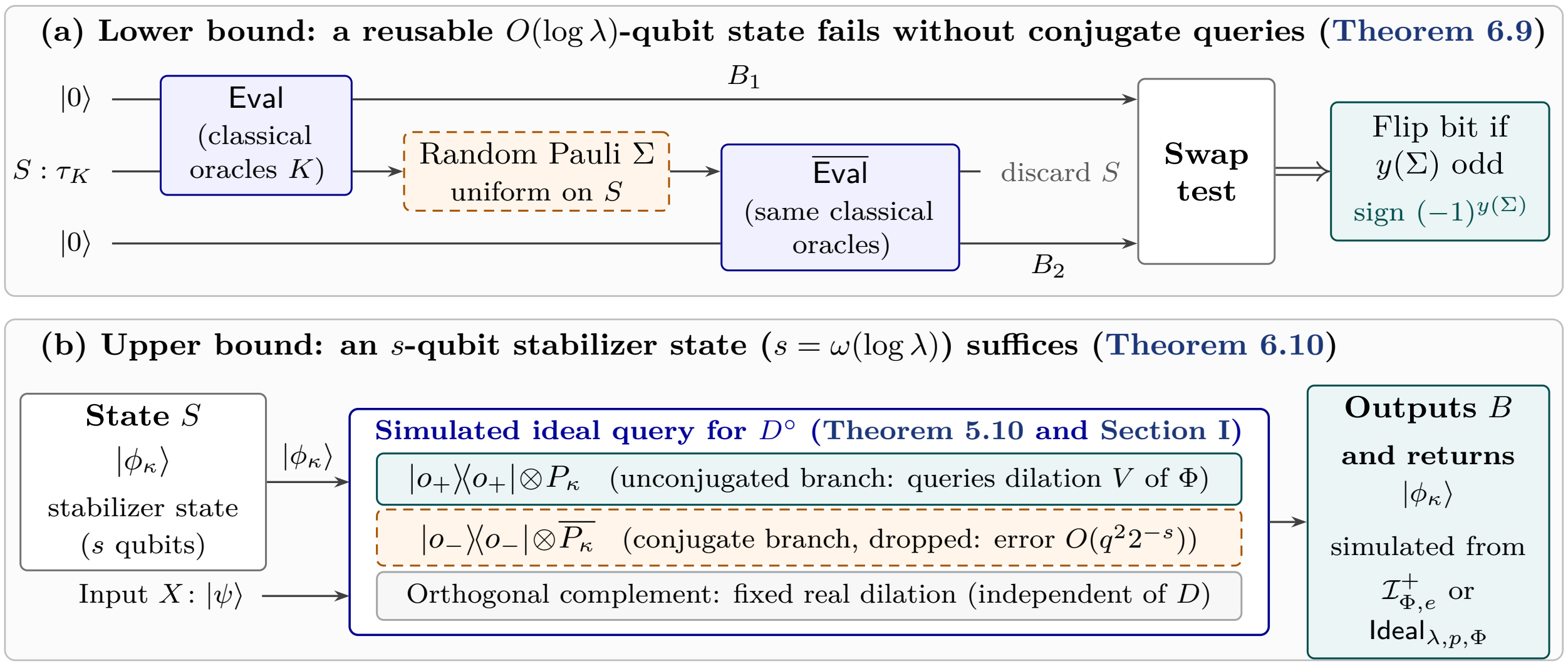
\begin{figure}[tbp]
\centering
\resizebox{\linewidth}{!}{\begin{tikzpicture}[x=1cm,y=1cm,font=\footnotesize,
  panel/.style={draw=black!25,line width=0.5pt,fill=black!1.5,rounded corners=3pt},
  box/.style={draw=black!55,line width=0.55pt,fill=white,rounded corners=2pt,inner xsep=4pt,inner ysep=3pt,align=center},
  bluebox/.style={box,draw=blue!55!black,fill=blue!6},
  tealbox/.style={box,draw=teal!60!black,fill=teal!8},
  warnbox/.style={box,draw=orange!65!black,fill=orange!8,densely dashed},
  warr/.style={-{Stealth[length=4.5pt,width=3.2pt]},line width=0.6pt,draw=black!75},
  cln/.style={double,double distance=1.5pt,-{Implies},line width=0.55pt,draw=black!75},
  ln/.style={line width=0.6pt,draw=black!75},
  albl/.style={font=\scriptsize,align=center,inner sep=1.5pt}
]
\draw[panel] (0,0) rectangle (16.0,2.98);
\node[anchor=west,font=\footnotesize\bfseries] at (0.22,2.70) {(a) Lower bound: a reusable $O(\log\lambda)$-qubit state fails without conjugate queries (\hyperref[qs:thm:lower]{Theorem~\ref*{qs:thm:lower}})};

\node[anchor=east,font=\scriptsize] at (1.04,2.02) {$\ket{0}$};
\node[anchor=east,font=\scriptsize] at (1.04,1.28) {$S:\tau_K$};
\node[anchor=east,font=\scriptsize] at (1.04,0.54) {$\ket{0}$};

\node[bluebox,minimum width=1.96cm,text width=1.68cm,minimum height=1.22cm] (ev1) at (2.58,1.65) {$\mathsf{Eval}$\\[-1pt]{\scriptsize (classical}\\[-2pt]{\scriptsize oracles $K$)}};
\node[warnbox,minimum width=2.72cm,text width=2.44cm,minimum height=0.72cm] (sig) at (5.46,1.28) {Random Pauli $\Sigma$\\[-1pt]{\scriptsize uniform on $S$}};
\node[bluebox,minimum width=2.44cm,text width=2.16cm,minimum height=1.22cm] (ev2) at (8.58,0.91) {$\overline{\mathsf{Eval}}$\\[-1pt]{\scriptsize (same classical}\\[-2pt]{\scriptsize oracles)}};
\node[box,minimum width=1.40cm,text width=1.12cm,minimum height=1.90cm] (swp) at (12.34,1.28) {\textbf{Swap}\\[-1pt]\textbf{test}};
\node[tealbox,minimum width=2.24cm,minimum height=1.42cm,text width=1.96cm] (dec) at (14.74,1.28)
  {Flip bit if\\[-1pt]$y(\Sigma)$ odd\\[2pt]{\scriptsize\color{teal!60!black}sign $(-1)^{y(\Sigma)}$}};

\draw[ln] (1.10,2.02) -- (ev1.west |- 0,2.02);
\draw[ln] (1.10,1.28) -- (ev1.west |- 0,1.28);
\draw[ln] (1.10,0.54) -- (ev2.west |- 0,0.54);

\draw[warr] (ev1.east |- 0,2.02) -- node[above=1.5pt,albl,pos=0.50]{$B_1$} (swp.west |- 0,2.02);
\draw[warr] (ev1.east |- 0,1.28) -- (sig.west);
\draw[warr] (sig.east) -- (ev2.west |- 0,1.28);
\draw[ln] (ev2.east |- 0,1.28) -- (10.02,1.28) node[right=2pt,font=\scriptsize,text=black!65]{discard $S$};
\draw[warr] (ev2.east |- 0,0.54) -- node[below=1.5pt,albl,pos=0.50]{$B_2$} (swp.west |- 0,0.54);
\draw[cln] (swp.east) -- (dec.west);

\draw[panel] (0,-3.74) rectangle (16.0,-0.24);
\node[anchor=west,font=\footnotesize\bfseries] at (0.22,-0.52) {(b) Upper bound: an $s$-qubit stabilizer state ($s=\omega(\log\lambda)$) suffices (\hyperref[qs:thm:upper]{Theorem~\ref*{qs:thm:upper}})};

\node[box,minimum width=2.40cm,minimum height=1.38cm,text width=2.24cm] (st) at (1.42,-1.91)
  {\textbf{State $S$}\\[1pt]$\ket{\phi_\kappa}$\\[2pt]{\scriptsize stabilizer state}\\[-1pt]{\scriptsize ($s$ qubits)}};

\draw[draw=blue!55!black,fill=white,line width=0.65pt,rounded corners=2.5pt] (3.54,-3.48) rectangle (12.98,-1.16);
\node[font=\scriptsize\bfseries,text=blue!60!black] at (8.26,-1.40) {Simulated ideal query for $D^\circ$ (\cref{lem:sim-model,app:shortstate})};

\node[tealbox,minimum width=8.88cm,minimum height=0.50cm] (br1) at (8.26,-1.88)
  {$\ket{o_+}\!\bra{o_+}\!\otimes\! P_\kappa$ \enspace{\scriptsize(unconjugated branch: queries dilation $V$ of $\Phi$)}};
\node[warnbox,minimum width=8.88cm,minimum height=0.50cm] (br2) at (8.26,-2.48)
  {$\ket{o_-}\!\bra{o_-}\!\otimes\!\overline{P_\kappa}$ \enspace{\scriptsize(conjugate branch, dropped: error $O(q^2 2^{-s})$)}};
\node[box,draw=black!35,fill=black!3,minimum width=8.88cm,minimum height=0.46cm,font=\scriptsize] (br3) at (8.26,-3.08)
  {Orthogonal complement: fixed real dilation (independent of $D$)};

\node[tealbox,minimum width=2.36cm,minimum height=2.32cm,text width=2.20cm] (res) at (14.62,-2.32)
  {\textbf{Outputs $B$}\\[2pt]{\scriptsize\textbf{and returns}}\\[-1pt]{\scriptsize\textbf{$\ket{\phi_\kappa}$}}\\[4pt]{\scriptsize simulated from}\\[1pt]{\scriptsize $\mathcal{I}^{+}_{\Phi,e}$ or $\mathsf{Ideal}_{\lambda,p,\Phi}$}};

\draw[warr] (st.east) -- node[above=1.5pt,albl]{$\ket{\phi_\kappa}$} (3.54,-1.91);
\node[anchor=east,font=\scriptsize] at (2.60,-3.08) {Input $X\colon \ket{\psi}$};
\draw[warr] (2.64,-3.08) -- (3.54,-3.08);
\draw[warr] (12.98,-2.32) -- (res.west);
\end{tikzpicture}}
\caption{(a)~By \cref{qs:eq:pauli}, the signed average over random $s$-qubit Pauli operators $\Sigma$ replaces $\tau_K$ with $2^{-s}\tau_K^\top$, which separates the two phase-state ensembles by $2^{-s-1}$ up to correctness error. (b)~In the simulator (\cref{lem:sim-model}) for $D^\circ$ with $P_\kappa=\ket{\phi_\kappa}\!\bra{\phi_\kappa}$, each ideal query acts via the unconjugated dilation $V$ of $\Phi$ on $\ket{o_+}\!\bra{o_+}\otimes P_\kappa$, via $\overline{V}$ on $\ket{o_-}\!\bra{o_-}\otimes\overline{P_\kappa}$, and via a fixed real dilation independent of $D$ on the orthogonal complement. Replacing $\overline{V}$ by that fixed real dilation drops conjugate queries at cost $O(q^2 2^{-s})$ across $q$ queries (\cref{qs:lem:branch}).}
\label{fig:shortstate-threshold}
\end{figure}

\proofidea Running $\overline{\mathsf{Eval}}$ directly requires the conjugate state $\overline{\tau_K}$, which the adversary does not hold. Instead, we design an adversary (\cref{fig:shortstate-threshold}(a)) that runs $\mathsf{Eval}$ on~$S$. It applies a uniformly random $s$-qubit Pauli operator $\Sigma\in\{I,X,Y,Z\}^{\otimes s}$ to~$S$ and runs $\overline{\mathsf{Eval}}$. It then performs a swap test on the two outputs and flips the outcome whenever the number $y(\Sigma)$ of Pauli-$Y$ factors in $\Sigma$ is odd. By the Pauli transpose identity
\begin{equation}
  4^{-s}\sum_{\Sigma\in\{I,X,Y,Z\}^{\otimes s}}(-1)^{y(\Sigma)}\,\Sigma M\Sigma=2^{-s}M^{\top}
  \qquad\text{for every operator $M$ on $s\ge0$ qubits,}
  \label{qs:eq:pauli}
\end{equation}
the signed expectation over $\Sigma$ replaces $\tau_K$ by $2^{-s}\tau_K^{\top}=2^{-s}\overline{\tau_K}$. Even though no single $\Sigma$ produces $\overline{\tau_K}$, this signed average separates $b=0$ from $b=1$ by $2^{-s-1}$ up to correctness error. Any efficient simulator querying $\mathcal{O}$ distinguishes $b=0$ from $b=1$ with negligible advantage (\cref{prop:separation}(ii)), so security forces $2^{-s(\lambda)}=\negl(\lambda)$ and $s(\lambda)=\omega(\log\lambda)$ (\cref{app:shortstate}).

For the matching upper bound, we combine our classical obfuscator (\cref{thm:main}) with one $s$-qubit stabilizer state carrying random quadratic phases. Setting $d = 2^s$, we sample independent uniform $a_j \in \mathbb{Z}_4$ ($1 \le j \le s$) and $b_{jk} \in \{0,1\}$ ($1 \le j < k \le s$), and for $\kappa = (a,b)$ we define
\begin{equation}
  F_\kappa(u) = \sum_{j=1}^s a_j u_j + 2\sum_{1\le j<k\le s} b_{jk} u_j u_k \pmod{4},
  \qquad
  \ket{\phi_\kappa} = d^{-1/2}\sum_{u\in\{0,1\}^s} i^{F_\kappa(u)}\ket{u}.
  \label{qs:eq:state}
\end{equation}
We prepare $\ket{\phi_\kappa}$ using Hadamard gates, single-qubit phase gates $\diag(1,i)$, and controlled-$Z$ gates. For uniform $\kappa$, the expected squared overlap of $\ket{\phi_\kappa}$ with $\ket{\overline{\phi_\kappa}}$ is $2^{-s}$. One copy therefore places negligible weight on the conjugate branch when $s=\omega(\log\lambda)$.

\begin{theorem}[Obfuscation with a stabilizer state of superlogarithmic size]\label{qs:thm:upper}
Assume the primitives of \cref{thm:main} against $\mathcal{X}$. Let $s(\lambda)=\omega(\log\lambda)$ be polynomially bounded and efficiently computable from $\lambda$. Let $w_{\mathrm{HT}}$ in $p=(n_X,n_B,w_{\mathrm{HT}},s_{\mathrm{HT}})$ be polynomially bounded, efficiently computable from $\lambda$ and the circuit parameters, and satisfy $w_{\mathrm{HT}} \ge n_X + 2n_B$. Then there is an obfuscator with a quantum state of $s$ qubits (\cref{qs:def:obfuscator}) in the classical oracle model for all circuits of \cref{def:circuits} with the following properties:
\begin{enumerate}[label=(\roman*)]
\item Its classical oracles are efficiently computable. For every circuit $D$ and all obfuscator randomness, register $S$ holds the pure $s$-qubit stabilizer state $\ket{\phi_\kappa}$ of \cref{qs:eq:state}, and
\[
  \dnorm{\Psi_{D,K}(\,\cdot\otimes\ket{\phi_\kappa}\!\bra{\phi_\kappa})-\Phi_D(\cdot)\otimes\ket{\phi_\kappa}\!\bra{\phi_\kappa}}\le\poly(\lambda,|D|)\,2^{-\lambda/2}.
\]
In particular, the obfuscator is correct.
\item It satisfies simulation-based security relative to $\mathcal{I}^{+}_{\Phi,e}$, including for every channel $\Phi$ at negligible diamond distance from $\Phi_D$.
\item When the public circuit parameters are determined by $p$ as in Definition~4.5 of Huang and Tang~\cite{HT26}, it satisfies simulation-based security relative to $\mathsf{Ideal}_{\lambda,p,\Phi}$, including for every channel $\Phi$ at negligible diamond distance from $\Phi_D$.
\end{enumerate}
\end{theorem}

\paragraph{Construction.} Let $\ket{\phi_\kappa}$ be the $s$-qubit stabilizer state of \cref{qs:eq:state} and set $P_\kappa = \ket{\phi_\kappa}\!\bra{\phi_\kappa}$. We use \cref{thm:main} to obfuscate a circuit $D^\circ$ from $S\otimes X$ to $S\otimes B$ that measures $\{P_\kappa, I - P_\kappa\}$ coherently on $S$, records the outcome in a discarded qubit, and returns~$S$. On the first outcome ($P_\kappa$), $D^\circ$ applies $D$ to $X$. On the second ($I-P_\kappa$), it applies the fixed channel $\rho \mapsto \Tr_E[\rho \otimes \ket{0}\!\bra{0}_A]$ under $X\otimes A = B\otimes E$ (\cref{sec:chan-to-unitary}). Our obfuscator outputs this classical program, the circuit parameters of~$D$, and one copy of $\ket{\phi_\kappa}$. Evaluation runs the classical program on $S$ and $X$, outputs $B$, and returns~$S$.

\proofidea On input $\ket{\phi_\kappa}$, the circuit $D^\circ$ obtains outcome $P_\kappa$ with certainty, applies $D$ to $X$, and returns $\ket{\phi_\kappa}$, so~(i) follows from \cref{thm:main}. For security, $D^\circ$ records the outcome of $\{P_\kappa, I - P_\kappa\}$ in a discarded qubit. We therefore dilate its target counterpart by combining any dilation $V$ of $\Phi$ on $P_\kappa$ with a fixed real dilation independent of $D$ on $I-P_\kappa$. By \cref{lem:sim-model,lem:ideal-linear}, for each seed $\kappa$ the simulator of \cref{thm:sim-ideal} produces the same view with this structured dilation as with a Haar-random one, up to $O(q^2\dnorm{\Phi-\Phi_D})=\negl(\lambda)$.

In $\mathcal{I}_{\Phi_{D^\circ},e^\circ}$, the $\ket{o_-}$ branch applies the complex conjugate of the dilation (\cref{def:ideal-functionality}). For our dilation of $D^\circ$, that branch calls $\overline{V}$ only after projecting $S$ onto $\overline{P_\kappa}$ (\cref{fig:shortstate-threshold}(b)). We purify the uniform seed~$\kappa$ and apply the second moment of the quadratic-phase stabilizer ensemble (Proposition~1 of~\cite{ZQYXEZ25}). In \cref{qs:lem:branch}, we show that replacing $\overline{V}$ by the fixed real dilation changes acceptance by $O(q^2 2^{-s})=\negl(\lambda)$ over $q$ queries.

In~(ii), we implement the remaining $\ket{o_+}\!\bra{o_+}\otimes P_\kappa$ branch directly from $\mathcal{I}^+_{\Phi,e}$. In~(iii), $\mathsf{Ideal}_{\lambda,p,\Phi}$ provides only uncontrolled calls to a $(\lambda+w_{\mathrm{HT}})$-qubit unitary extension $W$ and its inverse $W^\dagger$. Following the decontrolling technique of~\cite{SMM09,TW25}, we retain one maximally mixed $(\lambda+w_{\mathrm{HT}})$-qubit ancilla across all queries, viewed as a mixture of eigenstates of $W$. On an eigenstate with eigenvalue~$\xi$, routing inactive branches to this ancilla implements controlled-$(\xi^{-1}W)$ from $W$ up to global phase~$\xi$. The same routing implements controlled-$(\xi^{-1}W)^\dagger$ from $W^\dagger$ up to global phase~$\xi^{-1}$. We pair one inverse call with one forward call in each query so the two global phases $\xi^{-1}$ and $\xi$ cancel on inactive branches. This pairing implements controlled queries to the valid dilation induced by $\xi^{-1}W$ (\cref{app:shortstate}).

Finally, under post-quantum one-way functions (\cref{lem:owf}), \cref{cor:best-possible} cannot be strengthened to allow the comparison obfuscator $\mathsf{Obf}'$ to include a quantum state~\cite{HT26} (\cref{qs:def:obfuscator}). If an algorithm $\mathsf{Sim}_{\mathrm{bp}}$ simulated our classical obfuscator (\cref{thm:main}) from any correct quantum-state obfuscator~$\mathsf{Obf}'$, applying it to \cref{qs:thm:upper}(ii) on $D_{b,k}$ (\cref{eq:phasestates}) and composing the swap-test adversary of \cref{prop:separation}(i) with $\mathsf{Sim}_{\mathrm{bp}}$ and the simulator of \cref{qs:thm:upper}(ii) would distinguish $\mathcal{I}^{+}_{\Phi_{D_{0,k}},e}$ from $\mathcal{I}^{+}_{\Phi_{D_{1,k}},e}$ for uniform~$k$ with advantage $\frac12-\negl(\lambda)$, contradicting \cref{prop:separation}(ii).

\section{Applications}\label{sec:further}

\Crefrange{sec:intro}{sec:bestpossible} establish our main theorems (Theorems~A and~B). We now give two applications of our classical-oracle obfuscator. In \cref{sec:qpro}, we compile the classical oracles of \cref{thm:main} into a single classical string in the QPrO model. In \cref{sec:sampling-verif}, we construct a non-interactive private-key scheme for classical verification of quantum sampling. We prove \cref{cor:qpro} in \cref{sec:qpro} and defer the proof of \cref{cor:sampling-verif} to \cref{app:sampling}.

\subsection{Classical obfuscation in the QPrO model}\label{sec:qpro}

The obfuscated program of \cref{thm:main} contains circuit-dependent classical oracles. We now replace them with a single classical string in the QPrO model (\cref{def:models}), where the only oracle is independent of the obfuscated circuit. Since every oracle of \cref{thm:main} has a polynomial-size classical circuit, we apply the QPrO ideal obfuscator constructed by Jain, Lin, Luo, and Wichs~\cite{JLLW23}, whose post-quantum security was proved by Bartusek et al.~\cite{BJRT25}. This step is analogous to the QPrO compilation of Huang and Tang~\cite{HT26}. In Definition~3.24 of~\cite{BJRT25}, security is formulated against two-stage adversaries $(\mathcal{A}_1,\mathcal{A}_2)$ (a circuit sampler $\mathcal{A}_1$ and a distinguisher $\mathcal{A}_2$) without auxiliary input. To match our auxiliary-input convention (\cref{sec:conventions}), we state as a separate assumption that this ideal obfuscator remains secure when $(\mathcal{A}_1,\mathcal{A}_2)$ in $\mathcal{X}$ share a common classical auxiliary input.

\begin{corollary}[Obfuscation of all channels in the QPrO model]\label{cor:qpro}
Assume the primitives of \cref{thm:main} against $\mathcal{X}$, together with subexponentially secure post-quantum functional encryption and pseudorandom functions as in Definition~3.15 and Theorem~8.1 of~\cite{BJRT25}. Assume also that the resulting QPrO ideal obfuscator~\cite{JLLW23} satisfies Definition~3.24 of~\cite{BJRT25} against two-stage adversaries $(\mathcal{A}_1,\mathcal{A}_2)$ in $\mathcal{X}$ sharing a common classical auxiliary input (\cref{sec:conventions}).

Then there is a classical obfuscator for all circuits of \cref{thm:main} that outputs one classical string in the QPrO model, where the QPrO distribution depends only on $\lambda$ and the circuit parameters. It retains the worst-case diamond-norm bound of \cref{thm:main} for every QPrO and program, so it is correct. Moreover, it satisfies simulation-based security relative to $\mathcal{I}_{\Phi,e}$ (\cref{def:sim-security,def:ideal-functionality}), with a simulator that outputs the public string and answers QPrO queries, and in particular it is an iO scheme.
\end{corollary}

\begin{proof}
Given $D$, we generate $K$ with public string $s_{\mathrm{pub}}$ via \cref{thm:main} and combine its component oracles into one deterministic classical circuit $F_{D,K}$ whose first input selects the oracle (and returns $\bot$ out of range). We pad $F_{D,K}$ to a publicly computable input length $\ell_{\mathrm{in}}$, output length, and size depending only on $\lambda$ and the circuit parameters of~$D$. We then output $s_{\mathrm{pub}}$ together with the QPrO ideal obfuscation~\cite{JLLW23,BJRT25} of $F_{D,K}$ at security parameter $\lambda_{\mathrm{out}}=\poly(\lambda,\ell_{\mathrm{in}})\ge\lambda$, chosen so that the subexponential bounds of Theorem~8.1 of~\cite{BJRT25} are negligible in~$\lambda$. By Theorem~8.1 of~\cite{BJRT25}, the QPrO ideal obfuscation is perfectly correct for every input and QPrO. We can therefore evaluate $F_{D,K}$ reversibly in superposition, which preserves correctness and the worst-case diamond-norm bound of \cref{thm:main}.

Let $(\mathsf{S}_1,\mathsf{S}_2,\mathsf{S}_3)$ be the ideal-obfuscation simulator of Definition~3.24 of~\cite{BJRT25}, whose first stage makes no QPrO queries. Given oracle access to $\mathcal{I}=\mathcal{I}_{\Phi_D,e}$, we define $\mathsf{Sim}_{\mathrm{QPrO}}$ as follows:
\begin{enumerate}[label=(\arabic*)]
\item Run $\mathsf{Sim}$ (\cref{thm:sim-ideal}) with $\mathcal{I}$ to obtain $s_{\mathrm{pub}}$.
\item Invoke $(\mathsf{S}_1,\mathsf{S}_2)$, output $s_{\mathrm{pub}}$ together with the string from $\mathsf{S}_2$, and answer adversary QPrO queries via $\mathsf{S}_3$.
\item Whenever $\mathsf{S}_2$ or $\mathsf{S}_3$ makes a coherent query to $F_{D,K}$, answer it via $\mathsf{Sim}$ and the controlled-query decomposition of \cref{eq:interface-factor}.
\end{enumerate}
For any $\mathcal{A}\in\mathcal{X}$ with advice $\mathrm{adv}_\lambda$ and auxiliary input $\mathrm{aux}$, we give $(\mathcal{A}_1,\mathcal{A}_2)$ the common auxiliary input $(1^\lambda,D,\mathrm{adv}_\lambda,\mathrm{aux})$. Here $\mathcal{A}_1$ samples $K$ for $D$ and outputs $F_{D,K}$ without passing state, while $\mathcal{A}_2$ recomputes $s_{\mathrm{pub}}$ and runs $\mathcal{A}$. Writing $\mathsf{Obf}_{\mathrm{QPrO}}(D)$ for the combined program and QPrO, we transition in two steps:
\[
  \mathsf{Obf}_{\mathrm{QPrO}}(D)
  \;\approx_{\mathrm{QPrO}}\;
  \bigl(s_{\mathrm{pub}},\,(\mathsf{S}_1,\mathsf{S}_2,\mathsf{S}_3)^{F_{D,K}}\bigr)
  \;\approx_{\hyperref[thm:sim-ideal]{\text{Theorem~\ref*{thm:sim-ideal}}}}\;
  \bigl(s_{\mathrm{pub}},\,(\mathsf{S}_1,\mathsf{S}_2,\mathsf{S}_3)^{\mathsf{Sim}^{\mathcal{I}}}\bigr).
\]
QPrO ideal-obfuscation security on $F_{D,K}$ gives the first step at negligible cost. Composing $\mathcal{A}$ with $(\mathsf{S}_1,\mathsf{S}_2,\mathsf{S}_3)$ and \cref{eq:interface-factor} gives an adversary in $\mathcal{X}$ for which \cref{thm:sim-ideal} justifies the second step at negligible cost and matches $\mathsf{Sim}_{\mathrm{QPrO}}$. Across $q_{\mathrm{out}}=\poly(\lambda)$ queries of $\mathsf{S}_2$ and $\mathsf{S}_3$, $\mathsf{Sim}_{\mathrm{QPrO}}$ makes at most $q'=2q_{\mathrm{out}}$ queries to $\mathcal{I}$. By \cref{lem:ideal-coupling}(iv), this implies iO for circuits at diamond distance $\delta$ with loss at most $3q'\sqrt{\delta}+\negl(\lambda)$.
\end{proof}

\subsection{Private-key classical verification of quantum sampling}\label{sec:sampling-verif}

Let $D$ be a no-input quantum sampler (\cref{def:circuits}) with $|X|=1$, polynomial output length $n_{\mathrm{out}}\ge 1$, and computational-basis output distribution $\mathcal{D}$ on $\{0,1\}^{n_{\mathrm{out}}}$. We want a non-interactive, reusable protocol in which a classical verifier holding a private key checks evaluator submissions and obtains samples from $\mathcal{D}$ without running~$D$.

A natural attempt is to obfuscate a circuit that draws $y\leftarrow\mathcal{D}$, attaches a message authentication tag under a fresh nonce, and outputs $y$ in the clear together with the nonce and tag. That attempt fails against selective submission: if $n_{\mathrm{out}}=1$ and $\mathcal{D}$ outputs $1$ with probability~$p$, an evaluator that reads two honest samples before submitting can submit one equal to $1$ whenever either equals~$1$. The accepted sample then equals $1$ with probability $1-(1-p)^2$ instead of $p$, even though no tag is forged. To hide each sample until verification, we instead obfuscate a version of $D$ that encrypts its sample under a nonce-derived one-time pad before authenticating the ciphertext. Applying \cref{thm:sim-ideal} yields Protocol~1, where $N=2^\lambda$ and we identify $[N]$ with $\{0,1\}^\lambda$.

\begin{protocolbox}[float=tbp]{Protocol~1: Private-key classical verification of quantum sampling}
\begin{enumerate}[label=\textbf{\arabic*.},leftmargin=1.5em]
\item \textbf{Setup.} Sample a uniformly random key $k\in\{0,1\}^\lambda$ for a quantum-query-secure PRF $F_k\colon\{0,1\}^\lambda\to\{0,1\}^{n_{\mathrm{out}}+\lambda n_{\mathrm{out}}+\lambda}$. For each nonce $x\in[N]$, parse $F_k(x)=(p_x,H_x,b_x)$ into a pad $p_x\in\{0,1\}^{n_{\mathrm{out}}}$ and Carter--Wegman MAC parameters $a_x=(H_x,b_x)\in\F_2^{\lambda\times n_{\mathrm{out}}}\times\F_2^\lambda$ over~$\F_2$, with tag $h_{a_x}(z)=H_xz\oplus b_x$.

\item \textbf{Obfuscation.} Form the padded no-input circuit $D^{\mathrm{auth}}_k$ that draws uniform $x\in[N]$ and $y\leftarrow\mathcal{D}$, sets $z=y\oplus p_x$ and $\tau=h_{a_x}(z)$, and outputs $(x,z,\tau)$ as a classical mixture by retaining $(x,y)$ in the environment. Pad $D^{\mathrm{auth}}_k$ to public parameters shared with the dummy circuit $D^{\mathrm{auth}}_{0,k'}$ that fixes $y=0^{n_{\mathrm{out}}}$, and obfuscate $D^{\mathrm{auth}}_k$ via \cref{thm:main} to obtain~$K$.

\item \textbf{Evaluation.} Run $\mathsf{Eval}$ on $K$, measure in the computational basis, and submit $(x,z,\tau)$.

\item \textbf{Verification.} Keep $k$ private and maintain an initially empty set $\mathcal{U}$ of used nonces. On a submission, output $\bot$ unless it is a triple $(x,z,\tau)\in[N]\times\{0,1\}^{n_{\mathrm{out}}}\times\{0,1\}^\lambda$ with $x\notin \mathcal{U}$. Otherwise, insert $x$ into $\mathcal{U}$, check $\tau=h_{a_x}(z)$, and output $z\oplus p_x$ if the check passes or $\bot$ if it fails.
\end{enumerate}
\end{protocolbox}

\begin{definition}[Adaptive simulation-based security for verifiable sampling]\label{def:sampling-sec}
Fix a polynomial submission bound $M=\poly(\lambda)$ and a no-input sampler $D$ with output distribution $\mathcal{D}$ on $\{0,1\}^{n_{\mathrm{out}}}$. Fix also an adversary $\mathcal{A}$ and distinguisher (environment) $\mathcal{Z}$ with $(\mathcal{A},\mathcal{Z})\in\mathcal{X}$ whose joint auxiliary input (\cref{sec:conventions}) is additionally independent of the setup key~$k$. We compare two interactions (\cref{fig:sampling-online} in \cref{app:sampling}):
\begin{itemize}[leftmargin=1.4em]
\item In the real interaction, $\mathcal{A}$ receives the public string of~$K$, adaptively interleaves polynomially many oracle queries with up to $M$ classical submissions to the stateful verifier, and observes each reply (either $\bot$ or a decrypted sample) immediately. Security when replies are withheld follows as a special case since $\mathcal{A}$ can ignore them. At the end, $\mathcal{Z}$ receives the final state of $\mathcal{A}$ and the public transcript of all submissions and replies, without~$k$, and outputs a bit.
\item In the simulated interaction, a quantum polynomial-time simulator $\mathsf{Sim}_{\mathrm{samp}}$ takes $1^\lambda$, the circuit parameters of~$D$, and access to a sampling oracle returning independent samples from~$\mathcal{D}$. It outputs a public string and answers oracle queries and up to $M$ classical submissions. On each submission, $\mathsf{Sim}_{\mathrm{samp}}$ decides acceptance before querying its sampling oracle: it calls its sampling oracle for $\mathcal{D}$ once and returns the resulting sample if it accepts, and returns $\bot$ if it rejects.
\end{itemize}
A verification scheme satisfies \emph{adaptive simulation-based security} if there is a single quantum polynomial-time simulator $\mathsf{Sim}_{\mathrm{samp}}$, independent of $D$, $M$, and $(\mathcal{A},\mathcal{Z})$, such that every such $(\mathcal{A},\mathcal{Z})\in\mathcal{X}$ distinguishes the real and simulated interactions with negligible advantage. In this definition, $\mathsf{Sim}_{\mathrm{samp}}$ decides whether to accept a submission before sampling from~$\mathcal{D}$, so a sample's value cannot affect whether that submission is accepted, although it can affect later submissions and their total count.
\end{definition}

\begin{corollary}[Private-key classical verification of quantum sampling]\label{cor:sampling-verif}
Assume the primitives of \cref{thm:main} against $\mathcal{X}$. For any no-input circuit $D$ (\cref{def:circuits}) with computational-basis distribution $\mathcal{D}$ on $\{0,1\}^{n_{\mathrm{out}}}$ and any $M = \poly(\lambda)$, the verification scheme of Protocol~1 satisfies:
\begin{enumerate}[label=(\roman*)]
\item \textbf{Completeness.} Submitting $M$ independent computational-basis evaluations of $K$ produces $M$ verifier outputs within negligible statistical distance of $\mathcal{D}^{\otimes M}$.
\item \textbf{Verifier efficiency.} Verifying each submission takes classical polynomial time in $\lambda$, $n_{\mathrm{out}}$, and $\log M$, without running~$D$.
\item \textbf{Adaptive simulation-based security.} Protocol~1 satisfies adaptive simulation-based security (\cref{def:sampling-sec}) with a single quantum polynomial-time simulator $\mathsf{Sim}_{\mathrm{samp}}$, independent of $D$, $M$, and $(\mathcal{A},\mathcal{Z})$, against every $(\mathcal{A}, \mathcal{Z}) \in \mathcal{X}$ whose joint auxiliary input is independent of~$k$ (\cref{sec:conventions}).
\end{enumerate}
\end{corollary}

\proofidea Part~(i) follows from \cref{thm:main} and the nonce-collision bound $\binom{M}{2}\,2^{-\lambda}$, and part~(ii) follows by counting the verifier's operations. For~(iii) (\cref{fig:sampling-online}), $\mathsf{Sim}_{\mathrm{samp}}$ samples a fresh key $k'$, obfuscates $D^{\mathrm{auth}}_{0,k'}$, verifies tags under~$k'$, and releases a fresh sample from $\mathcal{D}$ on each accepted submission.

To bound the advantage of any $(\mathcal{A},\mathcal{Z})\in\mathcal{X}$, let $q' = \poly(\lambda)$ bound the ideal queries made by the simulator $\mathsf{Sim}$ of \cref{thm:sim-ideal}. For any target inverse-polynomial distinguishing advantage, we choose a polynomial power of two $r$ large enough that $O((q')^3/r)$ is smaller than half that target, while $\mathsf{Sim}_{\mathrm{samp}}$ itself does not depend on~$r$. First, we apply \cref{thm:sim-ideal}, the degree-$2q'$ polynomial representation of \cref{lem:ideal-linear-poly}, and Zhandry's small-range distribution analysis (Theorem~B.1 of~\cite{Zha12}). These replace the ideal functionality of $D^{\mathrm{auth}}_k$ with the uniform mixture of a list $\mathbf{t}$ of $r$ independent authenticated samples at cost $O((q')^3/r)$ (\cref{lem:sampling-list}). We then run $\mathsf{Sim}$ with an explicit real-valued dilation $V_{\mathbf{t}}$ of this mixture (\cref{lem:sim-model}). Now the experiment uses the PRF key only through $r+M$ classical evaluations, so we can replace $F_k$ with a uniformly random function. When the $r$ nonces in the list are distinct, the real and simulated lists have the same distribution, and we couple them. Finally, by pairwise independence of the MAC family and the rejection of repeated nonces in $\mathcal{U}$, the adversary cannot produce an accepted tuple outside the list, except with negligible probability (\cref{app:sampling}).

\begin{remark}[Extension to the QPrO model]\label{rem:sampling-qpro}
Under the assumptions of \cref{cor:qpro}, we can obfuscate $D^{\mathrm{auth}}_k$ with \cref{cor:qpro} to obtain one classical string in the QPrO model while preserving \cref{cor:sampling-verif}(i) and~(ii). When the auxiliary input of $(\mathcal{A},\mathcal{Z})$ is also independent of the QPrO, adaptive simulation-based security holds with a quantum polynomial-time simulator that replaces the QPrO permutation with a freshly keyed strong PRP and obfuscates $D^{\mathrm{auth}}_{0,k'}$ (\cref{app:sampling}).
\end{remark}

The selective-submission attack above shows why samples must remain hidden before submission, though it leaves open whether ciphertexts can be verified publicly before decryption keys are revealed (\cref{sec:discussion}).

\section{Classical obfuscation in the plain model}\label{sec:plain}

In the plain model (\cref{def:models}), an obfuscated program is a standalone classical string $K$ fixed before evaluation. Unlike in oracle models, any simulator must finish all ideal queries before outputting~$K$, and for fixed circuit parameters each string $K$ determines a single channel $\Psi_{D,K}$. Consider any two circuits $D_0,D_1$ with common circuit parameters whose obfuscated-program distributions $P_0,P_1$ have expected diamond-norm errors $\epsilon_0,\epsilon_1$. We weight the triangle inequality across $\Phi_{D_0}$, $\Psi_{D_0,K}=\Psi_{D_1,K}$, and $\Phi_{D_1}$ by $\min\{P_0(K),P_1(K)\}$ as in \cref{eq:plain-overlap} to obtain
\[
  \dnorm{\Phi_{D_0}-\Phi_{D_1}}\bigl(1-\mathrm{SD}(P_0,P_1)\bigr) \le \epsilon_0 + \epsilon_1,
\]
where $\mathrm{SD}(P_0,P_1)=\frac{1}{2}\sum_K |P_0(K)-P_1(K)|$ is the statistical distance, bounding the overlap $1-\mathrm{SD}(P_0,P_1)$. Whenever $\epsilon_0+\epsilon_1 \ll \dnorm{\Phi_{D_0}-\Phi_{D_1}}$, the distributions $P_0$ and $P_1$ must therefore be nearly disjoint (and the same bound holds in oracle models when $K$ includes the oracle truth tables). We prove the results of this section in \cref{app:plain}.

\subsection{One-qubit phase gates and one-way functions}\label{sec:plain-phase}

We show that simulation-based security is impossible in the plain model for an explicit family of one-qubit phase gates with angles $\pi 2^{-j}$, even against a single evaluation. Intuitively, a simulator that makes $q$ queries cannot be accurate both for angle $0$ and for an angle of order $1/q$. We also show that iO for the same family implies post-quantum one-way functions.

\begin{proposition}[One-qubit phase gates in the plain model]\label{prop:plain-phase}
Let $D_\theta$ be the one-qubit phase gate $U_\theta = \diag(e^{-i\theta}, e^{i\theta})$ for $\theta = 0$ or $\theta = \pi 2^{-j}$ ($1 \le j \le \lambda$), with common, efficiently computable circuit parameters.
\begin{enumerate}[label=(\roman*)]
\item No correct plain-model classical obfuscator for this family satisfies simulation-based security relative to $\mathcal{I}_{\Phi,e}$, even against a distinguisher that evaluates the received obfuscated program or simulated string once.
\item If a correct plain-model classical iO scheme exists for this family, then there exist post-quantum one-way functions secure against non-uniform quantum polynomial-time algorithms with classical advice.
\end{enumerate}
\end{proposition}

Plain-model iO for this one-qubit family therefore implies the one-way-function assumption used by \cref{thm:main} for all channels in the classical oracle model. Part~(ii) relies on indistinguishability for distinct channels at negligible diamond distance.

\proofidea Both parts use the same test. Given $\theta$ as auxiliary input, the distinguisher evaluates the received string $K$ once on $\ket{+}$ to obtain a state $\rho_K$. It then measures whether $\rho_K$ equals $U_\theta\ket{+}$ (which is $\ket{+}$ when $\theta = 0$). A fixed string outputs a single state $\rho_K$ that cannot be close to both $\ket{+}$ and $U_\theta\ket{+}$: its two rejection probabilities sum to at least $1-\cos\theta$ (\cref{eq:plain-overlap}). Thus, if obfuscated programs for $0$ and for $\theta$ are both rejected with small probability, their distributions must be far apart in statistical distance.

Let $\epsilon_{\mathrm{rej}} = \negl(\lambda)$ denote the worst-case expected rejection error of real programs over the family. For~(i), we couple the dilations of $U_0$ and $U_\theta$ so the unitaries $G(V)$ of \cref{eq:flag} stay within operator norm~$\theta$. Any $q$-query simulator therefore outputs strings within statistical distance $q\theta$. We choose an angle $\theta = \pi 2^{-j} = \Theta(1/q)$, which forces simulated rejection probability $\Omega(1/q^2)$ on at least one of the two gates. For~(ii), we choose a negligible angle $\theta = \pi 2^{-j}$ of order $\max\{\epsilon_{\mathrm{rej}}^{1/4}, \pi 2^{-\lambda}\}$ so that $1 - \cos\theta = \Theta(\theta^2) \gg \epsilon_{\mathrm{rej}}$. The channels $U_0$ and $U_\theta$ then lie at negligible diamond distance at most $2\theta$, yet by \cref{eq:plain-overlap} their obfuscated-program distributions have statistical distance $1-\negl(\lambda)$. Goldreich's construction~\cite{Gol90} obtains a one-way function from statistically far, computationally indistinguishable samplable distributions via universal hashing and the leftover hash lemma~\cite{ILL89,HILL99}. Here the angle index $j$ and the hash output length $k$ need not be efficiently computable. We therefore evaluate Goldreich's construction in parallel over all pairs $(j,k)$ on independent inputs and fix a suitable pair in the classical advice of the reduction (\cref{app:plain}).

\subsection{Equivalence for circuits of logarithmic total width}\label{sec:plain-width}

We define the \emph{total width} of a circuit (\cref{def:circuits}) as its total qubit count without reuse: input qubits, ancillas, and one outcome qubit for each measurement. We show that plain-model iO is equivalent for circuits of logarithmic total width, the phase gates of \cref{prop:plain-phase}, and biased-coin circuits. To handle the larger class from biased coins, we expand a Stinespring dilation in binary, obfuscate one biased-coin circuit for each bit, and purify each program in the evaluator to turn its bias into an amplitude.

\begin{proposition}[Equivalence of circuit classes for plain-model iO]\label{prop:plain-width}
Fix any constant $c > 0$. If one of the following circuit classes has a correct plain-model classical iO scheme, then so do the others:
\begin{enumerate}[label=(\roman*)]
\item The one-qubit phase gates of \cref{prop:plain-phase}.
\item One-qubit-input circuits with common circuit parameters that discard their input and output either $0$ or the AND of $j$ fair coins ($1 \le j \le \lambda$, with bias $2^{-j}$).
\item Circuits of total width at most $c\log_2(\lambda + 1)$.
\end{enumerate}
More generally, iO for~(ii) suffices for any circuit class with polynomially bounded input and output dimensions for which a single deterministic classical algorithm computes the entries of the Choi matrix of each circuit~$D$ to $p$ bits of precision in time $\poly(p, \lambda, |D|)$.
\end{proposition}

\proofidea To show that~(i) implies~(ii), we expand the rotation angle for bias $\beta$ in binary using the angles $\pi 2^{-j}$ ($1 \le j \le \lambda$). For each $j$, we independently obfuscate angle $\pi 2^{-j}$ when bit~$j$ is~$1$ and angle~$0$ otherwise. Evaluating these programs sequentially on $\ket{+}$ reproduces the bias when tested against $\ket{-}$, and iO makes negligible bias differences computationally indistinguishable. Restricting the circuit class shows that~(iii) implies~(i) for all large~$\lambda$ (once $c\log_2(\lambda+1) \ge 1$). At logarithmic total width, we compute the entries of the Choi matrix by multiplying polynomial-size matrices, so~(iii) is a special case of the final statement.

For the general sufficiency of~(ii), we proceed in three stages (\cref{app:plain}):
\begin{enumerate}[label=(\arabic*)]
\item \emph{Continuously varying Stinespring dilation from $\sqrt{C_\Phi}$.} From the Choi matrix $C_\Phi$, we compute $\sqrt{C_\Phi}$ stably using the matrix square-root iteration of Zhu et al.~\cite{ZWY26} to obtain a continuously varying Stinespring dilation~$V$.
\item \emph{Randomly shifted binary expansion.} We scale and round the real and imaginary parts of the entries of~$V$ and add a common uniformly random public shift~$r$ to every coordinate. We then obfuscate each fractional bit~$j$ as either the bias-$2^{-j}$ circuit or the constant-$0$ circuit. Two close numbers can differ in every bit, for example $0.0111$ and $0.1000$ in binary. After a random shift, their leading bits agree except with negligible probability. The remaining bits correspond to coins of negligible bias, and iO allows us to replace them with the constant-$0$ circuit.
\item \emph{Projected unitary encoding and amplification.} The evaluator purifies each one-bit obfuscated program into a block-encoding of its output probability and assembles a scaled projected unitary encoding of~$V$ as in Definition~11 of~\cite{GSLW19}. Robust oblivious amplitude amplification (Theorem~28 of~\cite{GSLW19}) then brings the success amplitude back to~$1$ for every input state.
\end{enumerate}

\section{Open problems}\label{sec:discussion}

We close with three open problems on plain-model iO, environment size, and verifiable sampling.

\paragraph{Plain-model iO for all quantum channels.}
Do post-quantum classical iO and post-quantum one-way functions imply plain-model classical iO for all quantum channels? Replacing the QPrO ideal obfuscator in \cref{cor:qpro} with plain-model classical iO fails because measurement oracles for equivalent circuits can differ on honest queries (\cref{ex:reachable}). Moreover, by \cref{sec:plain}, any plain-model scheme must assign nearly disjoint program distributions to distinct channels at negligible diamond distance above its correctness error. By quantum teleportation~\cite{BBCJPW93}, general channels reduce to classical-output channels with equal input and output lengths and a uniform marginal on each computational-basis input: the encoded channel maps two extra $n_B$-qubit inputs by $U_{\mathrm{Bell}}^\dagger$ (\cref{sec:program}), discards one, Bell-measures the other with the channel output, and appends $n_X$ uniform bits, while decoding applies $U_{\mathrm{Bell}}$ to half of a Bell pair and~$\ket{0}$, makes one forward call, and applies the Pauli correction. Conversely, plain-model iO for all channels (\cref{def:correctness,def:io}) implies null-iO (Definitions~37 and~39--41 of~\cite{BMM26}), since a binary measurement with maximum acceptance probability~$\epsilon$ has diamond distance at most~$2\epsilon$ from the always-rejecting measurement and averaging converts any uniform two-stage distinguisher with classical state into a fixed circuit pair with classical advice. Thus the conditional barrier of Barhoush, Morimae, and Movassagh (Theorem~42 of~\cite{BMM26}, instantiated relative to a unitary oracle in~\cite{Bar26}) applies to plain-model iO for all channels.

\paragraph{Environment size in the plain model.}
In the classical oracle model, the condition $e' - n_X = \omega(\log\lambda)$ in \cref{prop:converse}(i) cannot be dropped in general: for an explicit family of binary measurements, a perfectly correct classical obfuscator prevents implementing $\mathcal{I}_{\Phi,e'}$ at smaller~$e'$ (\cref{prop:env-body,thm:env}). Does an analogous separation hold in the plain model if plain-model iO exists for that family?

\paragraph{Publicly verifiable quantum sampling in the plain model.}
Existing schemes for classically verifying quantum outputs either use interaction in the plain model~\cite{CLLW20,KKR26} or restrict to pseudo-deterministic circuits in the classical oracle model~\cite{BGMS25}. Does there exist a reusable, non-interactive plain-model protocol for verifiable quantum sampling with the adaptive simulation-based security of \cref{def:sampling-sec,cor:sampling-verif}? Can we also verify candidate ciphertexts publicly before decryption keys are revealed, even when the key holder is dishonest?

\clearpage
\thispagestyle{plain}
\phantomsection

\addtocontents{toc}{\protect\tocdivider}
\addcontentsline{toc}{section}{References}
\begingroup
\raggedright
\bibliographystyle{alpha}
\bibliography{refs}
\endgroup

\newpage
\thispagestyle{plain}
\appendix
\pdfbookmark[1]{Appendices}{appendices}
\addtocontents{toc}{\protect\beginappendixtoc}
\makeatletter
\def\toclevel@section{2}\def\toclevel@subsection{3}
\makeatother
\section*{Appendices}
\section[Pseudorandom primitives against adversaries with classical advice]{Pseudorandom primitives against adversaries\\with classical advice}\label{app:owf}

\begin{proof}[Proof of \cref{lem:owf}]
Given a post-quantum one-way function $f$ on $\{0,1\}^\lambda$ with polynomial bound $\ell_f(\lambda)\ge|f(x)|$, we pad outputs to $f(x)\Vert 1\Vert 0^{\ell_f(\lambda)-|f(x)|}$ so that $f$ is length-regular. By averaging, we fix a worst-case classical auxiliary input, hybrid index, input length, query bound, and sign bit in the classical advice, so it suffices to consider classical advice alone. From length-regular $f$ on $\{0,1\}^\mu$, H{\aa}stad, Impagliazzo, Levin, and Luby (Theorem~6.3 of~\cite{HILL99}) construct a generator of strictly increasing polynomial seed length $\lambda_\mu\ge\mu$ and arbitrary polynomial output length. To map $\lambda$ bits to $2\lambda$ bits, we output $0^{2\lambda}$ when $\lambda<\lambda_1$. When $\lambda_\mu\le\lambda<\lambda_{\mu+1}$, we apply their generator at parameter~$\mu$ and output length $2\lambda_{\mu+1}$ to the first $\lambda_\mu$ seed bits, truncate to $\lambda_\mu+\lambda$ bits, and append the remaining $\lambda-\lambda_\mu$ seed bits.

Suppose $\mathcal{A}$ breaks this generator with advantage at least $\epsilon(\lambda)=\lambda^{-c}$ for some constant $c>0$ on infinitely many~$\lambda$. Placing $\lambda$ and a sign bit in advice, we truncate a $2\lambda_{\mu+1}$-bit challenge to $\lambda_\mu+\lambda$ bits and append $\lambda-\lambda_\mu$ uniform bits. This gives signed advantage at least $\epsilon(\lambda)\ge 1/\poly(\mu)$ against~\cite{HILL99} at parameter~$\mu$ on infinitely many~$\mu$. The classical oracle inverter $\mathcal{M}$ of~\cite{HILL99} queries a deterministic Boolean distinguisher, uses $O(\log\mu)$ bits of classical advice, and has a polynomial time-success ratio. We simulate a deterministic Boolean distinguisher $\beta$ on the fly: on each fresh query $w$, we run the padded quantum distinguisher on fresh ancillas with $\mathcal{A}$'s reusable classical advice and store $\beta(w)$ for repeated queries. Each bit $\beta(w)$ is drawn independently, and the signed advantage $\mathrm{Adv}(\beta)\le 1$ has mean at least $\epsilon(\lambda)$, so $\Pr_\beta[\mathrm{Adv}(\beta)\ge\epsilon(\lambda)/2]\ge\epsilon(\lambda)/2$.

Let $\tau(\mu)$ be a common polynomial bound on $\mathcal{M}$'s time-success ratio across all $\beta$ with $\mathrm{Adv}(\beta)\ge\epsilon(\lambda)/2$. For each such $\beta$, some $O(\log\mu)$-bit advice string $a(\beta)$ makes $\mathcal{M}$ invert $f$ with probability $p\ge 1/\tau(\mu)$ in expected time at most $\tau(\mu)p$. By Markov's inequality, stopping $\mathcal{M}$ after $2\tau(\mu)$ steps loses at most $\tau(\mu)p/(2\tau(\mu))=p/2$ and retains inversion probability at least $p/2\ge 1/(2\tau(\mu))$ in polynomial time. Let $A_\mu$ denote the set of all $O(\log\mu)$-bit advice strings, so $|A_\mu|=2^{O(\log\mu)}=\poly(\mu)$. Summing expected success over $a\in A_\mu$ gives at least $\epsilon(\lambda)/(4\tau(\mu))$ from $a(\beta)$ whenever $\mathrm{Adv}(\beta)\ge\epsilon(\lambda)/2$. Averaging over $A_\mu$ therefore fixes an advice string $a^*\in A_\mu$ achieving inversion probability at least
\[
  \frac{\epsilon(\lambda)}{4\tau(\mu)\,|A_\mu|} = \frac{1}{\poly(\mu)}
\]
at input length~$\mu$ on infinitely many~$\mu$. Taking $\lambda$, the sign bit, $\mathcal{A}$'s advice, and $a^*$ as classical advice contradicts the one-wayness of~$f$.

We now establish parts~(i) and~(ii) by single-invocation reductions. For \cref{lem:owf}(i), Zhandry proves in Theorem~4.5 and Corollary~7.5 of~\cite{Zha12} that the Goldreich--Goldwasser--Micali construction~\cite{GGM86} is a quantum-query-secure PRF, extended to arbitrary polynomial output lengths by truncation and counter concatenation. For \cref{lem:owf}(ii), Zhandry constructs in Lemma~3.3 and Theorem~3.10 of~\cite{Zha16} a strong PRP on bit strings of any polynomially bounded length against quantum forward and inverse queries from a quantum-query-secure PRF. Each reduction invokes the quantum distinguisher once without altering its classical advice register, so both hold against~$\mathcal{X}$. Finally, \cref{thm:main,thm:sim-ideal} instantiate this strong PRP on $[Y]\times[N_A]$ with $N_A=|A_y|$. Since this domain has power-of-two size (\cref{sec:program}), \cref{lem:owf}(ii) applies.
\end{proof}

\begin{remark}[Extension to quantum advice]\label{rem:owf-qadvice}
Any $O(\log\lambda)$-qubit advice state has a purification with $\poly(\lambda)$ amplitudes whose dyadic approximations in $\poly(\lambda)$ classical bits reconstruct it within trace distance $2^{-\lambda}$ (Section~4.5 of~\cite{NC00} and~\cite{BMPRV00,Kup23}), so all results for $\mathcal{X}$ extend to $O(\log\lambda)$-qubit quantum advice. Against a polynomial-size quantum advice state $\rho_\lambda$ independent of the keys and randomness, \cref{lem:owf} still holds using $\rho_\lambda^{\otimes\poly(\lambda)}$ if $f$ resists polynomial-copy quantum advice, although we do not extend later reductions beyond classical advice (\cref{sec:discussion} and Theorem~42 of~\cite{BMM26}).
\end{remark}

\section{Circuit compilation and gate teleportation}\label{app:compiler}

In this appendix, we specify the circuit $U_{\mathrm{prog}}$ and the basis-change unitary $F_c$ (\crefrange{app:compiler-teleport}{app:compiler-univ}), and we use them to prove \cref{lem:circuit-indep,lem:exact-bell} (\cref{app:compiler-indep,app:compiler-proj}). We then verify subspace sampling and real gate synthesis (\cref{app:keys-circuit}) and establish \cref{ex:reachable} (\cref{app:reachable}).

\subsection{Gate teleportation}\label{app:compiler-teleport}

We begin by expressing gate teleportation over $\{H,\mathrm{CNOT},\mathrm{CCZ}\}$ in terms of rotated Bell projectors. Let $U=G_{n_G}\cdots G_1$ be a circuit over $\{H,\mathrm{CNOT},\mathrm{CCZ}\}$ on $n_W$ qubits, where each gate $G_\tau$ acts on a subset $\mathcal{W}_\tau$ of size at most~$3$. We write $U_\tau=G_\tau\cdots G_1$ for the $\tau$-gate prefix, set $n_{\mathrm{Bell}} = \sum_{\tau=1}^{n_G} |\mathcal{W}_\tau|$, and for any $k\ge 1$ and $\xi,\zeta\in\{0,1\}^k$ set
\[
  \ket{\Omega_{\xi,\zeta}} = (I\otimes X^\xi Z^\zeta)\ket{\Phi^+}^{\otimes k}.
\]
For each gate $G_\tau$, we introduce $|\mathcal{W}_\tau|$ Bell pairs $\ket{\Phi^+}^{\otimes|\mathcal{W}_\tau|}$ on registers $\mathsf{L}_\tau\mathsf{R}_\tau$. We write $\ket{\Phi_{\mathrm{Bell}}} = \bigotimes_{\tau=1}^{n_G}\ket{\Phi^+}^{\otimes|\mathcal{W}_\tau|}_{\mathsf{L}_\tau\mathsf{R}_\tau}$ for all $n_{\mathrm{Bell}}$ Bell pairs, which we also regard as the isometry $I\otimes\ket{\Phi_{\mathrm{Bell}}}$ appending them while omitting identities on other registers as in \cref{sec:quantum-prelims}. We write $\mathsf{M}_\tau$ for the registers holding the $|\mathcal{W}_\tau|$ qubits of $\mathcal{W}_\tau$ just before step~$\tau$. Step~$\tau$ moves these $|\mathcal{W}_\tau|$ qubits from $\mathsf{M}_\tau$ to $\mathsf{R}_\tau$ by gate teleportation, and we write $\mathsf{Out}$ for the registers holding the $n_W$ qubits after step~$n_G$. Thus the blocks $\mathsf{M}_\tau\mathsf{L}_\tau$ for $\tau=1,\dots,n_G$ together with $\mathsf{Out}$ partition all $n_W+2n_{\mathrm{Bell}}\le n_W+6n_G$ qubits.

We fix an initial Pauli correction $P^{(0)}=P_{\mathrm{init}}$ indexed by $h$, with no scalar phase, and write a transcript as $r=(\xi_1,\zeta_1,\dots,\xi_{n_G},\zeta_{n_G},s_{\mathrm{fin}})$. In the notation $r=(r_1,\dots,r_{t+1})$ of \cref{sec:program}, we have $t=2n_{\mathrm{Bell}}$, where the Boolean outcomes $r_1,\dots,r_t$ list the bits of $\xi_1,\zeta_1,\dots,\xi_{n_G},\zeta_{n_G}$ and $r_{t+1}=s_{\mathrm{fin}}$. Given $r$, we obtain $P^{(\tau)}$ from $P^{(\tau-1)}$ by replacing its tensor factor $P^{(\tau-1)}_{\mathcal{W}_\tau}$ on $\mathcal{W}_\tau$ with $X^{\xi_\tau}Z^{\zeta_\tau}$. At step~$\tau$, we measure $\mathsf{M}_\tau\mathsf{L}_\tau$ in the rotated Bell basis
\begin{equation}\label{eq:comp-gate}
  \ket{\Omega^\tau_{\xi,\zeta}} = \bigl(P^{(\tau-1)}_{\mathcal{W}_\tau}\,G_\tau^\dagger\otimes I\bigr)\ket{\Omega_{\xi,\zeta}},
\end{equation}
and after step~$n_G$ we measure $\mathsf{Out}$ in the computational basis to obtain $s_{\mathrm{fin}}\in\{0,1\}^{n_W}$. Writing $P^{(n_G)} = X^{\xi^{\mathrm{fin}}}Z^{\zeta^{\mathrm{fin}}}$ and $z(r) = s_{\mathrm{fin}}\oplus\xi^{\mathrm{fin}}$, we associate to $(h,r)$ and any subset $\mathcal{Z}\subseteq\{0,1\}^{n_W}$ the vectors and projectors
\begin{align*}
  \ket{v_{h,r}} &= \bigotimes_{\tau=1}^{n_G} \ket{\Omega^\tau_{\xi_\tau,\zeta_\tau}} \otimes \ket{s_{\mathrm{fin}}},
  &
  \Pi_{h,r} &= \ket{v_{h,r}}\!\bra{v_{h,r}}, \\
  \Pi_{h,\mathcal{Z}} &= \sum_{z(r)\in\mathcal{Z}} \Pi_{h,r},
  &
  \Pi^{\mathrm{out}}_{\mathcal{Z}} &= \sum_{z\in\mathcal{Z}} \ket{z}\!\bra{z}.
\end{align*}

We decompose each rotated Bell measurement into two-outcome product-basis measurements by conjugating the standard Bell stabilizers $Z_{\mathsf{M}[i]}Z_{\mathsf{L}[i]}$ and $X_{\mathsf{M}[i]}X_{\mathsf{L}[i]}$. Conjugating them by the unitary in \cref{eq:comp-gate} gives $2n_{\mathrm{Bell}}\le 6n_G$ commuting observables, which \cref{tab:teleport-obs} lists at $P^{(\tau-1)}=I$. As calculated in \cref{sec:overview-classical}, each observable is diagonal in a fixed product of single-qubit $X$ and $Z$ bases, and for $\mathrm{CCZ}$ the $\mathrm{CZ}_{\mathsf{M}[i']\mathsf{M}[i'']}$ factor enters only as the quadratic Boolean term $z_{\mathsf{M}[i']}z_{\mathsf{M}[i'']}$. Within each gate we measure all $\xi_i$ observables before all $\zeta_i$ observables. Conjugating by $P^{(\tau-1)}$ flips signs on these observables and shifts measured bits modulo~$2$ in the outcome functions, so earlier outcomes determine which Boolean functions we evaluate rather than which bases we measure.

\begin{table}[ht]
\centering
\footnotesize
\setlength{\extrarowheight}{1.5pt}
\setlength{\tabcolsep}{4pt}
\renewcommand{\arraystretch}{1.18}
\begin{tabularx}{\linewidth}{@{}lll>{\raggedright\arraybackslash}X@{}}
\toprule
\textbf{Gate $G$} & \textbf{Conjugated $ZZ$ ($\xi_i$)} & \textbf{Conjugated $XX$ ($\zeta_i$)} & \textbf{Outcome function}\\
\midrule
$H$ & $X_{\mathsf{M}}Z_{\mathsf{L}}$ & $Z_{\mathsf{M}}X_{\mathsf{L}}$ & parity of measured bits\\
$\mathrm{CNOT}_{1\to 2}$ & $Z_{\mathsf{M}[1]}Z_{\mathsf{L}[1]},\,Z_{\mathsf{M}[1]}Z_{\mathsf{M}[2]}Z_{\mathsf{L}[2]}$ & $X_{\mathsf{M}[1]}X_{\mathsf{M}[2]}X_{\mathsf{L}[1]},\,X_{\mathsf{M}[2]}X_{\mathsf{L}[2]}$ & parity of measured bits\\
$\mathrm{CCZ}$ & $Z_{\mathsf{M}[i]}Z_{\mathsf{L}[i]}$ & $X_{\mathsf{M}[i]}X_{\mathsf{L}[i]}\mathrm{CZ}_{\mathsf{M}[i']\mathsf{M}[i'']}$ & $\xi_i$: parity;\newline $\zeta_i$: $x_{\mathsf{M}[i]}\oplus x_{\mathsf{L}[i]}\oplus z_{\mathsf{M}[i']}z_{\mathsf{M}[i'']}$\\
\bottomrule
\end{tabularx}
\caption{Conjugated Bell observables (\cref{eq:comp-gate}) at $P=I$, where $x_q,z_q\in\{0,1\}$ denote the single-qubit $X$- and $Z$-basis outcomes on qubit~$q$ and $\{i,i',i''\}=\{1,2,3\}$ for $\mathrm{CCZ}$. For $H$, $\mathrm{CNOT}$, and the $\xi_i$ observables of $\mathrm{CCZ}$, the outcome is the parity of the measured bits. For the $\zeta_i$ observables of $\mathrm{CCZ}$, it includes the quadratic term $z_{\mathsf{M}[i']}z_{\mathsf{M}[i'']}$. A general Pauli $P$ shifts bits modulo~$2$ in these outcome functions.}
\label{tab:teleport-obs}
\end{table}

\begin{fact}[Single-gate teleportation~{\cite{BBCJPW93,GC99}}]\label{lem:comp-gate}
For any $k$-qubit unitary $G$, $k$-qubit Pauli $P$, and strings $\xi,\zeta\in\{0,1\}^k$, the following identity of operators from $\mathsf{M}$ to $\mathsf{R}$ holds:
\[
  \bigl(\bra{\Omega_{\xi,\zeta}}(GP^\dagger\otimes I)\bigr)_{\mathsf{M}\mathsf{L}}\bigl(I_{\mathsf{M}}\otimes\ket{\Phi^+}^{\otimes k}_{\mathsf{L}\mathsf{R}}\bigr)=2^{-k}X^{\xi}Z^{\zeta}GP^\dagger.
\]
\end{fact}

\begin{proposition}[Gate teleportation with initial Pauli correction]\label{prop:comp-teleport}
Let $U = G_{n_G}\cdots G_1$ be an $n_W$-qubit circuit over $\{H,\mathrm{CNOT},\mathrm{CCZ}\}$, and let $\ket{\Phi_{\mathrm{Bell}}}$, $\ket{v_{h,r}}$, $\Pi_{h,r}$, $\Pi_{h,\mathcal{Z}}$, and $\Pi^{\mathrm{out}}_{\mathcal{Z}}$ be defined as above for a fixed index $h$ and initial Pauli correction $P_{\mathrm{init}}$.
\begin{enumerate}[label=(\roman*)]
\item The vectors $\{\ket{v_{h,r}}\}_r$ form an orthonormal basis, so $\{\Pi_{h,r}\}_r$ is complete and orthogonal. On $\mathrm{range}(\Pi_{h,r})$, the adaptive measurement sequence returns transcript $r$ with certainty.
\item For every transcript $r$,
\[
  \bra{v_{h,r}}(I\otimes\ket{\Phi_{\mathrm{Bell}}})
  = (-1)^{\zeta^{\mathrm{fin}}\cdot z(r)}\,2^{-n_{\mathrm{Bell}}}\bra{z(r)}UP_{\mathrm{init}}^\dagger.
\]
\item For every subset $\mathcal{Z}\subseteq\{0,1\}^{n_W}$,
\[
  \Pi_{h,\mathcal{Z}}\ket{\Phi_{\mathrm{Bell}}}
  = \ket{\Phi_{\mathrm{Bell}}}\,P_{\mathrm{init}}U^\dagger\Pi^{\mathrm{out}}_{\mathcal{Z}}UP_{\mathrm{init}}^\dagger.
\]
\end{enumerate}
\end{proposition}

These identities continue to hold with any reference register. When $P_{\mathrm{init}}=I$, part~(iii) recovers the Bell-outcome projector identity in Theorem~5.3 of~\cite{HT25} for our real gate set.

\begin{proof}
We verify parts~(i), (ii), and~(iii) in order. For~(i), the blocks $\mathsf{M}_\tau\mathsf{L}_\tau$ and $\mathsf{Out}$ partition all $n_W+2n_{\mathrm{Bell}}$ qubits. At the first step $\tau$ where two distinct transcripts $r$ and $r'$ differ, all earlier outcomes agree, so both transcripts use the same step-$\tau$ rotated Bell basis, or the computational basis on $\mathsf{Out}$ if they differ only in $s_{\mathrm{fin}}$. Hence $\ket{v_{h,r}}\perp\ket{v_{h,r'}}$, and dimension counting gives completeness. Since the observables in \cref{tab:teleport-obs} are diagonal in fixed single-qubit bases, each $\ket{\Omega^\tau_{\xi_\tau,\zeta_\tau}}$ in \cref{eq:comp-gate} is a joint eigenstate of the step-$\tau$ observables, so the adaptive measurement sequence returns transcript $r$ with certainty on $\ket{v_{h,r}}$.

For~(ii), we let $V_\tau$ append the Bell pairs of $G_1,\dots,G_\tau$ and post-select on the rotated Bell states of steps $1$ through~$\tau$. At step $\tau$, \cref{lem:comp-gate} replaces $P^{(\tau-1)}_{\mathcal{W}_\tau}$ with $2^{-|\mathcal{W}_\tau|}X^{\xi_\tau}Z^{\zeta_\tau}G_\tau$, so induction on $\tau$ gives $V_\tau = 2^{-\sum_{j\le\tau}|\mathcal{W}_j|}P^{(\tau)}U_\tau P_{\mathrm{init}}^\dagger$. Setting $\tau=n_G$ and applying $\bra{s_{\mathrm{fin}}}X^\xi Z^\zeta = (-1)^{\zeta\cdot(s_{\mathrm{fin}}\oplus\xi)}\bra{s_{\mathrm{fin}}\oplus\xi}$ with $z(r)=s_{\mathrm{fin}}\oplus\xi^{\mathrm{fin}}$, we obtain
\begin{align*}
  \bra{v_{h,r}}(I\otimes\ket{\Phi_{\mathrm{Bell}}})
  &= \bra{s_{\mathrm{fin}}}V_{n_G} \\
  &= 2^{-n_{\mathrm{Bell}}}\bra{s_{\mathrm{fin}}}P^{(n_G)}UP_{\mathrm{init}}^\dagger \\
  &= (-1)^{\zeta^{\mathrm{fin}}\cdot z(r)}\,2^{-n_{\mathrm{Bell}}}\bra{z(r)}UP_{\mathrm{init}}^\dagger.
\end{align*}

For~(iii), since $\{\ket{v_{h,r}}\}_r$ is an orthonormal basis by part~(i), we check both sides after multiplying on the left by $\bra{v_{h,r}}$ for an arbitrary transcript~$r$. Using parts~(i) and~(ii), $\mathbf{1}_{z(r)\in\mathcal{Z}}\bra{z(r)}=\bra{z(r)}\Pi^{\mathrm{out}}_{\mathcal{Z}}$, and $UP_{\mathrm{init}}^\dagger P_{\mathrm{init}}U^\dagger = I$, we have
\begin{align*}
  \bra{v_{h,r}}\Pi_{h,\mathcal{Z}}(I\otimes\ket{\Phi_{\mathrm{Bell}}})
  &= \mathbf{1}_{z(r)\in\mathcal{Z}}\bra{v_{h,r}}(I\otimes\ket{\Phi_{\mathrm{Bell}}}) \\
  &= (-1)^{\zeta^{\mathrm{fin}}\cdot z(r)}\,2^{-n_{\mathrm{Bell}}}\bra{z(r)}\Pi^{\mathrm{out}}_{\mathcal{Z}}UP_{\mathrm{init}}^\dagger \\
  &= \bra{v_{h,r}}(I\otimes\ket{\Phi_{\mathrm{Bell}}})P_{\mathrm{init}}U^\dagger\Pi^{\mathrm{out}}_{\mathcal{Z}}UP_{\mathrm{init}}^\dagger.\qedhere
\end{align*}
\end{proof}

\begin{lemma}[Gate teleportation with input-independent ancillas]\label{lem:comp-const}
Let $U$ be an $n_W$-qubit circuit over $\{H,\mathrm{CNOT},\mathrm{CCZ}\}$ whose qubits are partitioned into a main register, a $c$-register, an $h$-register, and an ancilla register, and let $\ket{\Phi_{\mathrm{Bell}}}$ denote the gate-teleportation Bell pairs of $U$. Fix a string $c$, and for each string $h$ let $P_h$ be a Pauli operator on the main register. Define
\[
  \ket{\mathrm{init}_c} = \ket{c}\ket{0}\ket{0}\ket{\Phi_{\mathrm{Bell}}},
  \qquad
  \widehat P_h = P_h\otimes I\otimes X^h\otimes I,
\]
where $\ket{\mathrm{init}_c}$ also denotes the isometry $\ket{\psi}\mapsto\ket{\psi}\ket{\mathrm{init}_c}$ appending the remaining registers. Suppose that for every $h$ and every computational-basis state $\ket{x}$ of the main register,
\[
  U\ket{x}\ket{c}\ket{h}\ket{0} = (U_{c,h}\ket{x})\ket{c}\ket{h}\ket{\gamma_{c,h}},
\]
for a unit state $\ket{\gamma_{c,h}}$ independent of~$x$. Then for every $h$, the operator $U_{c,h}$ is unitary, and for every subset $\mathcal{Z}$ of main-register output strings,
\[
  \Pi_{h,\mathcal{Z}}\ket{\mathrm{init}_c} = \ket{\mathrm{init}_c}\,P_h U_{c,h}^\dagger \Pi^{\mathrm{out}}_{\mathcal{Z}} U_{c,h} P_h^\dagger,
\]
where $\Pi^{\mathrm{out}}_{\mathcal{Z}}$ acts on the main register and $\Pi_{h,\mathcal{Z}}$ is the sum of the transcript projectors $\Pi_{h,r}$ under initial Pauli correction $\widehat P_h$ whose corrected output bits on the main register lie in~$\mathcal{Z}$. In particular, $\Pi_{h,\mathcal{Z}}$ preserves the subspace of states of the form $\ket{\psi}\ket{\mathrm{init}_c}$, and $\bra{\mathrm{init}_c}\Pi_{h,\mathcal{Z}}\ket{\mathrm{init}_c}$ is a projector.
\end{lemma}

\begin{proof}
We fix $h$ and evaluate how $U$ and $\Pi_{h,\mathcal{Z}}$ act on states initialized with $\ket{\mathrm{init}_c}$. Since $U$ is unitary and $\ket{\gamma_{c,h}}$ is a fixed unit vector, $U_{c,h}$ preserves inner products on the computational basis and is unitary. By linearity, $U^\dagger(\ket{\phi}\ket{c}\ket{h}\ket{\gamma_{c,h}}) = (U_{c,h}^\dagger\ket{\phi})\ket{c}\ket{h}\ket{0}$ for every main-register state~$\ket{\phi}$. For any main-register state $\ket{\psi}$, we have $\widehat P_h^\dagger(\ket{\psi}\ket{c}\ket{0}\ket{0}) = (P_h^\dagger\ket{\psi})\ket{c}\ket{h}\ket{0}$. Since $\ket{\gamma_{c,h}}$ does not depend on the main register, $\Pi^{\mathrm{out}}_{\mathcal{Z}}\otimes I$ leaves $\ket{c}\ket{h}\ket{\gamma_{c,h}}$ unchanged, and $U^\dagger$ maps $\ket{\gamma_{c,h}}$ back to~$\ket{0}$:
\begin{align*}
  \widehat{P}_h U^\dagger(\Pi^{\mathrm{out}}_{\mathcal{Z}}\otimes I)U \widehat{P}_h^\dagger(\ket{\psi}\ket{c}\ket{0}\ket{0})
  &= \widehat{P}_h U^\dagger\bigl((\Pi^{\mathrm{out}}_{\mathcal{Z}} U_{c,h} P_h^\dagger\ket{\psi})\ket{c}\ket{h}\ket{\gamma_{c,h}}\bigr) \\
  &= \widehat{P}_h\bigl((U_{c,h}^\dagger \Pi^{\mathrm{out}}_{\mathcal{Z}} U_{c,h} P_h^\dagger\ket{\psi})\ket{c}\ket{h}\ket{0}\bigr) \\
  &= (P_h U_{c,h}^\dagger \Pi^{\mathrm{out}}_{\mathcal{Z}} U_{c,h} P_h^\dagger\ket{\psi})\ket{c}\ket{0}\ket{0}.
\end{align*}
Tensoring with $\ket{\Phi_{\mathrm{Bell}}}$ and applying \cref{prop:comp-teleport}(iii) to $\Pi^{\mathrm{out}}_{\mathcal{Z}}\otimes I$ with initial Pauli correction $\widehat P_h$ gives
\[
  \Pi_{h,\mathcal{Z}}(\ket{\psi}\ket{\mathrm{init}_c})
  = (P_h U_{c,h}^\dagger \Pi^{\mathrm{out}}_{\mathcal{Z}} U_{c,h} P_h^\dagger\ket{\psi})\ket{\mathrm{init}_c},
\]
so $\Pi_{h,\mathcal{Z}}\ket{\mathrm{init}_c} = \ket{\mathrm{init}_c}\,P_h U_{c,h}^\dagger \Pi^{\mathrm{out}}_{\mathcal{Z}} U_{c,h} P_h^\dagger$. This identity shows that $\Pi_{h,\mathcal{Z}}$ preserves the subspace of states of the form $\ket{\psi}\ket{\mathrm{init}_c}$, and multiplying on the left by $\bra{\mathrm{init}_c}$ shows that $\bra{\mathrm{init}_c}\Pi_{h,\mathcal{Z}}\ket{\mathrm{init}_c} = P_h U_{c,h}^\dagger \Pi^{\mathrm{out}}_{\mathcal{Z}} U_{c,h} P_h^\dagger$ is a projector.
\end{proof}

\subsection{Universal circuit, Pauli correction, and change of basis}\label{app:compiler-univ}

We next construct the fixed circuit $U_{\mathrm{prog}} = U_{\mathrm{Bell}} U_{\mathrm{univ}} U_{\mathrm{corr}}$ over $\{H,\mathrm{CNOT},\mathrm{CCZ}\}$ and determine how the basis change $F_c$ conjugates its adaptive measurements.

\paragraph{Specification of $U_{\mathrm{prog}}$.} Let $C$ be an $s_C$-gate circuit on the $n$ qubits of $o\otimes\mathcal{H}$. For each of the $s_C$ gate positions, $U_{\mathrm{univ}}$ executes three stages:
\begin{enumerate}[label=(\arabic*)]
\item For $i\in\{1,2,3\}$, a sequence of individually controlled swaps $(i,j)$ for $i<j\le n$ moves the gate's $i$-th distinct target qubit, which sits at position at least~$i$, to qubit~$i$ and activates at most one swap in each sequence.
\item Individually controlled $H_1$, $\mathrm{CNOT}_{1\to 2}$, and $\mathrm{CCZ}_{1,2,3}$ subcircuits apply the selected gate on qubits $1,2,3$.
\item The controlled swaps from stage~(1) run in reverse order under the same control bits to restore all qubits to their original positions.
\end{enumerate}
In total, $U_{\mathrm{univ}}$ uses $O(s_C n)$ controlled operations, each controlled by a dedicated bit of the circuit-description string~$c$.

Using standard $O(1)$-gate circuits for $\mathrm{CCNOT}$ and $\mathrm{CSWAP}$ over $\{H,\mathrm{CNOT},\mathrm{CCZ}\}$~\cite{NC00}, we compile each controlled operation with at most one ancilla. A controlled $\mathrm{CNOT}$ is one $\mathrm{CCNOT}$ gate, and a controlled $\mathrm{CCZ}$ computes and uncomputes the AND of its control qubit and first target qubit in a fresh $\ket{0}$ ancilla. A controlled $H$ with control bit $c_\kappa$ controlled-swaps its target with a fresh $\ket{0}$ ancilla, applies $H$ to the ancilla, and swaps back, with $c_\kappa$ placed first in the $\mathrm{CCZ}$ gate of its first $\mathrm{CCNOT}$. We order $c=(c_\kappa)$ by first use, as needed in \cref{app:reachable}, and write $C_c$ for the circuit implemented on $o\otimes\mathcal{H}$, so $C_c=C$ when $c$ describes~$C$. Every control bit is preserved and each controlled-$H$ ancilla ends in the input-independent state $H^{1-c_\kappa}\ket{0}$.\footnote{Restoring controlled-$H$ ancillas to $\ket{0}$ is impossible over $\{H,\mathrm{CNOT},\mathrm{CCZ}\}$: any circuit with $n_H$ Hadamard gates has matrix entries in $2^{-n_H/2}\mathbb{Z}$, which cannot contain both $1$ and $1/\sqrt{2}$.} Thus $U_{\mathrm{univ}}(\ket{\psi}\ket{c}\ket{0}) = (C_c\ket{\psi})\ket{c}\ket{\gamma_c}$ for a unit state $\ket{\gamma_c}$ independent of~$\ket{\psi}$.

From \cref{sec:chan-to-unitary} and $\lambda\ge 2$, we have $n_A=n_B+e-n_X\ge 4$. Using $n_A-1$ fresh $\ket{0}$ ancillas and $O(n)$ gates over $\{H,\mathrm{CNOT},\mathrm{CCZ}\}$, the circuit $U_{\mathrm{corr}}$ first computes the OR of the qubits of $A$ into an ancilla $q_{\mathrm{OR}}$. For each qubit $p$ of $o\otimes X$, it then applies $(P_h)_p = X^{h^Z_p}Z^{h^X_p}$ controlled on $q_{\mathrm{OR}}$ and the corresponding qubits of~$h$ using one $\mathrm{CCZ}$ gate followed by one $\mathrm{CCNOT}$ gate, which introduces no relative phase, and uncomputes the OR to realize $U^{(h)}_{\mathrm{corr}}$ of \cref{sec:program} while restoring all $n_A-1$ ancillas to~$\ket{0}$. Composing $U_{\mathrm{corr}}$, $U_{\mathrm{univ}}$, and the $2n_B$-gate transformation $U_{\mathrm{Bell}} = \bigotimes_{a=1}^{n_B}(H\otimes I)\,\mathrm{CNOT}_a$ from $B$ to $R_{\mathrm{out}}$ defines a fixed circuit $U_{\mathrm{prog}}$ determined by $(n_X,n_B,n_A,s_C)$ and the positions of $X$ and $B$ in $\mathcal{H}$. For every state $\ket{\psi}$ of $\mathcal{K}$ and any reference register, $U_{\mathrm{prog}}$ satisfies
\begin{equation}\label{eq:prog-action}
  U_{\mathrm{prog}}\bigl(\ket{\psi}\ket{c}\ket{h}\ket{0}\bigr)
  = \bigl(U_{\mathrm{Bell}}(C_c\otimes I_{R_{\mathrm{out}}})\,U^{(h)}_{\mathrm{corr}}\ket{\psi}\bigr)\ket{c}\ket{h}\ket{\gamma_c}\ket{0}.
\end{equation}

\paragraph{The basis change.} We write the basis-change unitary $F$ of \cref{fig:registers}, denoted $F_c$ to show its dependence on~$c$, as
\[
  F_c = \bigotimes_{(u,v)} F_{uv} \otimes \bigotimes_w X^{c_w}H_w,
  \qquad
  F_{uv} = \mathrm{CNOT}_{u\to v}(I\otimes H_v),
\]
where $(u,v)$ runs over all input, output, and gate-teleportation Bell pairs with first qubit $u$ and second qubit $v$, so $(u,v)=(\mathsf L,\mathsf R)$ on gate-teleportation pairs, while $c_w=c_\kappa$ on qubits holding $c$ and $c_w=0$ on all other single qubits. Thus $F_c\ket{+}^{\otimes m}$ is the initial logical state. We let $\pi_{\theta,\beta}=(I+(-1)^\beta\theta)/2$ for $\theta\in\{X,Z\}$ and $\beta\in\{0,1\}$. Conditioned on $h$ and $r_{<j}$, measurement $j\in\{1,\dots,t+1\}$ has projector
\[
  \Pi_j(b\mid h,r_{<j})
  = \sum_{\substack{s\in\{0,1\}^{\mathcal{S}_j}\\ f_j(s\mid h,r_{<j})=b}}\ \bigotimes_{w\in\mathcal{S}_j} \pi_{\theta_{j,w},s_w}.
\]
For $j=t+1$, we write $\Pi_{\mathrm{fin}}$ for $\Pi_{t+1}$ and take $f_{t+1}$ to be the identity on the uncorrected final string $s=s_{\mathrm{fin}}=r_{t+1}$ of \cref{app:compiler-teleport}. Grouping these outcomes by $z=g(h,r)$, namely the corrected bits of $s_{\mathrm{fin}}\oplus\xi^{\mathrm{fin}}$ on $R_{\mathrm{out}}$ and $B$, produces the final Bell outcome. Below we suppress $I_{\mathrm{pub}}$ on the first qubits of the input and output Bell pairs when conjugating $\Pi_j(b\mid h,r_{<j})$ by $F_c$.

\begin{lemma}[Adaptive measurements conjugated by $F_c$]\label{lem:comp-conj}
Fix a circuit-description string $c$.
\begin{enumerate}[label=(\roman*)]
\item Before conjugation by $F_c$, each measurement $\Pi_j$ acts on at most one qubit of each Bell pair and on none of the first qubits of the input and output Bell pairs.
\item For each $j$, there exist a $c$-independent qubit subset $\mathcal{S}'_j$, a $c$-independent basis $\theta'_j\in\{X,Z\}^{\mathcal{S}'_j}$, and a $c$-independent $\F_2$-linear map $M_j : \{0,1\}^{\mathcal{S}'_j} \to \{0,1\}^{\mathcal{S}_j}$ such that for every $h$, $r_{<j}$, and $b$,
\begin{equation}\label{eq:comp-conj}
  F_c^\dagger\Pi_j(b\mid h,r_{<j})F_c
  = \sum_{\substack{d\in\{0,1\}^{\mathcal{S}'_j}\\ f_j(M_j(d)\oplus c^{(j)}\mid h,r_{<j})=b}}\ \bigotimes_{w'\in\mathcal{S}'_j}\pi_{\theta'_{j,w'},d_{w'}},
\end{equation}
where $c^{(j)}\in\{0,1\}^{\mathcal{S}_j}$ equals $c_\kappa$ on each qubit holding $c_\kappa$ that is measured in basis $Z$, and zero elsewhere.
\item Conjugating by $F_c$ maps the initial state from $F_c\ket{+}^{\otimes m}$ to $\ket{+}^{\otimes m}$, commutes with external registers, preserves projector products, orthogonality, and completeness, and sends any isometry identity $\Pi V = V\Lambda$ to $(F_c^\dagger\Pi F_c)(F_c^\dagger V) = (F_c^\dagger V)\Lambda$.
\end{enumerate}
\end{lemma}

\begin{proof}
We check each part using the factorized form of $F_c$. For~(i), step $\tau$ measures $\mathsf{M}_\tau$ and the fresh first qubits $\mathsf{L}_\tau$ of its gate-teleportation Bell pairs. Every qubit in $\mathsf{M}_\tau$ is the second qubit of an input or output Bell pair, a single qubit initialized in $\ket{0}$ or $\ket{c_w}$, or the second qubit $\mathsf{R}_{\tau'}$ ($\tau'<\tau$) of an earlier gate-teleportation Bell pair whose first qubit $\mathsf{L}_{\tau'}$ was already measured, whereas $\mathsf{R}_\tau$ is measured only at a later step or in $\mathsf{Out}$. Thus no measurement acts on both qubits of any Bell pair, $\mathsf{Out}$ holds no first qubit of any Bell pair, and $U_{\mathrm{prog}}$ never acts on the first qubits of the input and output Bell pairs.

For~(ii), Clifford conjugation gives
\begin{align*}
  F_{uv}^\dagger(Z_u,X_u,Z_v,X_v)F_{uv} &= (Z_u,\,X_uZ_v,\,Z_uX_v,\,Z_v), \\
  (X^{c_w}H)^\dagger(Z,X)(X^{c_w}H) &= \bigl((-1)^{c_w}X,\,Z\bigr).
\end{align*}
Hence each $w\in\mathcal{S}_j$ satisfies $F_c^\dagger\theta_{j,w}F_c = (-1)^{c^{(j)}_w}\prod_{w'\in\mathcal{N}_w}\theta'_{j,w'}$, where $\mathcal{N}_w$ lies inside the Bell pair of $w$ or equals $\{w\}$, and each $\theta'_{j,w'}\in\{X,Z\}$ depends only on $w$ and $\theta_{j,w}$. By part~(i), the sets $\mathcal{N}_w$ for $w\in\mathcal{S}_j$ are pairwise disjoint. We set $\mathcal{S}'_j = \bigcup_{w\in\mathcal{S}_j}\mathcal{N}_w$, whose size exceeds $|\mathcal{S}_j|$ whenever $|\mathcal{N}_w|=2$, namely for $X_u$ or $Z_v$. Each conjugated eigenprojector expands as
\[
  F_c^\dagger\pi_{\theta_{j,w},s_w}F_c
  = \sum_{\substack{d\in\{0,1\}^{\mathcal{N}_w}\\ \bigoplus_{w'\in\mathcal{N}_w}d_{w'}=s_w\oplus c^{(j)}_w}}\ \bigotimes_{w'\in\mathcal{N}_w}\pi_{\theta'_{j,w'},d_{w'}}.
\]
Tensoring over $w\in\mathcal{S}_j$ gives \cref{eq:comp-conj} with the public parity map $M_j(d)_w = \bigoplus_{w'\in\mathcal{N}_w} d_{w'}$, so only $c^{(j)}$ depends on $c$. Part~(iii) follows from unitary conjugation by $F_c$.
\end{proof}

\subsection{Circuit independence of the other oracles and of the measurement bases}\label{app:compiler-indep}

We now prove \cref{lem:circuit-indep} by checking items~(i) through~(v) from \cref{lem:comp-conj}.

\begin{proof}[Proof of \cref{lem:circuit-indep}]
We verify items~(i) and~(ii) first. The fixed authentication keys, subspaces $A^{\mathrm{sig}}_u$, instance nonces, and permutation $\pi$ determine every set $A_y$, its size $N_A$, the bijections $\beta_y$ and $\beta_y^{-1}$, and the valid-tuple set $\mathcal{T}$ independently of~$c$. They therefore determine $\varphi$, $\varphi^{-1}$, and $\mathsf{Mem}_{\mathcal{T}}$ independently of~$c$, which proves~(i) and the membership part of~(ii). On each input or output Bell pair $(u,v)$ with first qubit~$u$ and second qubit~$v$, the proof of \cref{lem:comp-conj}(ii) gives $F_c^\dagger Z_u F_c = Z_u$ and $F_c^\dagger X_u F_c = X_u Z_v$, so the teleportation oracles are also independent of~$c$. This completes~(ii).

For~(iii), the security parameter $\lambda$ and the circuit parameters determine $U_{\mathrm{prog}}$, the integers $(m,n_{\mathrm{in}},n_B,t)$, and the unconjugated qubit subsets $(\mathcal{S}_j)_{j=1}^{t+1}$. By \cref{lem:comp-conj}(ii), they also determine $(\mathcal{S}'_j,\theta'_j,M_j)_{j=1}^{t+1}$ and all oracle input and output lengths independently of~$c$.

For~(iv) and~(v), each measurement oracle $O_j$ checks the instance nonce, the signature $\sigma$, the earlier labels computed from $F_{\mathrm{lab}}$, and the queried strings on $\mathcal{S}'_j$ in bases $\theta'_j$ before evaluating $f_j$, and returns $\bot$ whenever any check fails. Thus its verification checks, decoding bases, and responses to invalid inputs do not depend on~$c$. When all checks pass, $O_j$ decodes $d\in\{0,1\}^{\mathcal{S}'_j}$, evaluates $r_j = f_j(M_j(d)\oplus c^{(j)}\mid h,r_{<j})$ by \cref{eq:comp-conj}, outputs $0\Vert w_{j,r_j}$ for $j\le t$ or $0\Vert g(h,r)$ for $j=t+1$, and uncomputes all intermediate values, so $c$ enters only through the modulo-two shifts~$c^{(j)}$.
\end{proof}

\subsection{Logical action of the measurement oracles}\label{app:compiler-proj}

We next combine \cref{lem:comp-const} with the action of $U_{\mathrm{prog}}$ in \cref{eq:prog-action} to prove \cref{lem:exact-bell}.

\begin{proof}[Proof of \cref{lem:exact-bell}]
We fix $h$ and let $c$ describe $C$, so $C_c=C$. By \cref{prop:comp-teleport}(i), $\{\Pi_{h,r}\}_r$ is complete and orthogonal on $\mathcal{V}$. We apply \cref{lem:comp-const} to $U_{\mathrm{prog}}$ with the private registers $\mathcal{K}$ as the main register and $\ket{\mathrm{init}_c}=\ket{\mathrm{aux}_0}$. For each $z=(\xi,\zeta)\in\{0,1\}^{2n_B}$, we let $\mathcal{Z}_z$ be the set of main-register output strings equal to $\zeta$ on $B$ and $\xi$ on $R_{\mathrm{out}}$, so that $\Pi^{(z)}_h = \Pi_{h,\mathcal{Z}_z}$ and
\[
  \Pi^{\mathrm{out}}_{\mathcal{Z}_z}
  = \ket{\zeta}\!\bra{\zeta}_B \otimes \ket{\xi}\!\bra{\xi}_{R_{\mathrm{out}}} \otimes I_{oE}.
\]
By \cref{eq:prog-action}, every computational-basis state of $\mathcal{K}$, including states with $A\neq 0$, satisfies the hypothesis of \cref{lem:comp-const} with input-independent ancilla $\ket{\gamma_c}\ket{0}$ and unitary $U_{c,h} = U_{\mathrm{Bell}}(C\otimes I_{R_{\mathrm{out}}})U^{(h)}_{\mathrm{corr}}$, which gives
\[
  \Pi^{(z)}_h\ket{\mathrm{aux}_0}
  = \ket{\mathrm{aux}_0}\,P_h U_{c,h}^\dagger \Pi^{\mathrm{out}}_{\mathcal{Z}_z} U_{c,h} P_h^\dagger.
\]

On each $(B_a,R_{\mathrm{out},a})$ pair, $(H\otimes I)\mathrm{CNOT}_a$ maps $(I\otimes X^{\xi_a}Z^{\zeta_a})\ket{\Phi^+} = 2^{-1/2}\sum_{b\in\{0,1\}}(-1)^{\zeta_a b}\ket{b}\ket{b\oplus\xi_a}$ to $\ket{\zeta_a}\ket{\xi_a}$. Tensoring over $a\in\{1,\dots,n_B\}$ gives
\begin{equation}\label{eq:bell-basis}
  U_{\mathrm{Bell}}^\dagger\,\Pi^{\mathrm{out}}_{\mathcal{Z}_z}\,U_{\mathrm{Bell}}
  = I_o\otimes\Pi^{BR_{\mathrm{out}}}_z\otimes I_E.
\end{equation}
Combining \cref{eq:bell-basis,eq:Qy} gives $U_{c,h}^\dagger \Pi^{\mathrm{out}}_{\mathcal{Z}_z} U_{c,h} = (U^{(h)}_{\mathrm{corr}})^\dagger Q_z U^{(h)}_{\mathrm{corr}}$. Substituting $U^{(h)}_{\mathrm{corr}}P_h^\dagger = L_h^\dagger$ into the expression for $\Pi^{(z)}_h\ket{\mathrm{aux}_0}$, we obtain
\[
  \Pi^{(z)}_h\ket{\mathrm{aux}_0} = \ket{\mathrm{aux}_0}\,L_h Q_z L_h^\dagger,
\]
which proves \cref{eq:exactproj}. Since $L_h Q_z L_h^\dagger$ is a projector and $\braket{\mathrm{aux}_0}{\mathrm{aux}_0}=1$, we obtain $\bra{\mathrm{aux}_0}\Pi^{(z)}_h\ket{\mathrm{aux}_0} = L_h Q_z L_h^\dagger$, so $\Pi^{(z)}_h$ preserves $\mathcal{K}\otimes\ket{\mathrm{aux}_0}$. Finally, by \cref{lem:comp-conj}(iii), all of these statements continue to hold after we conjugate the projectors by $F_c$ and start from $\ket{+}^{\otimes m}$. This is the state to which we apply \cref{lem:funcauth}, and we bound the error from authentication rejections in \cref{app:recovery}.
\end{proof}

\begin{remark}[Necessity of including the ancilla register $A$ in $\mathcal{K}$]\label{rem:ancilla-in-K}
If we placed $A$ in the auxiliary register rather than $\mathcal{K}$, then \cref{lem:exact-bell} would fail because $\Pi^{(z)}_h$ would not preserve $\mathcal{K}_0\otimes\ket{0}_A\otimes\ket{\mathrm{aux}_0}$. By \cref{eq:exactproj,eq:correction}, $\Lambda = \bra{0}_A\bra{\mathrm{aux}_0}\Pi^{(z)}_h\ket{\mathrm{aux}_0}\ket{0}_A = P_h(\bra{0}_A Q_z \ket{0}_A)P_h^\dagger$ satisfies
\[
  \opnorm{\bigl(I - \ket{0}\!\bra{0}_A\otimes\ket{\mathrm{aux}_0}\!\bra{\mathrm{aux}_0}\bigr)\Pi^{(z)}_h\ket{\mathrm{aux}_0}\ket{0}_A}^2
  = \opnorm{\Lambda-\Lambda^2}.
\]
For the depolarizing circuit $D$ of \cref{ex:depolarizing}, $\mathcal{R}(U_D)$ has induced POVM element $I/4$ and $\opnorm{C-\mathcal{R}(U_D)}\le 2^{-\lambda}$ keeps $\bra{0}_A Q_z \ket{0}_A$ within $2^{1-\lambda}$ of $I/4$, so for $\lambda\ge 4$ no eigenvalue of $\Lambda$ equals $0$ or~$1$ and $\Lambda-\Lambda^2\neq 0$.
\end{remark}

\subsection{Subspace sampling and circuit synthesis}\label{app:keys-circuit}

We now verify the bounded-trial subspace sampler and the gate-by-gate synthesis of $\mathcal{R}(U_D)$ over $\{H,\mathrm{CNOT},\mathrm{CCZ}\}$.

\paragraph{Subspace sampling.} Evaluating the instance-generation PRF at $y$ once, and at most twice with uncomputation inside each component oracle query, defines $n_y$, the offsets $x_{0,i}\in\F_2^{2\lambda+1}$, the key for $F_{\mathrm{lab}}$, and $N_{\mathrm{try}}=\lceil 3+\lambda^{-1}\log_2(m+2n_{\mathrm{in}})\rceil = O(1)$ independent trials for each of the $m+2n_{\mathrm{in}}$ subspaces. Each trial draws $d=\lambda$ uniform vectors in $\F_2^{2\lambda}$ for $A^{\mathrm{sig}}_u$, or $d=\lambda+1$ uniform vectors in $\F_2^{2\lambda+1}$ for $S_i\subset P_i$ with the first $\lambda$ vectors spanning $S_i$. Linear independence fails in one trial with probability at most $\sum_{j<d}2^{j-d-\lambda}<2^{-\lambda}$, and conditioned on independence the sampled subspace or nested pair is uniform. Selecting the first linearly independent trial, or a fixed default basis if all $N_{\mathrm{try}}$ trials fail, guarantees the prescribed dimensions for every seed within statistical distance $(m+2n_{\mathrm{in}})2^{-N_{\mathrm{try}}\lambda}\le 2^{-3\lambda}$ of uniform.

\paragraph{Synthesis and padding.} We compile $\mathcal{R}(U_D)$ gate by gate. Let $N_{\mathrm{gate}}\ge 1$ be a public polynomial bound on the number of elementary gates in the purified circuit $U_D$. Purifying a classically controlled gate turns it into a controlled gate in $U_D$ and increases the number of qubits it acts on by at most~$1$. For a $k_0$-qubit gate $G$, we compile $\mathcal{R}(G)$ on $k=\max\{4,k_0+1\}=O(1)$ qubits, reusing the same qubit $o$ for all gates and adding idle qubits of $\mathcal{H}$ when $k_0+1<4$, which exist because $e\ge 4$ for $\lambda\ge 2$. Every $\mathcal{R}(G)$ lies in $\mathrm{SO}(2^k)$ since $\det\mathcal{R}(G)=|\det G|^2=1$.

\begin{fact}[Density of $\{H,\mathrm{CNOT},\mathrm{CCZ}\}$ in $\mathrm{SO}(2^k)$~{\cite{Shi03,Aha03}}]
For every $k\ge 4$, the self-inverse gate set $\{H,\mathrm{CNOT},\mathrm{CCZ}\}$ generates a dense subgroup of $\mathrm{SO}(2^k)$.
\end{fact}

On $k\ge 4$ qubits, each gate in $\{H,\mathrm{CNOT},\mathrm{CCZ}\}$ is self-inverse and acts on at most $3$ qubits, so it has determinant~$1$, conjugating one qubit of $\mathrm{CCZ}$ by $H$ gives the Toffoli gate, and Toffoli together with $H$ generates a dense subgroup of $\mathrm{SO}(2^k)$~\cite{Shi03,Aha03}. Since $\mathrm{SO}(2^k)$ is compact, connected, and semisimple, Kuperberg's deterministic Solovay--Kitaev algorithm (Theorems~1.2 and~1.4 and Corollary~1.3 of~\cite{Kup23}) synthesizes each $\mathcal{R}(G)$ to operator-norm error $2^{-\lambda}/N_{\mathrm{gate}}$ in polynomial time (\cref{def:circuits}), and multiplicativity of $\mathcal{R}$ with telescoping gives $\opnorm{C-\mathcal{R}(U_D)}\le 2^{-\lambda}$. Given a public upper bound $s_{C,0}$ on the compiled gate count, we pad $C$ to $s_C=s_{C,0}+4$ gates using a five-gate $\mathrm{CNOT}$ identity if the gap is odd and $H^2$ pairs for the remaining even gap.

\subsection{Functionally equivalent circuits with distinct measurement oracles}\label{app:reachable}

We close this appendix by showing that two functionally equivalent circuits can produce measurement oracles that differ on an input queried with nonzero amplitude during honest evaluation.

\begin{example}[Measurement oracles of functionally equivalent circuits]\label{ex:reachable}
Let $D_0$ be the circuit that applies a $\mathrm{CNOT}$ gate from its input qubit to a fresh ancilla and discards the ancilla, and let $D_1$ also apply a Hadamard gate to the ancilla before discarding it. Both circuits implement the completely dephasing channel, and we pad $D_0$ and $D_1$ to common circuit parameters according to Convention~(1) of \cref{sec:conventions}. For all sufficiently large $\lambda$, when $D_0$ and $D_1$ are obfuscated with the same randomness, their measurement oracles differ on an input that has nonzero amplitude in some query made during honest evaluation.
\end{example}

\begin{proof}
We show that $D_0$ and $D_1$ compile to distinct circuit-description strings whose first disagreement occurs at a query input reached with nonzero amplitude. On input $\ket{0}$, the discarded ancilla ends in $\ket{0}$ for $D_0$ and in $\ket{+}$ for $D_1$, so for $\lambda\ge 2$ we have $\opnorm{\mathcal{R}(U_{D_0})-\mathcal{R}(U_{D_1})} \ge \norm{\ket{0}-\ket{+}} = (2-\sqrt{2})^{1/2} > 2\cdot 2^{-\lambda}$. Since the compiled circuits lie within operator-norm distance $2^{-\lambda}$ of these unitaries and share common circuit parameters by Convention~(1), they differ, and so do their circuit-description strings $c_0$ and $c_1$. Consider the first position where $c_0$ and $c_1$ differ, with distinct bit values $b_0 \neq b_1$. In $U_{\mathrm{univ}}$, the first gate acting on this qubit is the $\mathrm{CCZ}$ of a $\mathrm{CCNOT}$ gate, where the accumulated Pauli correction is still trivial. For $a\in\{0,1\}$, its $Z_{\mathsf{M}}Z_{\mathsf{L}}$ observable conjugates under $F_{c_a}$ to $(-1)^{b_a} X_{\mathsf{M}}Z_{\mathsf{L}}$ by \cref{lem:comp-conj}, which shifts its outcome bit by $b_a\bmod 2$. Since $b_0\neq b_1$, the corresponding measurement oracles return distinct labels on every input that passes verification.

Since $c_0$ and $c_1$ are ordered by first use, all earlier adaptive measurements depend only on bits where $c_0$ and $c_1$ agree, so by \cref{lem:comp-conj}(ii) and \cref{lem:circuit-indep} both honest evaluations arrive at this oracle in the same query state $\ket{\phi}$. Applying \cref{lem:test-modified} of \cref{app:recovery} to the prefix of query steps preceding this oracle shows that $\ket{\phi}$ and the corresponding state $\ket{\widetilde\phi}$ in the modified evaluation $\widetilde V_{\mathrm{eval}}$ satisfy $\norm{\ket{\phi}-\ket{\widetilde\phi}} = O(t\sqrt{m}\,2^{-\lambda/2})$. Let $\Pi_{\mathrm{acc}}$ project onto inputs that pass verification in this query, meaning that the instance nonce matches, all checked subspace-state and authenticated-qubit strings are valid, and all earlier labels match. In $\ket{\widetilde\phi}$, the instance nonce and all earlier labels match, and an input fails verification only when the zero vector appears in a checked subspace-state register~$u$ or, after $H^{\otimes(2\lambda+1)}$, in an authenticated qubit~$i$ decoded in basis~$X$. Using the commuting zero-vector projectors $\Pi^{\mathrm{zero}}_i$ and $\Pi^{\mathrm{zero}}_u$ of \cref{lem:modified-queries}(b) together with the uniform weight $2^{-\lambda}$ on $0$ in each signed subspace state, we obtain
\[
  \norm{(I-\Pi_{\mathrm{acc}})\ket{\widetilde\phi}}^2
  \le \sum_i \norm{\Pi^{\mathrm{zero}}_i\ket{\widetilde\phi}}^2
    + \sum_u \norm{\Pi^{\mathrm{zero}}_u\ket{\widetilde\phi}}^2
  \le (m+2n_{\mathrm{in}})2^{-\lambda}.
\]
Taking square roots and combining this bound with $\norm{\ket{\phi}-\ket{\widetilde\phi}} = O(t\sqrt{m}\,2^{-\lambda/2})$ gives $\norm{\Pi_{\mathrm{acc}}\ket{\phi}} \ge 1 - O(t\sqrt{m}\,2^{-\lambda/2}) > 0$ for all sufficiently large~$\lambda$.
\end{proof}

\section{Evaluation correctness}\label{app:recovery}

In this appendix, we prove \cref{lem:evalcorrect} by introducing a modified evaluation $\widetilde V_{\mathrm{eval}}$ that accepts the zero vector in \cref{app:coherent-test}, computing its channel in \cref{app:modified-eval}, and summing the single-query rejection errors in \cref{app:evalcorrect-proof}.

\subsection{Purified evaluation and modified queries}\label{app:coherent-test}

We first purify Steps~(3) through~(6) of the evaluation algorithm, define the modified evaluation, and analyze each single query step.

\paragraph{Purified evaluation.} We fix $D$, $K$, $(y,n_y)$, and $C$ in the notation of \cref{sec:chan-to-unitary,sec:program}. Let $X_{\mathrm{ev}}$ and $B_{\mathrm{ev}}$ denote the evaluator's input and output registers, identified with $X$ and $B$, let $W$ denote all remaining work registers, and set $\mathrm{Enc} = \bigotimes_{i=1}^m \mathrm{Enc}_{k_i}$. Conditioned on $(y,n_y)$, Steps~(1) and~(2) of \cref{sec:program} append a state $\ket{w_0}$ on $B_{\mathrm{ev}}W$, which we also view as the isometry $\ket{\psi}\mapsto\ket{\psi}\otimes\ket{w_0}$. Specifically, $\ket{w_0}$ holds $\ket{o_+}$ on $o_{\mathrm{ev}}$, $\ket{\Phi^+}^{\otimes n_B}$ on $B_{\mathrm{ev}}B'$, fresh $\ket{0}$ registers, and the instance state $\ket{A_y} = \mathrm{Enc}\ket{+}^{\otimes m} \otimes \bigotimes_{u=1}^{2n_{\mathrm{in}}} \ket{A^{\mathrm{sig}}_u}$.

We let $V_{\mathrm{eval}}$ purify Steps~(3) through~(6) and group each oracle call together with its surrounding $H^{\otimes(2\lambda+1)}$ gates on $X$-decoded authenticated qubits into one query step $\mathsf{P}_s$ for $s\in\{1,\dots,N_q\}$. In total, $V_{\mathrm{eval}}$ executes $N_q = 4(n_{\mathrm{in}}+n_B) + t + 1$ query steps of three kinds:
\begin{itemize}
\item $2(n_{\mathrm{in}}+n_B)$ $Z$-teleportation query steps in Step~(3), each decoding one authenticated qubit in basis~$Z$.
\item $2(n_{\mathrm{in}}+n_B)$ $X$-teleportation query steps in Step~(3), each decoding one authenticated qubit in basis~$X$ and one in basis~$Z$.
\item $t+1$ measurement query steps for $O_1,\dots,O_{t+1}$ in Step~(5), each decoding at most $m$ authenticated qubits in basis~$X$ and checking $2n_{\mathrm{in}}$ subspace-state registers by \cref{eq:comp-conj}.
\end{itemize}
Since $m$ counts all qubits of the input and output Bell pairs and $U_{\mathrm{corr}}$ and $U_{\mathrm{Bell}}$ apply disjoint gates to $o\otimes X$ and $R_{\mathrm{out}}$, we have $n_{\mathrm{in}}+n_B \le \min\{m,t\}$. Steps~(4) and~(6) are local unitaries outside the authenticated qubits. Step~(4) signs $h$ using controlled $H^{\otimes 2\lambda}$ gates and leaves $\tilde{h}$ unsigned, while Step~(6) applies $U_{z,\tilde{h}}=Z^{\zeta\oplus\tilde{h}^X}X^{\xi\oplus\tilde{h}^Z}$ to $B_{\mathrm{ev}}$. By deferred measurement, the channel implemented on instance~$y$ is
\[
  \Psi_{K,y}(\rho) = \Tr_{X_{\mathrm{ev}}W}\bigl[V_{\mathrm{eval}}(\rho\otimes\ket{w_0}\!\bra{w_0})V_{\mathrm{eval}}^\dagger\bigr].
\]
When we apply the basis change $F$ to the logical qubits, mapping $\ket{+}^{\otimes m}$ to $F\ket{+}^{\otimes m}$, the oracles act through the unconjugated projectors $\Pi_j(b\mid h,r_{<j})$ for $j\le t$, $\Pi_{\mathrm{fin}}(r_{t+1}\mid h,r_{\le t})$, $\Pi_{h,r}$, and $\Pi^{(z)}_h$ of \cref{app:compiler-univ,lem:comp-conj}.

\paragraph{Modified evaluation.} We define $\widetilde V_{\mathrm{eval}}$ and its channel $\widetilde\Psi_{K,y}$ by replacing each query step $\mathsf{P}_s$ with a modified query step $\widetilde{\mathsf{P}}_s$ that accepts the zero vector. In $X$-basis decoding $\widetilde{\mathsf{P}}_s$ evaluates $w\mapsto w\cdot\Delta_i$ on all $w\in S_i^\perp$, and in signature checks it accepts every vector $\sigma_u$ in $A^{\mathrm{sig}}_u$ or $(A^{\mathrm{sig}}_u)^\perp$. Decoding in basis~$Z$ and label checks remain unchanged, so $\widetilde{\mathsf{P}}_s=\mathsf{P}_s$ on all $Z$-teleportation query steps.

To state the logical action of $\widetilde{\mathsf{P}}_s$, consider the authenticated qubits decoded by $\mathsf{P}_s$ in bases $\theta_i\in\{Z,X\}$ in the notation of \cref{app:auth-setting}. For each bit string $d=(d_i)$ on these decoded coordinates, we define the logical projector $\pi_d = \bigotimes_i \ket{\theta_i,d_i}\!\bra{\theta_i,d_i}$, extended as the identity on all remaining authenticated qubits. We let $\ket{\beta}$ range over computational-basis states of the classical query-input registers, which hold the instance index, the instance nonce, and, for measurement queries, $h$, $\sigma$, and the earlier labels. Finally, we write $v(\beta,d)$ for the oracle's answer on classical input $\beta$ and decoded bits~$d$, which equals $\bot$ only when the instance-nonce, signature, or label check fails on~$\beta$.

\begin{lemma}[Modified queries on encoded states]\label{lem:modified-queries}
Let $\mathsf{P}_s$ be any query step in $V_{\mathrm{eval}}$ and $\widetilde{\mathsf{P}}_s$ be its modified counterpart in $\widetilde V_{\mathrm{eval}}$, with $\pi_d$, $\ket{\beta}$, and $v(\beta,d)$ defined above.
\begin{enumerate}[label=(\alph*)]
\item On $\mathrm{range}(\mathrm{Enc}\otimes I)$, the modified query step $\widetilde{\mathsf{P}}_s$ never rejects decoded strings, preserves $\mathrm{range}(\mathrm{Enc}\otimes I)$, and satisfies
\[
  \widetilde{\mathsf{P}}_s(\mathrm{Enc}\otimes I)
  = (\mathrm{Enc}\otimes I)\sum_{\beta,d} \pi_d \otimes \ket{\beta}\!\bra{\beta} \otimes \mathrm{XOR}_{v(\beta,d)},
\]
where $\mathrm{XOR}_{v(\beta,d)}$ acts on the query's answer register.
\item For each authenticated qubit $i$ decoded in basis~$X$ by $\mathsf{P}_s$, let $\Pi^{\mathrm{zero}}_i$ project onto $0$ in register~$i$ after $H^{\otimes(2\lambda+1)}$, and for each subspace-state register $u$ checked by $\mathsf{P}_s$, let $\Pi^{\mathrm{zero}}_u$ project onto $0$ in register~$u$. Then every vector $\ket{\phi}$ satisfies
\[
  \norm{(\mathsf{P}_s-\widetilde{\mathsf{P}}_s)\ket{\phi}}^2
  \le 4\sum_i \norm{\Pi^{\mathrm{zero}}_i\ket{\phi}}^2
    + 4\sum_u \norm{\Pi^{\mathrm{zero}}_u\ket{\phi}}^2,
\]
and every $\ket{\phi}\in\mathrm{range}(\mathrm{Enc}\otimes I)$ satisfies $\norm{\Pi^{\mathrm{zero}}_i\ket{\phi}} \le 2^{-\lambda/2}\norm{\ket{\phi}}$.
\end{enumerate}
\end{lemma}

\begin{proof}
We check the logical action in part~(a) on encoded basis states and bound the zero-vector perturbation in part~(b) by commuting projectors. For~(a), it suffices to evaluate $\widetilde{\mathsf{P}}_s$ on basis states $\mathrm{Enc}\ket{d}_\theta\otimes\ket{\beta}\otimes\ket{a}$, where $\ket{d}_\theta = \bigotimes_i \ket{\theta_i,d_i}$ on the decoded qubits, extended by arbitrary basis states on the remaining authenticated qubits, and $\ket{a}$ is any computational-basis state of the answer register. \Cref{lem:auth-correct} covers basis~$Z$. In basis~$X$, \cref{eq:auth-fourier} shows that $H^{\otimes(2\lambda+1)}\mathrm{Enc}_{k_i}\ket{X,d_i}$ is supported on $P_i^\perp$ for $d_i=0$ and on $S_i^\perp\setminus P_i^\perp$ for $d_i=1$. Since $\widetilde{\mathsf{P}}_s$ accepts $0\in P_i^\perp$, every string in this support decodes to $w\cdot\Delta_i=d_i$, so $\widetilde{\mathsf{P}}_s$ maps $\ket{a}$ to $\mathrm{XOR}_{v(\beta,d)}\ket{a}$ and leaves $\mathrm{Enc}\ket{d}_\theta\otimes\ket{\beta}$ unchanged.

For~(b), we let $\Pi^{\mathrm{zero}}$ project onto states having the zero vector in at least one checked subspace-state register or, after $H^{\otimes(2\lambda+1)}$, in at least one authenticated qubit decoded in basis~$X$. Both $\mathsf{P}_s$ and $\widetilde{\mathsf{P}}_s$ are unitary and agree on the kernel of $\Pi^{\mathrm{zero}}$, so $\norm{(\mathsf{P}_s-\widetilde{\mathsf{P}}_s)\ket{\phi}} \le 2\norm{\Pi^{\mathrm{zero}}\ket{\phi}}$. Since the projectors $\Pi^{\mathrm{zero}}_i$ and $\Pi^{\mathrm{zero}}_u$ act on distinct registers, they commute and satisfy $\Pi^{\mathrm{zero}} \le \sum_i \Pi^{\mathrm{zero}}_i + \sum_u \Pi^{\mathrm{zero}}_u$. Taking expectations in $\ket{\phi}$ gives
\[
  \norm{(\mathsf{P}_s-\widetilde{\mathsf{P}}_s)\ket{\phi}}^2
  \le 4\norm{\Pi^{\mathrm{zero}}\ket{\phi}}^2
  \le 4\sum_i \norm{\Pi^{\mathrm{zero}}_i\ket{\phi}}^2
    + 4\sum_u \norm{\Pi^{\mathrm{zero}}_u\ket{\phi}}^2.
\]
Finally, for $\ket{\phi}\in\mathrm{range}(\mathrm{Enc}\otimes I)$, \cref{eq:auth-fourier} shows that the zero vector has amplitude $2^{-\lambda/2}$ in $H^{\otimes(2\lambda+1)}\mathrm{Enc}_{k_i}\ket{X,0}$ and amplitude $0$ in $H^{\otimes(2\lambda+1)}\mathrm{Enc}_{k_i}\ket{X,1}$, which gives $\norm{\Pi^{\mathrm{zero}}_i\ket{\phi}} \le 2^{-\lambda/2}\norm{\ket{\phi}}$.
\end{proof}

\subsection{Channel of the modified evaluation}\label{app:modified-eval}

We next show that on every instance~$y$, the modified evaluation $\widetilde V_{\mathrm{eval}}$ implements $\widetilde\Phi_C$ on input $\ket{o_+}$ without error. In the Bell-basis notation of \cref{app:compiler-teleport}, we abbreviate $\ket{\Omega_h} = \ket{\Omega_{h^Z,h^X}}$, $\ket{\Omega_{\tilde{h}}} = \ket{\Omega_{\tilde{h}^Z,\tilde{h}^X}}$, $\ket{\Omega_z} = \ket{\Omega_{\xi,\zeta}}$, and $\Pi^{BR_{\mathrm{out}}}_z = \ket{\Omega_z}\!\bra{\Omega_z}$. Applying \cref{lem:comp-gate} with $G=I$ and $P=I$, as in Lemma~3.2 of~\cite{HT25}, and commuting $Z^\zeta X^\xi$ past $X^{\tilde{h}^Z}Z^{\tilde{h}^X}$ gives, for $U_{z,\tilde{h}}=Z^{\zeta\oplus\tilde{h}^X}X^{\xi\oplus\tilde{h}^Z}$,
\begin{equation}\label{eq:bell-correction}
  \bigl(\bra{\Omega_z}_{BR_{\mathrm{out}}}\otimes I_{B_{\mathrm{ev}}}\bigr)
  \bigl(I_B\otimes\ket{\Omega_{\tilde{h}}}_{B_{\mathrm{ev}}R_{\mathrm{out}}}\bigr)
  = (-1)^{\tilde{h}^X\cdot(\xi\oplus\tilde{h}^Z)}\,2^{-n_B}\,U_{z,\tilde{h}}^\dagger.
\end{equation}

\begin{lemma}[Channel of the modified evaluation]\label{lem:modified-channel}
For every instance~$y$ and every state $\rho$ of $X_{\mathrm{ev}}$ and a reference register, identifying $X_{\mathrm{ev}}$ with $X$ and $B_{\mathrm{ev}}$ with $B$,
\[
  \Tr_{X_{\mathrm{ev}}W}\bigl[(\widetilde V_{\mathrm{eval}}\ket{w_0}\otimes I)\,\rho\,(\widetilde V_{\mathrm{eval}}\ket{w_0}\otimes I)^\dagger\bigr]
  = (\widetilde\Phi_C\otimes\id)\bigl(\ket{o_+}\!\bra{o_+}\otimes\rho\bigr).
\]
\end{lemma}

\begin{proof}
We follow a pure input state $\rho=\ket{\psi}\!\bra{\psi}$ through Steps~(3) to~(6) of $\widetilde V_{\mathrm{eval}}$, which suffices by linearity. Set $\ket{\psi_+}=\ket{o_+}\otimes\ket{\psi}$. Since $\ket{\psi}\otimes\ket{w_0}\in\mathrm{range}(\mathrm{Enc}\otimes I)$, \cref{lem:modified-queries}(a) reduces every query step to its logical action. Both $\mathrm{Enc}$ and $F$ act only on registers that are traced out at the end, so we drop $\mathrm{Enc}$ and apply $F$ without altering the reduced state on $B_{\mathrm{ev}}$ and the reference register. By \cref{lem:comp-conj}(iii), $F$ maps $\ket{+}^{\otimes m}$ to $\ket{\Phi^+}^{\otimes(n_{\mathrm{in}}+n_B)}\otimes\ket{0}_A\otimes\ket{\mathrm{aux}_0}$. By \cref{lem:comp-gate}, Step~(3) teleports $o_{\mathrm{ev}}\otimes X_{\mathrm{ev}}$ into $o\otimes X$ and $B'$ into $R_{\mathrm{out}}$, records $(h,\tilde{h})$, and uncomputes its temporary oracle answers. Step~(4) then maps each subspace-state register to $\ket{\tau_{h,u}} = (H^{\otimes 2\lambda})^{h_u}\ket{A_u^{\mathrm{sig}}}$ as in \cref{app:auth-correct}, which produces the state
\begin{equation}\label{eq:testteleport}
  \sum_{h,\tilde{h}} 2^{-(n_{\mathrm{in}}+n_B)}
    \ket{h}\ket{\tilde{h}}\otimes\ket{\tau_h}\otimes\ket{\Omega_h}_{o_{\mathrm{ev}}X_{\mathrm{ev}}u_{\mathrm{in}}}\otimes\ket{\Omega_{\tilde{h}}}_{B'u_{\mathrm{out}}}\otimes\ket{\omega_{h,\tilde{h}}},
\end{equation}
where $u_{\mathrm{in}}$ and $u_{\mathrm{out}}$ hold the first qubits of the input and output Bell pairs, $\ket{\tau_h} = \bigotimes_u \ket{\tau_{h,u}}$, and $\ket{\omega_{h,\tilde{h}}} = P_h\ket{\psi_+}\otimes\ket{0}_A\otimes\ket{\Omega_{\tilde{h}}}_{B_{\mathrm{ev}}R_{\mathrm{out}}}\otimes\ket{\mathrm{aux}_0}$. Every $\sigma\in\mathrm{supp}(\ket{\tau_h})$ passes modified signature verification.

In Step~(5), we fix $(h,\tilde{h},\sigma)$ with $\braket{\sigma}{\tau_h}\neq 0$. By \cref{lem:modified-queries}(a) and distinctness of each outcome pair of labels, querying $O_1,\dots,O_{t+1}$ maps $\ket{\omega_{h,\tilde{h}}}$ together with fresh $\ket{0}$ label and answer registers to $\sum_r M_{h,r}\ket{\omega_{h,\tilde{h}}}\otimes\ket{\mathrm{lab}(r_{\le t})}\otimes\ket{0\Vert g(h,r)}$, where $\ket{\mathrm{lab}(r_{\le t})}$ holds the labels of $r_{\le t}$ for $(h,\sigma)$ and $M_{h,r} = \Pi_{\mathrm{fin}}(r_{t+1}\mid h,r_{\le t})\,\Pi_t(r_t\mid h,r_{<t})\cdots\Pi_1(r_1\mid h)$. By \cref{prop:comp-teleport}(i), $\{\Pi_{h,r'}\}_{r'}$ is complete on $\mathcal{V}$ and every adaptive measurement returns $r'_j$ with certainty on $\mathrm{range}(\Pi_{h,r'})$. Thus $M_{h,r}$ acts as the identity on $\mathrm{range}(\Pi_{h,r})$ and maps $\mathrm{range}(\Pi_{h,r'})$ to zero at the first differing coordinate whenever $r'\neq r$, so $M_{h,r}=\Pi_{h,r}$.

When we trace out $\mathcal{V}$ and the label registers, orthogonality of the label states eliminates all cross terms with $r\neq r'$, and grouping transcripts with $g(h,r)=z$ sums the projectors $\Pi_{h,r}$ into $\Pi^{(z)}_h$. We now evaluate $\Pi^{(z)}_h\ket{\omega_{h,\tilde{h}}}$. By \cref{lem:exact-bell}, $\Pi^{(z)}_h$ preserves $\ket{\mathrm{aux}_0}$ and applies $L_h Q_z L_h^\dagger$ to $\mathcal{K}$. By \cref{eq:correction}, $L_h^\dagger$ undoes $P_h$ on $P_h\ket{\psi_+}\otimes\ket{0}_A$ and leaves $\ket{\psi_+}\otimes\ket{0}_A$. Expanding $Q_z$ by \cref{eq:Qy} and setting $\ket{\chi_{\tilde{h}}} = C(\ket{\psi_+}\otimes\ket{0}_A)\otimes\ket{\Omega_{\tilde{h}}}_{B_{\mathrm{ev}}R_{\mathrm{out}}}$, we obtain
\[
  \Pi^{(z)}_h\ket{\omega_{h,\tilde{h}}}
  = \bigl(L_h(C^\dagger\otimes I_{R_{\mathrm{out}}})(I_o\otimes\Pi^{BR_{\mathrm{out}}}_z\otimes I_E)\ket{\chi_{\tilde{h}}}\bigr)\otimes\ket{\mathrm{aux}_0}.
\]
We trace out the unit state $\ket{\mathrm{aux}_0}$ and use cyclicity of the partial trace over $\mathcal{K}$ to cancel the unitary $L_h(C^\dagger\otimes I_{R_{\mathrm{out}}})$. Tracing out $oE$ replaces $C(\ket{\psi_+}\!\bra{\psi_+}\otimes\ket{0}\!\bra{0}_A)C^\dagger$ with $\rho_{\mathrm{out}} = (\widetilde\Phi_C\otimes\id)(\ket{\psi_+}\!\bra{\psi_+})$, and applying \cref{eq:bell-correction} to the remaining trace over $BR_{\mathrm{out}}$ gives
\begin{equation}\label{eq:eval-branches}
\begin{aligned}
  \Tr_{\mathcal{V}}\bigl[\Pi^{(z)}_h\ket{\omega_{h,\tilde{h}}}\!\bra{\omega_{h,\tilde{h}}}\Pi^{(z)}_h\bigr]
  &= \Tr_{BR_{\mathrm{out}}}\bigl[\Pi^{BR_{\mathrm{out}}}_z\bigl(\rho_{\mathrm{out}}\otimes\ket{\Omega_{\tilde{h}}}\!\bra{\Omega_{\tilde{h}}}\bigr)\Pi^{BR_{\mathrm{out}}}_z\bigr] \\
  &= 4^{-n_B}\,U_{z,\tilde{h}}^\dagger\rho_{\mathrm{out}} U_{z,\tilde{h}}.
\end{aligned}
\end{equation}
In Step~(6), we conjugate each $z$-branch on $B_{\mathrm{ev}}$ by $U_{z,\tilde{h}}$ to cancel $U_{z,\tilde{h}}^\dagger$. We then trace out the answer register, the registers holding $(h,\tilde{h},\sigma)$, and the teleported Bell registers. This sums over all $z\in\{0,1\}^{2n_B}$ to cancel $4^{-n_B}$ and over the orthogonal $(h,\tilde{h},\sigma)$ branches with weights $4^{-(n_{\mathrm{in}}+n_B)}|\braket{\sigma}{\tau_h}|^2$, which recovers $\rho_{\mathrm{out}}$.
\end{proof}

\subsection{Error from rejecting the zero vector}\label{app:evalcorrect-proof}

Finally, we bound the operator-norm distance between $V_{\mathrm{eval}}$ and $\widetilde V_{\mathrm{eval}}$ across all $N_q$ query steps and prove \cref{lem:evalcorrect}.

\begin{lemma}[Distance to the modified evaluation]\label{lem:test-modified}
With $N_q$ as in \cref{app:coherent-test}, set
\[
  \epsilon_{\mathrm{zero}}
  = \bigl(4(n_{\mathrm{in}}+n_B) + 2(t+1)\sqrt{m+2n_{\mathrm{in}}}\bigr)\,2^{-\lambda/2}
  = O\bigl(t\sqrt{m}\,2^{-\lambda/2}\bigr).
\]
For every instance~$y$ and every prefix $V_{\mathrm{eval}}^{(q_0)}$ of $V_{\mathrm{eval}}$ containing the first $q_0 \le N_q$ query steps, with corresponding modified prefix $\widetilde V_{\mathrm{eval}}^{(q_0)}$ as used in \cref{app:reachable},
\[
  \opnorm{\bigl(V_{\mathrm{eval}}^{(q_0)}-\widetilde V_{\mathrm{eval}}^{(q_0)}\bigr)\ket{w_0}}
  \le \epsilon_{\mathrm{zero}}.
\]
In particular, $\opnorm{(V_{\mathrm{eval}}-\widetilde V_{\mathrm{eval}})\ket{w_0}} \le \epsilon_{\mathrm{zero}}$.
\end{lemma}

\begin{proof}
We fix an instance~$y$ and decompose $V_{\mathrm{eval}}$ and $\widetilde V_{\mathrm{eval}}$ into interleaved local unitaries and $N_q$ query steps $\mathsf{P}_s$ and $\widetilde{\mathsf{P}}_s$ for $s=1,\dots,N_q$. For any $q_0\le N_q$ and any unit state $\ket{\psi}$ on $X_{\mathrm{ev}}$ and an arbitrary reference register, we obtain by telescoping
\[
  \norm{\bigl(V_{\mathrm{eval}}^{(q_0)}-\widetilde V_{\mathrm{eval}}^{(q_0)}\bigr)(\ket{\psi}\otimes\ket{w_0})}
  \le \sum_{s=1}^{q_0} \norm{(\mathsf{P}_s-\widetilde{\mathsf{P}}_s)\ket{\phi_s}},
\]
where $\ket{\phi_s}$ is the unit state immediately before query step~$s$ in $\widetilde V_{\mathrm{eval}}$. Every local unitary between query steps acts outside the authenticated qubits because the $H^{\otimes(2\lambda+1)}$ basis changes are included in $\mathsf{P}_s$ and $\widetilde{\mathsf{P}}_s$, so each local unitary preserves $\mathrm{range}(\mathrm{Enc}\otimes I)$. Together with \cref{lem:modified-queries}(a) and $\ket{\psi}\otimes\ket{w_0}\in\mathrm{range}(\mathrm{Enc}\otimes I)$, this shows that $\ket{\phi_s}\in\mathrm{range}(\mathrm{Enc}\otimes I)$ for every~$s$.

After Step~(4) signs~$h$, the state of $\widetilde V_{\mathrm{eval}}$ has the form $\sum_h \ket{h}\ket{\tau_h}\ket{\alpha_h}$ with $\sum_h\norm{\ket{\alpha_h}}^2=1$, and all subsequent steps act controlled on $(h,\sigma)$. Since each $\ket{\tau_{h,u}}$ is a uniform superposition over $2^\lambda$ vectors that includes $0$, every state $\ket{\phi_s}$ after Step~(4) satisfies $\norm{\Pi^{\mathrm{zero}}_u\ket{\phi_s}}^2 = 2^{-\lambda}$. Applying \cref{lem:modified-queries}(b) to the three kinds of query steps in \cref{app:coherent-test}, each $Z$-teleportation query step contributes~$0$ and each $X$-teleportation query step contributes at most $2\cdot 2^{-\lambda/2}$. Each measurement query step contributes at most $2\sqrt{m+2n_{\mathrm{in}}}\,2^{-\lambda/2}$. Summing over all $q_0 \le N_q$ query steps gives $\opnorm{(V_{\mathrm{eval}}^{(q_0)}-\widetilde V_{\mathrm{eval}}^{(q_0)})\ket{w_0}} \le \epsilon_{\mathrm{zero}}$. Finally, $n_{\mathrm{in}}+n_B \le \min\{m,t\}$ from \cref{app:coherent-test} gives $\epsilon_{\mathrm{zero}} = O(t\sqrt{m}\,2^{-\lambda/2})$.
\end{proof}

\begin{proof}[Proof of \cref{lem:evalcorrect}]
We combine \cref{lem:modified-channel,lem:test-modified} with the gate-synthesis bound of \cref{sec:chan-to-unitary}. For every instance~$y$, monotonicity of trace distance under partial trace, the pure-state bound $\norm{\ket{u}\!\bra{u}-\ket{v}\!\bra{v}}_1 \le 2\norm{\ket{u}-\ket{v}}$, and \cref{lem:test-modified} give $\dnorm{\Psi_{K,y} - \widetilde\Psi_{K,y}} \le 2\opnorm{(V_{\mathrm{eval}}-\widetilde V_{\mathrm{eval}})\ket{w_0}} \le 2\epsilon_{\mathrm{zero}}$. By \cref{lem:modified-channel} and \cref{eq:encoded,eq:encoded-close}, $\widetilde\Psi_{K,y}(\rho) = \widetilde\Phi_C(\ket{o_+}\!\bra{o_+}\otimes\rho)$ lies within diamond norm $2\epsilon_{\mathrm{syn}} = 2^{1-\lambda}$ of $\Phi_D$, so the triangle inequality gives $\dnorm{\Psi_{K,y} - \Phi_D} \le 2\epsilon_{\mathrm{zero}} + 2^{1-\lambda}$. Since Steps~(1) and~(2) leave $X_{\mathrm{ev}}$ unchanged and measure $(y,n_y)$, the channel $\Psi_{D,K}$ is a convex combination of $\{\Psi_{K,y}\}_y$, and convexity of the diamond norm gives $\dnorm{\Psi_{D,K} - \Phi_D} \le 2\epsilon_{\mathrm{zero}} + 2^{1-\lambda} = O(t\sqrt{m}\,2^{-\lambda/2})$.
\end{proof}

\section{Functional authentication without the \texorpdfstring{$Z$}{Z} one-time pad}\label{app:auth}

In this appendix, we prove \cref{lem:funcauth} on functional authentication without a Pauli-$Z$ one-time pad and \cref{lem:decoding-f} on decomposing each component oracle into two decoding queries. We first define the single-qubit decoding and verification oracles (\cref{app:auth-setting,app:auth-correct}), approximate verification by a random superspace oracle $\mathcal{V}_{k_+}$ (\cref{app:auth-enlarged}), and establish privacy and soundness given $\mathcal{V}_k$ by averaging over keys conditioned on~$k_+$ (\cref{app:auth-privsound}). We then combine privacy and soundness for one qubit via post-selected teleportation (\cref{app:auth-single}), extend the bound to $m$ independent keys, and factor each component oracle into two decoding calls (\cref{app:auth-proof}).

\subsection{Single-qubit authentication oracles}\label{app:auth-setting}

We begin by defining the single-qubit decoding and verification oracles and fixing the notation used throughout this appendix. We fix an even security parameter $\lambda\ge2$ and a key $k=(S,P,x_0)$ with $\Delta\in P\setminus S$ as in \cref{sec:program}. For any coset $v+N$, $\theta\in\{Z,X\}$, and $b\in\{0,1\}$, we define
\[
  \ket{v+N}=|N|^{-1/2}\sum_{u\in N}\ket{v+u},
  \quad
  \ket{Z,b}=\ket{b},
  \quad
  \ket{X,b}=H\ket{b},
  \quad
  \pi_{\theta,b}=\ket{\theta,b}\!\bra{\theta,b}.
\]
In basis~$Z$, the valid strings encoding bit $b$ form the coset $x_0+b\Delta+S$. In basis~$X$, the valid strings are the elements of $S^\perp\setminus\{0\}$, where $w$ decodes to $w\cdot\Delta$, namely $0$ on $P^\perp\setminus\{0\}$ and $1$ on $S^\perp\setminus P^\perp$. We let $\Pi_{\theta,c}$ project onto valid strings in basis~$\theta$ decoding to $c\in\{0,1\}$, and we set $\Pi_\theta=\Pi_{\theta,0}+\Pi_{\theta,1}$.

With $\mathrm{XOR}_c$ as in \cref{sec:program}, the real decoding oracle $\mathrm{Dec}_k$ acts on a $(2\lambda+1)$-qubit string register and an answer register, while the simulated decoding oracle $\mathrm{Dec}^{\mathrm{sim}}_k$ acts on those registers together with the challenger's logical qubit~$\mathsf{Q}$. In basis~$\theta$, we define
\begin{equation}\label{eq:auth-dec}
\begin{aligned}
  \mathrm{Dec}_{k,\theta}&=\sum_c\Pi_{\theta,c}\otimes\mathrm{XOR}_c+(I-\Pi_\theta)\otimes\mathrm{XOR}_\bot,\\
  \mathrm{Dec}^{\mathrm{sim}}_{k,\theta}&=\sum_b\Pi_\theta\otimes\mathrm{XOR}_b\otimes\pi^{\mathsf{Q}}_{\theta,b}+(I-\Pi_\theta)\otimes\mathrm{XOR}_\bot\otimes I_{\mathsf{Q}}.
\end{aligned}
\end{equation}
The \emph{verification oracle} $\mathcal{V}_k$ takes a basis $\theta$ and a string $w$ and returns $1$ if $w$ is valid in basis~$\theta$ and $0$ otherwise. Two calls to $\mathcal{V}_k$ implement $\mathrm{Dec}^{\mathrm{sim}}_k$: the first computes this bit and the second uncomputes it.

Now consider a single qubit ($m=1$ in \cref{sec:single-instance}). By purification, we may assume that the initial state $\ket{\psi}_{\mathsf{Q}R}$ is pure and that the adversary applies unitaries $U_0,\dots,U_q$ between its queries. We write $\rho^{\mathrm{real}}$ and $\rho^{\mathrm{ideal}}$ for the final states averaged over the key under $\mathrm{Dec}_k$ and under $\mathrm{Dec}^{\mathrm{sim}}_k$ with $\mathsf{Q}$ traced out, respectively. Throughout this appendix, all adversary operations outside oracle queries are independent of the keys and random subspaces, and string-register operators act as the identity on answer and reference registers. We also set
\[
  \eta=(2^{\lambda/2}+1)^{-1}=\frac{2^{\lambda/2}-1}{2^\lambda-1}\le 2^{-\lambda/2}.
\]

\subsection{Correctness of the decoding oracle}\label{app:auth-correct}

For any subspace $N\subseteq\F_2^d$ and vector $v\in\F_2^d$, the Fourier transform of a coset state is $H^{\otimes d}\ket{v+N}=|N^\perp|^{-1/2}\sum_{w\in N^\perp}(-1)^{v\cdot w}\ket{w}$. Setting $W_0=P^\perp$ and $W_1=S^\perp\setminus P^\perp$ gives
\begin{equation}\label{eq:auth-fourier}
H^{\otimes(2\lambda+1)}\mathrm{Enc}_k\ket{X,b}=2^{-\lambda/2}\sum_{w\in W_b}(-1)^{x_0\cdot w}\ket{w}\qquad(b\in\{0,1\}).
\end{equation}

\begin{lemma}[Decoding correctness; adapted from~\cite{BBV24,HT25}]\label{lem:auth-correct}
For every key~$k$, on the logical qubit, answer register, and any reference register (with operators acting as the identity on the reference register), decoding in basis~$Z$ is exact:
\[
  \mathrm{Dec}_{k,Z}(\mathrm{Enc}_k\otimes I)=(\mathrm{Enc}_k\otimes I)\sum_{b\in\{0,1\}}(\pi_{Z,b}\otimes\mathrm{XOR}_b).
\]
In basis~$X$, for every unit vector $\ket{\xi}$ on these registers,
\[
  \Bigl\lVert H^{\otimes(2\lambda+1)}\mathrm{Dec}_{k,X}H^{\otimes(2\lambda+1)}(\mathrm{Enc}_k\otimes I)\ket{\xi}-(\mathrm{Enc}_k\otimes I)\sum_{b\in\{0,1\}}(\pi_{X,b}\otimes\mathrm{XOR}_b)\ket{\xi}\Bigr\rVert\le 2^{1-\lambda/2}.
\]
\end{lemma}

\begin{proof}
In basis~$Z$, the state $\mathrm{Enc}_k\ket{b}$ is supported on $x_0+b\Delta+S$, and every string in this coset decodes to~$b$, which proves the first identity. In basis~$X$, \cref{eq:auth-fourier} places $H^{\otimes(2\lambda+1)}\mathrm{Enc}_k\ket{X,1}$ on $W_1$, where every string decodes to~$1$, and places $H^{\otimes(2\lambda+1)}\mathrm{Enc}_k\ket{X,0}$ on $W_0$, where every nonzero string decodes to~$0$ while $0$ decodes to~$\bot$. We write $\ket{\xi}=\sum_{b\in\{0,1\}}\ket{X,b}\otimes\ket{\xi_b}$ and apply unitarity of $H^{\otimes(2\lambda+1)}$ to remove the outer Fourier transform. The two vectors inside the norm then agree on every $w\neq 0$ and differ only on $w=0$ by $2^{-\lambda/2}\ket{0}\otimes(\mathrm{XOR}_\bot-\mathrm{XOR}_0)\ket{\xi_0}$, which has norm at most $2\cdot 2^{-\lambda/2}\norm{\ket{\xi_0}}\le 2^{1-\lambda/2}$.
\end{proof}

\subsection{Superspace verification oracle}\label{app:auth-enlarged}

Adapting Claims~4.10 and~4.11 of Bartusek, Brakerski, and Vaikuntanathan~\cite{BBV24} and Lemmas~4.4 and~4.6 of Huang and Tang~\cite{HT25}, for a key $k=(S,P,x_0)$ we sample independent uniform subspaces $S_-\subset S$ of dimension $\lambda/2$ and $P_+\supset P$ of dimension $3\lambda/2+1$. These subspaces form the dual chains
\[
  S_- \subset S \subset P \subset P_+ \subset \F_2^{2\lambda+1}
  \qquad\text{and}\qquad
  P_+^\perp \subset P^\perp \subset S^\perp \subset S_-^\perp \subset \F_2^{2\lambda+1}
\]
of dimensions $\lambda/2$, $\lambda$, $\lambda+1$, and $3\lambda/2+1$. Setting $k_+=(S_-,P_+,x_0+P_+)$, we define the \emph{superspace verification oracle} $\mathcal{V}_{k_+}$ to accept $x_0+P_+$ in basis~$Z$ and $S_-^\perp\setminus\{0\}$ in basis~$X$.

\begin{lemma}[Superspace verification approximation; adapted from~\cite{BBV24,HT25}]\label{lem:auth-enlarged}
Fix a key $k=(S,P,x_0)$, and let $(S_-,P_+,k_+)$ and $\mathcal{V}_{k_+}$ be sampled as above. Consider an oracle algorithm making $q_{\mathrm{ver}}$ queries on an input state $\ket{\omega_0}$ independent of $(S_-,P_+)$, and let $\ket{\omega}$ and $\ket{\omega^+}$ be its outputs under $\mathcal{V}_k$ and $\mathcal{V}_{k_+}$, respectively. With expectations over $(S_-,P_+)$ for fixed~$k$,
\[
  \E\norm{\ket{\omega}-\ket{\omega^+}}\le 2q_{\mathrm{ver}}\sqrt{\eta}\,\norm{\ket{\omega_0}}
  \qquad\text{and}\qquad
  \E\norm{\ket{\omega}-\ket{\omega^+}}^2\le 4q_{\mathrm{ver}}^2\eta\norm{\ket{\omega_0}}^2.
\]
\end{lemma}

\begin{proof}
In basis~$Z$, the two oracles differ only on strings $w\in(x_0+P_+)\setminus(x_0+P)$. For a fixed string $w\notin x_0+P$, the coset $(w-x_0)+P$ is a nonzero vector of the $\lambda$-dimensional quotient space $\F_2^{2\lambda+1}/P$, so it lies in the uniformly random $(\lambda/2)$-dimensional subspace $P_+/P$ with probability $(2^{\lambda/2}-1)/(2^\lambda-1)=\eta$. In basis~$X$, both oracles reject~$0$, and the same argument in $\F_2^{2\lambda+1}/S^\perp$ shows that any fixed string $w\notin S^\perp$ lies in $S_-^\perp$ with probability~$\eta$.

In a query-by-query hybrid from $\mathcal{V}_k$ to $\mathcal{V}_{k_+}$, the state before each query to $\mathcal{V}_k$ is independent of $(S_-,P_+)$, so we bound its expected squared norm on the inputs where $\mathcal{V}_k$ and $\mathcal{V}_{k_+}$ differ by $\eta\norm{\ket{\omega_0}}^2$. Since $\opnorm{\mathcal{V}_k-\mathcal{V}_{k_+}}\le 2$, replacing that query changes the state by at most $2\sqrt{\eta}\,\norm{\ket{\omega_0}}$ under $(\E\norm{\cdot}^2)^{1/2}$. Applying the triangle inequality to $(\E\norm{\cdot}^2)^{1/2}$ over the $q_{\mathrm{ver}}$ queries gives the second bound, and Cauchy--Schwarz gives the first.
\end{proof}

\begin{lemma}[Conditional key distribution; adapted from~\cite{BBV24,HT25}]\label{lem:auth-posterior}
Let $k=(S,P,x_0)$ be uniformly random, and let $(S_-,P_+,k_+)$ be sampled as above. Conditioned on $k_+$, the pair $(S,P)$ is uniformly distributed over subspaces of dimensions $\lambda$ and $\lambda+1$ with $S_-\subset S\subset P\subset P_+$, and $x_0$ is independently uniform on $x_0+P_+$. Equivalently, $(P^\perp/P_+^\perp,\,S^\perp/P_+^\perp)$ is uniformly distributed over nested subspaces of dimensions $\lambda/2$ and $\lambda/2+1$ in the $(\lambda+1)$-dimensional quotient $S_-^\perp/P_+^\perp$, so its distribution is invariant under all invertible linear maps on $S_-^\perp/P_+^\perp$.
\end{lemma}

\begin{proof}
The numbers of choices of $S_-$ and $P_+$ depend only on the dimensions, so every chain $S_-\subset S\subset P\subset P_+$ of these dimensions has the same probability. The offset $x_0$ is uniform and independent of the chain, so it is uniform on $x_0+P_+$ and independent of $(S,P)$ once $k_+$ is fixed. Taking orthogonal complements and quotienting by $P_+^\perp$, we obtain a bijection to nested subspaces of dimensions $\lambda/2$ and $\lambda/2+1$ in $S_-^\perp/P_+^\perp$. Since every invertible linear map on $S_-^\perp/P_+^\perp$ permutes such nested pairs bijectively, the conditional distribution is invariant under all such maps.
\end{proof}

\subsection{Privacy and soundness given the verification oracle}\label{app:auth-privsound}

We next bound privacy and soundness against any algorithm with query access to the verification oracle~$\mathcal{V}_k$.

\begin{lemma}[Privacy given the verification oracle]\label{lem:auth-privacy}
Let $\psi_{\mathsf{Q}R}$ be a state independent of~$k$ with reduced state $\psi_R=\Tr_{\mathsf{Q}}\psi_{\mathsf{Q}R}$. Consider an algorithm making $q_{\mathrm{ver}}$ queries to $\mathcal{V}_k$ followed by a completely positive trace-nonincreasing map independent of~$k$, and let $\rho_k$ and $\rho'_k$ denote its outputs on $(\mathrm{Enc}_k\otimes I_R)\psi_{\mathsf{Q}R}(\mathrm{Enc}_k^\dagger\otimes I_R)$ and on $\mathrm{Enc}_k\ket{0}\!\bra{0}\mathrm{Enc}_k^\dagger\otimes\psi_R$, respectively. Then
\[
  \frac12\norm{\E_k\rho_k-\E_k\rho'_k}_1\le 2^{-\lambda/2-1}+4q_{\mathrm{ver}}\sqrt{\eta}.
\]
\end{lemma}

\begin{proof}
We replace $\mathcal{V}_k$ by $\mathcal{V}_{k_+}$ and average the encoded input over $k$ conditioned on~$k_+$, where the shift $x_0\mapsto x_0+\Delta$ cancels the off-diagonal terms $\ket{+}\!\bra{-}$ and $\ket{-}\!\bra{+}$.

\proofstage{Step 1: Switching to the superspace verification oracle}
By \cref{lem:auth-enlarged}, convexity, and the fact that trace-nonincreasing completely positive maps do not increase trace distance, replacing $\mathcal{V}_k$ by $\mathcal{V}_{k_+}$ changes each averaged output in trace distance by at most $2q_{\mathrm{ver}}\sqrt{\eta}$. Since $\mathcal{V}_{k_+}$ depends only on $k_+$, it suffices to bound the trace distance between the two input states averaged over $k$ conditioned on~$k_+$ by~$2^{-\lambda/2-1}$.

\proofstage{Step 2: Reduction to the $X$-basis states}
We condition on $k_+$ and define
\[
  \mathcal{E}_{k_+}(\xi)=\E\bigl[\mathrm{Enc}_k\xi\mathrm{Enc}_k^\dagger\mid k_+\bigr],
  \qquad
  \rho_+=\mathcal{E}_{k_+}(\ket{+}\!\bra{+}),
  \qquad
  \rho_-=\mathcal{E}_{k_+}(\ket{-}\!\bra{-}).
\]
We fix $\Delta$ as a function of $(S,P)$. Since $\Delta\in P_+$, shifting $x_0\mapsto x_0+\Delta$ preserves the joint distribution of $(k,S_-,P_+)$, leaves $k_+$ fixed, and maps $\mathrm{Enc}_k\mapsto \mathrm{Enc}_k X$. Hence $\mathcal{E}_{k_+}(\xi)=\mathcal{E}_{k_+}(X\xi X)$ for every operator~$\xi$. Since $X\ket{+}\!\bra{-}X=-\ket{+}\!\bra{-}$, this symmetry cancels the off-diagonal terms $\ket{+}\!\bra{-}$ and $\ket{-}\!\bra{+}$ and gives
\[
  \mathcal{E}_{k_+}(\ket{+}\!\bra{-})=\mathcal{E}_{k_+}(\ket{-}\!\bra{+})=0
  \qquad\text{and}\qquad
  \mathcal{E}_{k_+}(\ket{0}\!\bra{0})=\frac{\rho_++\rho_-}{2}.
\]
We expand $\psi_{\mathsf{Q}R}=\sum_{a,b\in\{+,-\}}\ket{a}\!\bra{b}\otimes\psi^{ab}$, so $\psi_R=\psi^{++}+\psi^{--}$, and apply $\mathcal{E}_{k_+}\otimes\id$ to obtain
\[
  (\mathcal{E}_{k_+}\otimes\id)(\psi_{\mathsf{Q}R})-\mathcal{E}_{k_+}(\ket{0}\!\bra{0})\otimes\psi_R
  =\frac12(\rho_+-\rho_-)\otimes(\psi^{++}-\psi^{--}).
\]
Since $\norm{\psi^{++}-\psi^{--}}_1\le\Tr\psi^{++}+\Tr\psi^{--}=1$, it suffices to show
\begin{equation}\label{eq:auth-priv}
\rho_+=2^{-\lambda/2}\ket{\gamma_0}\!\bra{\gamma_0}+(1-2^{-\lambda/2})\rho_-
\end{equation}
for a unit vector $\ket{\gamma_0}\perp\mathrm{supp}(\rho_-)$, which implies $\norm{\rho_+-\rho_-}_1=2^{1-\lambda/2}$ and bounds the trace distance by $\frac14\norm{\rho_+-\rho_-}_1=2^{-\lambda/2-1}$.

\proofstage{Step 3: Averaging over $x_0$ and $(S,P)$}
By \cref{lem:auth-posterior}, we write $x_0=v_0+s$ where $v_0\in x_0+P_+$ is fixed by $k_+$ and $s\in P_+$ is uniform and independent of $(S,P)$. For $u\in S_-^\perp/P_+^\perp$ (where each coset $u$ has size $|P_+^\perp|=2^{\lambda/2}$), we define the orthonormal vectors
\[
  \ket{\gamma_u}=2^{-\lambda/4}H^{\otimes(2\lambda+1)}\sum_{w\in u}(-1)^{v_0\cdot w}\ket{w}.
\]
The expectation $\E_{s\in P_+}(-1)^{s\cdot(w+w')}$ equals $1$ if $w+w'\in P_+^\perp$ and $0$ otherwise. Averaging \cref{eq:auth-fourier} over~$s$ for fixed $(k_+,S,P)$ removes all cross terms between distinct cosets of $P_+^\perp$ and yields
\begin{align*}
  \E_{s\in P_+}\bigl[\mathrm{Enc}_k\ket{+}\!\bra{+}\mathrm{Enc}_k^\dagger\bigr]
  &=2^{-\lambda/2}\sum_{u\in P^\perp/P_+^\perp}\ket{\gamma_u}\!\bra{\gamma_u},\\
  \E_{s\in P_+}\bigl[\mathrm{Enc}_k\ket{-}\!\bra{-}\mathrm{Enc}_k^\dagger\bigr]
  &=2^{-\lambda/2}\sum_{u\in (S^\perp/P_+^\perp)\setminus(P^\perp/P_+^\perp)}\ket{\gamma_u}\!\bra{\gamma_u}.
\end{align*}
We now average over $(S,P)$ conditioned on $k_+$. By the linear invariance in \cref{lem:auth-posterior}, all nonzero cosets in $S_-^\perp/P_+^\perp$ have equal weight. For $\ket{+}$, the zero coset $u=0$ (representing $P_+^\perp$) receives weight $2^{-\lambda/2}$ and the remaining weight $1-2^{-\lambda/2}$ is uniform on $(S_-^\perp/P_+^\perp)\setminus\{0\}$, whereas for $\ket{-}$ the state $\rho_-$ is uniform on $(S_-^\perp/P_+^\perp)\setminus\{0\}$. This establishes \cref{eq:auth-priv}.
\end{proof}

\begin{lemma}[Soundness given the verification oracle]\label{lem:auth-soundness}
Fix $\theta\in\{Z,X\}$, $b\in\{0,1\}$, and a vector $\ket{\chi}$ on $R$ independent of~$k$. Let an algorithm making $q_{\mathrm{ver}}$ queries to $\mathcal{V}_k$ act on $\mathrm{Enc}_k\ket{\theta,b}\otimes\ket{\chi}$ and output $\ket{\omega_k}$. Then, for $\Pi_{\theta,1-b}$ acting on any string register,
\[
  \E_k\norm{\Pi_{\theta,1-b}\ket{\omega_k}}^2\le \eta(5+8q_{\mathrm{ver}}^2)\norm{\ket{\chi}}^2.
\]
The same bound holds after applying any operator of norm at most~$1$ independent of~$k$ that acts as the identity on that string register.
\end{lemma}

\begin{proof}
Any operator of norm at most~$1$ independent of~$k$ that acts as the identity on the string register commutes with $\Pi_{\theta,1-b}$ and does not increase Euclidean norm, so it suffices to prove the bound for $\ket{\omega_k}$. We let $\ket{\omega^+_k}$ denote the output under $\mathcal{V}_{k_+}$. By \cref{lem:auth-enlarged} and $(a+c)^2\le 2a^2+2c^2$, every projector $\Pi$ satisfies
\[
  \E\norm{\Pi\ket{\omega_k}}^2
  \le 2\E\norm{\Pi\ket{\omega^+_k}}^2+2\E\norm{\ket{\omega_k}-\ket{\omega^+_k}}^2
  \le 2\E\norm{\Pi\ket{\omega^+_k}}^2+8q_{\mathrm{ver}}^2\eta\norm{\ket{\chi}}^2.
\]

\proofstage{Basis $Z$}
Conditioning on $(k_+,S,x_0+b\Delta+S)$ fixes $\mathcal{V}_{k_+}$ and $\ket{\omega^+_k}$, while \cref{lem:auth-posterior} leaves $\Delta+S$ uniform on $(P_+/S)\setminus\{0\}$ of size $2^{\lambda/2+1}-1$. Any fixed string therefore lies in $x_0+(1-b)\Delta+S$ with probability at most $(2^{\lambda/2+1}-1)^{-1}\le\eta$. Hence $\E\norm{\Pi_{Z,1-b}\ket{\omega^+_k}}^2\le\eta\norm{\ket{\chi}}^2$, and the switching inequality yields $\E\norm{\Pi_{Z,1-b}\ket{\omega_k}}^2\le\eta(2+8q_{\mathrm{ver}}^2)\norm{\ket{\chi}}^2$.

\proofstage{Basis $X$: separating $P_+^\perp\setminus\{0\}$}
Conditioned on $k_+$, every nonzero string in $P_+^\perp$ lies in $P^\perp$ and decodes to~$0$, so averaging over $(S,P)$ below gives no bound on these strings. We therefore bound their weight first, while the oracle is still $\mathcal{V}_k$. Setting $\Pi'=\Pi_{X,1-b}(I-\Pi_{P_+^\perp\setminus\{0\}})$ gives
\[
  \norm{\Pi_{X,1-b}\ket{\omega_k}}^2
  \le \norm{\Pi_{P_+^\perp\setminus\{0\}}\ket{\omega_k}}^2 + \norm{\Pi'\ket{\omega_k}}^2.
\]
For fixed~$k$, the state $\ket{\omega_k}$ is independent of $P_+$, and the uniform $(\lambda/2)$-dimensional subspace $P_+^\perp\subset P^\perp$ contains any fixed nonzero string with probability at most~$\eta$, so $\E\norm{\Pi_{P_+^\perp\setminus\{0\}}\ket{\omega_k}}^2\le\eta\norm{\ket{\chi}}^2$. Applying the switching inequality above with $\Pi=\Pi'$ reduces the goal to $\E\norm{\Pi'\ket{\omega^+_k}}^2\le 2\eta\norm{\ket{\chi}}^2$, which yields the stated bound $\eta(5+8q_{\mathrm{ver}}^2)\norm{\ket{\chi}}^2$.

\proofstage{Basis $X$: bounding $\Pi'\ket{\omega^+_k}$}
As in \cref{lem:auth-privacy}, averaging over $x_0$ conditioned on $(k_+,S,P)$ replaces the input by the uniform mixture of $\ket{\gamma_u}\!\bra{\gamma_u}\otimes\ket{\chi}\!\bra{\chi}$ over $u\in P^\perp/P_+^\perp$ when $b=0$ and over $u\in (S^\perp/P_+^\perp)\setminus(P^\perp/P_+^\perp)$ when $b=1$. Since $\Pi'$ does not depend on $x_0$, we condition on $(k_+,u)$, which fixes $\ket{\gamma_u}$ and the output state under $\mathcal{V}_{k_+}$.

We fix any string $w\notin P_+^\perp$. If $w\notin S_-^\perp$, then $w$ is invalid. Otherwise $w$ represents a nonzero coset $u'=w+P_+^\perp$ in $S_-^\perp/P_+^\perp$. If $u'=u$, then $w$ decodes to $b$ and lies in the kernel of $\Pi'$. If $u'\notin\{0,u\}$, then $w$ lies in the support of $\Pi'$ only when $u'\in S^\perp/P_+^\perp$. We condition on $(k_+,u)$, where $u\in P^\perp/P_+^\perp$ for $b=0$ and $u\in(S^\perp/P_+^\perp)\setminus(P^\perp/P_+^\perp)$ for $b=1$. By \cref{lem:auth-posterior}, every $u'\in(S_-^\perp/P_+^\perp)\setminus\{0,u\}$ has the same conditional probability of lying in $S^\perp/P_+^\perp$, since invertible linear maps on $S_-^\perp/P_+^\perp$ fixing $u\neq 0$ permute $(S_-^\perp/P_+^\perp)\setminus\{0,u\}$ uniformly, and for $b=0$ likewise preserve $P^\perp/P_+^\perp$. When $u=0$ (which occurs only for $b=0$), every invertible linear map fixes~$u$. Counting the remaining nonzero vectors of $S^\perp/P_+^\perp$ inside $S_-^\perp/P_+^\perp$ gives
\[
  \Pr\bigl[u'\in S^\perp/P_+^\perp \;\big|\; k_+,u\bigr]
  = \begin{cases}
    \dfrac{2^{\lambda/2+1}-2}{2^{\lambda+1}-2} = \eta & \text{if } u\neq 0, \\[8pt]
    \dfrac{2^{\lambda/2+1}-1}{2^{\lambda+1}-1} \le 2\eta & \text{if } u=0.
  \end{cases}
\]
Thus $\Pr[u'\in S^\perp/P_+^\perp \mid k_+,u]\le 2\eta$ in both cases, and we obtain $\E\norm{\Pi'\ket{\omega^+_k}}^2\le 2\eta\norm{\ket{\chi}}^2$.
\end{proof}

\subsection{Single-qubit authentication bound}\label{app:auth-single}

We combine privacy and soundness to bound the trace distance between the real and ideal experiments for one qubit.

\begin{lemma}[Single-qubit functional authentication]\label{lem:auth-single}
In the single-qubit setting of \cref{app:auth-setting}, let $\rho^{\mathrm{real}}$ and $\rho^{\mathrm{ideal}}$ be the final states averaged over the key of a $q$-query adversary under $\mathrm{Dec}_k$ and under $\mathrm{Dec}^{\mathrm{sim}}_k$ with $\mathsf{Q}$ traced out, respectively. Then
\[
  \frac12\norm{\rho^{\mathrm{real}}-\rho^{\mathrm{ideal}}}_1\le\epsilon_{\mathrm{auth}}(q)=36(q+1)^2\,2^{-\lambda/4}.
\]
\end{lemma}

\begin{proof}
In place of the Pauli-update tracking in Theorem~4.3 and Lemma~4.5 of~\cite{HT25}, we interpolate from $\mathrm{Dec}_k$ to $\mathrm{Dec}^{\mathrm{sim}}_k$ via post-selected teleportation: \cref{lem:auth-privacy} bounds the final hybrid and \cref{lem:auth-soundness} bounds consecutive hybrids.

We set $D_k=\mathrm{Dec}_k$, $\widetilde D_k=\mathrm{Dec}^{\mathrm{sim}}_k$, and $L_\Phi=\bra{\Phi^+}_{\mathsf{Q}\mathsf{Q}'}\otimes I$, where challenger qubits $\mathsf{Q}',\mathsf{Q}''$ start in $\ket{\Phi^+}=(\ket{00}+\ket{11})/\sqrt2$. For every operator $M$ on $\mathsf{Q}$,
\begin{equation}\label{eq:auth-teleport}
L_\Phi\bigl(M_{\mathsf{Q}}\ket{\psi}_{\mathsf{Q}R}\otimes\ket{\Phi^+}_{\mathsf{Q}'\mathsf{Q}''}\bigr)=\frac12 M_{\mathsf{Q}''}\ket{\psi}_{\mathsf{Q}''R}.
\end{equation}
For $i\in\{0,\dots,q\}$, Hybrid~$i$ starts in $\ket{\psi}_{\mathsf{Q}R}\otimes(I_{\mathsf{Q}'}\otimes\mathrm{Enc}_k)\ket{\Phi^+}_{\mathsf{Q}'\mathsf{Q}''}$, gives the adversary $R$ together with the encoding of $\mathsf{Q}''$, answers the first $i$ queries with $\widetilde D_k$ on $\mathsf{Q}$, and answers the remaining queries with $D_k$. We let $\ket{\phi_{i,k}}$ be the result of applying $L_\Phi$ to the output of Hybrid~$i$, and we let $\ket{\psi^{\mathrm{real}}_k}$ and $\ket{\psi^{\mathrm{ideal}}_k}$ be the real output and the ideal output before tracing out~$\mathsf{Q}$.

\proofstage{Endpoints}
Hybrid~$0$ leaves $\mathsf{Q}$ and $\mathsf{Q}'$ unchanged, so \cref{eq:auth-teleport} with $M=I$ gives $\ket{\phi_{0,k}}=\ket{\psi^{\mathrm{real}}_k}/2$ and hence $\E_k\ket{\phi_{0,k}}\!\bra{\phi_{0,k}}=\frac14\rho^{\mathrm{real}}$.

Hybrid~$q$ answers all $q$ queries using $2q$ calls to $\mathcal{V}_k$. Applying \cref{lem:auth-privacy} with $(\mathsf{Q},R)\leftarrow(\mathsf{Q}'',\mathsf{Q}'\mathsf{Q}R)$, $q_{\mathrm{ver}}=2q$, and final map $\rho\mapsto L_\Phi\rho L_\Phi^\dagger$ replaces the initial state by $\mathrm{Enc}_k\ket{0}\!\bra{0}\mathrm{Enc}_k^\dagger\otimes(I_{\mathsf{Q}'}/2)\otimes\ket{\psi}\!\bra{\psi}_{\mathsf{Q}R}$ at trace-norm difference at most $2^{-\lambda/2}+16q\sqrt{\eta}$. Before $L_\Phi$ is applied, this state evolves to $\ket{\psi^{\mathrm{ideal}}_k}\!\bra{\psi^{\mathrm{ideal}}_k}\otimes(I_{\mathsf{Q}'}/2)$. Since $L_\Phi(M\otimes I_{\mathsf{Q}'}/2)L_\Phi^\dagger=\frac14\Tr_{\mathsf{Q}} M$ for every operator~$M$, we obtain
\begin{equation}\label{eq:auth-end}
\Bigl\lVert\E_k\ket{\phi_{q,k}}\!\bra{\phi_{q,k}}-\frac14\rho^{\mathrm{ideal}}\Bigr\rVert_1\le 2^{-\lambda/2}+16q\sqrt{\eta}.
\end{equation}

\proofstage{Consecutive hybrids}
Hybrids~$i$ and $i+1$ differ only at query~$i+1$. We let $V_{i,k}=U_i\widetilde D_k\cdots\widetilde D_k U_0$ prepare the pre-query state $\ket{p_{i,k}}$. All subsequent steps are unitaries acting as the identity on $\mathsf{Q}$ and $\mathsf{Q}'$, so they commute with $L_\Phi$ and preserve Euclidean norm. Setting $E_b=\mathrm{XOR}_{1-b}-\mathrm{XOR}_b$, we obtain from \cref{eq:auth-dec} that $\norm{\ket{\phi_{i,k}}-\ket{\phi_{i+1,k}}}=\norm{L_\Phi(D_k-\widetilde D_k)\ket{p_{i,k}}}$, where
\[
  D_k-\widetilde D_k=\sum_{\theta,b}\ket{\theta}\!\bra{\theta}\otimes\Pi_{\theta,1-b}\otimes E_b\otimes\pi^{\mathsf{Q}}_{\theta,b}.
\]
Since the $Z$ and $X$ eigenvectors have real entries, $\bra{\Phi^+}_{\mathsf{Q}\mathsf{Q}'}(\pi^{\mathsf{Q}}_{\theta,b}\otimes I_{\mathsf{Q}'})=2^{-1/2}\bra{\theta,b}_{\mathsf{Q}}\bra{\theta,b}_{\mathsf{Q}'}$. Moreover, since $V_{i,k}$ leaves $\mathsf{Q}'$ unchanged, applying $\bra{\theta,b}_{\mathsf{Q}'}$ to the initial Bell pair gives
\[
  L_\Phi\bigl(I\otimes\pi^{\mathsf{Q}}_{\theta,b}\bigr)\ket{p_{i,k}}
  =\tfrac12\bigl(\bra{\theta,b}_{\mathsf{Q}}\otimes I\bigr) V_{i,k}\bigl(\ket{\psi}_{\mathsf{Q}R}\otimes\mathrm{Enc}_k\ket{\theta,b}\bigr).
\]
For each of the four pairs $(\theta,b)$, the operator $V_{i,k}$ makes $q_{\mathrm{ver}}=2i$ queries to $\mathcal{V}_k$, while $\ket{\theta}\!\bra{\theta}\otimes E_b\otimes\bra{\theta,b}_{\mathsf{Q}}$ is independent of~$k$, acts as the identity on the string register, and has operator norm at most $\opnorm{E_b}\le 2$. Applying the triangle inequality over $(\theta,b)$, Jensen's inequality, and \cref{lem:auth-soundness} with $\ket{\chi}=\ket{\psi}_{\mathsf{Q}R}$ cancels the factor of~$1/2$ and yields
\[
\begin{aligned}
  \E_k\norm{\ket{\phi_{i,k}}-\ket{\phi_{i+1,k}}}
  &\le \sum_{\theta,b}\Bigl(\E_k\norm{L_\Phi\bigl(\ket{\theta}\!\bra{\theta}\otimes\Pi_{\theta,1-b}\otimes E_b\otimes\pi^{\mathsf{Q}}_{\theta,b}\bigr)\ket{p_{i,k}}}^2\Bigr)^{1/2} \\
  &\le 4\sqrt{\eta(5+32i^2)}
  \le 4\sqrt{\eta}\,(3+6i).
\end{aligned}
\]
Summing over $0\le i<q$ gives
\[
  \E_k\norm{\ket{\phi_{0,k}}-\ket{\phi_{q,k}}}
  \le 4\sqrt{\eta}\sum_{i=0}^{q-1}(3+6i)
  = 12q^2\sqrt{\eta}.
\]
Since $\norm{\ket{\phi_{0,k}}}=1/2$ and $\norm{\ket{\phi_{q,k}}}\le 1$ for every~$k$, the inequality $\norm{\ket{u}\!\bra{u}-\ket{v}\!\bra{v}}_1\le(\norm{\ket{u}}+\norm{\ket{v}})\norm{\ket{u}-\ket{v}}$ bounds $\norm{\E_k\ket{\phi_{0,k}}\!\bra{\phi_{0,k}}-\E_k\ket{\phi_{q,k}}\!\bra{\phi_{q,k}}}_1$ by $\frac32\cdot 12q^2\sqrt{\eta}=18q^2\sqrt{\eta}$. Combining this estimate with $\E_k\ket{\phi_{0,k}}\!\bra{\phi_{0,k}}=\frac14\rho^{\mathrm{real}}$ and \cref{eq:auth-end} via the triangle inequality gives
\[
  \frac12\norm{\rho^{\mathrm{real}}-\rho^{\mathrm{ideal}}}_1
  \le 2\bigl(18q^2\sqrt{\eta}+2^{-\lambda/2}+16q\sqrt{\eta}\bigr)
  \le 36(q+1)^2\,2^{-\lambda/4}=\epsilon_{\mathrm{auth}}(q),
\]
where the final inequality uses $\sqrt{\eta}\le 2^{-\lambda/4}$ and $2^{1-\lambda/2}\le 2\cdot 2^{-\lambda/4}$.
\end{proof}

\subsection{Multi-qubit authentication and oracle decomposition}\label{app:auth-proof}

We first extend the bound to $m$ qubits to prove \cref{lem:funcauth}. We then show that every component oracle of an instance factors into two decoding queries.

\begin{proof}[Proof of \cref{lem:funcauth}]
For $j\in\{0,\dots,m\}$, Hybrid~$j$ uses encodings of $\ket{0}$ and the oracles $\mathrm{Dec}^{\mathrm{sim}}_{k_i}$ for $i\le j$, and uses encodings of $\mathsf{Q}_i$ and the oracles $\mathrm{Dec}_{k_i}$ for $i>j$. Thus Hybrid~$0$ is the real experiment and Hybrid~$m$ is the ideal experiment.

To compare Hybrids~$j-1$ and~$j$, we construct a $2q$-query adversary against key~$k_j$ (\cref{app:auth-setting}) with reference registers $(\mathsf{Q}_i)_{i\neq j}$ and~$R$. It samples $(k_i)_{i\neq j}$ independently and answers each query to the decoding oracle for~$\mathcal{F}$ with two calls to the oracle for~$k_j$, one to decode and one to uncompute. Whenever the query omits index~$j$, both calls use the same fixed input so the second undoes the first. At the end, the adversary traces out $\mathsf{Q}_1,\dots,\mathsf{Q}_{j-1}$. By independence of the keys, \cref{lem:auth-single} with $2q$ calls, and convexity of trace distance, consecutive hybrids differ in trace distance by at most $\epsilon_{\mathrm{auth}}(2q)$. Summing over $j=1,\dots,m$ gives total trace distance at most $m\,\epsilon_{\mathrm{auth}}(2q)$.
\end{proof}

\begin{lemma}[Decomposition of component oracles into decoding queries]\label{lem:decoding-f}
Let $\mathcal{F}$ include the identity on decoded bits, and fix $A^{\mathrm{sig}}_u$, labels, and $C$ as in \cref{sec:program}. Every component oracle of an instance (including controlled and superposition queries) has the following two properties:
\begin{enumerate}[label=(\roman*)]
\item \emph{Factorization.} The oracle factors into three steps: a query to the decoding oracle for $\mathcal{F}$ writing into a work register, a controlled unitary $U=\sum_s\ket{s}\!\bra{s}\otimes U_s$, and a second query to the decoding oracle for $\mathcal{F}$ that uncomputes the work register. Here each $U_s$ is independent of the authentication keys, reads only controls and classical query inputs, writes into the answer register, and leaves the work register, the authenticated qubits, the subset and basis registers, and the challenger's logical qubits unchanged.
\item \emph{Action in the ideal experiment.} In the ideal experiment of \cref{lem:funcauth}, fix any values of the control bit and oracle selector specifying a decoded qubit subset and bases $\theta$, and let $\mathrm{Val}$ denote the projector onto valid strings in bases $\theta$. On this branch, the composition of the three steps acts as
\[
  (I-\mathrm{Val})\otimes U_{\bot}+\mathrm{Val}\otimes\sum_x\ket{x}\!\bra{x}_{\theta}\otimes U_x.
\]
\end{enumerate}
\end{lemma}

\begin{proof}
By \cref{fig:program}, we compute each component oracle's prescribed qubit subset and bases~$\theta$ coherently from the control bit and oracle selector, and query the decoding oracle for $\mathcal{F}$ into a work register. We then apply a key-independent controlled unitary $U=\sum_s\ket{s}\!\bra{s}\otimes U_s$ into the answer register and uncompute the work register with a second decoding query. Specifically, $U_\bot$ adds $0$ for membership and $\bot$ otherwise. On a valid decoded string~$s$, the unitary $U_s$ tests $\sigma_u\in A^{\mathrm{sig}}_u$ for membership and adds the Bell-pair parity for teleportation. For $O_j$, it checks $\mathrm{Ver}(h,\sigma)$ and earlier labels before applying $M_j$ (\cref{lem:comp-conj,eq:comp-conj}) to output the prefixed label of $f_j$ ($j\le t$) or $0\Vert g(h,r)$ ($j=t+1$). Since $U_s$ leaves the work, authenticated, selector, and challenger registers unchanged, the second decoding query restores the work register to zero. In the ideal experiment, the decoding step writes $\bot$ on $I-\mathrm{Val}$ and $x$ on $\mathrm{Val}\otimes\ket{x}\!\bra{x}_\theta$, which produces the displayed operator.
\end{proof}

\section{Simulation of the measurement oracles}\label{app:transcript}

In this appendix, we adapt the purified-oracle argument in Section~7.2 of Huang and Tang~\cite{HT25} to prove \cref{lem:measoracles} by a query-by-query comparison between the logical-measurement experiment and the simulated experiment. Two observations keep the simulation error $\epsilon_{\mathrm{sig}}(q) = 2q\sqrt{p_{\mathrm{forge}} + 2^{1-\ell}}$ independent of the number of adaptive measurements~$t$. First, although the transcript projectors $\Pi_{h,r}$ need not commute across distinct messages~$h$, restricting the label swaps to mutually orthogonal single-message subspaces yields a self-inverse unitary $U$ relating the two experiments whenever at most one message is recorded. We bound the remaining multi-message weight by~$p_{\mathrm{forge}}$. Second, whenever the queried earlier labels depart from the outcome-$0$ labels, both oracles reject unless the query matches the unread opposite label at the first mismatch. We bound the probability of that event by $2^{1-\ell}$ without a union bound over~$t$.

\subsection{Purified measurement labels and simulated oracles}\label{app:measoracles-setting}

We work after the change of basis $F$, and we write $O_i$ for the measurement oracles of the logical-measurement experiment with all checks included. For comparison, we let $\widetilde O_i$ be the simulated oracles modified only in the final measurement oracle by applying $\Pi^{(z)}_h = \sum_{r:\,g(h,r)=z}\Pi_{h,r}$ on $\mathcal{V}$ in place of $L_h Q_z L_h^\dagger$ on $\mathcal{K}$. By \cref{lem:exact-bell}, we have $\Pi^{(z)}_h \ket{\mathrm{aux}_0} = \ket{\mathrm{aux}_0}\,L_h Q_z L_h^\dagger$ on all of $\mathcal{K}$, and all other steps leave the auxiliary register unchanged. Appending $\ket{\mathrm{aux}_0}$ therefore maps one simulated evolution isometrically onto the other from their common initialization and produces the same adversary state.

For each $(j,h,\sigma)$ with $j\le t$, we let $(a,b)$ be the two $\ell$-bit labels after enforcing distinctness, and we write $e_1 = 10^{\ell-1}$. We draw two independent uniform strings in $\{0,1\}^\ell$ and flip the first bit of the second label whenever the two draws coincide (\cref{fig:program}). This procedure induces the joint distribution
\[
  \mu(a,b) = 2^{-2\ell}\bigl(\mathbf{1}_{a\ne b} + \mathbf{1}_{b = a\oplus e_1}\bigr),
\]
where the second term accounts for the colliding pair $(a,a)$ before the bit flip. The distribution $\mu$ is symmetric under exchanging $a$ and $b$, its first coordinate is uniformly distributed, and $\Pr[b = v \mid a] \le 2^{1-\ell}$ for every $a, v \in \{0,1\}^\ell$.

Following~\cite{Zha19,HT25}, we purify the label distribution by initializing each purified oracle register $D_{j,h,\sigma}$ independently to
\[
  \ket{\mu} = \sum_{a,b}\sqrt{\mu(a,b)}\,\ket{a,b}
  = 2^{-\ell/2}\sum_a \ket{a}\ket{\nu_a},
  \qquad
  \ket{\nu_a} = \sum_b \sqrt{2^\ell\mu(a,b)}\,\ket{b},
\]
where the conditional probability $2^\ell\mu(a,b) = \Pr[b \mid a]$ equals $2^{1-\ell}$ for $b = a\oplus e_1$, $2^{-\ell}$ for $b \notin \{a, a\oplus e_1\}$, and $0$ for $b = a$. The oracles read the two labels as computational-basis controls and attach the prefix $0$ to form the prefixed labels $0\Vert a$ and $0\Vert b$. Tracing out the purified oracle registers therefore recovers our target label averages.

The simulated oracles read only the first coordinate of each entry. Conditioned on the first coordinates, each second coordinate therefore stays in $\ket{\nu_a}$ in tensor product with every other register.

\subsection{Label-swapping symmetry and unforgeability}\label{app:measoracles-lemmas}

In the compressed-oracle view of~\cite{Zha19}, $\ket{\mu}$ represents an \emph{unrecorded} entry and $I - \ket{\mu}\!\bra{\mu}$ a \emph{recorded} entry. We let $\Pi_\varnothing$ project onto the state in which every purified oracle register $D_{j,h,\sigma}$ is unrecorded. For each message $h$, we let $\Pi^{\mathrm{only}}_h$ project onto the subspace where every entry for a message other than~$h$ is unrecorded. Then $\Pi_\varnothing \le \Pi^{\mathrm{only}}_h$ and $\Pi^{\mathrm{only}}_h \Pi^{\mathrm{only}}_{h'} = \Pi_\varnothing$ for $h \neq h'$, so the projectors $\Pi_h^+ = \Pi^{\mathrm{only}}_h - \Pi_\varnothing$ are mutually orthogonal and orthogonal to $\Pi_\varnothing$. For each message $h$ and full transcript $r$, we let $\tau_{h,r}$ exchange the two coordinates of $D_{j,h,\sigma'}$ for every $j \le t$ with $r_j = 1$ and every $\sigma'$ (while fixing all other registers), and we set $U_h = \sum_r \Pi_{h,r}\otimes \tau_{h,r}$.

\begin{claim}[Label-swapping unitary]\label{clm:label-swap}
The operator
\[
  U = \Pi_\varnothing + \sum_h U_h \Pi_h^+ + \Bigl(I - \Pi_\varnothing - \sum_h \Pi_h^+\Bigr)
    = I + \sum_h (U_h - I)\Pi_h^+
\]
is a Hermitian unitary ($U^\dagger = U$, $U^2 = I$) that fixes the initial state of the purified oracle registers, commutes with $\Pi^{\mathrm{only}}_h$ for every~$h$, and satisfies $U \Pi^{\mathrm{only}}_h = U_h \Pi^{\mathrm{only}}_h$. Moreover, $U$ commutes with the adversary's local operations, $\mathsf{Mem}_{A_k}$, and the teleportation oracles.
\end{claim}

\begin{proof}
For each fixed $h$, the projectors $\{\Pi_{h,r}\}_r$ form a complete orthogonal family on $\mathcal{V}$ by \cref{lem:exact-bell}, and each $\tau_{h,r}$ is a Hermitian unitary, so $U_h$ is also a Hermitian unitary. By symmetry of $\mu$ under exchanging $(a,b)$, every swap $\tau_{h,r}$ fixes $\ket{\mu}$ on each register at~$h$ and acts as the identity on registers for messages $h' \neq h$. Hence $U_h$ fixes $\Pi_\varnothing$ ($U_h\Pi_\varnothing = \Pi_\varnothing$) and commutes with every $\Pi^{\mathrm{only}}_{h'}$ and with $\Pi_h^+$. Since $\Pi_\varnothing$, $\{\Pi_h^+\}_h$, and $I - \Pi_\varnothing - \sum_h \Pi_h^+$ form a complete family of orthogonal projectors, the first expression exhibits $U$ as a block-diagonal operator acting as $I$ on $\Pi_\varnothing$, as $U_h$ on each $\Pi_h^+$, and as $I$ on $I - \Pi_\varnothing - \sum_h \Pi_h^+$. Hence $U$ is a Hermitian unitary that fixes the initial state (which lies in the range of $\Pi_\varnothing$). It also commutes with every $\Pi^{\mathrm{only}}_h$ and satisfies
\[
  U\Pi^{\mathrm{only}}_h = U(\Pi_\varnothing + \Pi_h^+) = \Pi_\varnothing + U_h\Pi_h^+ = U_h\Pi_\varnothing + U_h\Pi_h^+ = U_h\Pi^{\mathrm{only}}_h.
\]
Finally, the adversary's local operations, $\mathsf{Mem}_{A_k}$, and the teleportation oracles act outside $\mathcal{V}$ and the purified oracle registers, so they commute with~$U$.
\end{proof}

\begin{claim}[Multi-message recording bound]\label{clm:multi-msg}
Let $\ket{\psi}$ be any normalized pre-query state of the simulated evolution (including the reference register~$R$) immediately before a measurement-oracle query, reached after at most $q$ component-oracle queries. On the query's message and signature registers together with the purified oracle registers, define
\[
  \Pi_{\mathrm{forge}}
  = \sum_{h,\sigma:\,\mathrm{Ver}(h,\sigma)=1}
    \ket{h,\sigma}\!\bra{h,\sigma}\otimes(I - \Pi^{\mathrm{only}}_h).
\]
Averaging over the authentication keys and signature subspaces gives
\[
  \E\norm{\Pi_{\mathrm{forge}}\ket{\psi}}^2 \le p_{\mathrm{forge}}(8n_{\mathrm{in}}q).
\]
\end{claim}

\begin{proof}
We construct a computationally unbounded algorithm that receives the signature states $\bigotimes_{u=1}^{2n_{\mathrm{in}}}\ket{A^{\mathrm{sig}}_u}$ and oracle access to the $4n_{\mathrm{in}}$ membership oracles for $A^{\mathrm{sig}}_u$ and $(A^{\mathrm{sig}}_u)^\perp$. It samples the independent authentication keys itself, initializes the purified oracle registers to $\ket{\mu}$, and prepares $\ket{\psi}$. Each simulated query uses at most two calls to each membership oracle to compute and uncompute $\mathrm{Ver}$ or the subspace checks in $\mathsf{Mem}_{A_k}$, so at most $q$ queries use at most $8n_{\mathrm{in}}q$ membership calls in total. The algorithm then measures the query's message and signature registers to obtain $(h,\sigma)$ and measures every purified oracle register with $\{\ket{\mu}\!\bra{\mu}, I - \ket{\mu}\!\bra{\mu}\}$.

These measurements act on disjoint registers and commute, so the outcome satisfies $\mathrm{Ver}(h,\sigma) = 1$ with at least one recorded entry at some $h' \neq h$ with probability $\norm{\Pi_{\mathrm{forge}}\ket{\psi}}^2$. In the simulated evolution, invalid signatures leave their purified oracle registers unchanged in $\ket{\mu}$. Whenever a recorded entry appears at $(j,h',\sigma')$ with $h' \neq h$, its signature $\sigma'$ is therefore valid for~$h'$, which produces valid signatures on two distinct messages $h \neq h'$. Averaging over the keys and subspaces gives the bound.
\end{proof}

\begin{remark}[Bounding $p_{\mathrm{forge}}$ from subspace-state unforgeability]\label{rem:forge-bds}
To bound $p_{\mathrm{forge}}(8n_{\mathrm{in}}q)$, we embed a single random $\lambda$-dimensional subspace state $\ket{S_{\mathrm{sig}}}$ ($S_{\mathrm{sig}} \subset \F_2^{2\lambda}$) with membership oracles for $S_{\mathrm{sig}}$ and $S_{\mathrm{sig}}^\perp$ at a uniform index $u \in \{1,\dots,2n_{\mathrm{in}}\}$ and sample the remaining $2n_{\mathrm{in}}-1$ subspaces directly. Any two valid signatures on distinct messages $h \neq h'$ yield nonzero vectors in $S_{\mathrm{sig}}$ and $S_{\mathrm{sig}}^\perp$ whenever $h_u \neq h'_u$, which holds with probability at least $1/(2n_{\mathrm{in}})$. By Theorem~16 of Ben-David and Sattath~\cite{BDS16} in dimension $2\lambda$,\footnote{Under an invertible linear change of basis $f$, a vector in the subspace $S_{\mathrm{sig}}$ maps by $f$ whereas a vector in $S_{\mathrm{sig}}^\perp$ maps by $(f^{-1})^\top$, so membership queries and output vectors map back by $f^{-1}$ on $S_{\mathrm{sig}}$ and by $f^\top$ on $S_{\mathrm{sig}}^\perp$. In arXiv version~8 of~\cite{BDS16}, the proof of Theorem~16 writes $f^{-1}$ in both places.} this probability is negligible for polynomial~$q$, so $p_{\mathrm{forge}}(8n_{\mathrm{in}}q)$ is negligible.
\end{remark}

\subsection{Single-query analysis and total error bound}\label{app:measoracles-proof}

\begin{proof}[Proof of \cref{lem:measoracles}]
We compare the logical-measurement experiment with the modified simulated evolution using $\widetilde O_1,\dots,\widetilde O_{t+1}$ from \cref{app:measoracles-setting}, which induces the same state on the adversary and~$R$ as the simulated experiment. We fix any normalized pre-query state $\ket{\psi}$ of the simulated evolution immediately before a query to $O_i$ ($i\in\{1,\dots,t+1\}$). Since invalid queries and control-$\ket{0}$ branches contribute zero to $(O_i U - U\widetilde O_i)\ket{\psi}$, it suffices to analyze the orthogonal components $\ket{\psi_0}$ of $\ket{\psi}$ with fixed $(h,\sigma)$ satisfying $\mathrm{Ver}(h,\sigma)=1$, control~$\ket{1}$, and valid queried strings.

\proofstage{Guessing the opposite label at the first mismatch}
For such a component $\ket{\psi_0}$ (before the earlier labels are checked), we denote the two coordinates of $D_{j,h,\sigma}$ by $(a_j,b_j)$ and the queried earlier prefixed labels by $\mathsf{lab}_j$. If some $j < i$ satisfies $\mathsf{lab}_j \ne 0\Vert a_j$, let $j_*$ be the least such index, and let $\Pi^{\mathrm{guess}}_i$ project onto computational-basis states for which $j_*$ exists and $\mathsf{lab}_{j_*} = 0\Vert b_{j_*}$.

Since $\Pi^{\mathrm{only}}_h$ acts only on purified oracle registers for messages other than~$h$, the product-state property at the end of \cref{app:measoracles-setting} still holds for the second coordinates at~$h$ in $\Pi^{\mathrm{only}}_h\ket{\psi_0}$. Conditioned on the first coordinates $(a_j)$ at $(h,\sigma)$ and the queried earlier labels $(\mathsf{lab}_j)_{j<i}$, the index $j_*$ is fixed (whenever it exists) while the second coordinate at $(j_*,h,\sigma)$ remains in the product factor $\ket{\nu_{a_{j_*}}}$. Matching $\mathsf{lab}_{j_*} = 0\Vert v$ therefore scales the branch's squared norm by $\lvert\braket{v}{\nu_{a_{j_*}}}\rvert^2 = \Pr[b_{j_*} = v \mid a_{j_*}] \le 2^{1-\ell}$ (and by~$0$ if $j_*$ does not exist or $\mathsf{lab}_{j_*}$ begins with~$1$). Summing squared norms over these orthogonal branches yields
\[
  \norm{\Pi^{\mathrm{guess}}_i \Pi^{\mathrm{only}}_h \ket{\psi_0}}^2 \le 2^{1-\ell}\norm{\Pi^{\mathrm{only}}_h \ket{\psi_0}}^2.
\]

\proofstage{Agreement outside $\Pi^{\mathrm{guess}}_i$}
On the fixed-$h$ subspace containing $\ket{\psi_0}$, both $O_i$ and $\widetilde O_i$ access only entries at~$h$ and therefore commute with $\Pi^{\mathrm{only}}_h$, as does $U$ by \cref{clm:label-swap}. We claim that
\[
  (O_i U - U \widetilde O_i)(I - \Pi^{\mathrm{guess}}_i) \Pi^{\mathrm{only}}_h \ket{\psi_0} = 0.
\]
On the range of $\Pi^{\mathrm{only}}_h$, the unitary $U$ acts as $U_h$ by \cref{clm:label-swap}. We restrict to one projector $\Pi_{h,r}$ and fix the label pairs at~$h$ together with the queried earlier labels. The state is supported on $a_j \ne b_j$, and both oracles and the swaps $\tau_{h,r}$ preserve this condition.
\begin{itemize}[leftmargin=1.6em]
\item If $j_*$ exists, then on $I - \Pi^{\mathrm{guess}}_i$ the queried label $\mathsf{lab}_{j_*}$ matches neither $0\Vert a_{j_*}$ nor $0\Vert b_{j_*}$, so both $O_i U$ and $U\widetilde O_i$ output $\bot$ and leave the same swapped state.
\item Otherwise, every earlier label equals $0\Vert a_j$. After the swaps, this string is the label for outcome~$r_j$, so $O_i$ recovers $r_{<i}$. By \cref{prop:comp-teleport,lem:exact-bell}, on the range of $\Pi_{h,r}$ the oracle $O_i$ returns the prefixed label for $r_i$ when $i\le t$, which is $0\Vert a_i$ after the swaps, and returns $0\Vert g(h,r)$ when $i = t+1$. The oracle $\widetilde O_i$ returns the same answers (matching the measurement $\{\Pi^{(z)}_h\}_z$ when $i=t+1$), and both $O_i U$ and $U\widetilde O_i$ leave the logical component unchanged.
\end{itemize}
Summing over $r$, we obtain the claimed identity.

\proofstage{Hybrid argument over all $q$ queries}
Using the agreement identity above, we decompose
\[
  (O_i U - U\widetilde O_i)\ket{\psi_0}
  = (O_i U - U\widetilde O_i)\Pi^{\mathrm{guess}}_i\Pi^{\mathrm{only}}_h\ket{\psi_0}
    + (O_i U - U\widetilde O_i)(I - \Pi^{\mathrm{only}}_h)\ket{\psi_0}.
\]
Since $\Pi^{\mathrm{guess}}_i$ commutes with $\Pi^{\mathrm{only}}_h$, the two inputs $\Pi^{\mathrm{guess}}_i\Pi^{\mathrm{only}}_h\ket{\psi_0}$ and $(I - \Pi^{\mathrm{only}}_h)\ket{\psi_0}$ lie in orthogonal eigenspaces of $\Pi^{\mathrm{only}}_h$, which both $O_i U$ and $U\widetilde O_i$ preserve on the fixed-$h$ subspace. Applying $\opnorm{O_i U - U\widetilde O_i} \le 2$ to each orthogonal term together with the bound from the first step yields
\[
  \norm{(O_i U - U\widetilde O_i)\ket{\psi_0}}^2
  \le 4\Bigl(2^{1-\ell}\norm{\Pi^{\mathrm{only}}_h\ket{\psi_0}}^2 + \norm{(I - \Pi^{\mathrm{only}}_h)\ket{\psi_0}}^2\Bigr).
\]
Summing squares over the orthogonal valid components $\ket{\psi_0}$, averaging over the keys and subspaces, and applying \cref{clm:multi-msg} with $p_{\mathrm{forge}} = p_{\mathrm{forge}}(8n_{\mathrm{in}}q)$ gives
\[
  \E\norm{(O_i U - U \widetilde O_i)\ket{\psi}}^2
  \le 4\bigl(p_{\mathrm{forge}} + 2^{1-\ell}\bigr).
\]
By Cauchy--Schwarz, the expected single-query error is at most $2\sqrt{p_{\mathrm{forge}} + 2^{1-\ell}}$. Since $U$ fixes the initial state, commutes with every non-measurement step (\cref{clm:label-swap}), and acts only on private registers, we can apply the $q$-query hybrid argument~\cite{BBBV97}. By the pure-state trace-distance bound and convexity, we bound the trace distance between the averaged final states of the adversary and~$R$ by $2q\sqrt{p_{\mathrm{forge}} + 2^{1-\ell}} = \epsilon_{\mathrm{sig}}(q)$ (for $t = 0$, the two experiments coincide).
\end{proof}

\section{Multi-instance simulation security}\label{app:simtransfer}

In this appendix, we prove \cref{lem:simtransfer}, which lifts single-instance indistinguishability to all $Y=2^\lambda$ instances for the stateful hybrid simulator $\mathsf{Sim}^{\mathrm{hyb}}_D$ of \cref{sec:multi-instance}. In \cref{app:sim-setup}, we factor superposition queries into controlled calls to component oracles and complete the reversible specification of $\mathsf{Sim}^{\mathrm{hyb}}_D$ on its compressed database. In \cref{app:sim-bijection,app:sim-list}, we simulate the random bijection $\varphi$ using controlled reflections and show that unpacking the compressed database into uncompressed instance registers preserves the adversary's reduced state after every step. In \cref{app:sim-transfer}, we replace $\mathsf{gen}$ by a small-range distribution over $M$ samples, bound zero-copy and cross terms via instance nonces, and embed a single-instance challenge by coherently hashing a copy register.

\subsection{Superposition queries and the hybrid simulator}\label{app:sim-setup}

Every real component oracle XORs a classical function value into its answer register. Likewise, every simulated single-instance oracle (\cref{sec:single-instance}) XORs either $\bot$ or a measurement outcome across a complete family of orthogonal projectors. Each such oracle therefore has the form $\sum_v\mathrm{XOR}_v\otimes E_v$ with $\sum_v E_v = I$, and fixes the uniform superposition on its answer register. Thus one ordinary query suffices for a controlled query: when the control is~$\ket{0}$, we swap the answer register with a fresh uniform superposition before the query and swap it back afterwards. For the multi-instance simulator, we control the reversible circuit, allocate empty database entries deterministically on each query (independent of the query input and control), and act as the identity on control~$\ket{0}$. Let $\Pi_\kappa$ project onto valid selector~$\kappa$ with component-oracle unitary~$Q_\kappa$. Any superposition query then factors as
\begin{equation}
  \sum_\kappa\Pi_\kappa\otimes Q_\kappa+\Bigl(I-\sum_\kappa\Pi_\kappa\Bigr)\otimes I=\prod_\kappa\bigl(\Pi_\kappa\otimes Q_\kappa+(I-\Pi_\kappa)\otimes I\bigr),
  \label{eq:interface-factor}
\end{equation}
with $\bot$ added separately on the invalid-selector subspace $I-\sum_\kappa\Pi_\kappa$. From \cref{sec:single-instance}, each instance has $N_{\mathrm{or}}=2(n_{\mathrm{in}}+n_B)+t+2$ component oracles. Thus \cref{eq:interface-factor} expands a superposition query into $N_{\mathrm{or}}$ controlled queries to individual oracles for a single instance, or $N_{\mathrm{or}}+2$ controlled queries when $\varphi$ and $\varphi^{-1}$ are included in the full program, with $O_{t+1}$ appearing once.

To complete the reversible specification of $\mathsf{Sim}^{\mathrm{hyb}}_D$ from \cref{sec:multi-instance}, we define the fixed Bell-basis change on each instance register by applying $\mathrm{CNOT}$ from the first qubit to the second qubit of each of the $n_{\mathrm{in}}+n_B$ Bell pairs, followed by $H$ on the first qubits. This unitary maps $\ket{\Phi^+}^{\otimes(n_{\mathrm{in}}+n_B)}\otimes\ket{0}_A$ to the all-zero state. The compressed database keeps active pairs $(r,x)$ in strictly increasing order of $r\in\{0,1\}^{\ell_{\mathrm{id}}}$ with $x\neq 0$ and appends one empty entry on each query. Acting on the compressed database and a work register, the self-inverse lookup unitary $\mathsf{Load}_r$ swaps a database containing $(r,x)$ ($x\neq 0$) and work register~$\ket{0}$ with the database obtained by deleting $(r,x)$, appending an empty entry, and writing $x$ into the work register. On every other basis state, $\mathsf{Load}_r$ acts as the identity, so $\mathsf{Load}_r^2=I$. To apply an operator $W_{\mathrm{inst}}$ to instance register~$r$, $\mathsf{Sim}^{\mathrm{hyb}}_D$ conjugates $W_{\mathrm{inst}}$ by the Bell-basis change and $\mathsf{Load}_r$ and retains the work register.

For $\varphi$ and $\varphi^{-1}$, $\mathsf{Sim}^{\mathrm{hyb}}_D$ runs $\mathcal{C}_{\mathrm{perm}}$ (\cref{lem:bijection}) with $N=YN_A$ and implements controlled reflections about $\ket{\omega'}$ by preparing and uncomputing $\ket{\omega'}$ from $\mathsf{gen}$.

\subsection{Simulation of the bijection \texorpdfstring{$\varphi$}{phi} and controlled reflections}\label{app:sim-bijection}

Fix a circuit $D$ and its compiled circuit $C$. By \cref{lem:circuit-indep}, $A_{k_y}=A_y$ (\cref{sec:program}) has size $N_A=|A_k|=2^{m(\lambda+1)+2n_{\mathrm{in}}\lambda}$, so for $Y=2^\lambda$ and instance-nonce length $\nu$, the set $\mathcal{T}=\{(y,n_y,v):y\in[Y],\,v\in A_{k_y}\}$ of valid tuples has power-of-two size $N=YN_A$. We write $\mathsf{Mem}_S$ for the XOR membership oracle for~$S$, $\ket{S}$ for the uniform superposition over~$S$, and $\mathrm{Ref}_{\mathcal{T}}=I-2\ket{\omega_{\mathcal{T}}}\!\bra{\omega_{\mathcal{T}}}$ (\cref{sec:multi-instance}).

\begin{lemma}[Simulation of the bijection $\varphi$]\label{lem:bijection}
Fix keys and instance nonces, which determine the set $\mathcal{T}$ of size $N=YN_A$, and let $\varphi:[N]\to\mathcal{T}$ be a uniformly random bijection. Given the public encodings and $(N,Y,N_A,\nu)$, there is a reversible circuit $\mathcal{C}_{\mathrm{perm}}(R)$ built with exact elementary gates that does not depend on a query bound. Over $d_{\mathrm{perm}}$ queries to $\varphi$ and $\varphi^{-1}$, it runs in time $\poly(\lambda,d_{\mathrm{perm}})$ using at most $2d_{\mathrm{perm}}$ calls to $\mathsf{Mem}_{\mathcal{T}}$ and at most $4d_{\mathrm{perm}}$ controlled calls to a reflection $R$ on the register holding a tuple or the blank symbol~$\#$, such that:
\begin{enumerate}[label=(\roman*)]
\item $\mathcal{C}_{\mathrm{perm}}(R)$ is unitary for any reflection $R$ (and remains a well-defined channel when $R$ is replaced by a channel, as in \cref{lem:copies-any}), acts as the identity past $\lfloor N/6\rfloor$ queries, allocates fresh database entries and ancillas deterministically (independent of the query input and control) into a private workspace $\mathsf{Z}_{\mathrm{perm}}$, and tests membership in $\mathcal{T}$ only via $\mathsf{Mem}_{\mathcal{T}}$ and~$R$.
\item Consider any experiment that outputs a single bit, makes at most $q$ (possibly controlled) queries to $\varphi$ and $\varphi^{-1}$ with $6q\le N$, and is otherwise independent of $\varphi$. Replacing $\varphi$ and $\varphi^{-1}$ by $\mathcal{C}_{\mathrm{perm}}(\mathrm{Ref}_{\mathcal{T}})$ changes its acceptance probability by at most
\[
  \epsilon_{\mathrm{CM}}(q)=\frac{240\,q}{\sqrt{N-2q+1}}+\frac{2q(2q+1)}{N-4q+1}.
\]
\end{enumerate}
\end{lemma}

\begin{proof}
Following Definitions~3.1 and~3.4--3.6, Theorem~4.2, and Corollary~4.3 of~\cite{CM26}, we maintain a compressed database $\mathsf{db}$ of pairs $(a,v)$ in sorted order (appending an empty entry on each call and acting as the identity past $\lfloor N/6\rfloor$ calls). We implement each query by conjugating a coherent XOR with two compressed swap-oracle queries (\cref{fig:perm-circuit}). On inverse queries, we check $\mathsf{Mem}_{\mathcal{T}}$ first to output $\bot$ on nonmembers and $0\Vert a$ on members. Database extraction exchanges $(\mathsf{db}\cup\{(a,v)\},\#)$ and $(\mathsf{db},v)$ on partial bijections within capacity without testing membership in~$\mathcal{T}$. Identifying $\mathcal{T}$ with $[N]$ via a fixed bijection across all query indices, directions, and control values, Corollary~4.3 of~\cite{CM26} shows that replacing at most $2q$ swap-oracle queries changes the acceptance probability by at most $\epsilon_{\mathrm{CM}}(q)$ when $6q\le N$.

\begin{figure}[tbp]
\centering
\begin{tikzpicture}[x=1cm,y=1cm,font=\footnotesize,
  q/.style={line width=0.55pt,draw=black!75},
  bx/.style={draw=black!75,line width=0.55pt,rounded corners=2pt,fill=black!4},
  ex/.style={bx,draw=blue!50!black,fill=blue!6},
  nm/.style={anchor=east,inner sep=2pt},
  st/.style={anchor=west,inner sep=2pt}]
\node[nm] at (2.70,0) {Ancilla qubit};
\node[nm] at (2.70,-0.73) {Database $\mathsf{db}$};
\node[nm] at (2.70,-1.46) {Value $\ket{\#}$};
\node[nm] at (2.70,-2.19) {Target $\ket z$};
\foreach \yy in {-0.73,-1.46,-2.19} \draw[q] (2.80,\yy) -- (14.40,\yy);
\node[st] at (14.40,-0.73) {$\mathsf{db}'$};
\node[st] at (14.40,-1.46) {$\ket{\#}$};
\node[st] at (14.40,-2.19) {$\ket{z\oplus v}$};
\foreach \xx in {3.83,13.37}{
  \draw[bx] (\xx-0.84,-1.76) rectangle (\xx+0.84,-0.43);
  \node[align=center] at (\xx,-1.095) {Database\\[-1pt]extraction\\[-1pt]{\scriptsize at $a$}};
}
\foreach \xx in {6.11,11.09}{
  \node[nm] at (\xx-1.44,0) {$\ket0$};
  \draw[q] (\xx-1.44,0) -- (\xx+1.44,0);
  \node[st] at (\xx+1.44,0) {$\ket0$};
  \draw[ex] (\xx-1.12,-1.76) rectangle (\xx+1.12,0.28);
  \node[align=center] at (\xx,-0.74) {Exchange\\[-1pt]$\ket{\#}$ and $\ket{S'}$\\[3pt]{\scriptsize $W^\dagger,\, Z_{0,\#},\, W$}\\[-1pt]{\scriptsize $2$ calls to $R$}};
}
\draw[q] (8.60,-1.46) -- (8.60,-2.19);
\fill (8.60,-1.46) circle (1.8pt);
\node[above=2pt] at (8.60,-1.46) {$v$};
\draw[bx,fill=white] (7.88,-2.47) rectangle (9.32,-1.91);
\node at (8.60,-2.19) {$\mathrm{XOR}_v$};
\end{tikzpicture}
\caption{One forward query of $\mathcal{C}_{\mathrm{perm}}(R)$ at~$a$, shown for $R = \mathrm{Ref}_{\mathcal{T}}$. Each shaded block, which exchanges $\ket{\#}$ and $\ket{S'}$, uses two controlled calls to $R$ and applies a phase flip $Z_{0,\#}$ on $\ket{0,\#}$ between $W^\dagger$ and~$W$ (applied left to right to implement $W Z_{0,\#} W^\dagger$). The retrieved value $v$ controls the XOR coherently, with zero added on $\ket{\#}$. The second reflection and database extraction clear the value register. An inverse query implements this reflection without calls to $R$ and uses two calls to $\mathsf{Mem}_{\mathcal{T}}$.}
\label{fig:perm-circuit}
\end{figure}
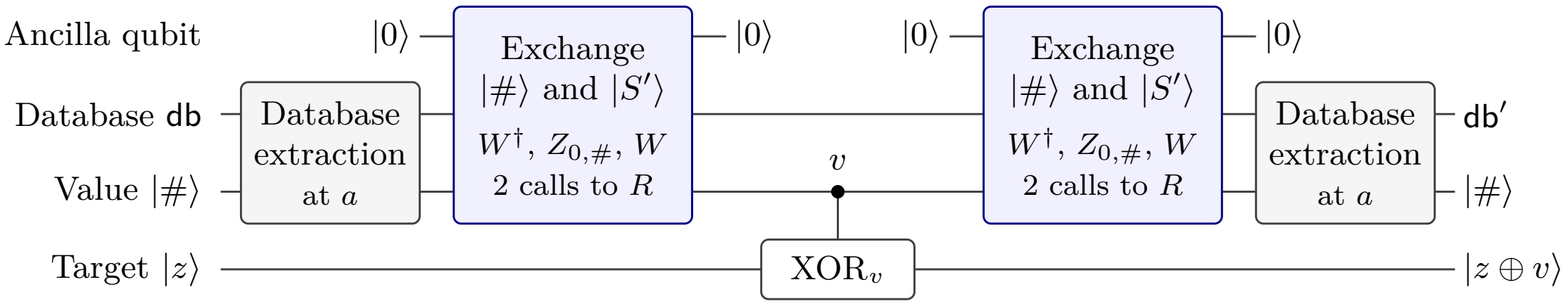

\proofstage{Exchanging $\ket{\#}$ and $\ket{S'}$}
The main new step is removing the $k$ recorded values $S_{\mathrm{rec}}$ from $\ket{\mathcal{T}}$ using only controlled calls to $R=\mathrm{Ref}_{\mathcal{T}}$, without knowing the rest of~$\mathcal{T}$. Let $S$ be the full value set ($S=\mathcal{T}$ for forward queries and $S=[N]$ for inverse queries), let $S_{\mathrm{rec}}\subset S$ be the $k$ values stored in $\mathsf{db}$ after database extraction, and set $\alpha_k=1-k/N$ and $S'=S\setminus S_{\mathrm{rec}}$. For $\alpha_k\ge 1/2$, we start from $\ket{0,\#}$, rotate the ancilla qubit, and apply the reflection exchanging $\ket{\#}$ with $\ket{S}$ controlled on the ancilla being~$1$ so that the state becomes
\[
  \sqrt{1-\frac1{2\alpha_k}}\ket{0,\#}-\frac1{\sqrt{2\alpha_k}}\ket{1,S}
  =
  \sqrt{1-\frac1{2\alpha_k}}\ket{0,\#}
  -\sqrt{\frac{1-\alpha_k}{2\alpha_k}}\ket{1,S_{\mathrm{rec}}}
  -\frac1{\sqrt2}\ket{1,S'}.
\]
The first two terms on the right have joint norm $1/\sqrt2$. We rotate them to $\ket{0,\#}/\sqrt2$ inside $\operatorname{span}\{\ket{0,\#},\ket{1,S_{\mathrm{rec}}}\}$ (omitting this rotation when $k=0$) and flip the ancilla on nonblank values to obtain $\ket{0}(\ket{\#}-\ket{S'})/\sqrt2$. Denoting this preparation unitary by~$W$, we see that the reflection $W(I-2\ket{0,\#}\!\bra{0,\#})W^\dagger$ exchanges $\ket{\#}$ and $\ket{S'}$ and restores the ancilla.

For $S=\mathcal{T}$, the reflection exchanging $\ket{\#}$ and $\ket{S}$ is $R=\mathrm{Ref}_{\mathcal{T}}$, so each reflection block uses two controlled calls to $R$ and each forward query uses four. For $S=[N]$, this reflection uses only Hadamard and reversible gates since $N$ is a power of two, while the inverse query as a whole uses two calls to $\mathsf{Mem}_{\mathcal{T}}$. We implement the two-level rotation in $\operatorname{span}\{\ket{0,\#},\ket{1,S_{\mathrm{rec}}}\}$ efficiently by conjugating a single-qubit rotation with a unitary that prepares $\ket{S_{\mathrm{rec}}}$ from a uniform superposition over $[k]$ and erases the index via index search.

Setting $W=I$ on invalid database states or $2k>N$, controlling the circuit, and retaining ancillas in $\mathsf{Z}_{\mathrm{perm}}$ proves~(i). Under $R=\mathrm{Ref}_{\mathcal{T}}$, each query preserves partial bijections, clears the value register, and adds at most one entry, so $k\le q$ and $\alpha_k\ge 5/6$, which establishes~(ii).
\end{proof}

\begin{lemma}[Controlled reflections from copies; adapted from~\cite{LMR14,KLLOY17}]\label{lem:copies-any}
For a pure state $\omega=\ket{\omega}\!\bra{\omega}$ on $\mathsf{S}$, a projector $\Pi$ on $\mathsf{W}$, and an integer $L\ge 1$, let $\mathcal{N}$ append $\omega$ on $\mathsf{S}'$, apply $e^{-i\pi\Pi\otimes\Swap/L}$, and discard $\mathsf{S}'$. Then $\mathcal{N}^L$ uses $L$ copies of $\ket{\omega}$ and satisfies
\[
  \dnorm{\mathcal{N}^L-\mathcal{U}_\omega}\le\frac{2\pi^2}{L},
  \qquad\text{where}\qquad
  \mathcal{U}_\omega(\rho)=(I-2\Pi\otimes\omega)\rho(I-2\Pi\otimes\omega).
\]
\end{lemma}

\begin{proof}
Setting $\theta=\pi/L$, $V=e^{-i\theta\Pi\otimes\omega}$, and $P=\Pi\otimes(I-\omega)$ gives the Kraus operator
\[
  K=\bra{\omega}_{\mathsf{S}'}e^{-i\theta\Pi\otimes\Swap}\ket{\omega}_{\mathsf{S}'}=V-(1-\cos\theta)P
\]
with $I-K^\dagger K=\sin^2\theta\,P$. The one-step diamond-norm error is therefore at most $2(1-\cos\theta)+\sin^2\theta\le 2\theta^2$. Since $V^L=I-2\Pi\otimes\omega$, the $L$-step error is at most $2L\theta^2=2\pi^2/L$, and each step is implemented via Hadamard and controlled-$\Swap$ phase kickback~\cite{LMR14,KLLOY17}.
\end{proof}

\subsection{Compressed-database representation of queried instances}\label{app:sim-list}

Following \cref{app:sim-setup,sec:sim-ideal}, let $\mathsf{Z}$ collect all registers outside the compressed database (including $\mathsf{Z}_{\mathrm{perm}}$), where the database starts empty and appends one empty entry and a fresh work register~$w$ in $\ket{0}$ on each query. Before gate synthesis, each query acts as $\sum_\gamma\ket{\gamma}\!\bra{\gamma}\otimes\Lambda_\gamma$ (\cref{eq:sim-answer}), where each $\Lambda_\gamma$ either acts only on $\mathsf{Z}$ or equals $\mathsf{Load}_r W_{\mathrm{inst}}\mathsf{Load}_r$ for an identifier $r\in\{0,1\}^{\ell_{\mathrm{id}}}$ and an operator $W_{\mathrm{inst}}$ on $(\mathsf{Z},w)$ incorporating both Bell-basis changes. In the \emph{uncompressed-register representation}, we replace the compressed database and its work registers by $2^{\ell_{\mathrm{id}}}$ uncompressed instance registers initialized to $\ket{0}$ (one for each identifier) and apply $\sum_\gamma\ket{\gamma}\!\bra{\gamma}\otimes\widetilde{\Lambda}_\gamma$, where $\widetilde{\Lambda}_\gamma$ equals $\Lambda_\gamma$ on $\mathsf{Z}$ or applies $W_{\mathrm{inst}}$ directly to $\mathsf{Z}$ and instance register~$r$.

\begin{lemma}[Equivalence of the compressed database and uncompressed instance registers]\label{lem:sim-list}
Consider an algorithm that alternates operations on $\mathsf{Z}$ with queries of the form in \cref{eq:sim-answer}, together with its uncompressed-register representation having $2^{\ell_{\mathrm{id}}}$ uncompressed instance registers initialized to $\ket{0}$. For each integer $d\ge 0$, let $\mathcal{W}_d$ be the span of the product basis states $\bigotimes_{r\in\{0,1\}^{\ell_{\mathrm{id}}}}\ket{x_r}$ with at most $d$ nonzero entries $x_r$, and let $\Theta_d$ be the linear map sending each such basis state to the $d$-entry compressed database holding the nonzero pairs $(r,x_r)$ in sorted order, padded with empty entries.
\begin{enumerate}[label=(\roman*)]
\item For every $d\ge 0$, $\Theta_d$ is an isometry sending the all-zero state to the empty database, and on $\mathcal{W}_d$ the map $\Theta_{d+1}$ equals $\Theta_d$ followed by appending an empty entry.
\item After any sequence of operations containing $d$ queries, the state $\ket{\psi}$ of the uncompressed-register representation lies in $\mathsf{Z}\otimes\mathcal{W}_d$, and the compressed-database state equals $(I_{\mathsf{Z}}\otimes\Theta_d)\ket{\psi}$ with all database work registers in $\ket{0}$. In particular, $\mathsf{Z}$ has the same reduced state in both representations after every operation.
\end{enumerate}
\end{lemma}

\begin{proof}
Distinct basis states in $\mathcal{W}_d$ differ at some $r$ and map to distinct compressed databases, so $\Theta_d$ is an isometry sending $\ket{0}$ to the empty database. Appending an empty entry preserves all active pairs, which proves~(i).

We fix $r$ and $d\ge 1$, write $\vec{x}_{r\to x'}$ for $\vec{x}$ with entry $r$ replaced by $x'$, and subscript the work register by $w$. Every basis state $\ket{\vec{x}}\in\mathcal{W}_d$ obeys
\begin{equation}
  \mathsf{Load}_r(\Theta_d\ket{\vec{x}}\ket{0}_w)=\Theta_d\ket{\vec{x}_{r\to0}}\ket{x_r}_w.
  \label{eq:sim-move}
\end{equation}
Indeed, if $x_r\neq 0$, then $\Theta_d\ket{\vec{x}_{r\to 0}}$ has at most $d-1$ pairs and inserting $(r,x_r)$ gives $\Theta_d\ket{\vec{x}}$, so $\mathsf{Load}_r$ swaps both sides of \cref{eq:sim-move}. If $x_r=0$, then $\mathsf{Load}_r$ fixes $\Theta_d\ket{\vec{x}}\ket{0}_w$. We write $\widetilde{\Theta}_d=I_{\mathsf{Z}}\otimes\Theta_d$ and $W_{\mathrm{inst}}^{(r)}$ for $W_{\mathrm{inst}}$ acting on $\mathsf{Z}$ and register~$r$. Applying \cref{eq:sim-move}, $W_{\mathrm{inst}}$, and $\mathsf{Load}_r^2=I$ to any basis vector $\ket{\zeta}\ket{\vec{x}}\in\mathsf{Z}\otimes\mathcal{W}_{d-1}$ yields
\[
  \mathsf{Load}_r W_{\mathrm{inst}}\mathsf{Load}_r(\widetilde{\Theta}_d\ket{\zeta}\ket{\vec{x}}\ket{0}_w)
  =\sum_{\zeta',x'}\bra{\zeta',x'}W_{\mathrm{inst}}\ket{\zeta,x_r}\,\ket{\zeta'}\Theta_d\ket{\vec{x}_{r\to x'}}\ket{0}_w.
\]
By linearity, every $\ket{\psi}\in\mathsf{Z}\otimes\mathcal{W}_{d-1}$ satisfies $W_{\mathrm{inst}}^{(r)}\ket{\psi}\in\mathsf{Z}\otimes\mathcal{W}_d$ and
\begin{equation}
  \mathsf{Load}_r W_{\mathrm{inst}}\mathsf{Load}_r(\widetilde{\Theta}_d\ket{\psi}\ket{0}_w)=\widetilde{\Theta}_d W_{\mathrm{inst}}^{(r)}\ket{\psi}\ket{0}_w.
  \label{eq:sim-conj}
\end{equation}

We now prove~(ii) by induction on~$d$. The base case $d=0$ is~(i), and operations on $\mathsf{Z}$ commute with $\widetilde{\Theta}_d$. On the $d$-th query, we decompose the state in $\mathsf{Z}\otimes\mathcal{W}_{d-1}$ over controls~$\gamma$: appending an empty entry preserves the representation by~(i), while each $\mathsf{Load}_r W_{\mathrm{inst}}\mathsf{Load}_r$ obeys \cref{eq:sim-conj}. Since $\widetilde{\Theta}_d=I_{\mathsf{Z}}\otimes\Theta_d$ is isometric on the instance registers, $\mathsf{Z}$ has the same reduced state in both representations.
\end{proof}

\subsection{From single-instance to multi-instance security for stateful simulators}\label{app:sim-transfer}

We now combine \cref{lem:bijection,lem:copies-any,lem:sim-list} to reduce the multi-instance experiments to the single-instance experiments and prove \cref{lem:simtransfer}. Fix a circuit $D$ with compiled circuit $C$, recall Experiments~\ref{exp:one-real}--\ref{exp:multi-sim} (\cref{sec:single-instance,sec:multi-instance}), and let $\mathcal{A}$ distinguish Experiment~\ref{exp:multi-real} from Experiment~\ref{exp:multi-sim} in $q\ge 1$ queries with $6q\le N$.

\paragraph{Copy-based distinguisher $\mathcal{A}_{\mathrm{copy}}$.}
We choose an integer $T$ and a power of two $M$ satisfying
\[
  \epsilon_{\mathrm{copy}}\in(0,1),\quad
  q_0=2q,\quad
  t_0=\bigl\lceil 8\pi^2 q/\epsilon_{\mathrm{copy}}\bigr\rceil,\quad
  T\ge 4qt_0,\quad
  M\in[T,Y],\quad
  q_g=4(q_0+T).
\]
Given $T$ copy registers (holding copies of $\ket{\omega_{\mathcal{T}}}$, $\ket{\omega'}$, or a $T$-register state such as \cref{eq:simembed} below), we define $\mathcal{A}_{\mathrm{copy}}$ to run $\mathcal{A}$ and answer $\varphi$ and $\varphi^{-1}$ via $\mathcal{C}_{\mathrm{perm}}$ (\cref{lem:bijection}) while keeping its workspace $\mathsf{Z}_{\mathrm{perm}}$ in $\mathsf{Z}$. It approximates each of the at most $4q$ controlled reflections in $t_0$ steps of \cref{lem:copies-any} and retains the copy registers in $\mathsf{Z}$ rather than tracing them out. Altogether, $\mathcal{A}_{\mathrm{copy}}$ makes at most $q_0$ queries outside $\varphi$ and $\varphi^{-1}$.

\paragraph{Small-range distribution and sample states.}
We draw a $2q_g$-wise independent hash function $g:[Y]\to[M]$ by truncating a random polynomial over $\F_Y$ of degree less than $2q_g$ to $\log_2 M$ bits. Since $2q_g\ge 8$, the hash function $g$ is in particular pairwise independent. For each sample $u\in[M]$, we draw a uniform tuple $(\tilde s_u,\tilde n_u,\tilde r_u)$, where the seed $\tilde s_u$ determines the key $\tilde k_u$. Writing $\mathsf{O}^{\mathrm{inst}}_{\tilde k_u}$ and $\mathsf{O}^{\mathrm{inst,sim}}_{\tilde k_u}$ for the teleportation and measurement oracles of Experiments~\ref{exp:one-real} and~\ref{exp:one-sim}, we set
\begin{align*}
  \ket{\beta_{u,0}} &= \ket{A_{\tilde k_u}}, &
  \mathsf{O}_{u,0} &= \bigl(\mathsf{Mem}_{A_{\tilde k_u}},\,\mathsf{O}^{\mathrm{inst}}_{\tilde k_u}\bigr), \\
  \ket{\beta_{u,1}} &= \ket{A'_{\tilde k_u}}, &
  \mathsf{O}_{u,1} &= \bigl(\mathsf{Mem}_{A_{\tilde k_u}},\,\mathsf{O}^{\mathrm{inst,sim}}_{\tilde k_u}\bigr),
\end{align*}
where $\mathsf{O}_{u,1}$ acts on the instance register for sample~$u$. For each $u\in[M]$, we define
\begin{gather}
  p_u = \frac{|g^{-1}(u)|}{Y},
  \qquad
  w^{(u)}_1 = T\,\frac{p_u}{2}\Bigl(1-\frac{p_u}{2}\Bigr)^{T-1}, \notag \\[3pt]
  \ket{\omega_{\neq u}}
  = \frac{1}{\sqrt{1-p_u/2}}\Biggl(\frac{1}{\sqrt{2}}\ket{\#}-\frac{1}{\sqrt{2Y}}\sum_{\substack{y\in[Y]\\ g(y)\ne u}}\ket{y}\ket{\tilde n_{g(y)}}\ket{a_y}\Biggr),
  \label{eq:simcopy}
\end{gather}
where $\ket{a_y}=\ket{\beta_{g(y),1}}$ for $g(y)<u$ and $\ket{a_y}=\ket{\beta_{g(y),0}}$ for $g(y)>u$. Whenever $g^{-1}(u)\neq\varnothing$, let $\ket{g^{-1}(u)}=|g^{-1}(u)|^{-1/2}\sum_{y\in g^{-1}(u)}\ket{y}$ be the uniform superposition over $g^{-1}(u)$, and for $b\in\{0,1\}$ set
\[
  \ket{\omega_{u,b}}=-\ket{g^{-1}(u)}\ket{\tilde n_u}\ket{\beta_{u,b}}.
\]

\paragraph{Single-instance reductions $\mathcal{B}_u$.}
For each $u\in[M]$, the reduction $\mathcal{B}_u$ places its single-instance challenge at sample~$u$. It receives $g$, all instance nonces including $\tilde n_u$, and only the seeds for samples $u'\neq u$. It outputs~$0$ if $g^{-1}(u)=\varnothing$. Otherwise, it applies the isometry
\begin{equation}
  \ket{\beta}\mapsto-\frac{1}{\sqrt{T}}\sum_{i\in[T]}\ket{\omega_{\neq u}}^{\otimes i}\ket{g^{-1}(u)}\ket{\tilde n_u}\ket{\beta}\ket{\omega_{\neq u}}^{\otimes(T-1-i)}
  \label{eq:simembed}
\end{equation}
to its challenge state $\ket{\beta}$, runs $\mathcal{A}_{\mathrm{copy}}$, and outputs the bit produced by $\mathcal{A}_{\mathrm{copy}}$. On a query at $(y,n')$ with $u'=g(y)$, the reduction $\mathcal{B}_u$ returns the rejection output if $n'\neq\tilde n_{u'}$. Otherwise it answers using $\mathsf{O}_{u',0}$ when $u'>u$, using $\mathsf{O}_{u',1}$ when $u'<u$, and using its challenge oracle when $u'=u$. Thus $\mathcal{B}_u$ makes at most $q_0$ challenge queries. We write $\alpha^0_u$ and $\alpha^1_u$ for the probability that $\mathcal{B}_u$ outputs~$1$ when its challenge is Experiment~\ref{exp:one-real} and Experiment~\ref{exp:one-sim}, respectively.

\begin{lemma}[Reduction from the multi-instance to the single-instance experiments]\label{lem:simgroups}
Let $D$ be a circuit, let $q\ge 1$ satisfy $6q\le N$, and let $\mathcal{A}$ be a (possibly unbounded) $q$-query distinguisher between Experiments~\ref{exp:multi-real} and~\ref{exp:multi-sim} that is independent of the seeds, instance nonces, identifiers $r_y$, and $\varphi$. For parameters $(\epsilon_{\mathrm{copy}},q_0,t_0,T,M,q_g)$, hash function~$g$, single-copy weights $w^{(u)}_1$, and reductions $\mathcal{B}_u$ with acceptance probabilities $\alpha^0_u,\alpha^1_u$ chosen as in the setup above, with exact elementary gates for $\mathsf{Sim}^{\mathrm{hyb}}_D$ (Convention~(3) in \cref{sec:conventions}),
\begin{multline*}
  \Bigl|\Pr[\hyperref[exp:multi-real]{\textup{Exp.~\ref*{exp:multi-real}}}]-\Pr[\hyperref[exp:multi-sim]{\textup{Exp.~\ref*{exp:multi-sim}}}]-\sum_{u\in[M]}\E[w^{(u)}_1(\alpha^0_u-\alpha^1_u)]\Bigr|\\
  \le\epsilon_{\mathrm{CM}}(q)+\epsilon_{\mathrm{copy}}+\frac{432(q_0+T)^3}{M}+\frac{3T^{3/2}}{\sqrt{M}}+M(24q_0+4\sqrt{T})2^{-\nu/2}+\frac{M^2}{2}2^{-\ell_{\mathrm{id}}},
\end{multline*}
averaged over $g$, sample seeds, and instance nonces, where $\epsilon_{\mathrm{CM}}(q)$ is the bound of \cref{lem:bijection}.
\end{lemma}

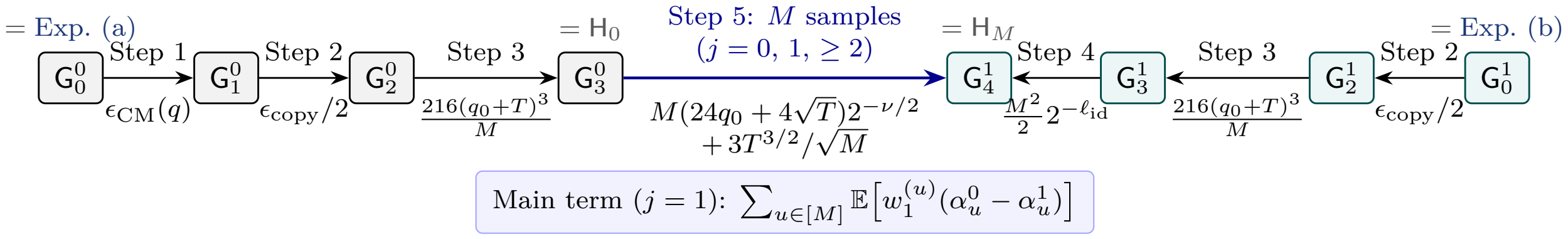
\begin{figure}[!htbp]
\centering
\resizebox{\linewidth}{!}{\begin{tikzpicture}[x=0.96cm,y=1cm,font=\footnotesize,
  rl/.style={draw,line width=0.55pt,rounded corners=2pt,fill=black!5,minimum width=0.68cm,minimum height=0.54cm,inner sep=1pt},
  sm/.style={draw=teal!60!black,line width=0.55pt,rounded corners=2pt,fill=teal!7,minimum width=0.68cm,minimum height=0.54cm,inner sep=1pt},
  ar/.style={->,>=Stealth,line width=0.55pt},
  br/.style={->,>=Stealth,line width=0.85pt,draw=blue!55!black},
  lbl/.style={font=\scriptsize,align=center,inner sep=1pt},
]
\node[rl] (g00) at (0.30,0) {$\mathsf{G}^0_0$};
\node[rl] (g01) at (2.02,0) {$\mathsf{G}^0_1$};
\node[rl] (g02) at (3.74,0) {$\mathsf{G}^0_2$};
\node[rl] (g03) at (6.05,0) {$\mathsf{G}^0_3$};
\node[sm] (g14) at (10.35,0) {$\mathsf{G}^1_4$};
\node[sm] (g13) at (12.05,0) {$\mathsf{G}^1_3$};
\node[sm] (g12) at (14.36,0) {$\mathsf{G}^1_2$};
\node[sm] (g10) at (16.08,0) {$\mathsf{G}^1_0$};
\node[lbl,text=black!65] at (0.30,0.52) {$=\hyperref[exp:multi-real]{\textup{Exp.~\ref*{exp:multi-real}}}$};
\node[lbl,text=black!65] at (6.05,0.52) {$=\mathsf{H}_0$};
\node[lbl,text=black!65] at (10.35,0.52) {$=\mathsf{H}_M$};
\node[lbl,text=black!65] at (16.08,0.52) {$=\hyperref[exp:multi-sim]{\textup{Exp.~\ref*{exp:multi-sim}}}$};
\draw[ar] (g00.east) -- (g01.west)
  node[midway,above=2.5pt,lbl] {Step 1}
  node[midway,below=4.5pt,lbl] {$\epsilon_{\mathrm{CM}}(q)$};
\draw[ar] (g01.east) -- (g02.west)
  node[midway,above=2.5pt,lbl] {Step 2}
  node[midway,below=4.5pt,lbl] {$\epsilon_{\mathrm{copy}}/2$};
\draw[ar] (g02.east) -- (g03.west)
  node[midway,above=2.5pt,lbl] {Step 3}
  node[midway,below=3.5pt,lbl] {$\tfrac{216(q_0+T)^3}{M}$};
\draw[br] (g03.east) -- (g14.west)
  node[midway,above=3pt,lbl,text=blue!55!black] {Step 5: $M$ samples\\[-0.5pt]($j=0,\,1,\,\ge 2$)}
  node[midway,below=4pt,lbl] {$M(24q_0+4\sqrt{T})2^{-\nu/2}$\\[-0.5pt]$+\,3T^{3/2}/\sqrt{M}$};
\draw[ar] (g13.west) -- (g14.east)
  node[midway,above=2.5pt,lbl] {Step 4}
  node[midway,below=3.5pt,lbl] {$\tfrac{M^2}{2}2^{-\ell_{\mathrm{id}}}$};
\draw[ar] (g12.west) -- (g13.east)
  node[midway,above=2.5pt,lbl] {Step 3}
  node[midway,below=3.5pt,lbl] {$\tfrac{216(q_0+T)^3}{M}$};
\draw[ar] (g10.west) -- (g12.east)
  node[midway,above=2.5pt,lbl] {Step 2}
  node[midway,below=4.5pt,lbl] {$\epsilon_{\mathrm{copy}}/2$};
\node[draw=blue!35,rounded corners=2pt,fill=blue!5,inner xsep=5pt,inner ysep=2.5pt,font=\scriptsize] at (8.20,-1.32)
  {Main term ($j=1$): $\sum_{u\in[M]}\E\bigl[w^{(u)}_1(\alpha^0_u-\alpha^1_u)\bigr]$};
\end{tikzpicture}}
\caption{Hybrids for \cref{lem:simgroups} before gate synthesis (Steps~1--5): superscript~$0$ starts from Experiment~\ref{exp:multi-real} (left) and superscript~$1$ from Experiment~\ref{exp:multi-sim} (right, without Step~1). Arrow labels bound each step's probability change, and the central arrow (Step~5) also extracts the boxed $j=1$ main term.}
\label{fig:simtransfer-hybrids}
\end{figure}

\begin{proof}
We purify $\mathcal{A}$, retain $\mathsf{Z}_{\mathrm{perm}}$ in~$\mathsf{Z}$ with exact elementary gates, and pass from $\mathsf{G}^0_0=\hyperref[exp:multi-real]{\textup{Exp.~\ref*{exp:multi-real}}}$ to $\mathsf{G}^1_0=\hyperref[exp:multi-sim]{\textup{Exp.~\ref*{exp:multi-sim}}}$ through the hybrids of \cref{fig:simtransfer-hybrids}. Steps~1--4 reduce both sides to $M$ independent samples (Step~1 is omitted on the simulated side, which already uses $\mathcal{C}_{\mathrm{perm}}$), and Step~5 switches the $M$ samples one at a time by expanding the $T$-copy input in the number $j$ of copies falling in $g^{-1}(u)$.

\proofstage{Step 1 ($\mathsf{G}^0_0\to\mathsf{G}^0_1$): Compressed permutation oracle}
Conditioned on $\mathsf{gen}$, we replace $\varphi$ and $\varphi^{-1}$ by $\mathcal{C}_{\mathrm{perm}}(\mathrm{Ref}_{\mathcal{T}})$. By \cref{lem:bijection}(ii), this changes the acceptance probability by at most $\epsilon_{\mathrm{CM}}(q)$.

\proofstage{Step 2 ($\mathsf{G}^0_1\to\mathsf{G}^0_2$ and $\mathsf{G}^1_0\to\mathsf{G}^1_2$): Reflections from copies}
We replace each of the at most $4q$ controlled reflections by $t_0$ steps of \cref{lem:copies-any} to obtain $\mathcal{A}_{\mathrm{copy}}$. On each side, this changes the acceptance probability by at most $4q\cdot\frac12\cdot\frac{2\pi^2}{t_0}=\frac{4\pi^2 q}{t_0}\le\epsilon_{\mathrm{copy}}/2$.

\proofstage{Step 3 ($\mathsf{G}^b_2\to\mathsf{G}^b_3$, $b\in\{0,1\}$): Small-range distribution}
Each experiment queries $\mathsf{gen}$ at most $2(q_0+T)$ times across computation and uncomputation for each copy and for each remaining component-oracle call. By Corollary~7.5 of~\cite{Zha12}, replacing $\mathsf{gen}$ by Zhandry's small-range distribution $\mathsf{gen}(y)=(\tilde s_{g(y)},\tilde n_{g(y)},\tilde r_{g(y)})$ for a uniform $g:[Y]\to[M]$ changes the acceptance probability by at most $27(2(q_0+T))^3/M=216(q_0+T)^3/M$. Since each evaluation of $\mathsf{gen}$ makes at most two calls to $g$, at most $q_g=4(q_0+T)$ queries to $g$ occur in total, so replacing uniform $g$ by a $2q_g$-wise independent hash function is exact by Theorem~3.1 of~\cite{Zha12b}.

\proofstage{Step 4 ($\mathsf{G}^1_3\to\mathsf{G}^1_4$): Unpacking the compressed database into uncompressed instance registers}
By \cref{lem:sim-list} and \cref{eq:sim-answer}, $\mathsf{G}^1_3$ has the same output distribution as the uncompressed-register representation with $2^{\ell_{\mathrm{id}}}$ uncompressed instance registers in $\ket{0}$ (since $\mathsf{Z}$ does not access the compressed database). Whenever the $M$ identifiers $\tilde r_u$ are distinct, queries access only the $M$ registers indexed by $\{\tilde r_u\}_{u\in[M]}$, so omitting the remaining unqueried $\ket{0}$ registers gives $\mathsf{G}^1_4$ (one register for each $u\in[M]$, accessed on instance nonce $\tilde n_u$). A union bound over identifier collisions gives $|\Pr[\mathsf{G}^1_3]-\Pr[\mathsf{G}^1_4]|\le\binom{M}{2}2^{-\ell_{\mathrm{id}}}\le\frac{M^2}{2}2^{-\ell_{\mathrm{id}}}$.

\proofstage{Step 5: Switching the $M$ samples}
For $u\in\{0,\dots,M\}$, let $\mathsf{H}_u$ use $(\ket{\beta_{u',0}},\mathsf{O}_{u',0})$ for $u'\ge u$ and $(\ket{\beta_{u',1}},\mathsf{O}_{u',1})$ for $u'<u$, so $\mathsf{H}_0=\mathsf{G}^0_3$ and $\mathsf{H}_M=\mathsf{G}^1_4$. Fix $u\in[M]$ and $b\in\{0,1\}$ (setting sample-$u$ terms to~$0$ when $g^{-1}(u)=\varnothing$), so $b=0$ gives $\mathsf{H}_u$ and $b=1$ gives $\mathsf{H}_{u+1}$. The single-copy state in $\mathsf{H}_{u+b}$ is $\ket{\omega_b}=\sqrt{p_u/2}\,\ket{\omega_{u,b}}+\sqrt{1-p_u/2}\,\ket{\omega_{\neq u}}$, whose $T$-fold tensor power expands by the number $j$ of copies in $g^{-1}(u)$ as
\[
  \ket{\Omega_b}=\ket{\omega_b}^{\otimes T}=\sum_{j=0}^T\sqrt{w_j}\ket{\Omega_{j,b}},
  \qquad
  w_j=\binom{T}{j}\Bigl(\frac{p_u}{2}\Bigr)^j\Bigl(1-\frac{p_u}{2}\Bigr)^{T-j},
\]
with $w_1=w^{(u)}_1$ and $\ket{\Omega_{0,b}}=\ket{\Omega_{\neq u}}=\ket{\omega_{\neq u}}^{\otimes T}$. Whenever $w_j>0$, the state $\ket{\Omega_{j,b}}$ is the normalized uniform superposition over all placements of $j$ factors of $\ket{\omega_{u,b}}$ with $\ket{\omega_{\neq u}}$ in the remaining $T-j$ positions, and these states are mutually orthogonal across~$j$ by their sample indices $g(y)$.

We write $U_b$ for the purified unitary of $\mathcal{A}_{\mathrm{copy}}$ when queries in $g^{-1}(u)$ are answered by $\mathsf{O}_{u,b}$, let $\Pi_1=\ket{1}\!\bra{1}\otimes I$, and let $\Lambda_b$ be the effective acceptance operator on the $T$-copy input register induced by $U_b^\dagger\Pi_1 U_b$ with all remaining registers in their fixed starting state (independent of $b$ and $\tilde n_u$). Then $\opnorm{\Lambda_b}\le 1$ and $\Pr[\mathsf{H}_{u+b}]=\E\bra{\Omega_b}\Lambda_b\ket{\Omega_b}$ (including when $g^{-1}(u)=\varnothing$, where $p_u=0$). Omitting the fixed initialization isometry from notation and setting $\ket{\Omega_{\ge i,b}}=\sum_{j\ge i}\sqrt{w_j}\ket{\Omega_{j,b}}$, we expand
\begin{align*}
  \bra{\Omega_b}\Lambda_b\ket{\Omega_b}
  &= w_0\bra{\Omega_{\neq u}}\Lambda_b\ket{\Omega_{\neq u}}
   + w_1\bra{\Omega_{1,b}}\Lambda_b\ket{\Omega_{1,b}}
   + 2\sqrt{w_0}\operatorname{Re}\bra{\Omega_{\neq u}}\Lambda_b\ket{\Omega_{\ge 1,b}}
   + \mathrm{rem}_b, \\
  \mathrm{rem}_b
  &= 2\sqrt{w_1}\operatorname{Re}\bra{\Omega_{1,b}}\Lambda_b\ket{\Omega_{\ge 2,b}}
   + \bra{\Omega_{\ge 2,b}}\Lambda_b\ket{\Omega_{\ge 2,b}}.
\end{align*}
We bound these four terms in expectation:
\begin{enumerate}[label=(\alph*),leftmargin=1.8em]
\item \emph{Remainder ($j\ge 2$).} The tail weights $w_{\ge i}=\sum_{j\ge i}w_j$ satisfy $w_{\ge 1}\le Tp_u/2$ and $w_{\ge 2}\le\binom{T}{2}(p_u/2)^2\le T^2p_u^2/8$, so
\[
  |\mathrm{rem}_b|
  \le 2\sqrt{w_{\ge 1}w_{\ge 2}}+w_{\ge 2}
  \le \frac{(Tp_u)^{3/2}}{2}+\frac{(Tp_u)^2}{8}.
\]
Since $g$ is pairwise independent and $M\le Y$, we have $\E(p_u-1/M)^2\le 1/(MY)$, and Jensen's inequality gives
\[
  \E p_u = \frac{1}{M},
  \qquad
  \E p_u^2 \le \frac{2}{M^2},
  \qquad
  \E p_u^{3/2} \le (\E p_u^2)^{3/4} \le 2^{3/4}M^{-3/2}.
\]
Since $T\le M$, taking expectations yields $\E|\mathrm{rem}_b|\le(2^{-1/4}+\frac14)(T/M)^{3/2}\le\frac32(T/M)^{3/2}$.

\item \emph{Zero-copy and cross terms ($j=0$).} Compare $U_b$ with the unitary $U'$ that rejects every query in $g^{-1}(u)$ and leaves the instance register for sample~$u$ unchanged, with effective acceptance operator $\Lambda'$ (independent of $b$, $\tilde k_u$, and $\tilde n_u$). Since $U_b$ and $U'$ agree outside the projector $\Pi_{\tilde n_u}$ onto inputs with $g(y)=u$ and $n'=\tilde n_u$, the projectors $\{\Pi_{\tilde n_u}\}_{\tilde n_u}$ are orthogonal, and the pre-query states $\ket{\phi_\tau}$ of $U'\ket{\Omega_{\neq u}}$ do not depend on $\tilde n_u$, we have $\E_{\tilde n_u}\norm{\Pi_{\tilde n_u}\ket{\phi_\tau}}^2\le 2^{-\nu}$. Setting $e_b=\norm{(\Lambda_b-\Lambda')\ket{\Omega_{\neq u}}}$, we expand $\Lambda_b-\Lambda'=U_b^\dagger\Pi_1(U_b-U')+(U_b^\dagger-U'^\dagger)\Pi_1 U'$ and apply the hybrid argument~\cite{BBBV97} over the at most $q_0$ queries, forward on $\ket{\Omega_{\neq u}}$ and backward on $\Pi_1 U'\ket{\Omega_{\neq u}}$, to obtain
\[
  \E\norm{(U_b-U')\ket{\Omega_{\neq u}}}\le 2q_0\,2^{-\nu/2},
  \qquad
  \E e_b\le 4q_0\,2^{-\nu/2}.
\]
Since $w_0\le 1$, the $j=0$ difference $w_0\bra{\Omega_{\neq u}}(\Lambda_0-\Lambda_1)\ket{\Omega_{\neq u}}$ has expected magnitude at most $\E(e_0+e_1)\le 8q_0\,2^{-\nu/2}$.

For the cross term, let $\Pi_u$ project onto states where at least one of the $T$ copies holds a tuple in $g^{-1}(u)$ with instance nonce $\tilde n_u$. Then $\Pi_u\ket{\Omega_{j,b}}=\ket{\Omega_{j,b}}$ for every $j\ge 1$ and $\E\norm{\Pi_u \Lambda'\ket{\Omega_{\neq u}}}^2\le T\,2^{-\nu}$ by a union bound over the $T$ copies. Splitting $\bra{\Omega_{\neq u}}\Lambda_b\ket{\Omega_{\ge 1,b}}$ via $\Lambda'$ gives
\[
  \bigl|\bra{\Omega_{\neq u}}\Lambda_b\ket{\Omega_{\ge 1,b}}\bigr|
  = \bigl|\bra{\Omega_{\neq u}}(\Lambda_b-\Lambda')\ket{\Omega_{\ge 1,b}} + \bra{\Omega_{\neq u}}\Lambda'\Pi_u\ket{\Omega_{\ge 1,b}}\bigr|
  \le e_b + \norm{\Pi_u \Lambda'\ket{\Omega_{\neq u}}}.
\]
Since $w_0\le 1$, each cross term $2\sqrt{w_0}\operatorname{Re}\bra{\Omega_{\neq u}}\Lambda_b\ket{\Omega_{\ge 1,b}}$ ($b\in\{0,1\}$) has expected magnitude at most $2(4q_0+\sqrt{T})\,2^{-\nu/2}$.

\item \emph{Main term ($j=1$).} The isometry in \cref{eq:simembed} maps $\ket{\beta_{u,b}}$ to $\ket{\Omega_{1,b}}$, with the challenger's register serving as the instance register for sample~$u$ in Experiment~\ref{exp:one-sim}, so $\alpha^b_u=\E_{\tilde k_u}\bra{\Omega_{1,b}}\Lambda_b\ket{\Omega_{1,b}}$.
\end{enumerate}
Combining the $j=0$ difference, both cross terms ($b\in\{0,1\}$), and both remainders yields
\[
  \Bigl|\Pr[\mathsf{H}_u]-\Pr[\mathsf{H}_{u+1}]-\E\bigl[w^{(u)}_1(\alpha^0_u-\alpha^1_u)\bigr]\Bigr|
  \le (24q_0+4\sqrt{T})\,2^{-\nu/2}+3\Bigl(\frac{T}{M}\Bigr)^{3/2}
\]
for each $u\in[M]$. Summing over $u\in[M]$ and along \cref{fig:simtransfer-hybrids} proves the lemma.
\end{proof}

\begin{proof}[Proof of \cref{lem:simtransfer}]
We first pick polynomial $(T,M)$ so \cref{lem:simgroups} places at least $\epsilon/2$ advantage in $\sum_{u\in[M]}\E[w^{(u)}_1(\alpha^0_u-\alpha^1_u)]$. Since the preimage sizes $|g^{-1}(u)|$ cannot be computed efficiently, our reduction $\mathcal{B}$ coherently hashes register~$0$ to measure $u=g(y)$ and aborts unless the remaining $T-1$ registers avoid $g^{-1}(u)$. This step selects $u\in[M]$ with probability $\frac2T w^{(u)}_1$ and projects the $T$ copy registers onto the input state of~$\mathcal{B}_u$.

\proofstage{Step 1: Parameter selection}
Suppose $\mathcal{A}\in\mathcal{X}$ distinguishes Experiment~\ref{exp:multi-real} from Experiment~\ref{exp:multi-sim} in $q=\poly(\lambda)$ queries ($q\ge 1$) with inverse-polynomial advantage $\epsilon$ infinitely often. We set $q_0=2q$, $\epsilon_{\mathrm{copy}}=\epsilon/4$, and $t_0=\lceil 8\pi^2 q/\epsilon_{\mathrm{copy}}\rceil$, and we choose minimal powers of two $T\ge 4qt_0$ and $M\ge T$ with
\[
  \frac{432(q_0+T)^3}{M}+\frac{3T^{3/2}}{\sqrt{M}}\le\frac{\epsilon}{4}.
\]
Then $T=O(q^2/\epsilon)$ and $M=O((q+T)^3/\epsilon+T^3/\epsilon^2)$ are polynomial in $\lambda$, so $6q\le N$ and $M\le Y$ for all sufficiently large $\lambda$, and $(q,T,t_0,M)$ together with a representation of $\F_Y$ fit in classical advice. Applying \cref{lem:simgroups} for each fixed auxiliary input with $\nu=\lambda$ and $\ell_{\mathrm{id}}=3\lambda$ and averaging over the auxiliary input gives
\begin{equation}
  \epsilon\le\Bigl|\sum_{u\in[M]}\E[w^{(u)}_1(\alpha^0_u-\alpha^1_u)]\Bigr|+\frac{\epsilon}{2}+\negl(\lambda).
  \label{eq:simtransfer-sum}
\end{equation}

\proofstage{Step 2: Constructing a single-instance distinguisher}
We now construct the single-instance distinguisher $\mathcal{B}$. Given its single-instance challenge state $\ket{\beta}$ and oracle access, $\mathcal{B}$ samples $g$ as above and prepares on $T$ copy registers
\[
  \ket{[Y]}\otimes\left(\frac{\ket{\#}-\ket{[Y]}}{\sqrt2}\right)^{\otimes(T-1)},
  \qquad
  \ket{[Y]}=Y^{-1/2}\sum_{y\in[Y]}\ket y.
\]
It coherently computes and measures $u=g(y)$ on register~$0$ without measuring $y$, jointly tests whether every other register equals $\#$ or satisfies $g(y')\ne u$, uncomputes the temporary hash values while keeping $u$ and the success bit, and outputs~$0$ on failure. Given $g$, the probability of obtaining $u$ and continuing is $p_u(1-p_u/2)^{T-1}=\frac2T w^{(u)}_1$. On success, register~$0$ holds $\ket{g^{-1}(u)}$, and each remaining register holds the normalized projection of $(\ket{\#}-\ket{[Y]})/\sqrt2$ onto the span of $\ket{\#}$ and the nonblank terms with $g(y')\ne u$.

Next, $\mathcal{B}$ samples all instance nonces and seeds for $u'\neq u$, appends $\ket{\tilde n_u}\ket{\beta}$ to register~$0$, and on all remaining nonblank registers coherently computes and appends $\ket{\tilde n_{u'}}\ket{a_{y'}}$ of \cref{eq:simcopy} (then uncomputes temporary ancillas) to obtain $\ket{\omega_{\neq u}}^{\otimes(T-1)}$. Swapping register~$0$ with register~$i$ in uniform superposition over $i\in[T]$ and erasing~$i$ by locating the unique nonblank register mapping to~$u$ prepares \cref{eq:simembed} up to the global sign~$-1$. Finally, $\mathcal{B}$ runs $\mathcal{A}_{\mathrm{copy}}$ (as in $\mathcal{B}_u$) with $D$ in classical advice and the original auxiliary input: it answers all other groups $g^{-1}(u')$ ($u'\neq u$) locally and forwards queries in $g^{-1}(u)$ with instance nonce $\tilde n_u$ via at most $q_0$ controlled challenge queries. Writing $\mathrm{Adv}(\mathcal{B})$ for the distinguishing advantage of this polynomial-time reduction $\mathcal{B}$ between Experiments~\ref{exp:one-real} and~\ref{exp:one-sim}, \cref{eq:simtransfer-sum} gives
\[
  \mathrm{Adv}(\mathcal{B})\ge
  \frac2T\Bigl|\sum_{u\in[M]}\E[w^{(u)}_1(\alpha_u^0-\alpha_u^1)]\Bigr|-\negl(\lambda)
  \ge\frac{\epsilon}{T}-\negl(\lambda).
\]
This contradicts the single-instance hypothesis.
\end{proof}

\section{Proof of the necessity of conjugate queries}\label{app:sep}

We prove \cref{prop:separation}(ii) by bounding the trace distance between $T$-copy mixtures of $\ket{\psi_{b,f}}$ (\cref{lem:copies-close}) and the advantage of $q$ reflection queries (\cref{lem:queries}). We then replace the random function $f$ by the pseudorandom function~$f_k$.

\begin{lemma}[Trace distance between multi-copy phase-state mixtures]\label{lem:copies-close}
Let $T\ge 1$, and let $f:\{0,1\}^{\lambda}\to\{0,1\}$ be uniformly random or drawn from a $2T$-wise independent family. For $\rho_b=\E_f\,\ket{\psi_{b,f}}\!\bra{\psi_{b,f}}^{\otimes T}$ ($b\in\{0,1\}$),
\[
  \tfrac12\norm{\rho_0-\rho_1}_1\le\binom{T}{2}2^{-\lambda}.
\]
\end{lemma}

\begin{proof}
For $\vec{x}=(x_1,\dots,x_T)$ and $\vec{y}=(y_1,\dots,y_T)$ in $(\{0,1\}^\lambda)^T$, we have
\[
  \bra{\vec{x}}\rho_b\ket{\vec{y}}=2^{-\lambda T}\,i^{\,b\sum_{j=1}^T(x_{j,1}-y_{j,1})}\,\E_f\,(-1)^{\sum_{j=1}^T(f(x_j)+f(y_j))},
\]
where $x_{j,1}$ and $y_{j,1}$ denote the first bits of $x_j$ and $y_j$. By $2T$-wise independence, $\bra{\vec{x}}\rho_b\ket{\vec{y}}$ vanishes unless every string in $(\vec{x},\vec{y})$ occurs an even number of times. Suppose that $\vec{x}$ has pairwise distinct entries. Then $\vec{y}$ must be a permutation of $\vec{x}$, so it also has pairwise distinct entries and contains the same number of strings with first bit~$1$. Hence the phases $i^{bx_{j,1}}$ and $i^{-by_{j,1}}$ cancel, and the matrix entry is identical for $b=0$ and $b=1$. By Hermiticity, $\rho_0-\rho_1$ is supported on tuples with a repeated string. Since each $\rho_b$ is positive semidefinite and has trace at most $\binom{T}{2}2^{-\lambda}$ on these tuples by a union bound over pairs, the triangle inequality gives $\tfrac12\norm{\rho_0-\rho_1}_1\le\binom{T}{2}2^{-\lambda}$.
\end{proof}

\begin{proof}[Proof of the $T$-copy bounds in \cref{prop:separation}(ii)]
For uniformly random~$f$, the claim is \cref{lem:copies-close}. For keyed $f_k$, fix any adversary $\mathcal{A}\in\mathcal{X}$ receiving $T=\poly(\lambda)$ copies with $k$-independent advice and auxiliary input. We let $\mathcal{P}_b^g\in\mathcal{X}$ ($b\in\{0,1\}$) prepare $\ket{\psi_{b,g}}^{\otimes T}$ via $T$ phase-kickback queries to~$g$ (and $\diag(1,i)$ on the first qubit of each copy when $b=1$) and then run~$\mathcal{A}$. By the triangle inequality, the distinguishing advantage of $\mathcal{A}$ is at most the sum of the PRF advantages of $\mathcal{P}_0$ and $\mathcal{P}_1$ plus $\binom{T}{2}2^{-\lambda}=\negl(\lambda)$.
\end{proof}

For both functionalities without conjugate queries, each query reduces to one application of the reflection below.

\begin{lemma}[Indistinguishability under reflection queries]\label{lem:queries}
Let $\ket{\omega}$ be a unit vector on an external register. For $b\in\{0,1\}$ and a function $f:\{0,1\}^{\lambda}\to\{0,1\}$, define
\[
  \ket{t_{b,f}}=\ket{\omega}\otimes\tfrac{1}{\sqrt2}\bigl(\ket{0}\ket{0^{\lambda}}+\ket{1}\ket{\psi_{b,f}}\bigr),
  \qquad
  R_{b,f}=I-2\ket{t_{b,f}}\!\bra{t_{b,f}}.
\]
Consider an algorithm that starts in a fixed state of these registers and a workspace, makes $q\ge 1$ calls to $R_{b,f}$ interleaved with $(b,f)$-independent unitaries, and produces final state $\ket{\xi_{b,f}}$. Then, for uniformly random~$f$,
\[
  \tfrac12\Bigl\lVert\E_f\ket{\xi_{0,f}}\!\bra{\xi_{0,f}}-\E_f\ket{\xi_{1,f}}\!\bra{\xi_{1,f}}\Bigr\rVert_1\le 8\,q^{3/2}\,2^{-\lambda/2}.
\]
\end{lemma}

\begin{proof}
Set $N=2^\lambda$. We purify the random function $f$ in an $N$-qubit database register in the Fourier basis $\{\ket{\widehat S}\}_{S\subseteq\{0,1\}^\lambda}$, and we conjugate the $b=1$ execution by a diagonal database phase unitary $\Gamma$. On each basis state $\ket{\widehat S}$, this conjugation cancels the phase $i^{x_1}$ whenever $x\notin S$ is inserted into~$S$, so the $b=0$ and $b=1$ query operators disagree only when an element $x\in S$ is deleted. Since $|S|\le 2j$ after $j$ queries, the $j$-th query changes the state by $O(\sqrt{j/N})$, and a $q$-query hybrid gives $O(q^{3/2}/\sqrt{N})$.

\proofstage{Purified database} Write $\ket{\xi_{b,f}}=Y_qR_{b,f}Y_{q-1}\cdots Y_1R_{b,f}Y_0\ket{\xi_0}$ for the initial state $\ket{\xi_0}$ and $(b,f)$-independent unitaries $Y_0,\dots,Y_q$. Following Zhandry~\cite{Zha19}, we hold $f$ in an $N$-qubit database register with computational basis $\{\ket{f}\}$ and Fourier basis
\[
  \ket{\widehat S}=2^{-N/2}\sum_f(-1)^{\sum_{x\in S}f(x)}\ket{f}
  \qquad (S\subseteq\{0,1\}^\lambda),
\]
so Pauli $Z_x$ maps $\ket{\widehat S}$ to $\ket{\widehat{S\triangle\{x\}}}$. We let $\Pi_{\le k}$ project onto $\operatorname{span}\{\ket{\widehat S}:|S|\le k\}$ and act as the identity on all other registers. Define the isometry $\Psi_b\ket{f}=\ket{t_{b,f}}\ket{f}$. Since $(-1)^{f(x)}\ket{f}=Z_x\ket{f}$, \cref{eq:phasestates} gives
\[
  \Psi_b=\ket{\omega}\otimes\frac{1}{\sqrt2}\Bigl(\ket{0}\ket{0^{\lambda}}\otimes I+\frac{1}{\sqrt N}\sum_{x}i^{\,bx_1}\ket{1}\ket{x}\otimes Z_x\Bigr).
\]
The controlled reflection $\widetilde R_b=\sum_f R_{b,f}\otimes\ket{f}\!\bra{f}=I-2\Psi_b\Psi_b^\dagger$ preserves each $\ket{f}$, and tracing out the database from
\[
  \ket{\phi_b}=Y_q\widetilde R_b\cdots Y_1\widetilde R_b Y_0\ket{\xi_0}\ket{\widehat\varnothing}=2^{-N/2}\sum_f\ket{\xi_{b,f}}\ket{f}
\]
recovers $\E_f\ket{\xi_{b,f}}\!\bra{\xi_{b,f}}$.

\proofstage{Phase cancellation on insertions} Let $w(S)$ count strings $x\in S$ with $x_1=1$, define $\Gamma\ket{\widehat S}=i^{w(S)}\ket{\widehat S}$ on the database, and set $\Psi'_1=\Gamma^\dagger\Psi_1\Gamma$. On $\ket{\widehat S}$, Pauli $Z_x$ toggles membership of $x$ in~$S$, so the $x$-terms of $\Psi'_1$ and $\Psi_0$ differ by the phase factor $i^{x_1+w(S)-w(S\triangle\{x\})}$. For $x\notin S$ we have $w(S\triangle\{x\})=w(S)+x_1$, so the factor equals~$1$ and the two terms agree. For $x\in S$ we have $w(S\triangle\{x\})=w(S)-x_1$, so the factor is $i^{2x_1}=(-1)^{x_1}$ and the two terms have opposite signs whenever $x_1=1$. Hence
\[
  (\Psi'_1-\Psi_0)\ket{\widehat S}=-\sqrt{\frac{2}{N}}\sum_{x\in S,\ x_1=1}\ket{\omega}\ket{1}\ket{x}\ket{\widehat{S\setminus\{x\}}}.
\]
Since $(x,S\setminus\{x\})$ uniquely determines $S$, the vectors $\ket{x}\ket{\widehat{S\setminus\{x\}}}$ are orthonormal across pairs $(S,x)$ with $x\in S$. We therefore have $\norm{(\Psi'_1-\Psi_0)\sum_S\beta_S\ket{\widehat S}}^2=\frac{2}{N}\sum_S w(S)|\beta_S|^2$, and thus
\begin{equation}
  \opnorm{(\Psi'_1-\Psi_0)\Pi_{\le k}}\le\sqrt{2k/N}\qquad\text{for every }k\ge 0.
  \label{eq:sep-diff}
\end{equation}
Moreover, since $\Psi'_1-\Psi_0$ lowers $|S|$ by one, $\Pi_{\le k}(\Psi'_1-\Psi_0)=(\Psi'_1-\Psi_0)\Pi_{\le k+1}$.

\proofstage{Single-query difference and $q$-query hybrid} We decompose the single-query difference as
\[
  \Gamma^\dagger\widetilde R_1\Gamma-\widetilde R_0=-2\bigl((\Psi'_1-\Psi_0)(\Psi'_1)^\dagger+\Psi_0(\Psi'_1-\Psi_0)^\dagger\bigr).
\]
Since $(\Psi'_1)^\dagger$ changes $|S|$ by at most one and $\Pi_{\le k}(\Psi'_1-\Psi_0)=(\Psi'_1-\Psi_0)\Pi_{\le k+1}$, we obtain
\begin{gather*}
  (\Psi'_1)^\dagger\Pi_{\le k}=\Pi_{\le k+1}(\Psi'_1)^\dagger\Pi_{\le k},\\
  \opnorm{(\Psi'_1-\Psi_0)^\dagger\Pi_{\le k}}=\opnorm{\Pi_{\le k}(\Psi'_1-\Psi_0)}=\opnorm{(\Psi'_1-\Psi_0)\Pi_{\le k+1}}.
\end{gather*}
Since $\Psi'_1$ and $\Psi_0$ are isometries, \cref{eq:sep-diff} bounds both summands in operator norm by $\sqrt{2(k+1)/N}$ on $\mathrm{range}(\Pi_{\le k})$, which gives
\begin{equation}
  \opnorm{(\Gamma^\dagger\widetilde R_1\Gamma-\widetilde R_0)\Pi_{\le k}}\le 4\sqrt2\,\sqrt{(k+1)/N}\qquad\text{for every }k\ge 0.
  \label{eq:sep-one}
\end{equation}

Each $\widetilde R_0$ increases $|S|$ by at most two and every $Y_j$ commutes with $\Pi_{\le k}$, so the intermediate state $\ket{\phi^{(j)}_0}=Y_j\widetilde R_0\cdots Y_1\widetilde R_0Y_0\ket{\xi_0}\ket{\widehat\varnothing}$ lies in $\mathrm{range}(\Pi_{\le 2j})$. Since $\Gamma$ commutes with $Y_j$ and fixes $\ket{\widehat\varnothing}$, a hybrid argument~\cite{BBBV97} and \cref{eq:sep-one} at $k=2(j-1)$ give
\[
  \bigl\lVert\ket{\phi_1}-\Gamma\ket{\phi_0}\bigr\rVert\le\sum_{j=1}^{q}4\sqrt2\,\sqrt{\frac{2j-1}{N}}\le 4\sqrt2\cdot q\,\sqrt{\frac{2q}{N}}=\frac{8\,q^{3/2}}{\sqrt N}.
\]
We conclude by combining $\tfrac12\norm{\ket{u}\!\bra{u}-\ket{v}\!\bra{v}}_1\le\norm{\ket{u}-\ket{v}}$, monotonicity of trace distance under partial trace, and unitarity of $\Gamma$ on the database.
\end{proof}

\begin{proof}[Proof of the query bounds in \cref{prop:separation}(ii)]
At uniformly random~$f$, we factor each query to either functionality into one application of $R_{b,f}$ from \cref{lem:queries} multiplied on the left and right by $(b,f)$-independent unitaries. We then replace $f$ by $f_k$ using stateful simulation of Haar-random unitaries~\cite{GY25,FLMNW26}.

\proofstage{Uniformly random function} Fix either functionality ($\mathsf{Ideal}_{\lambda,p,\Phi_\psi}$ or $\mathcal{I}^{+}_{\Phi_\psi,e}$ at $\ket{\psi}=\ket{\psi_{b,f}}$) and condition on its $(b,f)$-independent randomness. By purifying the distinguisher and padding shorter paths with dummy forward queries or $\ket{0}$-controlled queries, we reduce any unbounded $q$-query algorithm to fixed unitaries interleaved with $q$ queries. We factor each query, up to a global sign, as $R_{b,f}$ multiplied on the left and right by $(b,f)$-independent unitaries, with $\ket{\omega}$ determined by the functionality's randomness. \Cref{lem:queries} and averaging over that randomness then bound the distinguishing advantage by $8q^{3/2}2^{-\lambda/2}$.

For $\mathsf{Ideal}_{\lambda,p,\Phi_\psi}$, a $(\lambda+w_{\mathrm{HT}})$-qubit unitary $V_{\mathrm{ext}}$ extends $\Phi_\psi$ if $\Tr_{w_{\mathrm{HT}}}[V_{\mathrm{ext}}\ket{1^{\lambda+w_{\mathrm{HT}}}}\!\bra{1^{\lambda+w_{\mathrm{HT}}}}V_{\mathrm{ext}}^\dagger]=\ket{\psi}\!\bra{\psi}$ (Definition~4.7 of~\cite{HT26}). Given any such extension $V_{\mathrm{ext}}$, we draw independent Haar-random unitaries $U$ on the first $w_{\mathrm{HT}}$ qubits and $U'$ on $\ket{1^{\lambda+w_{\mathrm{HT}}}}^\perp$ fixing $\ket{1^{\lambda+w_{\mathrm{HT}}}}$. By Lemma~4.9 and Remark~2 of~\cite{HT26}, $W=(U\otimes I)V_{\mathrm{ext}}U'$ follows the uniform distribution $\mu^{\mathrm{unif}}_{\Phi_\psi}$ over unitary extensions of $\Phi_\psi$. Choosing
\[
  V_{\mathrm{ext}}=-(I-2\ket{s}\!\bra{s})X^{\otimes(\lambda+w_{\mathrm{HT}})},
  \qquad
  \ket{s}=\tfrac{1}{\sqrt2}\bigl(\ket{0^{\lambda+w_{\mathrm{HT}}}}+\ket{0^{w_{\mathrm{HT}}-1}1}\ket{\psi}\bigr)
\]
gives $V_{\mathrm{ext}}\ket{1^{\lambda+w_{\mathrm{HT}}}}=\ket{0^{w_{\mathrm{HT}}-1}1}\ket{\psi}$, and at $\ket{\psi}=\ket{\psi_{b,f}}$ we have $\ket{s}=\ket{t_{b,f}}$ with $\ket{\omega}=\ket{0^{w_{\mathrm{HT}}-1}}$. Thus $W=-(U\otimes I)R_{b,f}X^{\otimes(\lambda+w_{\mathrm{HT}})}U'$ and $W^\dagger=-U'^\dagger X^{\otimes(\lambda+w_{\mathrm{HT}})}R_{b,f}(U^\dagger\otimes I)$, so any coherent forward-or-inverse query $\ket{0}\!\bra{0}\otimes W + \ket{1}\!\bra{1}\otimes W^\dagger$ factors as
\begin{align*}
  \ket{0}\!\bra{0}\otimes W+\ket{1}\!\bra{1}\otimes W^\dagger
  = {}&-\bigl(\ket{0}\!\bra{0}\otimes(U\otimes I)+\ket{1}\!\bra{1}\otimes U'^\dagger X^{\otimes(\lambda+w_{\mathrm{HT}})}\bigr)\\
  &\quad\cdot (I\otimes R_{b,f})\,\bigl(\ket{0}\!\bra{0}\otimes X^{\otimes(\lambda+w_{\mathrm{HT}})}U'+\ket{1}\!\bra{1}\otimes(U^\dagger\otimes I)\bigr),
\end{align*}
which has the form required by \cref{lem:queries}.

For $\mathcal{I}^{+}_{\Phi_\psi,e}$, since $|X|=1$, the ancilla register $A$ coincides with $\mathcal{H}=B\otimes E$ and is initialized in $\ket{0}_A$. We take the Stinespring dilation $V=\ket{\psi}_B\ket{0^e}_E$, so $(I_B\otimes L_\star)V=\ket{\psi}_B\ket{\varphi}_E$ for the Haar-random unit vector $\ket{\varphi}=L_\star\ket{0^e}_E$ on~$E$. Since the self-inverse unitary $G((I_B\otimes L_\star)V)$ is a reflection about one state, a basis change on $\ket{0}_{\mathrm{fl}}$ turns a controlled query directly into $R_{b,f}$. Explicitly, fix a unitary $M_0$ on $\mathcal{H}$ mapping $\ket{0}_A\mapsto\ket{0^\lambda}_B\ket{\varphi}_E$ and set $\ket{v_\varphi}=\tfrac{1}{\sqrt2}(\ket{0}_{\mathrm{fl}}\ket{0}_A-\ket{1}_{\mathrm{fl}}\ket{\psi}_B\ket{\varphi}_E)$. By \cref{eq:flag}, we may write $G(\ket{\psi}_B\ket{\varphi}_E)$ and define the basis-change unitary $M$ by
\[
  G(\ket{\psi}_B\ket{\varphi}_E)=I-2\ket{v_\varphi}\!\bra{v_\varphi},
  \qquad
  M=\ket{0}\!\bra{0}\otimes M_0-\ket{1}\!\bra{1}\otimes I.
\]
A controlled query is $I-2\ket{1}\!\bra{1}\otimes\ket{v_\varphi}\!\bra{v_\varphi}$, and $(I\otimes M)\ket{1}\ket{v_\varphi}$ equals $\ket{t_{b,f}}$ up to register order with $\ket{\omega}=\ket{1}\ket{\varphi}_E$, so each controlled query equals $(I\otimes M^\dagger)R_{b,f}(I\otimes M)$.

\proofstage{Pseudorandom function} Consider any adversary $\mathcal{A}\in\mathcal{X}$ making $q=\poly(\lambda)$ queries with $k$-independent advice and auxiliary input. Given $b\in\{0,1\}$ and quantum oracle access to $g:\{0,1\}^\lambda\to\{0,1\}$, phase kickback (together with $\diag(1,i)$ on the first qubit when $b=1$) implements a unitary $A^g_b:\ket{1^\lambda}\ket{1}\mapsto\ket{\psi_{b,g}}\ket{1}$ and its inverse and controlled variants using $O(1)$ queries to~$g$. For $\mathsf{Ideal}_{\lambda,p,\Phi_{\psi_{b,g}}}$, we extend $A^g_b$ to $\widetilde A^g_b:\ket{1^{\lambda+w_{\mathrm{HT}}}}\mapsto\ket{1^{w_{\mathrm{HT}}}}\ket{\psi_{b,g}}$ in place of $V_{\mathrm{ext}}$ in $W=(U\otimes I)V_{\mathrm{ext}}U'$, and we implement $U\in U(2^{w_{\mathrm{HT}}})$ and $U'\in U(2^{\lambda+w_{\mathrm{HT}}}-1)$ (acting on $\ket{1^{\lambda+w_{\mathrm{HT}}}}^\perp$) by exact stateful simulation of Haar-random unitaries~\cite{GY25} (Theorems~1.2 and~1.3 and Sections~2.1.1 and~4.2.3 of~\cite{FLMNW26}). For $\mathcal{I}^+_{\Phi_{\psi_{b,g}},e}$, we extend $A^g_b$ to map $\ket{0}_A\mapsto\ket{\psi_{b,g}}_B\ket{0^e}_E$ and answer every query by stateful simulation of Haar-random unitaries~\cite{GY25,FLMNW26} for $L_\star$ on~$E$.

In either case, the resulting $O(q)$-query algorithm $\mathcal{P}_b^g\in\mathcal{X}$ simulates $\mathcal{O}_{\psi_{b,g}}$ for $\mathcal{A}$ up to uniform $\negl(\lambda)$ gate-synthesis error. By the triangle inequality, the distinguishing advantage of $\mathcal{A}$ is at most the sum of the PRF advantages of $\mathcal{P}_0$ and $\mathcal{P}_1$ plus $8q^{3/2}2^{-\lambda/2}+\negl(\lambda)=\negl(\lambda)$.
\end{proof}

\section{Unconditional converse and bounds on the environment size}\label{app:converse}

This appendix establishes our converse results for classical obfuscation and characterizes the environment sizes at which the ideal functionality can be simulated. In \cref{app:ideal-linear}, we prove linear diamond-norm continuity for $\mathcal{I}_{\Phi,e}$ (\cref{lem:ideal-linear}). In \crefrange{app:conv-tab}{app:conv-unitary}, we construct the path-recording algorithm $\mathsf{PR}$~\cite{MH25,SMLBH25} and the decontrolled-inversion algorithm $\mathsf{PR}_{\mathrm{unit}}$ to prove \cref{prop:converse}(i) and~(ii). In \cref{app:conv-env}, we show that the superlogarithmic gap $e' - n_X = \omega(\log\lambda)$ is both necessary and sufficient in the worst case over channels.

Throughout this appendix, $K$ denotes an obfuscated program of $D$ together with its oracles (including the QPrO in the QPrO model); it fixes the single-evaluation channel $\Psi_{D,K}$ and its diamond-norm error $\delta_K=\dnorm{\Psi_{D,K}-\Phi_D}$. We write $n_X$ and $n_B$ for the qubit counts of $X$ and $B$, $r_\Phi$ for the Kraus rank of $\Phi$, $q$ for the query count, and $L_\star$ for the Haar-random environment unitary of \cref{def:ideal-functionality}. We set $d=2^e$ on $E$ in \cref{app:ideal-linear} and $d=2^{e'}$ on a publicly computable, polynomially bounded $e'$-qubit environment $E'$ (including $e'=e$) in \crefrange{app:conv-tab}{app:conv-env}. As in \cref{sec:chan-to-unitary}, we identify $\mathcal{H}=X\otimes A_{\mathrm{pad}}=B\otimes E$ ($n_A=n_B+e-n_X$) in \cref{app:ideal-linear} and $\mathcal{H}=X\otimes A_{\mathrm{pad}}=B\otimes E'$ ($n_A=n_B+e'-n_X$) in \cref{app:conv-tab,app:conv-haar} so that $A_{\mathrm{pad}}$ stays distinct from the evaluator ancillas $A$ of $Q_K$. Within our algorithms (and in \cref{sec:ideal-functionality} for $e'>0$), we implement controlled calls to $L_\star,L_\star^\dagger,\overline{L_\star},L_\star^\top$ by exact stateful simulation of Haar-random unitaries~\cite{GY25} (Theorems~1.2 and~1.3 and Section~4.2.3 of~\cite{FLMNW26}). By Convention~(3) of \cref{sec:conventions}, elementary gate synthesis adds $O(k\,2^{-\lambda})$ trace-distance error over $k$ queries. At $e'=0$, $L_\star\in U(1)$ is a global phase; we reuse one uniform $2^\lambda$-th root of unity across all queries, which couples to a uniform phase in $U(1)$ within $O(2^{-\lambda})$ operator-norm error in each query (and for unitary circuits with discarded qubits also follows from \cref{prop:converse}(ii) with $K=D$).

\subsection{Linear diamond-norm continuity of \texorpdfstring{$\mathcal{I}_{\Phi,e}$}{I(Phi,e)}}\label{app:ideal-linear}

We prove \cref{lem:ideal-linear} via a Choi-matrix polynomial representation (\cref{lem:ideal-linear-poly}), a channel-difference decomposition (\cref{lem:ideal-linear-diff}), and Markov's inequality for bounded-degree polynomials (\cref{lem:ideal-linear-markov}), and we record a matching $q^2$ lower bound (\cref{rem:ideal-linear}).

A linear map $\mathcal{E}:\mathcal{L}(X)\to\mathcal{L}(B)$ is a channel if and only if its Choi matrix satisfies $C_{\mathcal{E}}\ge 0$ and $\Tr_B C_{\mathcal{E}}=I_X$ (Theorems~2.22 and~2.26 of~\cite{Wat18}). Fix $e$, the register identification $\mathcal{H}=B\otimes E=X\otimes A_{\mathrm{pad}}$, and an algorithm as in \cref{lem:ideal-linear}. We purify the algorithm, defer measurements, absorb fixed-oracle calls, and pad shorter execution paths with $\ket{0}_{\mathrm{c}}$-controlled queries. This reduces the execution to a fixed initial unit vector $\ket{\psi_0}$, $(L_\star,\Phi)$-independent unitaries $Y_1,\dots,Y_q$, and an accepting projector $\Pi_1$. For a Stinespring dilation $V:X\to B\otimes E$ of $\Phi$ and $V_{L_\star}=(I_B\otimes L_\star)V$, each query applies $\mathsf{G}_{L_\star}=\ket{0}\!\bra{0}_{\mathrm{c}}\otimes I+\ket{1}\!\bra{1}_{\mathrm{c}}\otimes\mathcal{R}(G(V_{L_\star}))$, so the final state and acceptance probability are
\[
  \ket{\psi_{L_\star}}=Y_q\mathsf{G}_{L_\star}\cdots Y_1\mathsf{G}_{L_\star}\ket{\psi_0},
  \qquad
  p(\Phi)=\E_{L_\star}[p_{L_\star}],
  \qquad
  p_{L_\star}=\bra{\psi_{L_\star}}\Pi_1\ket{\psi_{L_\star}}.
\]

\begin{lemma}[Polynomial representation of the acceptance probability]\label{lem:ideal-linear-poly}
Fix an environment register $E$ of dimension $d = 2^e$, a register identification $\mathcal{H} = B\otimes E = X\otimes A_{\mathrm{pad}}$ with ancilla register $A_{\mathrm{pad}}$ initialized in $\ket{0}_{A_{\mathrm{pad}}}$, and an algorithm as in \cref{lem:ideal-linear} making at most $q$ queries to $\mathcal{I}_{\Phi,e}$ with acceptance probability $p(\Phi)$. There is a polynomial $P$ of degree at most $2q$ in the entries of an operator on $B\otimes X$, determined by the algorithm, the register identification, and $d$, such that every channel $\Phi:\mathcal{L}(X)\to\mathcal{L}(B)$ admitting a Stinespring dilation with environment $E$ satisfies $p(\Phi)=P(C_\Phi)$.
\end{lemma}

\begin{proof}
We write $p_{L_\star}$ as a polynomial of degree at most $2q$ in the entries of $V_{L_\star}$ and $\overline{V_{L_\star}}$, and then average over Haar-random $L_\star$ using the Weingarten formula to sum out the environment indices in terms of $C_\Phi$.

\proofstage{Degree bound} Fix a Stinespring dilation $V$ of $\Phi$ on $E$. Since the register identification $\mathcal{H}=B\otimes E=X\otimes A_{\mathrm{pad}}$ does not depend on $(L_\star,V)$, each of the four blocks $I-I_X\otimes\ket{0}\!\bra{0}_{A_{\mathrm{pad}}}$, $(I_X\otimes\ket{0}_{A_{\mathrm{pad}}})V_{L_\star}^\dagger$, $V_{L_\star}(I_X\otimes\bra{0}_{A_{\mathrm{pad}}})$, and $I-V_{L_\star}V_{L_\star}^\dagger$ of $G(V_{L_\star})$ in \cref{eq:flag} has degree at most~$1$ in $V_{L_\star}$ and at most~$1$ in $\overline{V_{L_\star}}$. By the real representation $\mathcal{R}(G(V_{L_\star}))=\ket{o_+}\!\bra{o_+}\otimes G(V_{L_\star})+\ket{o_-}\!\bra{o_-}\otimes\overline{G(V_{L_\star})}$, the same degree bound holds for $\overline{G(V_{L_\star})}$ and $\mathsf{G}_{L_\star}$. Hence $\ket{\psi_{L_\star}}$ has entries of degree at most $q$ in $V_{L_\star}$ and at most $q$ in $\overline{V_{L_\star}}$. Consequently $p_{L_\star}=\bra{\psi_{L_\star}}\Pi_1\ket{\psi_{L_\star}}$ is a polynomial of degree at most $2q$ in the entries of $V_{L_\star}$ and at most $2q$ in the entries of $\overline{V_{L_\star}}$, with coefficients independent of $(L_\star,V)$.

\proofstage{Haar averaging into entries of the Choi matrix} Consider any monomial of degree $k\le2q$ in the entries of $V_{L_\star}$ and $l\le2q$ in the entries of $\overline{V_{L_\star}}$. Expanding $\bra{b,y}V_{L_\star}\ket{x}=\sum_u (L_\star)_{yu}\bra{b,u}V\ket{x}$ over basis tuples $u=(u_1,\dots,u_k)$ and $u'=(u'_1,\dots,u'_l)$ of $E$ gives
\begin{equation}
  \prod_{i=1}^k\bra{b_i,y_i}V_{L_\star}\ket{x_i}\prod_{i=1}^l\overline{\bra{b'_i,y'_i}V_{L_\star}\ket{x'_i}}
  = \sum_{u,u'}\;\prod_{i=1}^k\bra{b_i,u_i}V\ket{x_i}\prod_{i=1}^l\overline{\bra{b'_i,u'_i}V\ket{x'_i}}\;\prod_{i=1}^k(L_\star)_{y_iu_i}\prod_{i=1}^l\overline{(L_\star)_{y'_iu'_i}}.
  \label{eq:ideal-linear-monomial}
\end{equation}
Replacing $L_\star$ by $e^{i\varphi}L_\star$ multiplies the expectation by $e^{i(k-l)\varphi}$, so the expectation vanishes whenever $k\neq l$. When $k=l$, the Weingarten formula (Proposition~2.3 and Corollary~2.4 of~\cite{CS06}), valid for all $k$ and $d$, gives
\[
  \E_{L_\star}\prod_{i=1}^k(L_\star)_{y_iu_i}\overline{(L_\star)_{y'_iu'_i}}=\sum_{\pi,\pi'\in S_k}\mathrm{Wg}(\pi'\pi^{-1})\prod_{i=1}^k\delta_{y_i,y'_{\pi(i)}}\,\delta_{u_i,u'_{\pi'(i)}}.
\]
We substitute this identity into \cref{eq:ideal-linear-monomial}, reindex the product of conjugated entries of $V$ by $\pi'$, and sum over $u'$ to set $u'_{\pi'(i)}=u_i$. The remaining sum over $u$ factors into $k$ independent sums over $E$, each equal to
\[
  \sum_{u_i}\bra{b_i,u_i}V\ket{x_i}\overline{\bra{b'_{\pi'(i)},u_i}V\ket{x'_{\pi'(i)}}}
  =\bra{b_i}\Tr_E[V\ket{x_i}\!\bra{x'_{\pi'(i)}}V^\dagger]\ket{b'_{\pi'(i)}}
  =\bra{b_i,x_i}C_\Phi\ket{b'_{\pi'(i)},x'_{\pi'(i)}}.
\]
Thus the expectation of \cref{eq:ideal-linear-monomial} equals
\[
  \sum_{\pi,\pi'\in S_k}\mathrm{Wg}(\pi'\pi^{-1})\prod_{i=1}^k\delta_{y_i,y'_{\pi(i)}}\prod_{i=1}^k\bra{b_i,x_i}C_\Phi\ket{b'_{\pi'(i)},x'_{\pi'(i)}},
\]
which is a degree-$k$ polynomial in $C_\Phi$ whose coefficients depend only on the indices and~$d$. Summing over all monomials of $p_{L_\star}$ yields a polynomial $P$ of degree at most $2q$ satisfying $p(\Phi)=P(C_\Phi)$.
\end{proof}

\begin{lemma}[Decomposing a difference of channels]\label{lem:ideal-linear-diff}
For channels $\Phi,\Psi:\mathcal{L}(X)\to\mathcal{L}(B)$ with $\delta=\dnorm{\Phi-\Psi}>0$, there exist channels $\Lambda_0,\Lambda_1:\mathcal{L}(X)\to\mathcal{L}(B)$ such that $\Phi-\Psi=\frac{\delta}{2}(\Lambda_0-\Lambda_1)$.
\end{lemma}

\begin{proof}
For $\Delta=\Phi-\Psi$, the dual semidefinite program for the diamond norm (Section~3.2 of~\cite{Wat13}) gives operators $Y_0,Y_1\ge 0$ such that $\bigl(\begin{smallmatrix}Y_0&-C_\Delta\\-C_\Delta&Y_1\end{smallmatrix}\bigr)\ge 0$ and $\tfrac12(\opnorm{\Tr_B Y_0}+\opnorm{\Tr_B Y_1})=\delta$. Symmetrizing yields $Z=(Y_0+Y_1)/2\ge\pm C_\Delta$ with $\Tr_B Z\le\delta I_X$. For any density matrix $\sigma$ on $B$, we set $Z'=\sigma\otimes(\delta I_X-\Tr_B Z)$ so that $(Z+Z'\pm C_\Delta)/\delta$ are the Choi matrices of two channels $\Lambda_0$ and $\Lambda_1$ satisfying $\Phi-\Psi=\frac{\delta}{2}(\Lambda_0-\Lambda_1)$.
\end{proof}

\begin{lemma}[Linear sensitivity bound for bounded polynomials on channels]\label{lem:ideal-linear-markov}
Let $P$ be a polynomial of degree at most $2q$ in the entries of an operator on $B\otimes X$ such that $P(C_{\mathcal{E}})\in[0,1]$ for every channel $\mathcal{E}:\mathcal{L}(X)\to\mathcal{L}(B)$. Then for any channels $\Phi,\Psi:\mathcal{L}(X)\to\mathcal{L}(B)$ with $\delta=\dnorm{\Phi-\Psi}$,
\begin{equation}
  \bigl|P(C_\Phi)-P(C_\Psi)\bigr|\le 4q^2\delta.
  \label{eq:ideal-linear-markov}
\end{equation}
\end{lemma}

\begin{proof}
Assume $\delta>0$. \Cref{lem:ideal-linear-diff} gives channels $\Lambda_0,\Lambda_1:\mathcal{L}(X)\to\mathcal{L}(B)$ with $\Phi-\Psi=\frac{\delta}{2}(\Lambda_0-\Lambda_1)$. At $a=\delta/(2+\delta)$, the two line segments of channels $\mathcal{E}_0(s)=(1-s)\Phi+s\Lambda_1$ and $\mathcal{E}_1(s)=(1-s)\Psi+s\Lambda_0$ for $s\in[0,1]$ meet at the common channel $(1-a)\Phi+a\Lambda_1=(1-a)\Psi+a\Lambda_0$. Along each segment, $f_b(s)=P(C_{\mathcal{E}_b(s)})$ is a real polynomial of degree at most $2q$ mapping $[0,1]$ into $[0,1]$. Rescaling via $g_b(2s-1)=2f_b(s)-1$ onto $[-1,1]$ and applying Markov's inequality for bounded-degree polynomials~\cite{BE95} (Theorem~3.4 of~\cite{NS94}) gives $|f_b'(s)|=|g_b'(2s-1)|\le4q^2$ on $[0,1]$. Integrating both segments from $0$ to $a$ gives
\[
  \bigl|P(C_\Phi)-P(C_\Psi)\bigr|
  \le \bigl|f_0(0)-f_0(a)\bigr| + \bigl|f_1(a)-f_1(0)\bigr|
  \le 8q^2 a
  \le 4q^2\delta.\qedhere
\]
\end{proof}

\begin{proof}[Proof of \cref{lem:ideal-linear}]
Since $2^e\ge|X||B|\ge\operatorname{rank}C_{\mathcal{E}}$, every channel $\mathcal{E}:\mathcal{L}(X)\to\mathcal{L}(B)$ admits a Stinespring dilation with environment $E$ (Corollary~2.27 of~\cite{Wat18}). \Cref{lem:ideal-linear-poly} therefore yields a polynomial $P$ of degree at most $2q$ with $p(\mathcal{E})=P(C_{\mathcal{E}})\in[0,1]$ for every channel $\mathcal{E}$, and \cref{lem:ideal-linear-markov} completes the proof.
\end{proof}

\begin{remark}[Quadratic dependence on the number of queries]\label{rem:ideal-linear}
The factor $q^2$ in \cref{lem:ideal-linear} is tight up to a constant. Take $X=\mathbb{C}$, one-qubit $B$, $e\ge 1$, and $\Phi_\epsilon$ preparing $(1-\epsilon)\ket{0}\!\bra{0}+\epsilon\ket{1}\!\bra{1}$ ($0\le\epsilon<1$), so $\dnorm{\Phi_\epsilon-\Phi_0}=2\epsilon$. With $\ket{0}_{A_{\mathrm{pad}}}=\ket{0}_B\ket{0^e}_E$ and dilation $V_\epsilon=\sqrt{1-\epsilon}\ket{0}_B\ket{0^e}_E+\sqrt{\epsilon}\ket{1}_B\ket{0^{e-1}1}_E$, the self-inverse unitary $G_{L_\star}=G((I_B\otimes L_\star)V_\epsilon)$ swaps $\ket{a}=\ket{0}_{\mathrm{fl}}\ket{0}_B\ket{0^e}_E$ with $\ket{b_{L_\star}}=\ket{1}_{\mathrm{fl}}\otimes(I_B\otimes L_\star)V_\epsilon$, so $G_{L_\star}(I-2\ket{a}\!\bra{a})G_{L_\star}=I-2\ket{b_{L_\star}}\!\bra{b_{L_\star}}$. We prepare $\ket{b_{L_\star}}$ with one $\ket{o_+}$ query from $\ket{a}$ and run $t$ amplitude-amplification rounds, each applying phase $-1$ on $\ket{1}_B$ followed by $G_{L_\star}(I-2\ket{a}\!\bra{a})G_{L_\star}$. This uses $q=2t+1$ queries and, by Equation~(8) of~\cite{BHMT02} with $\theta=\arcsin\sqrt{\epsilon}$, outputs $\ket{1}_B$ with probability $\sin^2(q\theta)$ under $\mathcal{I}_{\Phi_\epsilon,e}$ and $0$ under $\mathcal{I}_{\Phi_0,e}$. As $\epsilon\to 0$, $\sin^2(q\theta)/(2\epsilon)\to q^2/2$, so any factor $c_q$ replacing $4q^2$ in \cref{eq:ideal-linear} satisfies $c_q\ge q^2/2$ for odd~$q$.
\end{remark}

\subsection{The path-recording algorithm}\label{app:conv-tab}

We construct the path-recording algorithm $\mathsf{PR}$ implementing $\mathcal{I}_{\Phi,e'}$ from an obfuscated program $K$ with its oracles by purifying evaluation of $K$ and coherently inserting workspace states into a sorted database.

\paragraph{Purified evaluator.} We purify evaluation of~$K$ without discarding qubits to obtain a polynomial-size unitary $Q_K=M_\ell U_{\mathrm{or}}\cdots U_{\mathrm{or}}M_0:X\otimes A\to B\otimes W$ with $\ell=\poly(\lambda)$ oracle calls (and $Q_K=I$ on invalid public strings). Here $W$ has $w$ qubits padded so that $n_B+w\ge n_X$, $A$ has $a=n_B+w-n_X$ ancillas, $U_{\mathrm{or}}$ is the real-valued self-inverse query permutation (\cref{def:models}), and each $M_j$ is determined by the public string of~$K$. Setting $F_K=Q_K(I_X\otimes\ket{0^a}_A):X\to B\otimes W$, we have $\Psi_{D,K}(\rho)=\Tr_W[F_K\rho F_K^\dagger]$, and we invert or entrywise conjugate each $M_j$ to implement $Q_K^\dagger$ and $\overline{Q_K}$ with the same classical oracles.

\paragraph{Sorted-database representation.} Fix $K$ and write $Q_+=Q_K$, $Q_-=\overline{Q_K}$, $F_+=F_K$, and $F_-=\overline{F_K}$. The algorithm $\mathsf{PR}$ maintains a sequence of \emph{database entries} and appends one empty $\ket{0}$ entry before each query. Each entry holds a record-flag qubit, an $e'$-qubit environment basis index $y\in\{0,\dots,d-1\}$, a conjugation-tag qubit $s\in\{+,-\}$ ($\ket{0}$ for $+$ and $\ket{1}$ for $-$), and a $w$-qubit workspace register. A computational-basis state of the record-flag, index, and conjugation-tag registers is a \emph{sorted database of size $k$} if precisely the first $k$ entries are recorded (record-flag~$\ket{1}$) with strictly increasing indices and all remaining entries are $\ket{0}$. Let $\mathcal{L}_k$ be the span of such states tensored with arbitrary states on the first $k$ workspace registers and $\ket{0^w}$ elsewhere. We set $\mathcal{L}_{\le k}=\bigoplus_{0\le j\le k}\mathcal{L}_j$ (with $\mathcal{L}_{\le-1}=\{0\}$) and identify these spaces across database lengths by appending empty entries.

For a computational-basis sorted database state $\ket{\tau}\in\mathcal{L}_k$ of size $k<d$, we write $y\notin\tau$ when $y\in\{0,\dots,d-1\}$ is not among the recorded indices of $\ket{\tau}$. For $\ket{\omega}\in W$, we write $\ket{\tau\cup(y,s,\omega)}\in\mathcal{L}_{k+1}$ for the state obtained by inserting $(y,s,\ket{\omega})$ in increasing order of~$y$. Extending by linearity to all $\ket{\tau}\in\mathcal{L}_k$, the map
\begin{equation}
  \mathsf{Append}_s:W\otimes\mathcal{L}_k\to E'\otimes\mathcal{L}_{k+1},\qquad
  \mathsf{Append}_s(\ket{\omega}\otimes\ket{\tau})=\frac{1}{\sqrt{d-k}}\sum_{y\notin\tau}\ket{y}_{E'}\otimes\ket{\tau\cup(y,s,\omega)}
  \label{eq:conv-append}
\end{equation}
is an isometry: distinct basis states $\ket{y}_{E'}$ are orthogonal, and at each fixed $y$ inserting an entry at index~$y$ only permutes registers. Restricted to a single conjugation branch, $\mathsf{Append}_s$ coincides with Ma and Huang's path-recording oracle (Definition~10 of~\cite{MH25}). For the $t$-th query ($t\le d$), we set $V_s=(I_B\otimes\mathsf{Append}_s)(F_s\otimes I):X\otimes\mathcal{L}_{\le t-1}\to\mathcal{H}\otimes\mathcal{L}_{\le t}$. As in \cref{eq:flag}, we define $G(V_s)$ to be the self-inverse unitary on $\mathrm{fl}\otimes\mathcal{H}\otimes\mathcal{L}_{\le t}$ that swaps $\ket{0}_{\mathrm{fl}}\ket{\xi}\otimes\ket{0}_{A_{\mathrm{pad}}}$ and $\ket{1}_{\mathrm{fl}}V_s\ket{\xi}$ for every $\ket{\xi}\in X\otimes\mathcal{L}_{\le t-1}$ and acts as the identity on all orthogonal states.

\paragraph{Insertion circuit and query unitary.} Whenever $t+1\le d/2$, $\mathsf{PR}$ implements $V_s$ coherently through the boxed unitary $\widehat{Q}_s$. In Step~2, $\mathsf{Prep}_k$ denotes the standard real-valued state-preparation unitary that prepares $(d-k)^{-1/2}\sum_{\nu<d-k}\ket{\nu}$ from $\ket{0^{e'}}$ bit by bit via controlled $Y$-rotations and acts as $I$ on bit prefixes with no completion below $d-k$.

\begin{protocolbox}[float=tbp]{Coherent database-insertion unitary $\widehat{Q}_s$}
{\small
\noindent\textbf{Registers:} $\mathcal{H}=X\otimes A_{\mathrm{pad}}=B\otimes E'$, ancillas $A$, work register $\mathsf{C}=(\mathsf{C}_1,\mathsf{C}_2)$, and $t$ database entries holding a sorted database state $\ket{\tau}$ of size $k\le t-1$.\par
\vspace{1.5pt}
\noindent\textbf{Action:} Maps $\ket{x}_X\ket{0^{n_A}}_{A_{\mathrm{pad}}}\ket{0}_{A\mathsf{C}}\ket{\tau}\mapsto(I_B\otimes\mathsf{Append}_s)(F_s\ket{x}\otimes\ket{\tau})\otimes\ket{0}_{A\mathsf{C}}$ ($t+1\le d/2$).}
\par\vspace{3pt}{\color[gray]{0.65}\hrule height 0.4pt}\vspace{4pt}
\begin{enumerate}[label=\textbf{\arabic*.},leftmargin=1.6em]
  \item \textbf{Evaluate and store $W$.} Apply $Q_s$ to $X\otimes A$ to form $B\otimes W$, swap $W$ into the last entry's $w$-qubit register, and apply a fixed qubit permutation of $\mathcal{H}\otimes A$ placing $B$ on its designated qubits and leaving $E'$ and $A$ in $\ket{0}$.
  \item \textbf{Prepare uniform superposition over unrecorded basis states in $E'$.} Add the count $k$ of recorded entries to $\mathsf{C}_1$; controlled on $\mathsf{C}_1$, apply $\mathsf{Prep}_k$ to $E'$ with $\mathsf{Prep}_k\ket{0^{e'}}=(d-k)^{-1/2}\sum_{\nu<d-k}\ket{\nu}$ when $k\le t-1$, and $I$ otherwise. For the integer $\nu$ in~$E'$, add to $\mathsf{C}_2$ the count $j$ of recorded entries whose index $y_i$ at position $i$ satisfies $y_i-i+1\le\nu$, and add $j$ to $E'$ modulo~$d$.
  \item \textbf{Insert sorted entry.} Flip the last entry's record-flag qubit, XOR $E'$ into its index register, flip its conjugation-tag qubit if $s=-$, and, controlled on $j\le t-1$ in $\mathsf{C}_2$, cyclic-shift the last entry into position $j+1$ while shifting entries $j+1,\dots,t-1$ up by one.
  \item \textbf{Uncompute work registers.} Subtract from $\mathsf{C}_2$ the count of recorded entries with index strictly below $E'$, and subtract from $\mathsf{C}_1$ the count of recorded entries minus one.
\end{enumerate}
\end{protocolbox}

In a sorted database state $\ket{\tau}$ with recorded indices $y_1<\dots<y_k$, exactly $y_i-i+1$ integers below $y_i$ are unrecorded, so the $\nu$-th unrecorded basis state $y$ satisfies $y_i<y$ if and only if $y_i-i+1\le\nu$. Hence $j$ counts the recorded indices below $y=\nu+j$, Step~2 prepares the uniform superposition over $y\notin\tau$ on $E'$, Step~3 inserts $(y,s,W)$ in sorted order, and Step~4 resets $\mathsf{C}$ to $\ket{0}$. By linearity, for $t+1\le d/2$, every $\ket{\xi}\in X\otimes\mathcal{L}_{\le t-1}$ satisfies
\begin{equation}
  \widehat{Q}_s\bigl(\ket{\xi}\otimes\ket{0}_{A_{\mathrm{pad}}A\mathsf{C}}\bigr)=V_s\ket{\xi}\otimes\ket{0}_{A\mathsf{C}}.
  \label{eq:conv-circuit}
\end{equation}

Let $\Pi_t$ be the computational-basis projector onto $(X\otimes\mathcal{L}_{\le t-1})\otimes\ket{0}_{A_{\mathrm{pad}}A\mathsf{C}}$. Equivalently, $\Pi_t$ checks that $A_{\mathrm{pad}}$, $A$, and $\mathsf{C}$ are zero, that the record-flag, index, and conjugation-tag registers form a sorted database of size $k\le t-1$, and that the workspace registers of empty entries $k+1,\dots,t$ are $\ket{0^w}$. Let $N_t$ apply $X$ on $\mathrm{fl}$ controlled on $\Pi_t$, and set $\widehat{Q}=\ket{o_+}\!\bra{o_+}\otimes\widehat{Q}_++\ket{o_-}\!\bra{o_-}\otimes\widehat{Q}_-$. To implement $\widehat{Q}$, we map $\ket{o_\pm}$ to $\ket{0},\ket{1}$ and control only the gates of $Q_\pm$ and the conjugation-tag flip in Step~3, since all remaining gates are real-valued and identical on both branches.

To answer the $t$-th query on control $\mathrm{c}$, real-representation qubit $o$, flag $\mathrm{fl}$, and $\mathcal{H}$, $\mathsf{PR}$ appends an empty database entry and, when $t+1\le d/2$, applies
\begin{equation}
  \mathsf{Query}_t=\diag(I,\widehat{Q})\,\bigl(\ket{0}\!\bra{0}_{\mathrm{c}}\otimes I+\ket{1}\!\bra{1}_{\mathrm{c}}\otimes N_t\bigr)\,\diag(I,\widehat{Q})^\dagger,
  \label{eq:conv-answer}
\end{equation}
where $\diag$ indexes $\mathrm{fl}$; when $t+1>d/2$, $\mathsf{PR}$ applies~$I$.

\begin{lemma}[Action of the $t$-th query unitary $\mathsf{Query}_t$]\label{lem:conv-answer}
For $t+1\le d/2$, on states in $\mathcal{H}\otimes\mathcal{L}_{\le t-1}\otimes\ket{0}_{A\mathsf{C}}$ (tensored with arbitrary states on all other registers), we have
\[
  \mathsf{Query}_t=\ket{0}\!\bra{0}_{\mathrm{c}}\otimes I+\ket{1}\!\bra{1}_{\mathrm{c}}\otimes\bigl(\ket{o_+}\!\bra{o_+}\otimes G(V_+)+\ket{o_-}\!\bra{o_-}\otimes G(V_-)\bigr),
\]
and $\mathsf{Query}_t$ maps $\mathcal{H}\otimes\mathcal{L}_{\le t-1}\otimes\ket{0}_{A\mathsf{C}}$ into $\mathcal{H}\otimes\mathcal{L}_{\le t}\otimes\ket{0}_{A\mathsf{C}}$.
\end{lemma}

\begin{proof}
By definition of $\Pi_t$ and \cref{eq:conv-circuit}, on each conjugation branch $s$ with $\mathrm{c}=\ket{1}$, $\mathsf{Query}_t$ conjugates $N_t$ by $\diag(I,\widehat{Q}_s)$ and takes the form of \cref{eq:flag} with ancilla register $A_{\mathrm{pad}}A\mathsf{C}$ and isometry $V_s$. Specifically, it swaps $\ket{0}_{\mathrm{fl}}\ket{\xi}\otimes\ket{0}_{A_{\mathrm{pad}}A\mathsf{C}}$ with $\ket{1}_{\mathrm{fl}}V_s\ket{\xi}\otimes\ket{0}_{A\mathsf{C}}$ for every $\ket{\xi}\in X\otimes\mathcal{L}_{\le t-1}$ and acts as the identity on all orthogonal states. Both families lie in $\mathcal{H}\otimes\mathcal{L}_{\le t}\otimes\ket{0}_{A\mathsf{C}}$, so this subspace is preserved and $\mathsf{Query}_t$ acts on it as $G(V_s)$. Block diagonality in $\ket{o_\pm}$ and cancellation on $\ket{0}_{\mathrm{c}}$ complete the proof.
\end{proof}

By induction on~$t$, $A\mathsf{C}$ remains $\ket{0}$ and the database stays in $\mathcal{L}_{\le t}$ after $t$ queries. Each query makes at most $4\ell$ oracle calls to~$K$ in time $\poly(\lambda,t,\text{circuit parameters})$ using $t(e'+w+2)$ database qubits and requires no prior query bound. We synthesize the first factor of \cref{eq:conv-answer} (with controls on $\mathrm{fl}$ and~$o$) to operator-norm error $2^{-\lambda-1}$ and apply its exact circuit inverse as the third factor. Since $\mathrm{c}$ controls only the reversible gate $N_t$, any synthesis global phase cancels and we approximate $\mathsf{Query}_t$ within operator-norm error $2^{-\lambda}$.

\subsection{Indistinguishability of path recording from a Haar-random dilation}\label{app:conv-haar}

For any channel $\mathcal{E}:\mathcal{L}(X)\to\mathcal{L}(B)$, define
\[
  c_{\mathcal{E}} = \opnorm{\mathcal{E}(I_X)},
  \qquad
  \mu_{\mathcal{E}} = \max\{1, c_{\mathcal{E}}\} \le |X|,
\]
where $I_X$ is unnormalized. To analyze $\mathsf{PR}$ for a target channel $\Phi$ of Kraus rank $r_\Phi\le d=2^{e'}$, we first replace $\Psi_{D,K}$ by $\Phi$ inside $\mathsf{PR}$ before gate synthesis via the Choi-matrix polynomial method of \cref{app:ideal-linear}. We then relate $\mathsf{PR}$ to $\mathcal{I}_{\Phi,e'}$ across both $\ket{o_\pm}$ branches through a linear map of operator norm at most~$1$ that sends each size-$k$ database to a product of entries from $k$ distinct rows of~$L_\star$.

\begin{proposition}[Path-recording approximation bound]\label{prop:env-bound-haar}
Let $\Phi = \Phi_D : \mathcal{L}(X) \to \mathcal{L}(B)$ have Kraus rank $r_\Phi$, and let $e'$ be publicly computable and polynomially bounded with $d = 2^{e'} \ge r_\Phi$. Against any (possibly computationally unbounded) distinguisher that receives an obfuscated program $K$ of~$D$ with query access to its oracles, retains arbitrary entanglement with a reference register, makes $q \ge 1$ queries, and outputs a bit, $\mathsf{PR}$ implements $\mathcal{I}_{\Phi,e'}$ (sampled independently of~$K$) with distinguishing advantage at most
\begin{equation}
  \E_K\min\{1, 4q^2\delta_K\} + 3q(q+1)\sqrt{\frac{2\mu_\Phi}{d}} + q\,2^{-\lambda},
  \label{eq:env-bound}
\end{equation}
even when the Kraus rank of $\Psi_{D,K}$ exceeds~$d$.
\end{proposition}

To prove \cref{prop:env-bound-haar}, fix $d = 2^{e'} \ge r_\Phi$, a program $K$, and an unbounded distinguisher making $q$ queries to $\mathsf{PR}$ (with exact elementary gates before gate synthesis) while retaining its access to~$K$ and arbitrary entanglement with a reference register. For any channel $\mathcal{E}:\mathcal{L}(X)\to\mathcal{L}(B)$ and any Stinespring dilation $F : X \to B \otimes W$ of $\mathcal{E}$ with an arbitrary finite-dimensional workspace~$W$, consider running $\mathsf{PR}$ internally with $F$ (allowing database entries to hold~$W$) in place of $F_K$ while the distinguisher retains its original access to~$K$.

\begin{claim}[Channel substitution inside $\mathsf{PR}$]\label{clm:pr-channel-swap}
In the setup above, there is a polynomial $p$ of degree at most $2q$ in the entries of an operator on $B\otimes X$, determined only by $d$, $K$, and the distinguisher, such that the acceptance probability when $F$ replaces $F_K$ inside $\mathsf{PR}$ equals $p(C_{\mathcal{E}})$, independent of $\dim W$ and even when $r_{\mathcal{E}} > d$. In particular, when $\Phi$ replaces $\Psi_{D,K}$ inside $\mathsf{PR}$, the acceptance probability changes by at most $\min\{1, 4q^2\delta_K\}$.
\end{claim}

\begin{proof}
The ancilla-padding identification $\mathcal{H} = X\otimes A_{\mathrm{pad}} = B\otimes E'$ exists since $|X| \le |B| r_\Phi \le |B| d$. Set $\ket{h_{bx}} = (\bra{b} \otimes I_W) F \ket{x}$, and expand the $q$-query execution as a sum over computational-basis paths on all registers outside~$W$. Along each path, each application of $V_s$ inserts a vector $\ket{h_{bx}}$ (or $\overline{\ket{h_{bx}}}$) into the database, and each application of $V_s^\dagger$ deletes a matching entry by taking an inner product with $\ket{h_{bx}}$ (or $\overline{\ket{h_{bx}}}$).

When we trace out the internal sorted database, two paths contribute only if their final databases share the same recorded indices and conjugation tags. Every vector $\ket{h_{bx}}$ therefore pairs with a dual vector, either when its entry is deleted or when the two final databases are traced out, and each pair evaluates to $\braket{h_{b'x'}}{h_{bx}} = \bra{b, x} C_{\mathcal{E}} \ket{b', x'}$ or its complex conjugate. Each pair of paths involves at most $4q$ workspace vectors and dual vectors, which pair into at most $2q$ inner products. Hence the acceptance probability equals $p(C_{\mathcal{E}}) \in [0,1]$ for a polynomial $p$ of degree at most $2q$ independent of $\dim W$ and defined for every channel $\mathcal{E}$, even when $r_{\mathcal{E}} > d$. By \cref{lem:ideal-linear-markov} (\cref{eq:ideal-linear-markov}), when $\Phi$ replaces $\Psi_{D,K}$ inside $\mathsf{PR}$, the acceptance probability changes by at most $\min\{1, 4q^2\delta_K\}$, so only the target channel $\Phi$ needs to admit a dilation into~$E'$.
\end{proof}

\paragraph{Relating path recording to a Haar-random unitary.}
Throughout the Haar analysis, we represent states of the ideal execution as $L_\star$-dependent state vectors $\ket{\varphi(L_\star)}$, equipped with the Haar-averaged inner product $\E_{L_\star}\braket{\varphi(L_\star)}{\varphi'(L_\star)}$ and root-mean-square norm $(\E_{L_\star}\norm{\ket{\varphi(L_\star)}}^2)^{1/2}$. Fix $K$, the distinguisher, and any channel $\mathcal{E}:\mathcal{L}(X)\to\mathcal{L}(B)$ of Kraus rank $r \le d$ with Stinespring dilation $F : X \to B \otimes W$ inside $\mathsf{PR}$ before gate synthesis. The subspace $S = \operatorname{span}\{(\bra{b}\otimes I_W)F\ket{x}\} \subseteq W$ has dimension $r$ since these vectors have Gram matrix $C_{\mathcal{E}}^\top$. Choose an orthonormal basis $\{\ket{\phi_{+,j}}\}_{j=1}^r$ of $S$, set $\ket{\phi_{-,j}} = \overline{\ket{\phi_{+,j}}}$, and write
\[
  F_s = \sum_{j=1}^r F_{s,j} \otimes \ket{\phi_{s,j}},
\]
setting $F_{s,j} = 0$ for $r < j \le d$, so $\sum_{j=1}^d F_{s,j}^\dagger F_{s,j} = I_X$ and $\opnorm{\sum_{j=1}^d F_{s,j} F_{s,j}^\dagger} = c_{\mathcal{E}}$ for $s \in \{+,-\}$. Every database entry with conjugation tag $s$ lies in $\operatorname{span}\{\ket{\phi_{s,j}}\}_{j=1}^r$, and we restrict to these database states.

For the Haar-random unitary $L_\star$ on $E'$ with $L_{\star,+} = L_\star$ and $L_{\star,-} = \overline{L_\star}$, define
\[
  A_{s,y} = \sum_{j=1}^d (L_{\star,s})_{yj} F_{s,j},
  \qquad
  V_{L_\star,s} = \sum_{y=0}^{d-1} A_{s,y} \otimes \ket{y}_{E'},
\]
so $V_{L_\star,+}$ is a Haar-random Stinespring dilation of $\mathcal{E}$ and $V_{L_\star,-}$ is its entrywise complex conjugate; both act pointwise in~$L_\star$ on $L_\star$-dependent vectors. We group size-$k$ database states by their recorded index-branch set $J = \{(y_1, s_{y_1}), \dots, (y_k, s_{y_k})\}$ of size $k$, where $0 \le y_1 < \dots < y_k < d$ index rows of~$L_\star$ and $s_{y_i} \in \{+,-\}$ are the conjugation tags. We write $y \in J$ when $(y,s_y) \in J$ for some $s_y$, and $y \notin J$ otherwise. On size-$k$ database states supported on $J$, we define the linear map $\mathcal{M}_J$ into $L_\star$-dependent scalars by
\[
  \mathcal{M}_J\!\left(\bigotimes_{(y,s_y)\in J}\ket{\phi_{s_y, j_y}}\right)
  = \sqrt{\frac{d!}{(d-k)!}} \prod_{(y,s_y)\in J} (L_{\star,s_y})_{y j_y},
\]
leaving the fixed sorted record-flag, index, conjugation-tag, and empty-entry registers implicit on the left and mapping the empty database $J = \varnothing$ to~$1$. Extending linearly across all $J$ and tensoring with the identity on all non-database registers defines a linear map $\mathcal{M}$ taking joint states with the database to $L_\star$-dependent state vectors on the non-database registers.

\begin{lemma}[Operator-norm and multiplication bounds for $\mathcal{M}$]\label{lem:conv-M-bounds}
Let $\mathcal{E}:\mathcal{L}(X)\to\mathcal{L}(B)$ be a channel of Kraus rank $r \le d$, and let $\mathcal{M}$ and $A_{s,y}$ ($s\in\{+,-\}$, $y\in\{0,\dots,d-1\}$) be defined from a Stinespring dilation of $\mathcal{E}$ as above. Then $\mathcal{M}$ is a linear map of operator norm at most~$1$ on the restricted database spaces: $\E_{L_\star}\norm{(\mathcal{M}\ket{\xi})(L_\star)}^2 \le \norm{\ket{\xi}}^2$ for every $\ket{\xi}$ in the restricted database space (tensored with arbitrary additional registers). Moreover, if $k \le d/2$, $M_y$ is either $A_{s,y}$ or $A_{s,y}^\dagger$, and $\ket{f}$ is a vector in the database space supported on a size-$k$ recorded index-branch set $J$ (tensored with arbitrary additional registers), then
\[
  \E_{L_\star}\norm{M_y (\mathcal{M}_J \ket{f})(L_\star)}^2 \le \frac{2\mu_{\mathcal{E}}}{d}\,\norm{\ket{f}}^2.
\]
\end{lemma}

\begin{proof}
We establish the operator-norm bound by separating distinct sets $J$ under random diagonal phase unitaries and integrating rows of $L_\star$ one at a time. Multiplication by $M_y$ then splits into conditional covariance when $y \notin J$ and the spherical fourth-moment formula when $y \in J$.

\proofstage{Operator-norm bound} Multiplying row $y$ of $L_\star$ by $e^{i\theta_y}$ scales $\mathcal{M}_J$ by $e^{i s_y \theta_y}$ when $(y,s_y) \in J$ and leaves it unchanged when $y \notin J$, so distinct sets $J$ map to orthogonal subspaces under the Haar-averaged inner product. Conditioned on any $k - 1$ selected rows of $L_\star$, the next row is uniform on the unit sphere of their $(d - k + 1)$-dimensional orthogonal complement and has covariance bounded above by $I / (d - k + 1)$. Averaging over that row cancels the factor $d - k + 1$ in $\frac{d!}{(d-k)!}$, and iterating over all $k$ rows shows that $\mathcal{M}$ has operator norm at most~$1$.

\proofstage{Multiplication by $M_y$} Write $M_y = \sum_{j=1}^d u_j D_j$, where $u = (u_1,\dots,u_d)$ is row $y$ of $L_\star$ or $\overline{L_\star}$, so both $\sum_j D_j^\dagger D_j$ and $\sum_j D_j D_j^\dagger$ are bounded by $\mu_{\mathcal{E}} I$. If $y \notin J$, then conditioned on the $k$ rows in $J$, row~$y$ has covariance at most $I/(d - k)$. Since $\mathcal{M}_J$ has operator norm at most~$1$, we obtain $\E_{L_\star}\norm{M_y(\mathcal{M}_J\ket{f})(L_\star)}^2 \le \frac{\mu_{\mathcal{E}}}{d - k}\norm{\ket{f}}^2 \le \frac{2\mu_{\mathcal{E}}}{d}\norm{\ket{f}}^2$.

If $y \in J$, we first average over all other rows of $J$ conditioned on row~$y$. This step cancels every factor of $\frac{d!}{(d-k)!}$ except $d$ and leaves row~$y$ uniform on the unit sphere of $\mathbb{C}^d$. It remains to bound $\E\norm{\sqrt{d}\sum_{j,a} u_j v_a D_j\ket{f_a}}^2$ with $v \in \{u, \overline{u}\}$, where $a$ is the column index stored at row~$y$ and $\ket{f_a}$ denotes the residual vector after fixing the other rows. For a uniform unit vector $u \in \mathbb{C}^m$, the Weingarten fourth-moment formula (Corollary~2.4 of~\cite{CS06}) gives
\[
  \E\bigl[u_i \overline{u}_j u_k \overline{u}_l\bigr]
  = \frac{\delta_{ij}\delta_{kl} + \delta_{il}\delta_{kj}}{m(m+1)}.
\]
Evaluating $\E\norm{\sqrt{d}\sum_{j,a} u_j v_a D_j\ket{f_a}}^2$ at $m = d$ yields
\[
  \frac{1}{d+1}\left(\sum_{j,a}\norm{D_j\ket{f_a}}^2 +
  \begin{cases}
    \sum_{j,a}\bra{f_j}D_a^\dagger D_j\ket{f_a} & \text{if } v = u,\\[2pt]
    \norm{\sum_j D_j\ket{f_j}}^2 & \text{if } v = \overline{u}.
  \end{cases}\right)
\]
Each term inside the parentheses is at most $\mu_{\mathcal{E}}\sum_a\norm{\ket{f_a}}^2$, by Cauchy--Schwarz when $v = u$ and by $\opnorm{\sum_j D_j D_j^\dagger} \le \mu_{\mathcal{E}}$ when $v = \overline{u}$. Dividing by $d + 1$ completes the proof.
\end{proof}

\begin{lemma}[Approximation bounds for database insertion and deletion]\label{lem:conv-estimates}
In the setting of \cref{lem:conv-M-bounds} with operators $V_s$ and $V_{L_\star,s}$ defined as above, for $t + 1 \le d/2$, either conjugation branch $s \in \{+,-\}$, and every vector $\ket{\xi}$ supported on input databases of size at most $t - 1$ (tensored with arbitrary additional registers),
\[
\begin{aligned}
  \max\Bigl\{&\bigl(\E_{L_\star}\norm{((V_{L_\star,s}\mathcal{M} - \mathcal{M}V_s)\ket{\xi})(L_\star)}^2\bigr)^{1/2}, \\
             &\bigl(\E_{L_\star}\norm{((V_{L_\star,s}^\dagger\mathcal{M} - \mathcal{M}V_s^\dagger)\ket{\xi})(L_\star)}^2\bigr)^{1/2}\Bigr\}
  \le t\sqrt{\frac{2\mu_{\mathcal{E}}}{d}}\,\norm{\ket{\xi}}.
\end{aligned}
\]
\end{lemma}

\begin{proof}
Set $\alpha = \sqrt{2\mu_{\mathcal{E}} / d}$. Insertion agrees on unrecorded indices $y \notin J$ and differs only on collision terms $y \in J$. Deletion splits into unmatched inputs (separated by their row-phase exponent vectors) and matched inputs (where we decompose the deleted row's rank-one projector $H_y$ into its conditional mean $P/m$ plus terms on the remaining recorded rows).

\proofstage{Insertion} On a size-$k$ recorded index-branch set $J$ with $k \le t - 1$, for each unrecorded index $y \notin J$ the operators $V_{L_\star,s}\mathcal{M}$ and $\mathcal{M}V_s$ produce identical outputs by \cref{eq:conv-append} and $\frac{d!}{(d-k-1)!} = (d - k)\frac{d!}{(d-k)!}$. For each of the $k$ recorded indices $y \in J$, only $V_{L_\star,s}\mathcal{M}$ contributes, with root-mean-square norm at most $\alpha$ times the norm of the $J$-component by \cref{lem:conv-M-bounds}. Contributions with distinct basis states $\ket{y}_{E'}$ are orthogonal on $E'$, and for fixed $y$ contributions from distinct sets $J$ are orthogonal under averaging over random diagonal phase unitaries multiplying $L_\star$ on the left. Hence the total insertion error is at most $\sqrt{t - 1}\,\alpha\,\norm{\ket{\xi}}$.

\proofstage{Deletion on unmatched inputs} Decompose $\ket{\xi}$ by its basis state $\ket{y}_{E'}$ and database support $J$. First consider unmatched inputs, where either $y \notin J$ or $(y, -s) \in J$, so $V_s^\dagger$ vanishes. Identifying $+,-$ with $+1,-1$, let $\chi_J \in \{-1, 0, 1\}^d$ be the row-phase exponent vector of $J$ under left multiplication of $L_\star$ by diagonal phase unitaries, with entry $s_z$ when $(z, s_z) \in J$ and $0$ when $z \notin J$. Multiplying by $A_{s,y}^\dagger$ shifts this row-phase exponent vector according to
\[
  \chi_J \longmapsto \chi_J - s e_y,
\]
which has support size at most~$t$. For any fixed vector $\chi' \in \{-2,-1,0,1,2\}^d$ of support size at most~$t$, at most $t$ pairs $(y, J)$ satisfy $\chi_J - s e_y = \chi'$: since $\chi'_y \in \{-s, -2s\}$ is nonzero in both unmatched cases, $y$ lies in the support of $\chi'$ and uniquely recovers $\chi_J$ and~$J$. Orthogonality under averaging over random diagonal phase unitaries, Cauchy--Schwarz, and \cref{lem:conv-M-bounds} therefore bound the unmatched contribution by $\sqrt{t}\,\alpha$ times the norm of the unmatched input component.

\proofstage{Deletion on matched inputs} Fix the set $J$ of remaining recorded index-branch pairs of size $k \le t - 2$ after removing $(y,s)$, and set $m = d - k$; distinct sets $J$ give orthogonal contributions under averaging over random diagonal phase unitaries. Let $\ket{f_{y,j}}$ be the input component on $\ket{y}_{E'}$ ($y \notin J$) with $\ket{\phi_{s,j}}$ in the deleted $(y,s)$ entry, and set $\ket{v_{y,j}} = \mathcal{M}_J\ket{f_{y,j}}$ (with $\ket{v_{y,j}} = 0$ for $j > r$). For each row $z \in \{0,\dots,d-1\}$, define the unit ket $\ket{u_z} = \sum_{a=1}^d \overline{(L_{\star,s})_{za}}\,\ket{a}$ and
\[
  H_z = \ket{u_z}\!\bra{u_z},
  \qquad
  P = I - \sum_{\ell \in J} H_\ell,
  \qquad
  T_y(H) = \sum_{a,j=1}^d H_{aj} F_{s,a}^\dagger \ket{v_{y,j}},
\]
so $(H_z)_{aj} = \bra{a}H_z\ket{j} = \overline{(L_{\star,s})_{za}}\,(L_{\star,s})_{zj}$. On matched inputs, $\mathcal{M}V_s^\dagger$ contributes $T_y(I)/\sqrt{m}$ whereas $V_{L_\star,s}^\dagger\mathcal{M}$ contributes $\sqrt{m}\,T_y(H_y)$, so their difference summed over $y \notin J$ equals
\[
  \sqrt{m}\sum_{y\notin J} T_y(H_y - P/m)
  - \frac{1}{\sqrt{m}}\sum_{y\notin J}\sum_{\ell\in J} T_y(H_\ell).
\]
Conditioned on the $k$ rows of $L_\star$ indexed by $J$, the $m$ vectors $\{\ket{u_y}\}_{y\notin J}$ form a Haar-random orthonormal basis of $\mathrm{range}(P)$, so the centered operators $Z_y = H_y - P/m$ sum to zero with a joint distribution invariant under permutations of the $m$ unrecorded rows. Write $Z$ for one of the operators $Z_y$. By permutation symmetry among the $m$ unrecorded rows and $\sum_{y\notin J} Z_y = 0$, every off-diagonal covariance equals $-1/(m-1)$ times the diagonal covariance, and thus
\[
  \E\Bigl\lVert\sum_{y\notin J} T_y(Z_y)\Bigr\rVert^2
  = \frac{m}{m-1}\sum_{y\notin J}\E\norm{T_y(Z)}^2
  - \frac{1}{m-1}\E\Bigl\lVert\sum_{y\notin J} T_y(Z)\Bigr\rVert^2.
\]
In an orthonormal basis $\{\ket{w_1}, \dots, \ket{w_m}\}$ of $\mathrm{range}(P)$, the fourth-moment formula of \cref{lem:conv-M-bounds} gives
\[
  \E\norm{T_y(Z)}^2
  = \frac{\sum_{a,j=1}^m \norm{T_y(\ket{w_a}\!\bra{w_j})}^2 - \norm{T_y(P)}^2/m}{m(m+1)}
  \le \frac{\mu_{\mathcal{E}} \sum_j \norm{\ket{v_{y,j}}}^2}{m(m+1)},
\]
since extending $\{\ket{w_a}\!\bra{w_j}\}$ to an orthonormal basis of all $d \times d$ matrices only increases the numerator, which in the standard basis equals $\sum_{a,j}\norm{F_{s,a}^\dagger \ket{v_{y,j}}}^2 \le \mu_{\mathcal{E}} \sum_j \norm{\ket{v_{y,j}}}^2$. Since $k \le t - 2 \le d/2 - 3$, we have $m = d - k \ge d/2 + 3$ and $m/(m^2 - 1) \le 2/d$. We multiply by $m$ and average over the $k$ recorded rows in $J$, where $\mathcal{M}_J$ has operator norm at most~$1$, to bound the root-mean-square norm of the first sum by $\alpha$ times the matched-input norm.

For each $\ell \in J$ in the second sum, $T_y(H_\ell) = \sum_{j=1}^d (L_{\star,s})_{\ell j} A_{s,\ell}^\dagger \ket{v_{y,j}}$. Since $\sum_j |(L_{\star,s})_{\ell j}|^2 = 1$, Cauchy--Schwarz over $j$ and \cref{lem:conv-M-bounds} give
\[
  \E_{L_\star}\norm{T_y(H_\ell)}^2
  \le \sum_{j=1}^d \E_{L_\star}\norm{A_{s,\ell}^\dagger (\mathcal{M}_J \ket{f_{y,j}})(L_\star)}^2
  \le \alpha^2 \sum_{j=1}^r \norm{\ket{f_{y,j}}}^2.
\]
Applying Cauchy--Schwarz over the $m$ indices $y \notin J$ cancels $1/\sqrt{m}$, and summing over the $k$ elements $\ell \in J$ bounds the second sum by $k\alpha$ times the matched-input norm. Combining both sums bounds the matched-input error by $(k + 1)\alpha \le (t - 1)\alpha$, and orthogonality of matched and unmatched inputs gives total squared deletion error at most
\[
  \bigl((t - 1)^2 + t\bigr)\alpha^2\,\norm{\ket{\xi}}^2 \le t^2\alpha^2\,\norm{\ket{\xi}}^2
\]
(with only unmatched inputs present when $t = 1$).
\end{proof}

\begin{lemma}[Path-recording approximation for a fixed program]\label{lem:conv-fixed}
Let $F : X \to B \otimes W$ be a Stinespring dilation of a channel $\mathcal{E}:\mathcal{L}(X)\to\mathcal{L}(B)$ of Kraus rank at most $d = 2^{e'}$. Fix a program $K$ and any distinguisher that receives $K$ with oracle access, retains arbitrary entanglement with a reference register, and is independent of the Haar-random unitary $L_\star$ on $E'$. If $\mathsf{PR}$ runs with exact elementary gates (before gate synthesis) using $F$ internally while the distinguisher retains its original access to~$K$, then the trace distance between the distinguisher's final states after $q \ge 1$ queries to $\mathsf{PR}$ and to $\mathcal{I}_{\mathcal{E},e'}$ is at most
\begin{equation}
  3q(q+1)\sqrt{\frac{2\mu_{\mathcal{E}}}{d}}.
  \label{eq:conv-fixed}
\end{equation}
\end{lemma}

\begin{proof}
When $q + 1 > d/2$, the bound in \cref{eq:conv-fixed} exceeds~$1$. Assume $q + 1 \le d/2$, and purify the distinguisher so that all operations outside $\mathsf{PR}$ and $\mathcal{I}_{\mathcal{E},e'}$ are independent of~$L_\star$. Let $\ket{\psi_t}$ be the joint state with the database after $t$ queries to $\mathsf{PR}$, and let $\ket{\varphi_t(L_\star)}$ be the ideal state after $t$ queries for fixed $L_\star$, so $(\mathcal{M}\ket{\psi_0})(L_\star) = \ket{\varphi_0(L_\star)}$.

We compare the four $\mathrm{fl}$-blocks of \cref{eq:flag} on $\ket{\psi_{t-1}}$, whose database size is at most $t - 1$. The upper-left blocks $I - I_X\otimes\ket{0}\!\bra{0}_{A_{\mathrm{pad}}}$ commute with $\mathcal{M}$ and agree. The two off-diagonal blocks, $(I_X\otimes\ket{0}_{A_{\mathrm{pad}}})V_{L_\star,s}^\dagger$ versus $(I_X\otimes\ket{0}_{A_{\mathrm{pad}}})V_s^\dagger$ and $V_{L_\star,s}(I_X\otimes\bra{0}_{A_{\mathrm{pad}}})$ versus $V_s(I_X\otimes\bra{0}_{A_{\mathrm{pad}}})$, act on orthogonal subspaces with orthogonal ranges and together contribute root-mean-square error at most $t\sqrt{2\mu_{\mathcal{E}}/d}$ by \cref{lem:conv-estimates}. On the lower-right block, we decompose
\[
  V_{L_\star,s} V_{L_\star,s}^\dagger \mathcal{M} - \mathcal{M} V_s V_s^\dagger
  = V_{L_\star,s}(V_{L_\star,s}^\dagger \mathcal{M} - \mathcal{M} V_s^\dagger)
  + (V_{L_\star,s} \mathcal{M} - \mathcal{M} V_s) V_s^\dagger,
\]
where $V_{L_\star,s}$ is an isometry for each $L_\star$ and $V_s^\dagger$ has operator norm at most~$1$ and either decreases the database size or vanishes; together these two terms add at most $2t\sqrt{2\mu_{\mathcal{E}}/d}$. Orthogonality of the control qubit and $\ket{o_\pm}$ branches preserves this $3t\sqrt{2\mu_{\mathcal{E}}/d}$ bound by \cref{lem:conv-answer}. Since the ideal query operator is unitary for every $L_\star$ and the distinguisher acts outside the database, we sum over $t = 1, \dots, q$ to obtain
\[
  \bigl(\E_{L_\star}\norm{(\mathcal{M}\ket{\psi_q})(L_\star) - \ket{\varphi_q(L_\star)}}^2\bigr)^{1/2}
  \le \sum_{t=1}^q 3t\sqrt{\frac{2\mu_{\mathcal{E}}}{d}}
  = \frac{3}{2}q(q+1)\sqrt{\frac{2\mu_{\mathcal{E}}}{d}} = \kappa.
\]

Let $\rho$ and $\sigma$ be the distinguisher's final reduced states in the path-recording and ideal executions, and let $\rho'$ be the Haar-averaged reduced state of $(\mathcal{M}\ket{\psi_q})(L_\star)$. Since $\mathcal{M}$ has operator norm at most~$1$ and acts only on the database, we have $\rho' \le \rho$, and Cauchy--Schwarz over $L_\star$ yields
\begin{gather*}
  \Tr(\rho - \rho') = 1 - \E_{L_\star}\norm{(\mathcal{M}\ket{\psi_q})(L_\star)}^2 \le 2\kappa,
  \qquad
  \norm{\rho' - \sigma}_1 \le 2\kappa, \\
  \tfrac12\norm{\rho - \sigma}_1 \le \tfrac12\Tr(\rho - \rho') + \tfrac12\norm{\rho' - \sigma}_1 \le 2\kappa,
\end{gather*}
which proves \cref{eq:conv-fixed}.
\end{proof}

\begin{proof}[Proof of \cref{prop:env-bound-haar} and \cref{prop:converse}(i)]
For any publicly computable, polynomially bounded $e'$ with $d = 2^{e'} \ge r_\Phi$ (which holds whenever $d \ge |X||B|$), we first replace $F_K$ inside $\mathsf{PR}$ (before gate synthesis) by a minimal Stinespring dilation of $\Phi = \Phi_D$, padded in workspace if needed. By \cref{clm:pr-channel-swap}, this step shifts the acceptance probability by at most $\min\{1, 4q^2\delta_K\}$. Next, \cref{lem:conv-fixed} at $\mathcal{E} = \Phi$ replaces $\mathsf{PR}$ by $\mathcal{I}_{\Phi,e'}$ within trace distance $3q(q+1)\sqrt{2\mu_\Phi/d}$. Restoring elementary gate synthesis adds at most $q\,2^{-\lambda}$ and averaging over $K$ establishes \cref{prop:env-bound-haar} (\cref{eq:env-bound}).

Since $\mu_\Phi \le |X|$, the middle term in \cref{eq:env-bound} is negligible whenever $|X|/d = \negl(\lambda)$ (including $e' = e$ and $e' - n_X = \omega(\log\lambda)$). Moreover, $\min\{1, 4q^2\delta_K\} \le 2q\sqrt{\delta_K} \le 3q\sqrt{\delta_K}$ holds pointwise, so $\E_K\min\{1, 4q^2\delta_K\} \le \min\{3q\,\E_K\sqrt{\delta_K}, 4q^2\,\E_K\delta_K\}$, which proves \cref{prop:converse}(i).
\end{proof}

\subsection{Improved converse for unitary channels}\label{app:conv-unitary}

We now prove \cref{prop:converse}(ii). When $\Psi_{D,K}(\rho)=U\rho U^\dagger$ exactly, its dilation factors as $F_K\ket{x}=U\ket{x}\otimes\ket{\gamma}$ for an input-independent state $\ket{\gamma}\in W$, so one evaluation on a fixed input prepares $\ket{\gamma}$ and applying $Q_K^\dagger$ to $U\ket{x}\otimes\ket{\gamma}$ recovers $\ket{x}\ket{0^a}$. The next lemma shows that this inversion remains accurate when $\Psi_{D,K}$ is only close to $U(\cdot)U^\dagger$.

\begin{lemma}[Inverse of a unitary channel]\label{lem:converse-inverse}
Let $U:X\to B$ and $Q:X\otimes A\to B\otimes W$ be unitaries, where $A$ is an $a$-qubit ancilla register and $W$ is a workspace register. Set $F=Q(I_X\otimes\ket{0^a}_A):X\to B\otimes W$, and let $\delta=\dnorm{\Psi-U(\cdot)U^\dagger}$ for the channel $\Psi(\rho)=\Tr_W[F\rho F^\dagger]$. For a fixed unit vector $\ket{v}\in X$ and $\rho_W=\Tr_B[F\ket{v}\!\bra{v}F^\dagger]$, let $\mathcal{D}:\mathcal{L}(B)\to\mathcal{L}(X)$ be the channel that appends $\rho_W$ on $W$, applies $Q^\dagger$, and discards $A$. Then $\dnorm{\mathcal{D}-U^\dagger(\cdot)U}\le4\delta$.
\end{lemma}

\begin{proof}
Set $\ket{u}=U\ket{v}$, $\ket{\gamma}=(\bra{u}\otimes I_W)F\ket{v}$, and $A_\gamma=(I_B\otimes\bra{\gamma})F$, each of norm at most~$1$. For every unit vector $\ket{x}\in X$, we have $\bigl(\Psi(\ket{x}\!\bra{v})-U\ket{x}\!\bra{v}U^\dagger\bigr)\ket{u}=(A_\gamma-U)\ket{x}$, so evaluating the diamond norm on $\ket{x}\!\bra{v}$ (\cref{sec:quantum-prelims}) and maximizing over unit $\ket{x}$ gives $\opnorm{A_\gamma-U}\le\delta$.

Tracing out $B$ in an orthonormal basis containing $\ket{u}$ shows that $\rho_W\ge\ket{\gamma}\!\bra{\gamma}$, so $\mathcal{D}=\mathcal{D}_\gamma+\mathcal{D}'$ with both maps completely positive, where $\mathcal{D}_\gamma$ appends $\ket{\gamma}\!\bra{\gamma}$. Since the Kraus operator of $\mathcal{D}_\gamma$ for outcome $\ket{0^a}_A$ is $(I_X\otimes\bra{0^a}_A)Q^\dagger(I_B\otimes\ket{\gamma})=A_\gamma^\dagger$, the remainder $\Theta(\rho)=\mathcal{D}(\rho)-A_\gamma^\dagger\rho A_\gamma$ is completely positive with $\Theta^\dagger(I)=I-A_\gamma A_\gamma^\dagger$. Therefore
\begin{align*}
  \dnorm{\Theta}
  &\le \opnorm{\Theta^\dagger(I)}
  = \opnorm{UU^\dagger-A_\gamma A_\gamma^\dagger}
  \le \opnorm{U-A_\gamma}\bigl(\opnorm{U}+\opnorm{A_\gamma}\bigr)
  \le 2\delta,\\
  \dnorm{A_\gamma^\dagger(\cdot)A_\gamma-U^\dagger(\cdot)U}
  &\le 2\opnorm{A_\gamma-U}
  \le 2\delta,
\end{align*}
and the triangle inequality gives $\dnorm{\mathcal{D}-U^\dagger(\cdot)U}\le4\delta$.
\end{proof}

\begin{proof}[Proof of \cref{prop:converse}(ii)]
\proofstage{Decontrolled forward and inverse calls} Fix any publicly computable, polynomially bounded $e'\ge 0$, let $E'$ have $e'$ qubits, and write $\Phi_D(\rho)=U\rho U^\dagger$ on $n=n_X=n_B$ qubits. We identify $\mathcal{H}'=B\otimes E'$ with $X\otimes A'_{\mathrm{pad}}$ via a fixed qubit permutation $P_{\mathrm{perm}}$ (with $A'_{\mathrm{pad}}$ omitted when $e'=0$). For fixed~$K$, we approximate uncontrolled calls to $U$ and $\overline{U}$ by $\Psi_{D,K}$ and its complex conjugate within diamond distance $\delta_K$. Likewise, we approximate uncontrolled calls to $U^\dagger$ and $U^\top$ within diamond distance $4\delta_K$ by applying \cref{lem:converse-inverse} at $\ket{v}=\ket{0^n}$ to $Q_K$ and $\overline{Q_K}$. By the decontrolling reduction of Tang and Wright (Theorem~1.1, Equation~(2), and Figures~6--7 of~\cite{TW25}), we maintain a $\lambda$-qubit counter (with $4q<2^\lambda$ for large~$\lambda$) and two maximally entangled $n$-qubit registers across all queries to implement controlled calls $cU,cU^\dagger,c\overline{U},cU^\top$ from these uncontrolled channels. Discarding the ancilla registers at the end averages over a uniformly random global phase $\varphi\in U(1)$ that replaces $U$ by $\varphi U$.

\proofstage{Query simulation} When $e'>0$, we implement controlled calls to $L_\star,L_\star^\dagger,\overline{L_\star},L_\star^\top$ on $U(2^{e'})$ by stateful simulation of Haar-random unitaries~\cite{GY25,FLMNW26}, which requires no lower bound on~$e'$; when $e'=0$, we set $L_\star=1$. Let $N_0$ flip $\mathrm{fl}$ controlled on $A'_{\mathrm{pad}}$ being in $\ket{0^{e'}}$ (acting as $X_{\mathrm{fl}}$ when $e'=0$), and set $T=(\varphi U\otimes L_\star)P_{\mathrm{perm}}$. Conditioned on the query control qubit, $\mathsf{PR}_{\mathrm{unit}}$ answers each query by conjugating $I_o\otimes N_0$ with the approximate $\mathrm{fl}$-controlled implementation of $\mathcal{R}(\diag(I,T))$, which uses six calls in total to $Q_K,Q_K^\dagger,\overline{Q_K},\overline{Q_K}^\dagger$. Under exact channels and $L_\star$, we have
\begin{gather*}
  \mathcal{R}(\diag(I,T))(I_o\otimes N_0)\mathcal{R}(\diag(I,T^\dagger))=\mathcal{R}\bigl(G(V_T)\bigr), \\
  V_T=T(I_X\otimes\ket{0^{e'}}_{A'_{\mathrm{pad}}})=(I_B\otimes\varphi L_\star)(U\otimes\ket{0^{e'}}_{E'}),
\end{gather*}
and averaging over uniform $\varphi\in U(1)$ matches $\mathcal{I}_{\Phi_D,e'}$ because $\varphi L_\star$ is Haar-random on $U(2^{e'})$, including $U(1)$ at $e'=0$.

\proofstage{Error bound} Each query invokes one forward channel and one inverse channel on each of the $\ket{o_+}$ and $\ket{o_-}$ branches; this incurs diamond-norm error at most $2(\delta_K+4\delta_K)=10\delta_K$ and changes the acceptance probability by at most $5\delta_K$. Over $q$ queries, stateful simulation of Haar-random unitaries~\cite{GY25,FLMNW26} and gate synthesis add $\negl(\lambda)$ error. We sum over the $q$ queries and average over~$K$ to bound the distinguishing advantage by $5q\,\E_K\delta_K+\negl(\lambda)$.
\end{proof}

\subsection{Bounds on the environment size}\label{app:conv-env}

We show that $|X|/d=\negl(\lambda)$ (equivalently $e'-n_X=\omega(\log\lambda)$) is necessary as well as sufficient in the worst case over channels. Specifically, we construct binary measurements for which $\mathcal{I}_{\Phi,e'}$ cannot be implemented from obfuscated programs (\cref{prop:environment-separation}) or from $\mathcal{I}_{\Phi,e}$ with $e>e'$ (\cref{prop:environment-transfer}). Throughout this subsection, $\ket{\Omega_k}=k^{-1/2}\sum_{a\in[k]}\ket{a,a}$.

\begin{theorem}[Necessary and sufficient environment size]\label{thm:env}
Fix public dimensions with $n_B \ge 1$, register positions, and polynomial resource bounds, and let $e' \ge \lambda$ be publicly computable and polynomially bounded with $d = 2^{e'} \ge |X||B|$.
\begin{enumerate}[label=(\roman*),leftmargin=*]
\item If $|X|/d = \negl(\lambda)$, then unconditionally $\mathsf{PR}$ implements $\mathcal{I}_{\Phi,e'}$ with negligible average statistical error from the programs of every correct classical obfuscator (\cref{prop:converse}(i)).
\item If $|X|/d$ is non-negligible and the public resource bounds cover the binary measurement family of \cref{prop:environment-separation}, then unconditionally that family admits a perfectly correct classical iO in the classical oracle model whose programs cannot simulate two queries to $\mathcal{I}_{\Phi,e'}$ (\cref{prop:environment-separation}).
\item Under the hypotheses of~(ii), for every publicly computable, polynomially bounded $e > e'$, two queries to $\mathcal{I}_{\Phi,e'}$ cannot be simulated from polynomial queries to $\mathcal{I}_{\Phi,e}$ (\cref{prop:environment-transfer}). When $|B| \ge 4$ and the public resource bounds cover the channels of \cref{rem:environment-one}, both~(ii) and~(iii) already hold for a single query to $\mathcal{I}_{\Phi,e'}$.
\end{enumerate}
\end{theorem}

\begin{proof}
Part~(i) follows from \cref{prop:converse}(i) (\cref{prop:env-bound-haar}) since $\mu_\Phi \le |X|$. Parts~(ii) and~(iii) follow directly from \cref{prop:environment-separation,prop:environment-transfer}, with the single-query refinement for $|B| \ge 4$ established in \cref{rem:environment-one}.
\end{proof}

Parts~(ii) and~(iii) still allow efficient simulation given an explicit circuit description, and apply for instance at $n_X=\lambda+1$, $n_B=1$, and $e'=\lambda+3$ ($d=2|X||B|$ and $|X|/d=1/4$). Conversely, when $n_B=\omega(\log\lambda)$, even $e'=n_X+n_B$ satisfies~(i) once $e'\ge\lambda$, while at $n_B=0$ the unique channel has a public dilation.

\begin{lemma}[Monotonicity in the environment size]\label{lem:env-monotone}
Let $e$ and $e'$ be publicly computable and polynomially bounded with $e \ge e' \ge 0$. On any circuit class admitting Stinespring dilations into $e'$ environment qubits, there is a quantum polynomial-time algorithm that, given the public parameters and oracle access to $\mathcal{I}_{\Phi,e'}$, simulates polynomially many queries to $\mathcal{I}_{\Phi,e}$ within negligible statistical error.
\end{lemma}

\begin{proof}
When $e = e'$, we match register positions by a fixed qubit permutation. When $e > e'$, we append $e - e'$ clean qubits in state $\ket{0}$ to the $e'$-qubit environment and match register positions by public permutations. By \cref{eq:flag}, the larger self-inverse unitary acts as the $e'$-qubit query unitary when the added qubits are $\ket{0^{e-e'}}$ and as $I$ otherwise, so one controlled query to $\mathcal{I}_{\Phi,e'}$ implements it. We then conjugate the $\mathrm{fl}=\ket{1}$ block by an independent Haar-random unitary on $E$ on the $\ket{o_+}$ branch and by its entrywise complex conjugate on the $\ket{o_-}$ branch via stateful simulation of Haar-random unitaries~\cite{GY25,FLMNW26}.
\end{proof}

Conversely, when $2^{e'} \ge |X||B|$, we can run $\mathsf{PR}$ on the one-query evaluation of $\mathcal{I}_{\Phi,e}$ at $\mathrm{fl}=\ket{0}$ to implement $\mathcal{I}_{\Phi,e'}$ whenever $|X|/d = \negl(\lambda)$ by \cref{prop:env-bound-haar}. Combined with \cref{lem:env-monotone,prop:environment-transfer}, $\mathcal{I}_{\Phi,e}$ and $\mathcal{I}_{\Phi,e'}$ ($e \ge e' \ge \lambda$, $2^{e'} \ge |X||B|$, $n_B \ge 1$) are mutually simulatable across all channels with these register dimensions if and only if $\mathbf{1}_{\{e > e'\}}|X|/d$ is negligible.

\begin{remark}[Lower bound on the environment size for $\mathsf{PR}$]\label{rem:conv-env-lower}
One query with control $\ket{1}$, $\mathrm{fl}=\ket{1}$, branch $\ket{o_+}$, and input $\ket{v}_B\ket{0}_{E'}$ (for a top eigenvector $\ket{v}$ of $\Phi(I_X)$) flips $\mathrm{fl}$ to~$\ket{0}$ with probability $c_\Phi/d$ under $\mathcal{I}_{\Phi,e'}$ (since $\E[V_{L_\star}V_{L_\star}^\dagger]=\Phi(I_X)\otimes I_{E'}/d$) and probability~$0$ under $\mathsf{PR}$. Since $\Tr\Phi(I_X)=|X|$ and $\operatorname{rank}\Phi(I_X)\le|X|r_\Phi$, we have $c_\Phi\ge 1/d$, so $c_\Phi/d$ is negligible if and only if $\mu_\Phi/d$ is. When $d\ge|X||B|$, we replace $\ket{v}$ by $I_B/|B|$ to obtain an efficient distinguisher with advantage $|X|/(|B|d)\ge(|X|/d)^2$. Moreover, for the constant-$\ket{0}_B$ channel, we coherently switch on a $\ket{+}$ control between (i)~one $\ket{o_+}$ query and one $\ket{o_-}$ query on the two halves of $\ket{\Omega_{|X|}}$ ($\mathrm{fl}=\ket{0}$ and $\ket{0}$ ancillas) and (ii)~preparing $\ket{\Omega_d}$ on the two environments with the same outputs and flags. The two branches have overlap $\sqrt{|X|/d}$ under $\mathcal{I}_{\Phi,e'}$ and~$0$ under $\mathsf{PR}$ (whose two inserted labels differ), so an $X$-basis measurement on the control achieves advantage $\frac{1}{2}\sqrt{|X|/d}$ for $d\ge 6$, which matches the square-root scaling in \cref{eq:env-bound}.
\end{remark}

\begin{proposition}[Lower bound on the environment size for programs in the classical oracle model]\label{prop:environment-separation}
Under the hypotheses of \cref{thm:env}, if $|X|/d$ is non-negligible and the public resource bounds are large enough for the family below, then unconditionally some family of binary measurements admits a perfectly correct classical iO in the classical oracle model such that no algorithm given an obfuscated program, with polynomially many queries to its oracle, can answer two queries to $\mathcal{I}_{\Phi,e'}$ with negligible distinguishing advantage against all efficient distinguishers.
\end{proposition}

\begin{proof}
We construct small-acceptance binary measurements indexed by subsets $S$ with $|S|\le 2$ whose obfuscated programs hide each $i\in S$ at an independent uniform location. Since the hidden locations are independent, any polynomial-query simulator's accepting state vector on a pair $S=\{i,k\}$ is additive up to a component orthogonal to the uniform state on both hidden-location registers. We restrict to an infinite subsequence where $m=|X|/2$ is an integer and $\lambda^{-b}\le\beta=m/d\le 1/4$ for a fixed integer $b\ge 1$ (since $d\ge\max\{2^\lambda,2|X|\}$). Along this subsequence, one $\ket{o_+}$ query and one $\ket{o_-}$ query to $\mathcal{I}_{\Phi,e'}$ share $L_\star$ and introduce a relative correlation of size~$\beta$ that violates near-additivity once the index range exceeds $1/\beta$.

\proofstage{The measurement family and its iO} A circuit description specifies an integer $1 \le j \le \lambda$ and a subset $S \subseteq [L]$ with $|S| \le 2$, where $L = 2^j$. We set
\[
  N_{\mathrm{loc}} = L^{10},
  \qquad
  \gamma = (L N_{\mathrm{loc}})^{-1},
  \qquad
  \ket{u_i} = \frac{\ket{0} + (i/L)\ket{1}}{\sqrt{2}},
  \qquad
  G_S = \sum_{i \in S} \ket{u_i}\!\bra{u_i},
\]
so that the third-order remainder $q^3 L^2/(\gamma N_{\mathrm{loc}}^{3/2}) = q^3/L^2$ decays rapidly compared with $\beta$. On $X = \mathbb{C}^2 \otimes \mathbb{C}^m$, the measurement writes its binary outcome into two fixed computational-basis states of $B$ with outcome-$1$ POVM element $\gamma G_S \otimes I_m$, padded to common circuit parameters hiding $(j, S)$. When $|X| = 1$, we use the constant-zero circuit and program.

To obfuscate $(j, S)$, we sample an independent uniform hidden location $a_i \in [N_{\mathrm{loc}}]$ for each $i \in S$. The program consists of a fixed public string and one Boolean oracle on $(x, s, r, y) \in \{0,1\} \times \{0,1\}^\lambda \times \{0,1\}^\lambda \times \{0,1\}^{10\lambda}$: for the integer $i \in [L]$ encoded by the first $j$ bits of~$s$, the oracle outputs~$1$ if and only if $i \in S$, $y_{1\dots 10j} = a_i$, and either $x = 0$ or $r_{1\dots j} < i$.

To evaluate, we sample $(s, y)$ uniformly, query on the first input qubit $x$ and a uniform superposition over $r$ into a fresh $\ket{0}$ answer qubit, and output~$1$ when the answer qubit is~$1$ and $(x, r)$ project onto their uniform superposition states. On a marked pair $(s, y)$ the accepting amplitude vector is $\bra{u_i}$, and each $i \in S$ occurs with probability $1/(L N_{\mathrm{loc}})$, which realizes $\gamma G_S \otimes I_m$ with zero error. Input circuits take this same form with $a_i = 0$ and an explicit list for $S$, so both obfuscation and evaluation run in polynomial time. Moreover, given $(j,S)$, we place the $2\times 2$ matrix square roots $\sqrt{\gamma G_S}\otimes I_m$ and $\sqrt{I_2-\gamma G_S}\otimes I_m$ into two orthogonal copies of $X$ inside $E'$ ($d\ge 2|X|$) to form an explicit dilation, and simulate $\mathcal{I}_{\Phi,e'}$ efficiently via stateful simulation of Haar-random unitaries~\cite{GY25,FLMNW26}.

For fixed $j$, the entries of $2L^2 G_S$ determine $L^2|S|$, $L\sum_{i\in S}i$, and $\sum_{i\in S}i^2$, and therefore determine~$S$. Writing $\Phi_{j,S}$ for the channel of $(j,S)$, distinct subsets at fixed $j$ differ in some entry of $2L^2 G_S$ by at least~$1$ and satisfy $\dnorm{\Phi_{j,S}-\Phi_{j,S'}}\ge\gamma/(2L^2)$, while nonempty subsets with $j<j'$ differ in the $00$ entry by at least $\gamma/4$ and satisfy $\dnorm{\Phi_{j,S}-\Phi_{j',S'}}\ge\gamma/4$; all empty subsets produce the all-zero oracle. Hence two circuit sequences with negligibly close channels can have differing oracle distributions only where $1/L=\negl(\lambda)$ for every nonempty subset. Against the all-zero oracle, each query places expected squared amplitude at most $1/N_{\mathrm{loc}}$ on marked inputs, so the hybrid bound of~\cite{BBBV97} bounds the $q$-query distinguishing advantage from the all-zero oracle by $2q/\sqrt{N_{\mathrm{loc}}}=\negl(\lambda)$. This establishes unconditional classical iO even with circuit descriptions in classical advice.

\proofstage{The two-query test} For any $2\times 2$ matrix $G$, define the four-dimensional vector $\ket{v_G} = \sum_{a,b\in\{0,1\}} G_{ab}\ket{a,b}$. Given a two-qubit test state $\ket{\xi}$, the distinguisher prepares $\ket{\xi}$ on the two first input qubits and $\ket{\Omega_m}$ on the two $m$-dimensional registers of $X^{\otimes 2}$, makes one $\ket{o_+}$ query and one $\ket{o_-}$ query with $\mathrm{fl}=\ket{0}$ and $\ket{0}$ ancillas, and accepts if both flags and outcomes equal~$1$ while the two environment registers project onto $\ket{\Omega_d}^\perp$. We verify that the ideal acceptance probability equals
\begin{equation}\label{eq:env-probe}
  \gamma^2 r_\beta(G_S, \xi),
  \qquad
  r_\beta(G, \xi) = \bra{\xi}(G \otimes G)\ket{\xi} - \beta\bigl|\braket{v_G}{\xi}\bigr|^2.
\end{equation}
Indeed, the outcome-$1$ dilation block $W_1$ satisfies $W_1^\dagger W_1 = \gamma G_S \otimes I_m$ (real symmetric). Since $(L_\star\otimes\overline{L_\star})^\dagger\ket{\Omega_d}=\ket{\Omega_d}$ and $\sum_{c\in[m]}\ket{c,c}=\sqrt{m}\ket{\Omega_m}$, we take the inner product with $\ket{\Omega_d}$ to obtain
\[
  \bra{\Omega_d}(L_\star W_1\otimes\overline{L_\star W_1})(\ket{\xi}\otimes\ket{\Omega_m})
  = \frac{\gamma}{\sqrt{d}}\braket{v_{G_S}}{\xi}\sqrt{m}
  = \gamma\sqrt{\beta}\,\braket{v_{G_S}}{\xi}.
\]
Subtracting its squared modulus from $\norm{(L_\star W_1\otimes\overline{L_\star W_1})(\ket{\xi}\otimes\ket{\Omega_m})}^2=\gamma^2\bra{\xi}(G_S\otimes G_S)\ket{\xi}$ establishes \cref{eq:env-probe} for every~$L_\star$. We run this test separately on the four computational-basis states $\ket{\xi}$ and their six normalized pairwise sums (without giving $\ket{\xi}$ to the implementation, and taking worst-case circuit sequences). Since a real symmetric matrix $M$ is determined by $\bra{\xi}M\ket{\xi}$ on the four basis states and their six normalized pairwise sums, the resulting squared-norm identities extend to all real vectors $\ket{\xi}$ of polynomial norm up to $\negl(\lambda)$.

\proofstage{Second-order expansion for pairs} Suppose a quantum polynomial-time algorithm answers the two queries across all ten tests using at most $q = \poly(\lambda)$ oracle calls ($q \ge 1$). We choose a constant integer $C_0$ large enough and set $j = \lceil C_0 \log_2(\lambda + 1) \rceil$ so that $\gamma^{-1} = L^{11} = \poly(\lambda)$ and, for all sufficiently large $\lambda$ along our subsequence, $j \le \lambda$, $L\beta \ge \lambda^2$, and $q/\sqrt{N_{\mathrm{loc}}} \le 1/\lambda$. We also take $C_0$ large enough that the $O(q^3/L^2)$ and $O(q^3 L^{-7/2}/\sqrt{\beta})$ error terms in the pair evaluations below are at most $\beta^2/\lambda$ for large~$\lambda$. We defer measurements, pad shorter paths to $q$ queries with inactive controls, and purify the hidden locations $a_\ell \in [N_{\mathrm{loc}}]$ with an independent uniform register for each $\ell \in [L]$, accessed only by the oracle. Write $A_S \ket{\xi}$ for the final vector projected onto the accepting subspace and divided by $\gamma$, so $\norm{A_S \ket{\xi}}^2 = r_\beta(G_S, \xi) + \negl(\lambda)$, and set $A_i = A_{\{i\}}$. For $i \ne k$, let $P_i$ project hidden-location register $i$ onto its initial uniform state and set $Q_i = I - P_i$. We claim that
\begin{equation}\label{eq:env-pair}
  \opnorm{(I - Q_i Q_k) A_{\{i,k\}} - (A_i + A_k - A_\varnothing)}
  = O\!\left(\frac{q^3}{\gamma N_{\mathrm{loc}}^{3/2}}\right).
\end{equation}
Write the oracle unitary as $I + \sum_{\ell\in S}\Delta_\ell$, where each Hermitian operator $\Delta_\ell$ ($\opnorm{\Delta_\ell}\le 2$) acts nontrivially only when the queried index is $\ell$ and location is $a_\ell$. Decomposing $\Delta_\ell$ via $P_\ell+Q_\ell=I$ splits the oracle into order-$0$, $1$, and $2$ pieces $(I+\sum_{\ell\in S}Q_\ell\Delta_\ell Q_\ell) + \sum_{\ell\in S}(P_\ell\Delta_\ell Q_\ell+Q_\ell\Delta_\ell P_\ell) + \sum_{\ell\in S}P_\ell\Delta_\ell P_\ell$. Matching $a_\ell$ on the uniform state over $[N_{\mathrm{loc}}]$ has squared amplitude $1/N_{\mathrm{loc}}$, so $\opnorm{P_\ell\Delta_\ell P_\ell}\le 2/N_{\mathrm{loc}}$ and $\opnorm{P_\ell\Delta_\ell Q_\ell+Q_\ell\Delta_\ell P_\ell}\le 2/\sqrt{N_{\mathrm{loc}}}$, while the order-$0$ piece has operator norm at most~$1$. Since distinct $\ell$ act on orthogonal query subspaces, the same bounds hold for the sums over $\ell\in S$. Setting $z=1/\sqrt{N_{\mathrm{loc}}}$ (so $qz\le 1/\lambda$ for large~$\lambda$), all terms of total order at least~$3$ in the $q$-query product before dividing by~$\gamma$ have combined norm bounded by the degree-$\ge 3$ tail of $(1+2z+2z^2)^q\le(1+2z)^{2q}$, which is $O(q^3/N_{\mathrm{loc}}^{3/2})$. Through order~$2$, every term involving both $i$ and $k$ maps the initial state into $\mathrm{range}(Q_i Q_k)$, whereas every remaining term appears in $A_i$ or $A_k$ with $A_\varnothing$ counted twice, which gives \cref{eq:env-pair}.

\proofstage{Contradiction} Set $\ket{g_i} = A_i(2\ket{00})$. On a singleton $S = \{i\}$, \cref{eq:env-probe} gives $\norm{A_i \ket{\xi}}^2 = (1 - \beta)|(\bra{u_i} \otimes \bra{u_i})\ket{\xi}|^2 + \negl(\lambda)$, and hence $\norm{\ket{g_i}}^2 = 1 - \beta + \negl(\lambda)$. For $i \ne k$ in $[L]$, let $(\ket{w_i}, \ket{w_k})$ be the basis dual to $(\ket{u_i}, \ket{u_k})$ and set $\ket{\xi_{ik}} = \ket{w_i} \otimes \ket{w_i} + \ket{w_k} \otimes \ket{w_k}$. Since $|\det(\ket{u_i}, \ket{u_k})| \ge 1/(2L)$, the vector $\ket{\xi_{ik}}$ has norm $O(L^2)$ and satisfies $(\bra{u_p}\otimes\bra{u_{p'}})\ket{\xi_{ik}}=\delta_{pp'}$ for $p,p'\in\{i,k\}$, so \cref{eq:env-probe} gives $r_\beta(G_{\{i,k\}},\xi_{ik}) = 2 - 4\beta$. Applying the singleton formula to $\ket{\xi_{ik}} - 2\ket{00}$ shows that $A_i\ket{\xi_{ik}} = \ket{g_i}$ and $A_k\ket{\xi_{ik}} = \ket{g_k}$ up to negligible norm, while $\norm{A_\varnothing\ket{\xi_{ik}}} = \negl(\lambda)$. By our choice of $C_0$, we apply \cref{eq:env-pair} to $\ket{\xi_{ik}}$ with error $O(q^3 L^2/(\gamma N_{\mathrm{loc}}^{3/2})) = O(q^3/L^2) \le \beta^2/\lambda$ for large~$\lambda$. Since $\norm{(I - Q_i Q_k)A_{\{i,k\}}\ket{\xi_{ik}}} \le \norm{A_{\{i,k\}}\ket{\xi_{ik}}}$, we obtain $2 - 4\beta + \negl(\lambda) \ge \norm{\ket{g_i} + \ket{g_k}}^2 - \beta/\lambda$ and hence $\operatorname{Re}\braket{g_i}{g_k} \le -\beta + \beta/\lambda$ for all $i \ne k$ and large~$\lambda$. Summing over $[L]$ gives
\[
  0 \le \Bigl\lVert\sum_{i\in[L]} \ket{g_i}\Bigr\rVert^2
  = \sum_{i\in[L]}\norm{\ket{g_i}}^2 + \sum_{i\neq k}\operatorname{Re}\braket{g_i}{g_k}
  \le L\bigl(1 - \beta + \negl(\lambda)\bigr) - L(L - 1)\beta\Bigl(1 - \frac{1}{\lambda}\Bigr),
\]
which is negative for large~$\lambda$ since $L\beta \ge \lambda^2$, a contradiction.
\end{proof}

\begin{remark}[Single-query impossibility for $|B| \ge 4$]\label{rem:environment-one}
When $|B|\ge 4$, one $\ket{o_+}$ query at $\mathrm{fl}=\ket{1}$ already suffices with $m=|X|$ and $\beta=m/d\le 1/4$. The channel discards~$X$, measures half of a Bell pair with accepting POVM element $\gamma G_S$, and outputs the other half in basis states $\ket{r_0},\ket{r_1}$ of~$B$ on acceptance (block $\gamma G_S/2$) and $\ket{f}$ on rejection. It dilates into $d\ge 4m$ and admits unconditional iO as in \cref{prop:environment-separation}. For a $2\times 2$ test matrix $M=(\xi_{ab})$ with $\ket{\xi}=\ket{v_M}=\sum_{a,b}\xi_{ab}\ket{a,b}$, the distinguisher prepares $\sum_{a,b}\xi_{ab}\ket{a}_P\ket{r_b}_B$ on a private qubit~$P$ and~$B$ together with $\ket{\Omega_d}$ on $E'$ and a $d$-dimensional reference. It makes one $\ket{o_+}$ query with control~$\ket{1}$ and $\mathrm{fl}=\ket{1}$, and accepts if $\mathrm{fl}=\ket{1}$, $P\otimes B$ projects onto $\sum_a\ket{a}_P\ket{r_a}_B/\sqrt{2}$, and $E'$ with the reference projects onto $\ket{\Omega_d}^\perp$. For any realized dilation $V$, we set $W_1(\ket{a}\otimes I_X)=\sqrt{2/\gamma}(\bra{r_a}\otimes I)V$ so that $W_1^\dagger W_1=G_S\otimes I_m$. Write $\ket{v_A}=\sum_{y,y'\in[d]}A_{yy'}\ket{y,y'}$ for an operator $A$ on~$E'$. Projecting onto $\ket{\Omega_d}^\perp$ removes the identity term in $I-VV^\dagger$, and the post-$P\otimes B$ state before that projection is $-\frac{\gamma}{2\sqrt{2d}}\ket{v_{W_1(M\otimes I_m)W_1^\dagger}}$. Its squared norm after projecting onto $\ket{\Omega_d}^\perp$ equals $\gamma^2(\beta/8)\,r_\beta(G_S,\xi)$, which yields the same contradiction as in \cref{prop:environment-separation}.
\end{remark}

\begin{proposition}[Impossibility of implementing $\mathcal{I}_{\Phi,e'}$ from a larger environment]\label{prop:environment-transfer}
Under the register sizes of \cref{prop:environment-separation}, let $e \ge e'$ be publicly computable and polynomially bounded. If $\mathbf{1}_{\{e > e'\}}|X|/d$ is non-negligible, then no algorithm given only the public parameters and polynomially many queries to $\mathcal{I}_{\Phi,e}$ can implement $\mathcal{I}_{\Phi,e'}$ on all the measurements of \cref{prop:environment-separation}, even for two queries against efficient distinguishers. For $|B| \ge 4$, the channels of \cref{rem:environment-one} give the same obstruction with one query to $\mathcal{I}_{\Phi,e'}$.
\end{proposition}

\begin{proof}
We adapt \cref{prop:environment-separation} by replacing the hidden locations with independent uniform signs on mutually orthogonal copies of the accepting block inside the larger environment~$E$, which leaves $\mathcal{I}_{\Phi,e}$ unchanged. When we expand each query to second order in $t=\sqrt{\gamma}=L^{-11/2}$, every two-index term maps into the $\ket{-}\ket{-}$ sign subspace, and this contradicts $\E_{L_\star}\norm{\sum_i \ket{g_i(L_\star)}}^2\ge 0$ by the same inner-product bound.

\proofstage{Sign-randomized orthogonal dilations} We use the ten tests and notation of \cref{prop:environment-separation} with $c_0 = 1$ for the binary measurements and $c_0 = \beta / 8$ for the channels of \cref{rem:environment-one}, along a subsequence where $2^e \ge 2d$ (since $e > e'$) and $\beta \ge \lambda^{-b}$. We set $L_0 = \min\{L,\, 2^e/m - 2\}$ and choose $L$ as in \cref{prop:environment-separation} for the polynomial bound $q \ge 1$ on queries to $\mathcal{I}_{\Phi,e}$, so $L_0 \ge 2/\beta - 2$ for large~$\lambda$.

We fix real-valued isometries $R_i : \mathbb{C}^m \to \mathbb{C}^{2^e - 2m}$ ($i \in [L_0]$) with mutually orthogonal ranges, where $\mathbb{C}^{2^e - 2m}$ corresponds to the last $2^e - 2m$ coordinates of the register $E$ of dimension $2^e$. For $S \subseteq [L_0]$ with $|S| \le 2$ and signs $\sigma_i \in \{1, -1\}$, set $H_i = R_i(\bra{u_i} \otimes I_m)$, $H = \sum_{i\in S} \sigma_i H_i$ (so $H^\dagger H = G_S \otimes I_m$, with $H = 0$ when $S = \varnothing$), $H^{(a)} = H(\ket{a}\otimes I_m) = \sum_{i\in S}\sigma_i\braket{u_i}{a}\,R_i$ for $a\in\{0,1\}$, and $t = \sqrt{\gamma}$. Decomposing $E = \mathbb{C}^{2m} \oplus \mathbb{C}^{2^e - 2m}$, we define the Stinespring dilation $V_S$ into $B \otimes E$ by
\begin{align*}
  V_S &= \ket{0}_B \otimes \begin{pmatrix}\sqrt{I - t^2 H^\dagger H} \\ 0\end{pmatrix}
        + \ket{1}_B \otimes \begin{pmatrix}0 \\ t H\end{pmatrix}
  &&\text{(binary measurement)},\\
  V_S &= \ket{f}_B \otimes \begin{pmatrix}\sqrt{1 - \tfrac{1}{2}t^2\Tr(G_S)}\,I_m \\ 0\end{pmatrix}
        + \sum_{a\in\{0,1\}} \ket{r_a}_B \otimes \begin{pmatrix}0 \\ \tfrac{t}{\sqrt{2}}\,H^{(a)}\end{pmatrix}
  &&\text{(\cref{rem:environment-one})},
\end{align*}
where $\ket{0}_B$ and $\ket{1}_B$ denote the two outcome states of $B$ in the first line, and the top block in the second line embeds into the first $m$ coordinates of $\mathbb{C}^{2m}$. By \cref{lem:ideal-coupling}(iii), left-multiplying $E$ by a Haar-random unitary $L_\star$ realizes $\mathcal{I}_{\Phi,e}$ identically for every choice of signs and embeddings.

We purify independent uniform signs $\sigma_i$ for all $i \in [L_0]$ using sign qubits initialized in $\ket{+}$, let $P_i = \ket{+}\!\bra{+}$ project the $i$-th sign qubit onto $\ket{+}$, and set $Q_i = I - P_i$. For each fixed $L_\star$, the purified implementation and distinguisher map $\ket{\xi}$ linearly to an $L_\star$-dependent subnormalized accepting vector $\ket{\varphi_S(\xi, L_\star)}$, with all operations outside the ideal queries independent of~$S$. As in \cref{app:conv-haar}, we equip $L_\star$-dependent vectors with the Haar-averaged inner product $\E_{L_\star}\braket{\varphi(L_\star)}{\varphi'(L_\star)}$ and root-mean-square norm $(\E_{L_\star}\norm{\ket{\varphi(L_\star)}}^2)^{1/2}$.

\proofstage{Order-$2$ expansion in $t$} Before dividing by $\gamma\sqrt{c_0}=t^2\sqrt{c_0}$, we apply $\sqrt{1-x}=1-x/2+O(x^2)$ to obtain
\begin{align*}
  \sqrt{I - t^2 H^\dagger H} &= I - \tfrac{1}{2}t^2 H^\dagger H + O(t^4), \\
  \sqrt{1 - \tfrac{1}{2}t^2\Tr(G_S)}\,I_m &= I_m - \tfrac{1}{4}t^2\sum_{a\in\{0,1\}}(\bra{a}\otimes I_m)H^\dagger H(\ket{a}\otimes I_m) + O(t^4).
\end{align*}
Substituting these expansions into \cref{eq:flag} expresses each query through order~$2$ as a sum of constant, linear, and homogeneous quadratic terms in the real-valued matrix~$H$. Since $\opnorm{H}\le\sqrt{2}$, the first three $t$-derivatives of each query operator have $O(1)$ operator norm near $t=0$, so the product rule and unitarity bound the order-$\ge 3$ remainder by $O(q^3 t^3)$ uniformly over all signs $\sigma_i$ and~$L_\star$.

\proofstage{Contradiction} For $S = \{i, k\}$, every term through order~$2$ that involves both $i$ and $k$ carries the factor $\sigma_i \sigma_k$ and maps $\ket{+}^{\otimes L_0}$ into $\mathrm{range}(Q_i Q_k)$. Projecting out $Q_i Q_k$ establishes \cref{eq:env-pair} with operator-norm error $O(q^3 t / \sqrt{c_0})$. On $\ket{\xi_{ik}}$ (of norm $O(L^2)$), this error is $O(q^3 L^{-7/2}/\sqrt{c_0}) \le \beta^2/\lambda$ for large~$\lambda$ by our choice of $C_0$. By the ten tests and dual vectors of \cref{prop:environment-separation}, we obtain $L_\star$-dependent vectors $\{\ket{g_i(L_\star)}\}_{i\in[L_0]}$ satisfying $\E_{L_\star}\norm{\ket{g_i(L_\star)}}^2 = 1 - \beta + \negl(\lambda)$ and $\E_{L_\star}\operatorname{Re}\braket{g_i(L_\star)}{g_k(L_\star)} \le -\beta + \beta/\lambda$ for all $i \ne k$ and large~$\lambda$. Summing over $[L_0]$ gives
\[
  0 \le \E_{L_\star}\Bigl\lVert\sum_{i\in[L_0]} \ket{g_i(L_\star)}\Bigr\rVert^2
  \le L_0\bigl(1 - \beta + \negl(\lambda)\bigr) - L_0(L_0 - 1)\beta\Bigl(1 - \frac{1}{\lambda}\Bigr),
\]
which is negative for large~$\lambda$ because $1/(L_0 - 1) \le \beta/(2 - 3\beta) \le 4\beta/5 < \beta(1 - 1/\lambda)$, a contradiction.
\end{proof}

\begin{corollary}[Environment-size lower bound for our obfuscator]\label{cor:env-our-obf}
Under the hypotheses of \cref{thm:main}, whenever $|X|/d$ is non-negligible and the public resource bounds cover the family of \cref{prop:environment-separation}, no quantum polynomial-time algorithm can implement $\mathcal{I}_{\Phi,e'}$ across all channels in that family from programs produced by our obfuscator.
\end{corollary}

\begin{proof}
Our obfuscator's prescribed environment dimension $2^e$ grows superpolynomially faster than $|X|$, so $e > e'$ along the subsequence on which $|X|/d$ is non-negligible. Composing any such algorithm with $\mathsf{Sim}$ of \cref{thm:sim-ideal} would implement $\mathcal{I}_{\Phi,e'}$ from $\mathcal{I}_{\Phi,e}$ on that family and contradict \cref{prop:environment-transfer}. Only this corollary invokes a computational assumption.
\end{proof}

\begin{remark}[Plain-model iO for the binary measurement family]\label{rem:env-width}
At $n_X=\lambda+1$ and $n_B=1$, plain-model iO for the measurements of \cref{prop:environment-separation} is equivalent to plain-model iO for the circuit classes of \cref{prop:plain-width}. Discarding the $\lambda$ unused input qubits reduces each measurement to a one-qubit measurement with efficiently computable Choi entries without changing diamond distances, which gives the forward implication by \cref{prop:plain-width}. Conversely, on a singleton $S=\{2^{j-a}\}$ ($1\le a\le 11$, $j\ge 11$) with first input $\ket{1}$ and remaining qubits $\ket{0}$, evaluation accepts with probability $\gamma\bra{1}G_{\{2^{j-a}\}}\ket{1}=2^{-11j-2a-1}$, which attains every integer exponent $k\ge 144$ with $\gamma=O(2^{-k})$ since $\gcd(2,11)=1$. Bias~$0$ is realized by $S=\varnothing$ ($j=1$), and the finitely many biases with $k<144$ are stored explicitly in the public string since they remain at constant distance from all others. Since $\gamma=O(2^{-k})$ ensures that negligibly close distinct biases correspond to POVM elements of negligible norm, plain-model iO for this measurement family implies plain-model iO for the biased-coin samplers of \cref{prop:plain-width}(ii).
\end{remark}

\section{Obfuscation with a small quantum state}\label{app:shortstate}

We first prove \cref{qs:thm:lower}. To prove \cref{qs:thm:upper}, we construct the obfuscated channel and prove correctness (\cref{qs:app:construction}), bound the effect of dropping the conjugate branch (\cref{qs:app:branch}), and establish simulation-based security and extension to nearby channels (\cref{qs:app:sim,qs:lem:ht-impl}).

\begin{proof}[Proof of \cref{qs:thm:lower}]
We first verify \cref{qs:eq:pauli}. Both sides are linear in $M$ and factor across qubits on tensor products of Pauli operators, while on a single qubit $\tfrac14(M+XMX-YMY+ZMZ)$ equals $\tfrac12 M$ for $M\in\{I,X,Z\}$ and $-\tfrac12 Y=\tfrac12 Y^{\top}$ for $M=Y$.

\proofstage{Proof of~(i)} Fix the classical component $K$ of an obfuscation of the circuit $D$ preparing $\ket{\psi}=\ket{\psi_{b,k}}$, and set $P=\ket{\psi}\!\bra{\psi}$. Since $|X|=1$, the single-evaluation channel $\Psi=\Psi_{D,K}$ maps $S$ to $B\otimes S$, and we set $\delta_K=\norm{\Psi(\tau_K)-P\otimes\tau_K}_1$. Purifying measurements and random bits with clean ancillas yields a unitary $Q_K$ dilating $\Psi$. As in the proof of \cref{prop:separation}(i), the complex conjugate $\overline{\mathsf{Eval}}$ runs on the same real-valued classical oracles with unitary $\overline{Q_K}$ and implements $\overline{\Psi}(\rho)=\overline{\Psi(\overline{\rho})}$.

As shown in \cref{fig:shortstate-threshold}(a), the adversary runs $\mathsf{Eval}$ on $S$ to obtain $B_1$, applies a uniformly random $s$-qubit Pauli $\Sigma$ to~$S$, and runs $\overline{\mathsf{Eval}}$ on $S$ to obtain $B_2$. It then runs a swap test on $B_1,B_2$ and flips the outcome whenever $y(\Sigma)$ is odd. Write $\Psi_B$ and $\overline{\Psi}_B$ for $\Psi$ and $\overline{\Psi}$ followed by tracing out~$S$. Since a swap test accepts $\rho$ with probability $\tfrac12(1+\Tr[\Swap\,\rho])$, any state $\omega$ on $B_1\otimes S$ after the first evaluation yields acceptance probability
\[
  a(\omega)=\frac12+\frac12\cdot4^{-s}\sum_{\Sigma}(-1)^{y(\Sigma)}\Tr\Bigl[\Swap\,\bigl(\id\otimes\overline{\Psi}_B\bigr)\bigl((I\otimes\Sigma)\,\omega\,(I\otimes\Sigma)\bigr)\Bigr].
\]
At $\omega=P\otimes\tau_K$, we combine \cref{qs:eq:pauli}, $\Tr[\Swap\,(M\otimes M')]=\Tr[MM']$, and Hermiticity of $\tau_K$ (so $\overline{\Psi}_B(\tau_K^{\top})=\overline{\Psi}_B(\overline{\tau_K})=\overline{\Psi_B(\tau_K)}$) to obtain
\[
  a(P\otimes\tau_K)
  = \frac12 + 2^{-s-1}\Tr\bigl[\Swap\,(P\otimes\overline{\Psi}_B(\tau_K^{\top}))\bigr]
  = \frac12 + 2^{-s-1}\Tr\bigl[P\,\overline{\Psi_B(\tau_K)}\bigr].
\]
Since $\Delta=\overline{\Psi_B(\tau_K)}-\overline{P}$ is traceless and Hermitian with $\norm{\Delta}_1\le\delta_K$, we have $|\Tr[P\Delta]|\le\tfrac12\delta_K$, while $|a(\Psi(\tau_K))-a(P\otimes\tau_K)|\le\tfrac12\delta_K$ because $a(\omega)$ is a measurement probability. Since $|\braket{\psi_{b,k}}{\overline{\psi_{b,k}}}|^2=1-b$ by \cref{eq:phasestates}, the triangle inequality gives
\[
  \Bigl|a\bigl(\Psi(\tau_K)\bigr) - \bigl(\tfrac12 + (1-b)\,2^{-s-1}\bigr)\Bigr|
  \le \bigl|a(\Psi(\tau_K)) - a(P\otimes\tau_K)\bigr| + 2^{-s-1}\bigl|\Tr[P\Delta]\bigr|
  \le \bigl(\tfrac12 + 2^{-s-2}\bigr)\delta_K \le \tfrac34\,\delta_K.
\]
Averaging over $K$ proves~(i).

\proofstage{Proof of~(ii)} Let $\mathsf{Sim}'$ be the simulator, and let $D_{b,k}$ prepare $\ket{\psi_{b,k}}$ with ideal functionality $\mathcal{O}_{\psi_{b,k}}$. Let $a_{b,k}$ and $a'_{b,k}$ denote the acceptance probabilities of the adversary of~(i) on the real obfuscation and on $\mathsf{Sim}'$ querying $\mathcal{O}_{\psi_{b,k}}$. We apply correctness and~(i) to worst-case sequences of keys~$k$ to obtain $\epsilon_1=\negl(\lambda)$ with $a_{0,k}\ge\tfrac12+2^{-s-1}-\epsilon_1$ and $a_{1,k}\le\tfrac12+\epsilon_1$ for all~$k$. Simulation-based security gives $\epsilon_2=\negl(\lambda)$ with $|a_{b,k}-a'_{b,k}|\le\epsilon_2$ for all $b$ and~$k$. Since all $D_{b,k}$ share the same circuit parameters, the composition of $\mathsf{Sim}'$ with the adversary lies in $\mathcal{X}$ and does not depend on $(b,k)$. Hence \cref{prop:separation}(ii) gives $|\E_k a'_{0,k}-\E_k a'_{1,k}|\le\epsilon_3=\negl(\lambda)$ for uniform~$k$. By the triangle inequality, we obtain
\[
  2^{-s-1} - 2\epsilon_1
  \le \E_k[a_{0,k} - a_{1,k}]
  \le \E_k\bigl|a_{0,k} - a'_{0,k}\bigr| + \bigl|\E_k a'_{0,k} - \E_k a'_{1,k}\bigr| + \E_k\bigl|a'_{1,k} - a_{1,k}\bigr|
  \le 2\epsilon_2 + \epsilon_3.
\]
Thus $2^{-s(\lambda)}\le 4\epsilon_1+4\epsilon_2+2\epsilon_3=\negl(\lambda)$ and $s(\lambda)=\omega(\log\lambda)$.
\end{proof}

\subsection{Construction and correctness}\label{qs:app:construction}

Set $e' = \max\{e, \lambda + w_{\mathrm{HT}} - n_B\}$, and let $E'$ be the $e'$-qubit environment obtained by adjoining $e' - e$ clean qubits to~$E$. We identify $B \otimes E' = X \otimes A'$, where $A'$ consists of $A$ together with those $e' - e$ clean qubits so that $\ket{0}_{A'} = \ket{0}_A \otimes \ket{0^{e'-e}}$, and define the real isometry $I_X \otimes \ket{0}_{A'} : X \to B \otimes E'$. We fix publicly computable polynomial circuit bounds for $D^\circ$ depending only on $\lambda$ and the circuit parameters of~$D$. These bounds account for $S$, the $e' - e$ clean qubits, a discarded outcome qubit, and environment padding as in \cref{sec:chan-to-unitary}, and we let $e^\circ$ denote the resulting prescribed environment qubit count of~$D^\circ$.

Let $E_0$ hold the outcome qubit together with the remaining padding and work registers so that $E'\otimes E_0$ has $e^\circ$ qubits. Let $c_0$ and $c_1$ be the computational-basis strings of $E_0$ that are all zero and that have only the outcome bit set, respectively. We choose a qubit ordering identifying $S \otimes B \otimes E' \otimes E_0 = S \otimes X \otimes A' \otimes E_0$ so that the input embedding of $D^\circ$ is the real isometry $I_{SX} \otimes \ket{0}_{A'} \otimes \ket{c_0}$. For any channel $\Phi : X \to B$ and any Stinespring dilation $V : X \to B \otimes E'$ of $\Phi$, define
\[
  W_{\kappa,V}
  = P_\kappa \otimes V \otimes \ket{c_0} + (I - P_\kappa) \otimes I_X \otimes \ket{0}_{A'} \otimes \ket{c_1}.
\]
Its two terms act on orthogonal subspaces of $S$, and tracing out $E_0$ eliminates cross terms. Hence $W_{\kappa,V}$ dilates the channel that applies $\Phi$ on the first outcome of $\{P_\kappa, I - P_\kappa\}$ and the fixed channel $\rho \mapsto \Tr_{E'}[\rho \otimes \ket{0}\!\bra{0}_{A'}] = \Tr_E[\rho \otimes \ket{0}\!\bra{0}_A]$ on the second; in particular, at $\Phi = \Phi_D$, $W_{\kappa,V}$ dilates $D^\circ$. The circuit $D^\circ$ implements $\{P_\kappa, I - P_\kappa\}$ coherently by uncomputing the Clifford circuit preparing $\ket{\phi_\kappa}$ in \cref{qs:eq:state}, recording in the outcome qubit whether $S$ is in $\ket{0^s}$ while uncomputing ancilla registers, and reapplying that Clifford circuit. Padding $V_D$ with clean qubits yields a polynomial-size circuit as in \cref{def:circuits}.

\begin{proof}[Proof of \cref{qs:thm:upper}(i)]
On input $\ket{\phi_\kappa}$, the measurement produces the first outcome with certainty. Thus $D^\circ$ returns $\ket{\phi_\kappa}$ and applies $\Phi_D$ to $X$, even when $X$ is entangled with a reference. Let $p_{D^\circ} = \poly(\lambda,|D^\circ|)$ be the polynomial factor of \cref{thm:main} for $D^\circ$. Appending a fixed state does not increase diamond distance, so for every choice of obfuscator randomness the error is at most $p_{D^\circ}\,2^{-\lambda/2} \le \poly(\lambda,|D|)\,2^{-\lambda/2}$. When distinct seeds yield the same classical component $K$, the conditional state $\tau_K$ is a mixture of the states $\ket{\phi_\kappa}$, and \cref{qs:def:obfuscator}(1) follows by convexity.
\end{proof}

\subsection{The conjugate branch}\label{qs:app:branch}

We next show that the simulator can drop the conjugate branch, since $\overline{P_\kappa}$ has small overlap with one copy of $\ket{\phi_\kappa}$ under a uniform seed~$\kappa$.

Set $G_1 = G(V \otimes \ket{c_0})$ and $G_0 = G(I_X \otimes \ket{0}_{A'} \otimes \ket{c_1})$, both defined with input embedding $I_X \otimes \ket{0}_{A'} \otimes \ket{c_0}$ in \cref{eq:flag}, so $G_0$ is real-valued and independent of~$D$. Since $P_\kappa(I - P_\kappa) = 0$, we have $G(W_{\kappa,V}) = P_\kappa \otimes G_1 + (I - P_\kappa) \otimes G_0$. Let $P_\pm = \ket{o_\pm}\!\bra{o_\pm}$ act on the simulator's internal real-representation qubit~$o$, separate from~$S$. Then the real representation $R_\kappa$ and its counterpart $R^0_\kappa$ without the conjugate branch are
\begin{equation}
\begin{aligned}
  R^0_\kappa &= I_{oS} \otimes G_0 + P_+ \otimes P_\kappa \otimes (G_1 - G_0), \\
  R_\kappa &= \mathcal{R}\bigl(G(W_{\kappa,V})\bigr)
            = R^0_\kappa + P_- \otimes \overline{P_\kappa} \otimes (\overline{G_1} - G_0).
\end{aligned}
\label{qs:eq:R}
\end{equation}

\begin{lemma}[Eliminating the conjugate branch]\label{qs:lem:branch}
Let $G_0, G_1$ be any fixed Hermitian unitaries with $G_0$ real-valued. For each seed $\kappa$, let $\ket{\phi_\kappa}$ be the $s$-qubit stabilizer state of \cref{qs:eq:state}, set $P_\kappa = \ket{\phi_\kappa}\!\bra{\phi_\kappa}$, and define $R_\kappa$ and $R^0_\kappa$ by \cref{qs:eq:R}. Suppose an algorithm begins with one copy of $\ket{\phi_\kappa}$ for a uniformly random seed $\kappa$, together with an arbitrary $\kappa$-independent state, and makes at most $q$ controlled calls to $R_\kappa$, with all intermediate operations and the final measurement independent of~$\kappa$. Replacing every controlled call to $R_\kappa$ by a controlled call to $R^0_\kappa$ changes its average acceptance probability by at most $12q^2 / d$, where $d = 2^s$.
\end{lemma}

\begin{proof}
We purify the uniform seed $\kappa$ so that the initial state lies in a $d$-dimensional subspace with projector $\Pi_{\mathrm{seed}}$. Using the second moment of $P_\kappa$, we bound the $O(q^2/d)$ state difference inside $\mathrm{range}(\Pi_{\mathrm{seed}})$ and the $O(q/\sqrt{d})$ amplitude on its orthogonal complement, which affects acceptance only quadratically because the final measurement commutes with $\Pi_{\mathrm{seed}}$.

\proofstage{Second moment of the stabilizer phase-state ensemble} Writing $z_u = i^{F_\kappa(u)}$, Zhang et al.\ (Proposition~1 of~\cite{ZQYXEZ25})\footnote{In the notation of Proposition~1 of~\cite{ZQYXEZ25}, their state $U^\dagger\ket{b}$ translates to our parameters by $a_j = 2b_j - A_{jj} \pmod{4}$ and $b_{jk} = A_{jk}$.} establish the second-moment identity
\[
  \E_\kappa\bigl[z_u z_v \overline{z_x z_y}\bigr]
  = \mathbf{1}\bigl\{\{u,v\} = \{x,y\} \text{ as multisets}\bigr\}.
\]

\proofstage{Purifying the seed and projecting onto $\mathrm{range}(\Pi_{\mathrm{seed}})$} Let $M_{\mathrm{seed}}$ be the number of seeds $\kappa$. In a private seed register, the vectors
\[
  \ket{\chi_u} = M_{\mathrm{seed}}^{-1/2}\sum_\kappa z_u \ket{\kappa}
  \qquad (u \in \{0,1\}^s)
\]
are orthonormal by the second-moment identity at $v = y$. Let $\Pi_{\mathrm{seed}}$ project onto $\operatorname{span}\{\ket{\chi_u}\}$ and act as the identity on all other registers; the purified initial state $d^{-1/2}\sum_u \ket{\chi_u}\ket{u}$ lies in $\mathrm{range}(\Pi_{\mathrm{seed}})$. Define
\[
  \widetilde{P} = \sum_\kappa \ket{\kappa}\!\bra{\kappa} \otimes P_\kappa,
  \qquad
  \widetilde{N} = \sum_\kappa \ket{\kappa}\!\bra{\kappa} \otimes \overline{P_\kappa},
\]
together with $\ket{\Omega} = d^{-1/2}\sum_u \ket{u,u}$ and $\Pi_= = \sum_u \ket{u,u}\!\bra{u,u}$. Since the $(u,x),(v,y)$ entry of $\Pi_{\mathrm{seed}}\widetilde{P}\Pi_{\mathrm{seed}}$ in the basis $\{\ket{\chi_u}\ket{x}\}$ is $d^{-1}\E_\kappa[\overline{z_u} z_v z_x \overline{z_y}]$, the second-moment identity gives
\begin{equation}
  \Pi_{\mathrm{seed}}\widetilde{P}\Pi_{\mathrm{seed}} = \frac{I + d\ket{\Omega}\!\bra{\Omega} - \Pi_=}{d},
  \qquad
  \Pi_{\mathrm{seed}}\widetilde{N}\Pi_{\mathrm{seed}} = \frac{I + \Swap - \Pi_=}{d}.
  \label{qs:eq:fourier}
\end{equation}
Since $Q_P = \Pi_{\mathrm{seed}}\widetilde{P}\Pi_{\mathrm{seed}}$ acts as $\ket{\Omega}\!\bra{\Omega}$ on the diagonal subspace and as $I/d$ on its complement, its spectrum lies in $\{0, 1/d, 1\}$. Therefore
\[
  \opnorm{(I - \Pi_{\mathrm{seed}})\widetilde{P}\Pi_{\mathrm{seed}}}^2 = \opnorm{Q_P - Q_P^2} \le \frac{1}{d},
  \qquad
  \opnorm{\widetilde{N}\Pi_{\mathrm{seed}}}^2 = \opnorm{\Pi_{\mathrm{seed}}\widetilde{N}\Pi_{\mathrm{seed}}} \le \frac{2}{d}.
\]

\proofstage{Query norms and induction} Let $U$ and $U_0$ denote the controlled calls to $R_\kappa$ and $R^0_\kappa$ from \cref{qs:eq:R}, conditioned coherently on the purified seed register. Since $G_0$ is independent of $\kappa$, the two correction terms in \cref{qs:eq:R} act on the orthogonal states $\ket{o_+}$ and $\ket{o_-}$ of register~$o$, and each difference of unitaries has operator norm at most~$2$, we obtain
\[
  \opnorm{(I - \Pi_{\mathrm{seed}})U\Pi_{\mathrm{seed}}} \le \sqrt{\frac{8}{d}},
  \qquad
  \opnorm{(I - \Pi_{\mathrm{seed}})U_0 \Pi_{\mathrm{seed}}} \le \sqrt{\frac{4}{d}},
  \qquad
  \opnorm{\Pi_{\mathrm{seed}}(U - U_0)\Pi_{\mathrm{seed}}} \le \frac{4}{d},
\]
with the same bounds for the adjoint off-diagonal blocks by Hermiticity.

After we purify the algorithm and pad unused calls with control $\ket{0}$, all intervening unitaries commute with~$\Pi_{\mathrm{seed}}$. Let $\ket{\psi_j}$ and $\ket{\psi^0_j}$ be the states after $j$ queries under $U$ and $U_0$, respectively. By induction on~$j$, we have $\norm{(I - \Pi_{\mathrm{seed}})\ket{\psi_j}} \le j\sqrt{8/d}$ and $\norm{(I - \Pi_{\mathrm{seed}})\ket{\psi^0_j}} \le j\sqrt{4/d}$. Setting $\Delta_j = \norm{\Pi_{\mathrm{seed}}(\ket{\psi_j} - \ket{\psi^0_j})}$ and bounding both the difference inside $\mathrm{range}(\Pi_{\mathrm{seed}})$ and the two off-diagonal amplitudes returning to $\mathrm{range}(\Pi_{\mathrm{seed}})$ gives
\[
  \Delta_{j+1} \le \Delta_j + \frac{4}{d} + \frac{12j}{d},
  \qquad
  \Delta_q \le \frac{6q^2 - 2q}{d}.
\]
The acceptance projector minus $I/2$ commutes with $\Pi_{\mathrm{seed}}$ and has operator norm at most $1/2$. On $\mathrm{range}(\Pi_{\mathrm{seed}})$ its expectation changes by at most $\Delta_q$, while on the orthogonal complement the two states contribute at most half the sum of their squared norms, which is at most $(8 + 4)q^2 / (2d) = 6q^2 / d$. Hence the acceptance probability changes by at most $\Delta_q + 6q^2/d \le 12q^2/d$.
\end{proof}

\subsection{Simulation-based security and nearby channels}\label{qs:app:sim}

\begin{proof}[Proof of \cref{qs:thm:upper}(ii) and~(iii)]
Write $\Phi$ for the target channel, either $\Phi_D$ or a channel at negligible diamond distance $\delta = \dnorm{\Phi - \Phi_D}$. The simulator samples $\kappa$ and outputs $\ket{\phi_\kappa}$, the circuit parameters of~$D$, and the public string of $\mathsf{Sim}$ (\cref{thm:sim-ideal}) for the circuit parameters of~$D^\circ$. It then runs $\mathsf{Sim}$ and answers each ideal query with a controlled call to $R^0_\kappa$: we coherently test $P_+ \otimes P_\kappa$ using the Clifford circuit for $\ket{\phi_\kappa}$ in \cref{qs:eq:state}, apply controlled $G_1$ or $G_0$, and uncompute the test.

Fix $D$ and an adversary $\mathcal{A} \in \mathcal{X}$ making $q = \poly(\lambda)$ queries. We pass from the real obfuscation to the simulator in four steps:
\begin{enumerate}[label=(\arabic*),leftmargin=1.8em]
\item Replace the classical obfuscation of $D^\circ$ by $\mathsf{Sim}$ querying $\mathcal{I}_{\Phi_{D^\circ}, e^\circ}$. By \cref{thm:sim-ideal}, since a reduction can fix a worst-case seed $\kappa$ in classical advice and prepare $\ket{\phi_\kappa}$ locally, the average distinguishing loss is negligible.
\item Replace $\Phi_D$ by $\Phi$ on the first measurement outcome of $D^\circ$ inside the ideal functionality. The difference of the two channels applies $P_\kappa$ to $S$ and $\Phi - \Phi_D$ to $X$, so their diamond distance is at most $\delta$. Since $\mathsf{Sim}$ makes at most $2q$ ideal queries, \cref{lem:ideal-linear} bounds this step by $16q^2\delta = \negl(\lambda)$ for each~$\kappa$.
\item Replace the Haar-random dilation of the modified channel of $D^\circ$ by $W_{\kappa,V}$, for any $\kappa$-independent Stinespring dilation $V : X \to B \otimes E'$ of $\Phi$. By \cref{lem:sim-model}, this step incurs zero error for each fixed~$\kappa$.
\item Replace the at most $2q$ controlled queries to $R_\kappa$ by controlled calls to $R^0_\kappa$. Since all dependence on $\kappa$ now appears only in $\ket{\phi_\kappa}$ and these queries, we apply \cref{qs:lem:branch} for each fixed $V$ and average over $V$ to bound this step by $48q^2 / d = \negl(\lambda)$.
\end{enumerate}

It remains to implement a controlled call to $G_1$ from $\mathcal{I}^+_{\Phi,e}$ in~(ii) and from $\mathsf{Ideal}_{\lambda,p,\Phi}$ in~(iii).

For~(ii), take $V$ to be the dilation of $\mathcal{I}^+_{\Phi,e}$ padded with $e' - e$ clean qubits to match $E'$. By \cref{eq:flag}, $G_1$ acts as the query unitary of $\mathcal{I}^+_{\Phi,e}$ when all added qubits and $E_0$ are in state $\ket{0\dots 0}\ket{c_0}$ and as $I$ otherwise, so a controlled call to $G_1$ uses one controlled call to $\mathcal{I}^+_{\Phi,e}$. Efficient simulation of $\mathcal{I}^+_{\Phi,e}$ (\cref{def:sim-security}(1)) follows by restricting the implementation of $\mathcal{I}_{\Phi,e}$ in \cref{sec:ideal-functionality} to the $\ket{o_+}$ branch.

For~(iii), let $W$ be the $(\lambda + w_{\mathrm{HT}})$-qubit unitary extension of $\mathsf{Ideal}_{\lambda,p,\Phi}$, and pad $W$ with $e' - (\lambda + w_{\mathrm{HT}} - n_B)$ work qubits. We fix unitaries $\Pi_{\mathrm{in}}$ and $\Pi_{\mathrm{out}}$ built from qubit permutations and $X$ gates so that $\Pi_{\mathrm{in}}(\ket{x}\ket{0}_{A'}) = \ket{1^{\lambda+w_{\mathrm{HT}}-n_X}}\ket{x}\ket{0\dots 0}$ and $\Pi_{\mathrm{out}}$ places the last $n_B$ qubits of $W$ on $B$. For any unit-modulus phase $\varphi$, we set $T_W = \Pi_{\mathrm{out}}(\varphi W \otimes I)\Pi_{\mathrm{in}}$ to obtain an isometry $V = T_W(I_X \otimes \ket{0}_{A'})$ dilating $\Phi$. Moreover, we obtain $G_1$ by conjugating the $X$ gate on $\mathrm{fl}$ controlled on $A' \otimes E_0$ being in $\ket{0}_{A'}\ket{c_0}$ with $T_W \otimes I_{E_0}$ controlled on $\mathrm{fl}=\ket{1}$.

Since $\mathsf{Ideal}_{\lambda,p,\Phi}$ answers only uncontrolled calls to $W$ and $W^\dagger$, we add controls using the eigenstate-ancilla construction of~\cite{SMM09} and Proposition~2.8(1),(3) of~\cite{TW25}. Across all queries, the simulator maintains one maximally mixed $(\lambda + w_{\mathrm{HT}})$-qubit ancilla, viewed as a random eigenstate of $W$ with eigenvalue~$\xi$. Controlled swaps route $W$ or $W^\dagger$ to the target register on the control-$\ket{1}$ branch and to the ancilla on the control-$\ket{0}$ branch. This leaves the eigenstate unentangled and realizes controlled $\varphi W$ and $(\varphi W)^\dagger$ up to a global phase with $\varphi = \xi^{-1}$. We apply one inverse call and one forward call in that fixed order, controlled on the conjunction of the external control, the $P_+ \otimes P_\kappa$ test, and $\mathrm{fl}$. This realizes controlled $G_1$ with a single $\kappa$-independent phase $\varphi = \xi^{-1}$ shared across all calls, and \cref{qs:lem:ht-impl} completes the proof.
\end{proof}

It remains to verify \cref{def:sim-security}(1) for $\mathsf{Ideal}_{\lambda,p,\Phi}$ and extend simulation to channels close to $\Phi_D$.

\begin{lemma}[Efficient implementation of $\mathsf{Ideal}_{\lambda,p,\Phi}$]\label{qs:lem:ht-impl}
Let $D$ be a circuit (\cref{def:circuits}) with $n_X$ input qubits and $n_B$ output qubits, and let $p = (n_X, n_B, w_{\mathrm{HT}}, s_{\mathrm{HT}})$ with publicly computable $w_{\mathrm{HT}} = \poly(\lambda)$ satisfying $w_{\mathrm{HT}} \ge n_X + 2n_B$. There is a quantum polynomial-time algorithm that, given $(1^\lambda, D)$, simulates $\mathsf{Ideal}_{\lambda,p,\Phi_D}$ across any polynomial number of adaptive forward and inverse queries to its unitary extension $W$ with negligible distinguishing error (\cref{def:sim-security}(1)), with no prior query bound. More generally, for any channel $\Phi$ at diamond distance $\epsilon = \dnorm{\Phi - \Phi_D}$ and any $q = \poly(\lambda)$, any $q$-query algorithm distinguishes this implementation from $\mathsf{Ideal}_{\lambda,p,\Phi}$ with advantage at most $4q^2\epsilon + \negl(\lambda)$.
\end{lemma}

\begin{proof}
We simulate $G(V)$ for a Haar-random Stinespring dilation $V$ of $\Phi_D$ by path recording (\cref{prop:converse}(i)), together with an independent Haar-random unitary $M$ implemented by exact stateful simulation of Haar-random unitaries~\cite{GY25,FLMNW26}. Whenever the overlap $\delta_{\mathrm{ov}} = \opnorm{\bra{1^{\lambda+w_{\mathrm{HT}}-n_X}} M V}$ satisfies $\delta_{\mathrm{ov}} < 1$, we construct a unitary extension $W_0$ of $MV$ that lies within operator norm $O(\delta_{\mathrm{ov}})$ of conjugating $G(MV)$ by input-projector flag flips. Then $W = M^\dagger W_0$ is a uniformly random unitary extension of $V$ that our query operator approximates within $O(\delta_{\mathrm{ov}})$. A net bound shows that $\delta_{\mathrm{ov}}$ is exponentially small except with negligible probability, and \cref{lem:ideal-linear} extends the bound to channels within diamond distance~$\epsilon$.

\proofstage{Setup and oracle construction} Set $h = 2^{\lambda+w_{\mathrm{HT}}}$ and $e_{\mathrm{HT}} = \lambda + w_{\mathrm{HT}} - n_B$. We identify $\mathbb{C}^h$ with $B \otimes E_{\mathrm{HT}}$ (placing $B$ on the last $n_B$ qubits) and with $(\mathbb{C}^2)^{\otimes(\lambda+w_{\mathrm{HT}}-n_X)} \otimes X$ (placing $X$ on the last $n_X$ qubits). Writing $\ket{1^{\lambda+w_{\mathrm{HT}}-n_X}}$ for the input embedding $\ket{x} \mapsto \ket{1^{\lambda+w_{\mathrm{HT}}-n_X}}\ket{x}$ (omitting $I_X$), define
\[
  P_{\mathrm{HT}} = \ket{1^{\lambda+w_{\mathrm{HT}}-n_X}}\!\bra{1^{\lambda+w_{\mathrm{HT}}-n_X}} \otimes I_X.
\]
Since $w_{\mathrm{HT}} \ge n_X + 2n_B$, we have $2^{e_{\mathrm{HT}}} \ge 2^\lambda |X||B|$. We apply \cref{prop:converse}(i) at environment size $e_{\mathrm{HT}}$ to $K = D$, for which $\delta_K = 0$, and restrict to $\ket{o_+}$ and control $\ket{1}$. Conjugating the $\mathrm{fl}=\ket{0}$ block by the fixed unitary of qubit permutations and $X$ gates mapping $\ket{x}\ket{0\dots 0}$ to $\ket{1^{\lambda+w_{\mathrm{HT}}-n_X}}\ket{x}$ implements $G(V)$ (with input embedding $\ket{1^{\lambda+w_{\mathrm{HT}}-n_X}}$) for a Haar-random Stinespring dilation $V : X \to \mathbb{C}^h$ within negligible error.

We pair $G(V)$ with an independent stateful simulation of Haar-random unitaries~\cite{GY25,FLMNW26} for $M \in U(h)$, and first analyze truly Haar-random $V$ and~$M$. Set $V_M = MV$ and define
\begin{align*}
  U_P &= X_{\mathrm{fl}} \otimes P_{\mathrm{HT}} + I_{\mathrm{fl}} \otimes (I - P_{\mathrm{HT}}), \\
  T_{\mathrm{fl}} &= \ket{1}_{\mathrm{fl}} \otimes I_h, \\
  G(V_M) &= \diag(I, M)\,G(V)\,\diag(I, M^\dagger).
\end{align*}
The algorithm initializes a fresh flag qubit in $\ket{1}$ and answers forward and inverse calls using
\[
  \widehat{W} = (I_{\mathrm{fl}} \otimes M^\dagger)\,U_P\,G(V_M)\,U_P,
  \qquad
  \widehat{W}^\dagger = U_P\,G(V_M)\,U_P\,(I_{\mathrm{fl}} \otimes M).
\]

\proofstage{Coupling to a random unitary extension $W$} Set $\delta_{\mathrm{ov}} = \opnorm{\bra{1^{\lambda+w_{\mathrm{HT}}-n_X}} V_M} = \opnorm{P_{\mathrm{HT}} V_M}$. On the event $\delta_{\mathrm{ov}} < 1$, we obtain an isometry $Y = (I - P_{\mathrm{HT}})\,V_M\,(I - V_M^\dagger P_{\mathrm{HT}} V_M)^{-1/2}$ by normalizing $(I - P_{\mathrm{HT}})V_M$; it satisfies $Y^\dagger Y = I$, $P_{\mathrm{HT}} Y = 0$, $Y^\dagger V_M = (I - V_M^\dagger P_{\mathrm{HT}} V_M)^{1/2} \ge 0$, and $\opnorm{Y - V_M} \le \sqrt{2}\,\delta_{\mathrm{ov}}$. Let $R_Y$ swap $\ket{1^{\lambda+w_{\mathrm{HT}}-n_X}}\ket{x}$ with $Y\ket{x}$ and act as $I$ on $(\mathrm{range}(P_{\mathrm{HT}}) \oplus \mathrm{range}(Y))^\perp$, so $U_P G(Y) U_P T_{\mathrm{fl}} = T_{\mathrm{fl}} R_Y$. In an orthonormal eigenbasis $\{\ket{v_i}\}$ of $Y^\dagger V_M$, the vectors $P_{\mathrm{HT}} V_M\ket{v_i}$ are mutually orthogonal and orthogonal to $\mathrm{range}(Y)$, so the planes $\operatorname{span}\{Y\ket{v_i}, V_M\ket{v_i}\}$ are mutually orthogonal. Rotating $Y\ket{v_i}$ to $V_M\ket{v_i}$ within each plane (and acting as $I$ on their orthogonal complement) defines a unitary $A_{\mathrm{rot}}$ determined by $V_M$ such that $A_{\mathrm{rot}} Y = V_M$ and $\opnorm{A_{\mathrm{rot}} - I} \le \sqrt{2}\,\delta_{\mathrm{ov}}$.

We define the deterministic extension map $F(V_M) = A_{\mathrm{rot}} R_Y$ on the event $\delta_{\mathrm{ov}} < 1$, and on the probability-zero event $\delta_{\mathrm{ov}} = 1$ we take $F(V_M)$ to be a fixed deterministic unitary extension (via Gram--Schmidt) satisfying $F(V_M)(\ket{1^{\lambda+w_{\mathrm{HT}}-n_X}}\ket{x}) = V_M\ket{x}$ for all~$x$. Setting $W = M^\dagger F(MV)$ gives $W(\ket{1^{\lambda+w_{\mathrm{HT}}-n_X}}\ket{x}) = V\ket{x}$ for all~$x$. For fixed $V$, under $M \mapsto M U_1$, any unitary $U_1$ satisfying $U_1 V = V$ preserves both the Haar distribution of $M$ and the product $MV$, while mapping $W$ to $U_1^\dagger W$. Since left multiplication by such $U_1^\dagger$ maps any unitary extension of $V$ onto every other, the distribution of $W$ is uniform over unitary extensions of~$V$ and matches $\mathsf{Ideal}_{\lambda,p,\Phi_D}$ of Huang and Tang (Lemma~4.9, Remark~2, and Figure~1 of~\cite{HT26}).

\proofstage{Error bound and nearby channels} By \cref{eq:flagcont}, we have $\opnorm{G(V_M) - G(Y)} \le 3\sqrt{2}\,\delta_{\mathrm{ov}}$, which together with $\opnorm{A_{\mathrm{rot}} - I} \le \sqrt{2}\,\delta_{\mathrm{ov}}$ gives
\[
  \max\bigl\{\opnorm{\widehat{W} T_{\mathrm{fl}} - T_{\mathrm{fl}} W},\, \opnorm{\widehat{W}^\dagger T_{\mathrm{fl}} - T_{\mathrm{fl}} W^\dagger}\bigr\} \le 4\sqrt{2}\,\delta_{\mathrm{ov}}.
\]
Hence $q$ calls incur trace distance at most $4\sqrt{2}\,q\delta_{\mathrm{ov}}$.

By Lemma~5.2 of~\cite{Ver12}, the unit sphere in $\mathbb{C}^{|X|}$ admits a $1/4$-net $\mathcal{N}$ of size at most $9^{2|X|}$, and $\delta_{\mathrm{ov}} \le 2\max_{\ket{u},\ket{v} \in \mathcal{N}} |\bra{1^{\lambda+w_{\mathrm{HT}}-n_X}}\bra{u} M V \ket{v}|$. Since $\Pr[|\bra{1^{\lambda+w_{\mathrm{HT}}-n_X}}\bra{u} M V \ket{v}| > t] = (1 - t^2)^{h-1}$ for each pair, a union bound over $\mathcal{N} \times \mathcal{N}$ gives $\Pr[\delta_{\mathrm{ov}} > 2t] \le 9^{4|X|}(1 - t^2)^{h-1}$. Setting $t = 2^{-\lambda/4}$ and using $h/|X| = 2^{\lambda + w_{\mathrm{HT}} - n_X} \ge 2^\lambda$, we bound the ideal-coupling error over $q = \poly(\lambda)$ queries by $8\sqrt{2}\,qt + 9^{4|X|}(1 - t^2)^{h-1} = \negl(\lambda)$.

Replacing $G(V)$ and $M$ by their stateful simulations adds negligible error with no prior query bound. Finally, for any channel $\Phi$ with $\dnorm{\Phi - \Phi_D} = \epsilon$, each query to $W$ uses one call to $G(V)$, so \cref{lem:ideal-linear} at environment size $e_{\mathrm{HT}}$ adds at most $4q^2\epsilon$ over $q$ queries and satisfies Definition~4.5 of~\cite{HT26}.
\end{proof}

\section{Private-key classical verification of quantum sampling}\label{app:sampling}

We prove \cref{cor:sampling-verif} and \cref{rem:sampling-qpro} for Protocol~1 (\cref{sec:sampling-verif}). In \cref{app:samp-list}, we approximate the ideal functionality $\mathcal{I}_{\Phi_\rho,e}$ of the no-input channel $\Phi_\rho$ preparing~$\rho$ by a fixed list of $r$ independent samples. In \cref{app:samp-soundness}, we use this list representation to establish completeness, verifier efficiency, and adaptive simulation-based security.

\subsection{From \texorpdfstring{$\mathcal{I}_{\Phi_\rho,e}$}{I(Phi\_rho,e)} to a list of samples}\label{app:samp-list}

\begin{lemma}[Approximation of $\mathcal{I}_{\Phi_\rho,e}$ by a finite list]\label{lem:sampling-list}
Let $2^e \ge |B|$, and for any state $\rho$ on~$B$ let $\Phi_\rho$ denote the no-input channel preparing~$\rho$. Fix an algorithm making at most $q'$ queries to the ideal functionality $\mathcal{I}_{\Phi_\rho,e}$. The algorithm may include a stateful verifier and classical auxiliary input, and its initial state and all its operations between queries are independent of the Haar-random unitary of $\mathcal{I}_{\Phi_\rho,e}$ and of the samples below. Let $p(\rho)$ be its acceptance probability, and let $\sigma_0, \dots, \sigma_{r-1}$ be independent samples from a distribution on states with mean~$\rho$. Then for every integer $r \ge 1$,
\[
  \left|p(\rho) - \E\, p\!\left(\frac{1}{r}\sum_{i=0}^{r-1} \sigma_i\right)\right|
  \le \frac{14(q')^3}{r},
\]
where the uniform mixture of $r$ independent samples inside the expectation stays fixed across all $q'$ queries.
\end{lemma}

\begin{proof}
By \cref{lem:ideal-linear-poly}, $p(\rho)$ is a polynomial of degree at most $2q'$ in the entries of~$\rho$. Following Zhandry's small-range distribution analysis~\cite{Zha12}, we expand each monomial of degree $1 \le m \le 2q'$ at $\frac{1}{r}\sum_{i=0}^{r-1} \sigma_i$ and group $m$-tuples of indices by their collision pattern (the partition of $\{1,\dots,m\}$ induced by index equalities). A collision pattern with $b \le m$ distinct indices contributes an $r$-independent moment multiplied by
\[
  \frac{r(r-1)\cdots(r-b+1)}{r^m}
  = r^{b-m}\prod_{j=0}^{b-1}\left(1 - \frac{j}{r}\right),
\]
which is a polynomial of degree at most $m - 1$ in $1/r$. At $1/r = 0$, only the collision pattern with $m$ distinct indices ($b = m$) contributes, and by independence this recovers the monomial evaluated at~$\rho$. We sum over all monomials to express the expectation as $g(1/r)$ for a polynomial $g$ of degree at most $\max\{0, 2q' - 1\}$ with $g(0) = p(\rho)$ and $g(0), g(1/r) \in [0,1]$ for all integers $r \ge 1$. When $g$ is constant, the difference is zero. Otherwise, we apply Theorem~B.1 of~\cite{Zha12} with $\Delta = 1$ to obtain $|g(1/r) - g(0)| \le \frac{\pi^2}{6}\cdot\frac{(2q' - 1)^3}{r} \le \frac{14(q')^3}{r}$.
\end{proof}

Let $\sigma_i = \ket{t_i}\!\bra{t_i}$ for independent samples $\mathbf{t} = (t_0, \dots, t_{r-1})$, where $r$ is a polynomially bounded power of two with $\log_2 r \le e$. Then $V_{\mathbf{t}} = r^{-1/2}\sum_{i=0}^{r-1} \ket{t_i}_B \ket{i}_E$, with $i$ padded by zeros to $e$ bits, is a real-valued Stinespring dilation of the channel preparing their uniform mixture. We prepare $V_{\mathbf{t}}$ from $\ket{0}$ using Hadamard gates and a reversible table lookup, which by \cref{eq:flag} yields a circuit for $\mathcal{R}(G(V_{\mathbf{t}}))$. By \cref{lem:sim-model}, $\mathsf{Sim}$ can use $V_{\mathbf{t}}$ in place of the Haar-random dilation without changing any public circuit parameter.

\subsection{Completeness and adaptive simulation-based security}\label{app:samp-soundness}

\begin{figure}[tbp]
\centering
\begin{tikzpicture}[x=1cm,y=1cm,font=\footnotesize,
  card/.style={draw=black!28,line width=0.55pt,fill=black!1.5,rounded corners=3pt},
  box/.style={draw=black!55,line width=0.55pt,fill=white,rounded corners=2pt,inner xsep=3.5pt,inner ysep=3.5pt,align=center},
  bluebox/.style={box,draw=blue!55!black,fill=blue!6},
  tealbox/.style={box,draw=teal!60!black,fill=white},
  idealbox/.style={box,draw=teal!65!black,line width=0.7pt,fill=teal!13},
  arr/.style={-{Stealth[length=4.5pt,width=3.2pt]},line width=0.6pt,black!75},
  biarr/.style={{Stealth[length=4.5pt,width=3.2pt]}-{Stealth[length=4.5pt,width=3.2pt]},line width=0.6pt,black!75},
  albl/.style={font=\scriptsize,align=center,inner sep=1.2pt}
]
\node[font=\footnotesize\bfseries] at (3.87,4.42) {Real interaction};
\node[box,font=\scriptsize,minimum width=1.48cm,inner xsep=3pt,minimum height=2.04cm] (advR) at (1.04,2.50) {Adversary\\$\mathcal{A}$\\[2pt]{$s_{\mathrm{pub}},\,\mathrm{aux}$}};
\node[bluebox,font=\scriptsize,minimum width=3.56cm,minimum height=0.80cm] (obfR) at (5.66,3.12) {$K=\mathsf{Obf}(D^{\mathrm{auth}}_k)$\\[-1pt]{classical oracles}};
\node[bluebox,font=\scriptsize,minimum width=3.56cm,minimum height=0.86cm] (verR) at (5.66,1.90) {Stateful verifier $(k,\mathcal{U})$\\[-1pt]{insert $x$, check $\tau=h_{a_x}(z)$}};
\node[box,font=\scriptsize,minimum width=7.14cm,minimum height=0.58cm] (zR) at (3.87,0.48) {$\mathcal{Z}$ ($\mathcal{A}$'s final state and public transcript, no $k$) $\to \{0,1\}$};

\node[font=\normalsize] at (8.02,2.24) {$\approx_c$};

\node[font=\footnotesize\bfseries] at (12.17,4.42) {Simulated interaction};
\node[box,font=\scriptsize,minimum width=1.48cm,text width=1.32cm,inner xsep=2.2pt,minimum height=2.04cm] (advS) at (9.18,2.50) {Adversary\\$\mathcal{A}$\\[2pt]{$s_{\mathrm{pub}},\,\mathrm{aux}$}};
\node[tealbox,font=\scriptsize,minimum width=2.16cm,text width=1.96cm,inner xsep=3pt,inner ysep=2.8pt,minimum height=0.98cm] (obfS) at (12.41,3.04) {$\mathsf{Obf}(D^{\mathrm{auth}}_{0,k'})$\\[-0.2pt]{dummy circuit}\\[-1pt]{($y=0^{n_{\mathrm{out}}}$)}};
\node[tealbox,font=\scriptsize,minimum width=2.16cm,text width=1.96cm,inner xsep=3pt,minimum height=0.80cm] (verS) at (12.41,1.88) {Verifier $(k',\mathcal{U})$\\[-1pt]{insert $x$, verify}};
\node[idealbox,font=\scriptsize,minimum width=0.92cm,text width=0.72cm,inner xsep=2.8pt,minimum height=0.80cm] (idealD) at (15.42,1.88) {Ideal\\[-1pt]$\mathcal{D}$};
\node[box,font=\scriptsize,minimum width=7.14cm,minimum height=0.58cm] (zS) at (12.17,0.48) {$\mathcal{Z}$ ($\mathcal{A}$'s final state and public transcript) $\to \{0,1\}$};

\begin{scope}[on background layer]
  \draw[card] (0.00,0) rectangle (7.74,4.68);
  \draw[card] (8.30,0) rectangle (16.04,4.68);
  \node[fit=(obfS)(verS),draw=teal!60!black,densely dashed,line width=0.6pt,fill=teal!5,rounded corners=2.5pt,inner xsep=3pt,inner ysep=6pt] (simbox) {};
\end{scope}
\node[draw=teal!60!black,line width=0.45pt,fill=white,rounded corners=1.5pt,inner xsep=3.5pt,inner ysep=1.2pt,font=\scriptsize\bfseries,text=teal!60!black] at ([yshift=1pt]simbox.north) {$\mathsf{Sim}_{\mathrm{samp}}$};

\draw[biarr] (advR.east |- obfR) -- node[above=1.5pt,albl]{quantum\\[-1pt]queries} (obfR.west);
\draw[arr] ($(advR.east |- verR)+(0,0.20)$) -- node[above=1pt,albl]{$(x,z,\tau)$} ($(verR.west)+(0,0.20)$);
\draw[arr] ($(verR.west)+(0,-0.20)$) -- node[below=1pt,albl]{$z\oplus p_x/\bot$} ($(advR.east |- verR)+(0,-0.20)$);
\draw[arr] (advR.south) -- node[right=2pt,albl]{state} (advR.south |- zR.north);
\draw[arr] (verR.south) -- node[left=2pt,albl]{transcript} (verR.south |- zR.north);

\draw[biarr] (advS.east |- obfS) -- node[above=1.5pt,albl]{queries} (simbox.west |- obfS);
\draw[arr] ($(advS.east |- verS)+(0,0.20)$) -- node[above=1pt,albl]{$(x,z,\tau)$} ($(simbox.west |- verS)+(0,0.20)$);
\draw[arr] ($(simbox.west |- verS)+(0,-0.20)$) -- node[below=1pt,albl]{$y/\bot$} ($(advS.east |- verS)+(0,-0.20)$);
\draw[biarr] (simbox.east |- verS) -- node[above=1.5pt,albl]{accept} node[below=1.5pt,albl]{$y\leftarrow\mathcal{D}$} (idealD.west);
\draw[arr] (advS.south) -- node[right=2pt,albl]{state} (advS.south |- zS.north);
\draw[arr] (simbox.south) -- node[left=2pt,albl]{transcript} (simbox.south |- zS.north);
\end{tikzpicture}
\caption{Adaptive simulation-based security for private-key classical verification of quantum sampling (\cref{cor:sampling-verif}(iii)). Left: given the public string $s_{\mathrm{pub}}$ and auxiliary input $\mathrm{aux}$, $\mathcal{A}$ adaptively interleaves quantum queries to $K=\mathsf{Obf}(D^{\mathrm{auth}}_k)$ with up to $M$ classical submissions to the stateful verifier $(k,\mathcal{U})$. Right: $\mathsf{Sim}_{\mathrm{samp}}$ runs an obfuscation $\mathsf{Obf}(D^{\mathrm{auth}}_{0,k'})$ of the dummy authenticated circuit internally and calls its sampling oracle for $\mathcal{D}$ once on each accepted submission. Here $\approx_c$ denotes computational indistinguishability.}
\label{fig:sampling-online}
\end{figure}
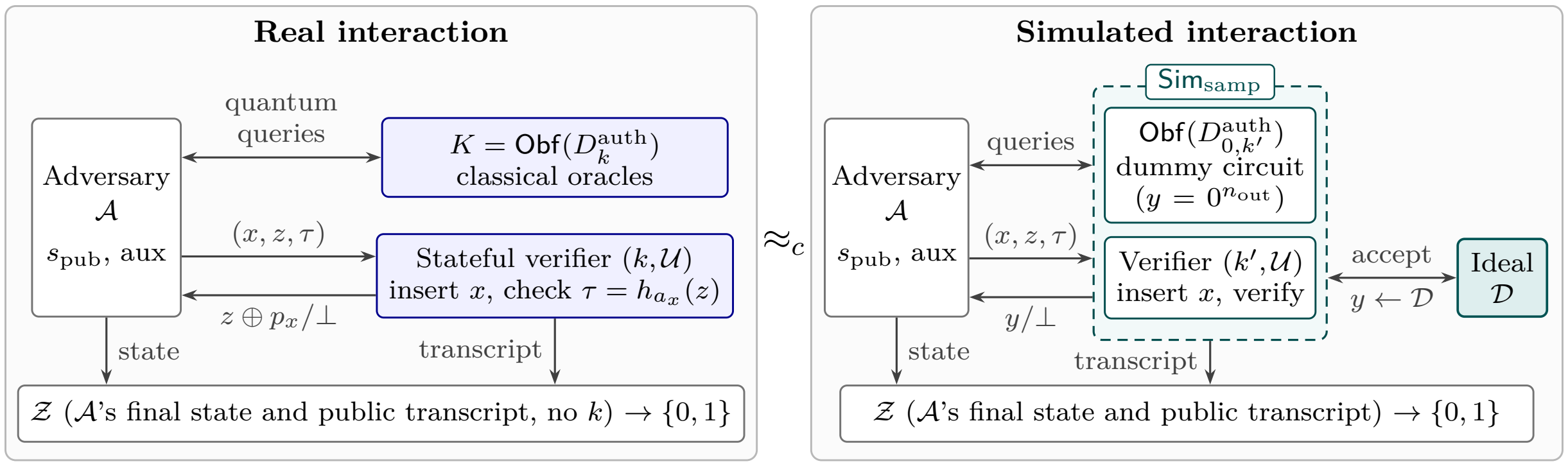

Set $N = 2^\lambda$. In Protocol~1, we output $(x,z,\tau)$ as a classical mixture by retaining $(x,y)$ in the discarded environment. We pad both $D^{\mathrm{auth}}_k$ and the dummy circuit $D^{\mathrm{auth}}_{0,k'}$ (formed from a fresh key $k'$ by fixing $y = 0^{n_{\mathrm{out}}}$) to common publicly computable circuit parameters depending only on $\lambda$ and those of~$D$. \Cref{fig:sampling-online} depicts the real and simulated interactions.

\begin{proof}[Proof of \cref{cor:sampling-verif} and \cref{rem:sampling-qpro}]
We deduce completeness and verifier efficiency from \cref{thm:main}, a nonce-collision bound, and an operation count. For adaptive security, we replace the ideal functionality in both interactions by a fixed list of $r$ independent authenticated samples (\cref{lem:sampling-list,lem:sim-model}). This step reduces PRF access to $r+M$ classical evaluations and allows pairwise independence of the MAC to rule out forgeries outside the list as $r$ varies over polynomial powers of two.

\proofstage{Completeness and verifier efficiency} Let $p_{\mathrm{auth}} = \poly(\lambda, |D^{\mathrm{auth}}_k|)$ be the polynomial factor from \cref{thm:main} on $D^{\mathrm{auth}}_k$, so for every obfuscated program $K$ the diamond-norm error is at most $p_{\mathrm{auth}}\,2^{-\lambda/2}$. Under the ideal channel, $M$ independent samples have distinct nonces except with probability at most $\binom{M}{2}/N$, and on distinct nonces every tag passes verification and every ciphertext decrypts to its sample from $\mathcal{D}$. By \cref{thm:main}, the statistical distance between the $M$ verifier outputs and $\mathcal{D}^{\otimes M}$ is at most
\[
  \frac{M p_{\mathrm{auth}}\,2^{-\lambda/2}}{2} + \frac{\binom{M}{2}}{N} = \negl(\lambda).
\]
Honest evaluation runs only the obfuscated sampler. On each submission, the verifier performs one lookup and insertion in the set $\mathcal{U}$ of size at most $M$, one evaluation of $F_k$, and one matrix-vector multiplication over $\F_2$ with a matrix in $\F_2^{\lambda\times n_{\mathrm{out}}}$. This takes classical time $\poly(\lambda, n_{\mathrm{out}}, \log M)$ without running~$D$.

\proofstage{Adaptive simulation-based security} We define $\mathsf{Sim}_{\mathrm{samp}}$ to sample a fresh key $k'$, obfuscate the padded dummy circuit $D^{\mathrm{auth}}_{0,k'}$, output the resulting public string, and answer oracle queries using that obfuscation. On each submission $(x,z,\tau)$, $\mathsf{Sim}_{\mathrm{samp}}$ performs the format check, insertion into~$\mathcal{U}$, and tag check $\tau = h_{a_x}(z)$ of Protocol~1 under~$k'$, with $a_x$ derived from $F_{k'}(x)$. Whenever the check passes, we query the sampling oracle for a fresh sample from $\mathcal{D}$, and otherwise we output~$\bot$. In the QPrO setting of \cref{rem:sampling-qpro}, we first analyze the experiment with a uniformly random QPrO permutation and switch to a strong PRP at the end.

We fix $D$ and $(\mathcal{A}, \mathcal{Z}) \in \mathcal{X}$, and let $r$ be any efficiently computable, polynomially bounded power of two, so $\log_2 r \le e$ for large $\lambda$ because $e \ge \lambda$. We compare the real and simulated interactions in four steps:
\begin{enumerate}[label=(\arabic*),leftmargin=1.8em]
\item \emph{Replacing the obfuscated program by a list of $r$ samples.} In both interactions, we replace the obfuscated sampler by the simulator of \cref{thm:sim-ideal} (or \cref{cor:qpro} in the QPrO model). This step incurs negligible loss, since fixing a worst-case key $k$ or $k'$ (together with $D$ in the simulated interaction) in classical advice would otherwise violate \cref{thm:sim-ideal} or \cref{cor:qpro}. Let $q' = \poly(\lambda)$ bound all ideal queries of $\mathsf{Sim}$, including those made through~\cite{BJRT25}. By \cref{lem:sampling-list}, we replace each ideal channel by the uniform mixture of $r$ independent authenticated samples at cost at most $14(q')^3 / r$ in each interaction, and by \cref{lem:sim-model} we substitute the dilation $V_{\mathbf{t}}$ with zero error.

\item \emph{Random pads and distinct nonces.} We replace $F_k$ and $F_{k'}$ by uniform random functions at negligible loss via a reduction making $r + M$ classical PRF calls with $D$ in classical advice. We then couple the $r$ list nonces in the two experiments to coincide, and condition on those $r$ nonces being distinct at cost at most $\binom{r}{2} / N$.

\item \emph{Coupling the lists.} Conditioned on distinct list nonces, we draw independent $Y_x \leftarrow \mathcal{D}$ and uniform $Z_x \in \{0,1\}^{n_{\mathrm{out}}}$ for each list nonce~$x$. We set $p_x^{\mathrm{real}} = Z_x \oplus Y_x$ and $p_x^{\mathrm{sim}} = Z_x$, and share uniform pads outside the list and uniform $a_x = (H_x, b_x)$ everywhere. Both interactions then use the exact same list $(x, Z_x, h_{a_x}(Z_x))$ independently of $(Y_x)$. Since each nonce is accepted at most once, when $\mathsf{Sim}_{\mathrm{samp}}$ returns $Y_x = Z_x \oplus p_x^{\mathrm{real}}$ on an accepted list nonce~$x$ (and fresh samples from $\mathcal{D}$ elsewhere), the two views coincide until some pair $(x, z)$ outside the list is accepted.

\item \emph{Unforgeability outside the list.} Consider the first formatted submission with nonce~$x$ in the simulated interaction. If $x$ is off the list, then $a_x$ is uniform; if $x$ is on the list with $z \ne Z_x$, then $H_x$ remains uniform given $h_{a_x}(Z_x)$ (the only prior dependence on $a_x$), so $h_{a_x}(z) = h_{a_x}(Z_x) \oplus H_x(z \oplus Z_x)$ is uniform. In either case, $\tau = h_{a_x}(z)$ holds with probability $1/N$. Since even rejected submissions insert $x$ into~$\mathcal{U}$, a union bound over at most $M$ submissions gives forgery probability at most $M / N$.
\end{enumerate}

Steps~(1)--(4) bound the distinguishing advantage for every efficiently computable polynomial power of two~$r$ by $28(q')^3/r + (\binom{r}{2} + M)/N + \negl(\lambda)$, where the negligible term may depend on~$r$. Since $\mathsf{Sim}_{\mathrm{samp}}$ does not depend on~$r$, we rule out an advantage of at least $1/q_{\mathrm{adv}}(\lambda)$ infinitely often for any polynomial~$q_{\mathrm{adv}}$ by choosing a power of two $r \ge 112\,q_{\mathrm{adv}}(\lambda)(q' + 1)^3$. Thus the distinguishing advantage is negligible. In the QPrO setting (\cref{rem:sampling-qpro}), we replace the uniform QPrO permutation in the simulated interaction by a freshly keyed strong PRP to obtain a quantum polynomial-time simulator at negligible loss. The reduction answers QPrO queries using its forward and inverse permutation oracles together with the QPrO's PRF family, and runs $D$ from classical advice to sample from~$\mathcal{D}$.
\end{proof}

\begin{remark}[Indistinguishability of classical-output circuits]\label{rem:sampling-classical}
Consider two sequences of no-input circuits with common circuit parameters that output classical mixtures. The obfuscated programs of \cref{thm:main} are computationally indistinguishable against $\mathcal{X}$ if and only if their single-sample output distributions are computationally indistinguishable against $\mathcal{X}$ with the same independent classical auxiliary input. We obtain the forward implication by evaluating the obfuscated program once. Conversely, suppose an adversary distinguishes the obfuscated programs with non-negligible advantage. By \cref{thm:sim-ideal,lem:sampling-list} and the dilation $V_{\mathbf{t}}$ for a sufficiently large polynomial power of two~$r$, we can also distinguish lists of $r$ independent samples with non-negligible advantage. A hybrid over the $r$ list positions then gives a single-sample distinguisher holding both circuit descriptions in classical advice.
\end{remark}

\section{Obfuscation in the plain model}\label{app:plain}

We prove \cref{prop:plain-phase} in \cref{app:plain-phase} and \cref{prop:plain-width} in \cref{app:plain-width}.

\subsection{One-qubit phase gates and one-way functions}\label{app:plain-phase}

\begin{proof}[Proof of \cref{prop:plain-phase}]
We first lower-bound the statistical distance between accurate program distributions for $U_0$ and $U_\theta$ via a single evaluation on~$\ket{+}$. For~(i), we couple the ideal dilations to bound the output shift of a $q$-query simulator by $q\theta$. For~(ii), we choose a negligible angle $\theta$ with $\theta^2$ much larger than the correctness error to obtain statistically far yet computationally indistinguishable distributions for Goldreich's one-way-function construction~\cite{Gol90}.

\proofstage{Statistical-distance lower bound} Give $\theta$ to the distinguisher as auxiliary input. The distinguisher evaluates the received string $K$ on $\ket{+}$ (returning a fixed state on invalid strings) to obtain a state $\rho_K$, and measures against $\ket{u_\theta} = U_\theta\ket{+}$. Let $r_\theta(K) = 1 - \bra{u_\theta}\rho_K\ket{u_\theta}$ denote the resulting rejection probability. Since $\ket{u_0}\!\bra{u_0} + \ket{u_\theta}\!\bra{u_\theta}$ has largest eigenvalue $1 + \cos\theta$, every string satisfies $r_0(K) + r_\theta(K) \ge 1 - \cos\theta$. Weighting by $\min\{P_0(K), P_\theta(K)\}$ shows that any two string distributions $P_0, P_\theta$ with statistical distance $\mathrm{SD}(P_0, P_\theta)$ satisfy
\begin{equation}\label{eq:plain-overlap}
  \bigl(1 - \mathrm{SD}(P_0, P_\theta)\bigr)(1 - \cos\theta)
  \le \E_{P_0}[r_0] + \E_{P_\theta}[r_\theta].
\end{equation}
Here $\rho_K$ does not depend on $\theta$, since $\theta$ is used only in the final measurement. Let $\epsilon_{\mathrm{rej}}$ be the largest expected rejection probability of real programs over the gates of the family. Applying correctness to a sequence of gates attaining this maximum shows that $\epsilon_{\mathrm{rej}}$ is negligible.

\proofstage{Proof of~(i)} Fix any simulator making $q = \poly(\lambda)$ ideal queries with $q \ge 1$ and without receiving~$\theta$. Coupling the dilations as $I \otimes \ket{v}$ and $U_\theta \otimes \ket{v}$ with a common Haar-random unit vector $\ket{v}$ equates their range projectors. The corresponding unitaries $G(V)$ of \cref{eq:flag} therefore differ only on their off-diagonal blocks, with operator-norm difference $2\sin(\theta/2) \le \theta$, and this bound is preserved under $\mathcal{R}$ and controlled queries. A $q$-query hybrid thus bounds the statistical distance between simulated strings by $q\theta$. For large $\lambda$, we choose an allowed angle $\theta = \pi 2^{-j} \in [1/(4q), 1/(2q)]$. By \cref{eq:plain-overlap} and $q\theta \le 1/2$, the simulated rejection probability on at least one of the two gates is at least $(1 - \cos\theta)/4 \ge 1/(32\pi^2 q^2)$ since $1 - \cos\theta = 2\sin^2(\theta/2) \ge 2\theta^2/\pi^2$ on $[0,\pi]$. A single evaluation therefore achieves distinguishing advantage at least $1/(32\pi^2 q^2) - \epsilon_{\mathrm{rej}}$.

\proofstage{Proof of~(ii)} Choose $\theta = \pi 2^{-j}$ within a factor of two of $\max\{\epsilon_{\mathrm{rej}}^{1/4}, \pi 2^{-\lambda}\}$. The channel diamond distance is at most $2\opnorm{I - U_\theta} \le 2\theta = \negl(\lambda)$, whereas $1 - \cos\theta = \Omega(\theta^2)$ and \cref{eq:plain-overlap} give $\mathrm{SD}(P_0, P_\theta) = 1 - \negl(\lambda)$ for real programs.

Since the target angle index $j$ and hash output length $k$ need not be efficiently computable, we evaluate Goldreich's construction~\cite{Gol90} (via~\cite{ILL89,HILL99}) in parallel over all pairs $(j,k)$ on independent inputs and isolate a target pair using classical advice. Write $f_j(b, \omega) = \mathsf{Obf}(1^\lambda, D_{b\pi 2^{-j}}; \omega)$ with common padded input length $m$ for $(b, \omega)$, and set $t = (\lambda + m)^4$. On $t$ independent uniform inputs $\mathbf{x} = ((b_i, \omega_i))_{i=1}^t$ with bits $\mathbf{b} = (b_i)_{i=1}^t$ and images $\mathbf{y} = f_j^{\otimes t}(\mathbf{x})$, define our classical polynomial-time function as the parallel evaluation on independent inputs across all $1 \le j \le \lambda$ and $0 \le k \le mt$ of
\[
  (\mathbf{x}, h) \longmapsto (\mathbf{y}, \mathbf{b}, h, h\mathbf{x}),
  \qquad
  h \in \F_2^{k \times mt}.
\]
Sampling independent inputs for all other pairs reduces inverting this parallel function to inverting a single component $(j,k)$ stored in classical advice. At the chosen $j$, maximum likelihood recovers each bit of $\mathbf{b}$ from $\mathbf{y}$ with error $(1 - \mathrm{SD}(P_0, P_\theta))/2$ and hence recovers $\mathbf{b}$ with negligible error by a union bound over the $t$ coordinates. Meanwhile, $t$ iO hybrids replacing each program by $\mathsf{Obf}(D_0)$ make $(\mathbf{y}, \mathbf{b})$ computationally indistinguishable from $(\mathbf{y}, R_t)$ for uniform $R_t \in \{0,1\}^t$.

Set $M_{\mathrm{pre}} = |(f_j^{\otimes t})^{-1}(\mathbf{y})|$ and $k = \max\{0, \lfloor \E\log_2 M_{\mathrm{pre}} - t/2 \rfloor\}$. We combine Goldreich's analysis~\cite{Gol90} via Hoeffding's inequality~\cite{Hoe63} and the leftover hash lemma~\cite{ILL89,HILL99} with maximum-likelihood recovery of $\mathbf{b}$ and the $t$ iO hybrids above. Then $(\mathbf{y}, \mathbf{b}, h, h\mathbf{x})$ is computationally indistinguishable from $(\mathbf{y}, R_t, h, R_k)$ for uniform $R_k \in \{0,1\}^k$, whereas outside a negligible Hoeffding tail event a random tuple $(\mathbf{y}, R_t, h, R_k)$ falls in the image of component $(j,k)$ with probability at most $2^{1 - t/4}$. Since preimage verification calls any quantum inverter in $\mathcal{X}$ once without disturbing its classical advice, component $(j,k)$ is post-quantum one-way. Standard input-length padding (with a worst-case input length fixed in classical advice) extends the function to all input lengths.
\end{proof}

\subsection{Equivalence of plain-model iO for circuits of logarithmic total width}\label{app:plain-width}

\begin{proof}[Proof of \cref{prop:plain-width}]
We first check (i)~$\Rightarrow$~(ii), (iii)~$\Rightarrow$~(i), and Choi-matrix computation at logarithmic total width. To prove the general sufficiency of~(ii), we compute the continuously varying dilation $\sqrt{C_\Phi}$ via~\cite{ZWY26}, obfuscate each bit of its randomly shifted binary expansion, and assemble and amplify the resulting projected unitary encoding~\cite{GSLW19}.

\proofstage{Implications (i)~$\Rightarrow$~(ii) and (iii)~$\Rightarrow$~(i), and Choi computation} For (i)~$\Rightarrow$~(ii), we discard the input qubit. Since $\sqrt{\beta} \in [0, 1/\sqrt{2}]$, we approximate $\arcsin(\sqrt{\beta})/\pi$ to $\lambda$ fractional bits within $2^{-\lambda}$, and for each $j$ we independently obfuscate angle $\pi 2^{-j}$ when fractional bit $j$ is~$1$ and angle~$0$ otherwise. Sequential evaluation on $\ket{+}$ applies the sum $\theta$ of nonzero angles, so measuring against $\ket{-}$ accepts with probability $\sin^2\theta$ up to evaluation errors. Equal biases yield identical program distributions. Whenever two distinct biases in $\{0, 2^{-1}, \dots, 2^{-\lambda}\}$ are negligibly close, the larger bias is at most twice their difference and hence negligible. Every nonzero angle in both expansions is therefore negligible, so iO replaces each component program by an obfuscation of~$I$.

Restricting the circuit class gives (iii)~$\Rightarrow$~(i) once $c\log_2(\lambda+1) \ge 1$. At logarithmic total width, we compute the entries of the Choi matrix deterministically to $p$ bits of precision by multiplying the polynomial-size gate matrices of the purified circuit to precision $p + O(\log(\lambda + |D|))$. We evaluate classical controls on each basis string of the measurement outcome qubits. We now prove the general sufficiency of~(ii), which in particular implies (ii)~$\Rightarrow$~(iii).

\proofstage{Step 1: Continuous square-root dilation} Set $a = |X|$, $b = |B|$, $n = ab$, and let $C = C_\Phi$ be the unnormalized Choi matrix on $B \otimes X$. Whereas an arbitrary Stinespring dilation can jump discontinuously when eigenvalues cross, the $bn \times a$ matrix $V_{y\ell, x} = (\sqrt{C})_{yx, \ell}$ dilates $\Phi$ (since summing over $\ell$ recovers $C$ and $\Tr_B C = I_X$) and varies continuously with~$\Phi$. Indeed, if two channels lie at diamond distance $\delta$ with Choi matrices $C_0$ and $C_1$, we apply them to half of a maximally entangled state to obtain $\opnorm{C_0 - C_1} \le a\delta$, and the matrix square-root inequality $\opnorm{\sqrt{C_0} - \sqrt{C_1}} \le \opnorm{C_0 - C_1}^{1/2}$ (Theorem~X.1.1 of~\cite{Bha97}) yields
\[
  \opnorm{\sqrt{C_0} - \sqrt{C_1}} \le \sqrt{a\delta}.
\]

Since $C \ge 0$ and $\Tr C = \Tr I_X = a$, every eigenvalue of $C/a$ lies in $[0,1]$. To compute $\sqrt{C}$ stably even at zero eigenvalues, we run the inversion-free matrix square-root iteration of Zhu et al.\ (Equation~(19) of~\cite{ZWY26}) from $Y = C/a$ and $R = I - Y$ with simultaneous updates
\[
  Y \longleftarrow Y(I + R/2),
  \qquad
  R \longleftarrow R^2(3I + R)/4.
\]
Since $Y$ and $R$ are polynomials in $C/a$, they diagonalize simultaneously. On each eigenvalue $\xi \in [0,1]$ of $C/a$, the corresponding eigenvalues $\nu$ and $u$ of $Y$ and $R$ start at $\nu = \xi$ and $u = 1 - \xi$ and maintain $0 \le u \le 1$, $\nu \ge 0$, and $\nu^2 = \xi(1 - u)$. While $u \ge 1/2$, each step multiplies $1 - u$ by $(1 + u/2)^2 \ge (5/4)^2$, so after $k$ steps either $\xi \le (4/5)^{2k}$ or $u \le 1/2$; in the second case $k$ further steps give $u \le 2^{-2^k}$, so $2k$ exact steps achieve error at most $(4/5)^k$.

For finite-precision arithmetic over the $2k$ steps, we set
\[
  k = 4(\lambda + \log_2 n + 2),
  \qquad
  b_{\mathrm{prec}} = 8k + \log_2 n + 2,
\]
and compute $C$ to $b_{\mathrm{prec}} + 1$ fractional bits at initialization. Expanding the quadratic and cubic differences shows that whenever $\opnorm{Y}, \opnorm{R}, \opnorm{Y'}, \opnorm{R'} \le 2$, one joint update multiplies $\max\{\opnorm{Y - Y'}, \opnorm{R - R'}\}$ by at most~$6$. Rounding the initial matrices and every update to $b_{\mathrm{prec}}$ fractional bits with $O(b_{\mathrm{prec}} + \log n)$-bit cubic products adds operator-norm error at most $2n\,2^{-b_{\mathrm{prec}}}$ at each step. By induction, all iterates satisfy $\max\{\opnorm{Y}, \opnorm{R}\} \le 2$ and accumulate rounding error at most $3n\,6^{2k}\,2^{-b_{\mathrm{prec}}} \le 2^{-2k}$. Rescaling by $\sqrt{a}$ yields $\sqrt{C}$ within operator norm $2^{-\lambda}$ in time $\poly(\lambda, n, |D|)$.

\proofstage{Step 2: Randomly shifted binary encoding} We sample one uniformly random public shift $r$ on the $2^{-\lambda}$ grid in $[0, 1/4)$ so that close coordinates such as $0.0111\dots$ and $0.1000\dots$ rarely differ in high-order carry bits. For each real or imaginary part $w$ of an entry of our Step~1 approximation to~$V$, we round $(w + 1)/8$ to the $2^{-\lambda}$ grid, truncated to $[0, 1/4]$, and add~$r$. Since $|w| \le 1$ for exact entries of~$V$, $(w + 1)/8 \in [0, 1/4]$ and $r \in [0, 1/4)$ keep the sum in $[0, 1/2)$ without integer carry. For $\lambda \ge 2$ and each fractional bit $j \in \{1, \dots, \lambda\}$ of each shifted coordinate, we independently obfuscate the bias-$2^{-j}$ circuit when bit~$j$ is~$1$ and the constant-$0$ circuit otherwise, in a fixed order and padding.

For two negligibly close channels, let $\Delta$ be the maximum coordinate difference plus $2^{-\lambda}$, so $\Delta = \negl(\lambda)$ by Step~1. We couple both encodings to the same shift $r$ and set $k_* = \lfloor \frac{1}{2}\log_2(1/\Delta) \rfloor$. Since $r$ is uniform modulo $2^{-k_*}$, the first $k_*$ bits agree for a given coordinate except with probability at most $2^{k_*}\Delta$, and hence agree across all coordinates except with negligible probability by a union bound. Every remaining bit has bias at most $2^{-k_*} = \negl(\lambda)$, so we replace all trailing bits by obfuscations of the constant-$0$ circuit via iO hybrids with $r$, the circuit descriptions, and the hybrid index fixed in classical advice. The two program distributions are therefore computationally indistinguishable.

\proofstage{Step 3: Projected unitary encoding and amplification} We purify the bit-$j$ evaluator to a unitary $U_j$ on~$\ket{0}$, apply $X$ to a fresh ancilla controlled on output~$0$, and apply $U_j^\dagger$ to obtain a scalar block-encoding of the output-$1$ probability~$p_j$. By correctness and rounding, $\widetilde{w} = 8(\sum_{j=1}^\lambda p_j - r - 1/8)$ and the resulting matrix $\widetilde{V}$ satisfy $\E\opnorm{\widetilde{V} - V} = \negl(\lambda)$. We then apply two linear-combination-of-unitaries steps (Definition~11 of~\cite{GSLW19}). The first step sums over $j \in \{0, \dots, \lambda\}$ with selector dimension $M = 2^{\lceil\log_2(\lambda+1)\rceil}$ and a $-r - 1/8$ rotation at $j = 0$ to block-encode $\widetilde{w}/(8M)$. The second step combines real and imaginary parts across the $bn$ rows in~$B \otimes E$ and $a$ columns in~$X$ ($ab = n$) to form a projected unitary encoding $\Pi U \widetilde{\Pi} = \widetilde{V}/\Lambda$ with $\Lambda = 16Mn$.

Set $d_{\mathrm{amp}} = 2\Lambda + 1$ and $\alpha = \sin(\pi / (2 d_{\mathrm{amp}}))$, and scale the encoded operator by $\Lambda\alpha < \pi/4$ with one clean ancilla. Applying robust oblivious amplitude amplification (Definition~11 and Theorem~28 of~\cite{GSLW19}) produces a projected unitary encoding of $V_{\mathrm{amp}}$ with $\opnorm{V_{\mathrm{amp}} - V} \le \epsilon = 2 d_{\mathrm{amp}}\alpha\,\opnorm{\widetilde{V} - V}$, which also holds trivially when $\alpha\opnorm{\widetilde{V} - V} > 1/3$ because then $\epsilon \ge 2$. Tracing out the registers projected onto $\ket{0}$ by $\Pi$ removes cross terms between success and failure (contributing at most~$2\epsilon$ each), and tracing out $E$ does not increase trace distance. Since $d_{\mathrm{amp}}\alpha \le \pi/2$, the resulting diamond-norm error is at most $4\epsilon$, which is negligible in expectation.
\end{proof}

\end{document}